\documentclass[reprint, twocolumn, longbibliography, amsmath, amssymb, aps, prl, superscriptaddress]{revtex4-2}

\usepackage{physics}
\usepackage{amsthm}
\usepackage{graphicx}
\usepackage[colorlinks]{hyperref}
\hypersetup{linkcolor=magenta,urlcolor=blue,citecolor=blue}

\newtheorem{theorem}{Theorem}

\begin{document}

\title{Universality and Uniqueness of Scrooge Ensembles from Local Measurements}

\author{Chenxu Wang}
\affiliation{School of Physics Science and Engineering, Tongji University, Shanghai 200092, China}

\author{Jinfu Gu}
\affiliation{School of Physics Science and Engineering, Tongji University, Shanghai 200092, China}

\author{Xingze Qiu}
\email{xingze@tongji.edu.cn}
\affiliation{School of Physics Science and Engineering, Tongji University, Shanghai 200092, China}

\date{\today}

\begin{abstract}
A mixed quantum state admits infinitely many pure-state decompositions, among which the Scrooge (Gaussian adjusted projected) ensemble plays a universal role. Measuring the bath of a joint pure state realizes one decomposition on the subsystem, forming a basis-dependent projected ensemble. We prove that measuring every bath site in the same local basis forces the averaged projected ensemble to converge weakly to the Scrooge ensemble if and only if ratios of positive eigenvalues sharing an outcome generate all spectral ratios. This holds across all preparations with an identical-site product mean invariant under independent unitaries in every positive eigenspace. For Gibbs states, this requires exact integer combinations of energy gaps, so a detector resolving one level can still enforce Scrooge statistics. At fixed finite rank, classical mutual information bounds worst-case error, single-site probabilities predict convergence rates for varying bases, and one two-copy observable certifies convergence. The same mechanism proves hereditary uniqueness on separable Hilbert spaces without continuity or finite-entropy assumptions.
\end{abstract}

\maketitle

{\it Introduction}---A mixed density operator $\rho$ fixes every single-copy measurement probability yet arises from infinitely many pure-state distributions whose higher moments generally differ~\cite{Hughston1993}. Measuring the bath of a global pure state prepares such a conditional distribution on the remaining subsystem, called a projected ensemble, probing structure invisible to $\rho$ alone~\cite{Ho2022,Choi2023,Cotler2023,Bhore2023,Mark2024,Mark2026Review}. Among decompositions of a finite-dimensional $\rho$, the Scrooge ensemble minimizes accessible information at the subentropy bound~\cite{Jozsa1994,Datta2014,Wootters2018}, whereas an eigenstate ensemble attains Holevo's upper bound~\cite{Holevo1973}. Independently, Goldstein \textit{et al.}~\cite{Goldstein2006JSP} derived this same Gaussian adjusted projected (GAP) measure $G_\rho$ for equilibrium conditional wave functions, extending canonical typicality~\cite{Goldstein2006PRL,Popescu2006} to conditional pure states~\cite{Goldstein2016CMP,Teufel2025,Igelspacher2026}.

Understanding when local bath measurements force projected ensembles to converge to $G_\rho$, and at what rate, is central to deep thermalization and quantum state design. Chaotic dynamics can generate Haar ensembles at infinite temperature~\cite{Ippoliti2022,Ippoliti2023} and Scrooge statistics for nonuniform reduced states~\cite{Mark2024}, with moment analyses and scrambling conditions developed for local designs~\cite{McGinley2025,Mok2026}. By contrast, conserved charges make projected ensembles sensitive to both preparation and readout basis~\cite{Chang2025,Manna2025}, including Bayesian charge inference for $U(1)$ dynamics~\cite{Chang2025} and charge-concealing readouts in specific models~\cite{Manna2025}, whereas restricted Gaussian dynamics yield distinct Gaussian ensembles~\cite{Liu2024,Lucas2023,Sun2026,Russotto2026}. Separately, Ref.~\cite{Goldstein2006JSP} conjectured that mean-state consistency, unitary covariance, and Born heredity on product backgrounds uniquely select $G_\rho$, relying on an equilibrium approximation assuming continuity of the rule. Existing studies thus leave open which local readouts enforce universality for arbitrary spectra, how rapidly convergence occurs, and how to certify convergence or prove uniqueness without continuity assumptions.

Here we resolve these questions on $n$ sites whose ensemble mean is strictly $\rho^{\otimes n}$, holding the first-site mean fixed at $\rho$ so every finite-size discrepancy arises beyond the first moment. Independent unitary invariance in every positive eigenspace of $\rho^{\otimes n}$ produces controlled Gaussian branch statistics, reducing readout selectivity to a classical inference problem. Given the global product eigenvalue and the bath record, how accurately can one infer the eigenvalue at site $1$? This reduction proves continuity-free hereditary uniqueness on separable Hilbert spaces without finite-entropy assumptions (Theorem~\ref{thm:local_uniqueness}) and classifies fixed local readouts by exact eigenvalue-ratio generation (Theorem~\ref{thm:fixed_basis}). It further yields quantitative error and rate laws from single-site probabilities, single-observable certification, and a spectrum-uniform qubit law down to rank loss.

{\it Setup and axioms}---On a separable Hilbert space $\mathcal{H}$, a pure state up to global phase is represented by the rank-one projector $P_x = \ketbra{x}{x}/\norm{x}^2$ ($x \neq 0$). A pure-state ensemble is a probability distribution $\mu$ over these projectors, specified by expectations $\mu(f) = \int f(P)\,\dd\mu(P)$ of bounded continuous real tests $f$. Measuring the bath $E$ of a joint unit state $\ket{\Psi}$ on $S$ and $E$ in a predetermined orthonormal basis $\mathcal{B} = \{\ket{e_y}\}$ leaves unnormalized branches $x_y(\Psi) = (I_S \otimes \bra{e_y})\ket{\Psi}$ with Born probability $\norm{x_y(\Psi)}^2$ and state $P_{x_y(\Psi)}$ for nonzero branches. Setting $B_f(x) = \norm{x}^2 f(P_x)$ ($B_f(0) = 0$) defines the Born-weighted conditional ensemble $(\mathcal{T}_{\mathcal{B}}\nu)(f) = \mathbb{E}_{\Psi\sim\nu}[\sum_y B_f(x_y(\Psi))]$ for any joint law $\nu$.

The same quadratic weight defines GAP. For $\rho = \sum_j \lambda_j \ketbra{j}{j}$ with positive eigenvalues $\lambda_j$ summing to $1$ and support $\mathrm{supp}(\rho) = (\ker\rho)^\perp$, form $Z_\rho = \sum_j g_j \sqrt{\lambda_j}\ket{j}$ with independent standard complex Gaussians $g_j$ (independent zero-mean real and imaginary parts of variance $1/2$), giving $\mathbb{E}[\ketbra{Z_\rho}{Z_\rho}] = \rho$ and $\mathbb{E}[\norm{Z_\rho}^2] = 1$ [Supplemental Material (SM), Sec.~S1~\cite{OurSM}]. Weighting $P_{Z_\rho}$ by $\norm{Z_\rho}^2$ cancels normalization and defines $G_\rho(f) = \mathbb{E}[\norm{Z_\rho}^2 f(P_{Z_\rho})]$~\cite{Goldstein2006JSP,Tumulka2020}, restoring mean $\rho$. Because this weight shares the quadratic homogeneity of Born probabilities, conditioning acts directly on Gaussian covariances. We compare ensembles via $d_{\mathrm{BL}}(\mu, \nu) = \sup_f \abs{\mu(f) - \nu(f)}$ over real tests obeying $\abs{f(P)} \le 1$ and $\abs{f(P) - f(Q)} \le \frac{1}{2}\norm{P - Q}_1$. This metric lies in $[0, 1]$ and metrizes weak convergence (SM Sec.~S1~\cite{OurSM}). For rules $\rho \mapsto \mu_\rho$ across separable spaces and tensor products, we impose mean-state consistency (A1) $\int P\,\dd\mu_\rho(P) = \rho$, unitary covariance (A2) pushing $\mu_\rho$ forward under $P \mapsto UPU^\dagger$ for $\rho \mapsto U\rho U^\dagger$, and Born heredity (A3) $\mathcal{T}_{\mathcal{B}}\mu_{\rho_S \otimes \tau_E} = \mu_{\rho_S}$ for every product mean and predetermined bath basis~\cite{Goldstein2006JSP}. GAP satisfies A1 through A3, and global phase covariance lifts projective uniqueness to unit-sphere laws (SM Secs.~S1 and S6~\cite{OurSM}).

{\it Local uniqueness}---Write a mixed target $\rho$, initially of finite rank $r \ge 2$, over distinct positive eigenvalues $\alpha$ as $\rho = \sum_\alpha \alpha P_\alpha$, with multiplicities $m_\alpha = \Tr P_\alpha$ and sector probabilities $p_\alpha = m_\alpha \alpha$ (pure states follow directly from A1). On $n \ge 2$ sites with mean $\rho^{\otimes n}$, take site $1$ as system $S$ and sites $2$ through $n$ as bath $E$. Group all product eigenstates sharing a numerical eigenvalue $a > 0$ into one spectral block with projector $\Pi_a$ and dimension $d_a = \Tr\Pi_a \le 1/a$, merging distinct occupations whenever products collide, such as $(4/7)(1/7) = (2/7)^2$. For Gibbs states, each block is a microcanonical shell of fixed total energy. Assume A1 and A2, imposing A3 below. Because blockwise unitaries commute with $\rho^{\otimes n}$, A2 enforces invariance of $\nu_n = \mu_{\rho^{\otimes n}}$ under independent Haar unitaries in every positive eigenspace, including one-dimensional phases. Given block weights $w_a = \norm{\Pi_a\Psi_n}^2$, one may write $\ket{\Psi_n} = \sum_a \sqrt{w_a}\ket{u_a}$ with independent Haar unit vectors $\ket{u_a}$ and uniform phases (SM Sec.~S2~\cite{OurSM}), where $w_a$ fluctuates arbitrarily subject only to $\mathbb{E}[w_a] = d_a a$. For example, the single-block Haar source $\nu_n^{\mathrm{EIG}}$~\cite{Goldstein2006JSP} samples uniformly inside one block $a$ drawn with probability $d_a a$, obeying A1 and A2 while generally violating A3.

Three properties of $\rho^{\otimes n}$ drive the conditioned law toward $G_\rho$. First, spectral blocks grow large on average, enabling Gaussian coupling. Because a standard $d_a$-dimensional complex Gaussian has Haar direction and $\mathrm{Gamma}(d_a, 1)$ squared norm, rescaling each $\ket{u_a}$ by an independent normalized radius $\sqrt{x_a}$ with $d_a x_a \sim \mathrm{Gamma}(d_a, 1)$ (mean $1$, variance $1/d_a$) produces a vector $Z$ that is complex Gaussian with covariance $C_w = \sum_a (w_a/d_a)\Pi_a$ given $w$. By block orthogonality, applying $(1 - \sqrt{x_a})^2 \le (1 - x_a)^2$ and $\mathbb{E}[w_a] = d_a a$ removes the unknown weight law and yields
\begin{equation}
\label{eq:local_core_1}
\mathbb{E}\bigl[\norm{\Psi_n - Z}^2\bigr] \le \sum_a \frac{\mathbb{E}[w_a]}{d_a} = \sum_a a \equiv b_n,
\end{equation}
where $b_n$ sums each distinct positive eigenvalue of $\rho^{\otimes n}$ once and equals the mean inverse block dimension. For every mixed state, $b_n$ decays exponentially as $b_n \sim c_\rho \lambda_{\max}(\rho)^n$ with $1 \le c_\rho < \infty$ (SM Sec.~S2~\cite{OurSM}).

Second, measuring each bath site in one local basis on $\mathrm{supp}(\rho)$ mutually unbiased to an eigenbasis of $\rho$ (such as the discrete Fourier basis, completed on $\ker\rho$) forms $\mathcal{F}_n$ and conceals bath occupations. Every support outcome $\mathbf{y}$ among the $N = r^{n-1}$ records has squared overlap $1/N$ with every support eigenstring, giving each branch $Z_{\mathbf{y}}$ conditional covariance $R_w/N$, where $R_w = \Tr_E C_w = \sum_a w_a \tau_a$ and $\tau_a = \Tr_E\Pi_a/d_a$. Quadratic scaling of $B_f$ and linearity of expectation, without branch independence, give
\begin{equation}
\label{eq:local_core_2}
\sum_{\mathbf{y}} \mathbb{E}\bigl[B_f(Z_{\mathbf{y}}) \mid w\bigr] = N \cdot \frac{1}{N}\,G_{R_w}(f) = G_{R_w}(f),
\end{equation}
while Parseval's identity and Cauchy-Schwarz propagate Eq.~\eqref{eq:local_core_1} to error at most $\sqrt{2 b_n}$ (SM Sec.~S3~\cite{OurSM}). Third, draw independent one-site eigenvalues $K_1, \dots, K_n$ from $p_\alpha$ with product $A_n = \prod_{s=1}^n K_s$ ($\Pr(A_n = a) = d_a a$). Given $A_n = a$, all $d_a$ eigenstrings in block $a$ are equiprobable, so the sector weights of $\tau_a$ equal $\Pr(K_1 = \alpha \mid A_n = a)$. By site exchangeability, this equals the conditional mean empirical frequency of $\alpha$, so convexity and $\mathbb{E}[w_a] = d_a a$ force $\mathbb{E}\norm{R_w - \rho}_1 \to 0$. Imposing A3 equates $\mathcal{T}_{\mathcal{F}_n}\nu_n$ with $\mu_\rho$, and GAP continuity~\cite{Tumulka2020} yields $\mu_\rho = G_\rho$. At infinite rank, applying the Fourier basis on the top $M(n)$ bath eigenvectors with $n\sum_{j > M(n)}\lambda_j \to 0$ and completing it orthogonally defines $\mathcal{F}_n$. For joint laws $\nu_n$ ($n \ge 2$) and candidate $\mu$, define joint mean error $\gamma_n = \frac{1}{2}\norm{\mathbb{E}_{\nu_n}[P_\Psi] - \rho^{\otimes n}}_1$, symmetry defect $\kappa_n = d_{\mathrm{BL}}(\nu_n, \bar{\nu}_n)$ relative to the blockwise Haar average $\bar{\nu}_n$ (identity on the kernel), and heredity defect $\varepsilon_n = d_{\mathrm{BL}}(\mu, \mathcal{T}_{\mathcal{F}_n}\nu_n)$.

\begin{theorem}[Local uniqueness and stability]
\label{thm:local_uniqueness}
Fix a mixed density operator $\rho$ on a separable Hilbert space, a candidate law $\mu$, and joint laws $\nu_n$ ($n \ge 2$) with defects $\gamma_n, \kappa_n, \varepsilon_n$ for $\mathcal{F}_n$. Let $B_n = \sup_{\tilde{\nu}_n} d_{\mathrm{BL}}(\mathcal{T}_{\mathcal{F}_n}\tilde{\nu}_n, G_\rho)$ over exact-mean, block-invariant joint laws $\tilde{\nu}_n$. Then $B_n \to 0$, $d_{\mathrm{BL}}(\mu, G_\rho) \le 1$, and
\begin{equation}
\label{eq:local_stability}
d_{\mathrm{BL}}(\mu, G_\rho) \le \varepsilon_n + \sqrt{2}\,\kappa_n + 2\sqrt{\gamma_n} + B_n.
\end{equation}
Hence $\gamma_n, \kappa_n, \varepsilon_n \to 0$ along a common unbounded sequence forces $\mu = G_\rho$ without continuity or finite-entropy assumptions, with $B_n = O_\rho(1/n)$ at fixed finite rank.
\end{theorem}

\begin{figure}[t]
\centering
\includegraphics[width=0.93\columnwidth]{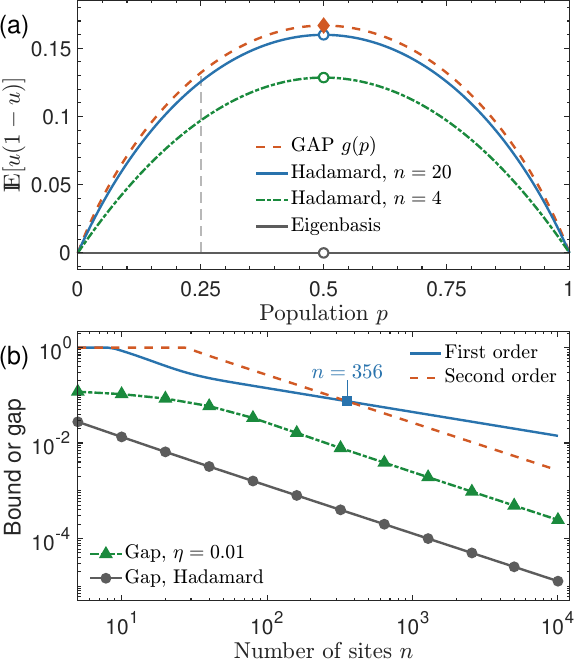}
\caption{Qubit projected ensembles for $\nu_n^{\mathrm{EIG}}$ on mean $\rho_p^{\otimes n}$. (a) Witness $\mathbb{E}[u(1-u)]$ ($u = \abs{\braket{1}{\psi}}^2$) vs.\ $p$. For $p \neq 1/2$, eigenbasis readout gives $0$ (gray), whereas Hadamard readout yields $\mu_{\mathrm{F},n}$ ($n = 4$, green; $n = 20$, blue), approaching $g(p)$ (dashed orange). At $p = 1/2$, every basis gives $1/6$ (diamond); open circles show nondegenerate $p \to 1/2$ limits. (b) At $p = 1/4$ (vertical guide in (a)), analytical Hadamard upper bounds (first order, solid blue; second order, dashed orange, crossing at $n = 356$, square) and exact witness gaps for Hadamard readout (gray circles, Eq.~\eqref{eq:qubit_1_over_n}) and rotated readout at $\eta = \sin^2\theta = 0.01$ (green triangles).}
\label{fig:qubit}
\end{figure}

The four terms in Eq.~\eqref{eq:local_stability} separate heredity failure, broken block symmetry, mean error, and finite-bath fluctuations. Here $\sqrt{2}$ is the sharp universal Lipschitz constant of Born conditioning, while a weight-repair map transfers any exact-mean bound to imperfect means at cost $2\sqrt{\gamma_n}$ (SM Secs.~S1 and S3~\cite{OurSM}, including a cutoff-free single-outcome proof). At fixed finite rank, GAP continuity gives a first-order $O_\rho(n^{-1/2})$ bound on $B_n$, whereas centered deviations ($\mathbb{E}[R_w] = \rho$) cancel the linear GAP variation and sharpen $B_n$ to an $O_\rho(1/n)$ response. These two bounds cross at $n = 356$ for $p = 1/4$ in Fig.~\ref{fig:qubit}(b) (SM Secs.~S3 and S5~\cite{OurSM}).

{\it Spectral inference}---In practice, one typically measures every bath site in one fixed local basis $\mathcal{B} = \{\ket{e_y}\}$ that may partially resolve the spectrum~\cite{Mark2024,Chang2025,Manna2025}. To classify which fixed bases enforce universal weak convergence to $G_\rho$ across all exact-mean, block-invariant preparations, note that the radial coupling in Eq.~\eqref{eq:local_core_1} is basis independent and still costs at most $\sqrt{2 b_n}$, so only the branch covariances change. In the classical reference model, each bath site $s \ge 2$ draws outcome $Y_s$ from $\bar{q}(y \mid \alpha) = \norm{P_\alpha e_y}^2 / m_\alpha$ at $\alpha = K_s$, forming $\mathbf{Y} = (Y_2, \dots, Y_n)$. Because $\mathbf{Y}$ depends only on bath labels, $I(K_1{:} \mathbf{Y}) = 0$. Information arises solely when $\mathbf{Y}$ combines with the latent block $A_n$, quantified by $\mathcal{I}_n = I(K_1{:} A_n, \mathbf{Y}) = I(K_1{:} A_n \mid \mathbf{Y})$ in nats. On a qubit ($p \neq 1/2$), the block fixes total excitation count $J$; eigenbasis readout reveals bath excitations and fixes the system bit by subtraction, whereas Hadamard readout conceals them and leaves posterior probability $J/n \to p$. In general, conditioning the Gaussian vector on $\mathbf{y}$ leaves a diagonal covariance whose sector weights are the posterior probabilities of $K_1$ given $\mathbf{Y} = \mathbf{y}$ and $w$. This yields a GAP mixture exact for $\nu_n^{\mathrm{EIG}}$ and within $\sqrt{2 b_n}$ of every admissible preparation (SM Sec.~S4~\cite{OurSM}).

Whenever distinct eigenvalues $\alpha$ and $\beta$ share an outcome of positive probability, the typical number of ambiguous bath sites grows linearly with $n$, so the hidden occupation count has width $\sqrt{n}$. Changing one hidden occupation from $\alpha$ to $\beta$ scales $A_n$ by $\beta/\alpha$ while shifting the joint observation law of $(A_n, \mathbf{Y})$ by only $O(1/n)$ in squared Hellinger distance (SM Sec.~S4~\cite{OurSM}). Let $\Gamma_{\mathcal{B}}$ be the multiplicative group of exact finite products and inverses of all such concealed ratios, calling $\alpha$ and $\beta$ equivalent when $\beta/\alpha \in \Gamma_{\mathcal{B}}$. This partitions the positive spectrum into classes $\mathcal{C}$, with $\rho_L = \sum_{\alpha \in L}\alpha P_\alpha$ and $s_L = \Tr\rho_L$. Within one class, unresolved bath transitions compensate a system change; between classes, $(A_n, \mathbf{Y})$ identifies the system class exactly. For positive-temperature Gibbs states, all levels merge ($\abs{\mathcal{C}} = 1$) if and only if every energy gap is an exact integer linear combination of gaps between levels sharing an outcome.

\begin{theorem}[Fixed-basis classification]
\label{thm:fixed_basis}
Fix a mixed state $\rho = \sum_\alpha \alpha P_\alpha$ on a separable Hilbert space and a complete orthonormal basis $\mathcal{B} = \{\ket{e_y}\}$ repeated on every bath site. For every sequence of exact-mean, block-invariant joint laws $\nu_n$ ($n \ge 2$) on $\rho^{\otimes n}$, there exist random class weights $\xi_L^{(n)}$, determined by $w$ and $\mathbf{Y}$, summing to $1$ with means $s_L$ such that $\mathcal{T}_{\mathcal{B}^{\otimes(n-1)}}\nu_n$ approaches $\mathbb{E}[G_{\rho_\xi^{(n)}}]$ in $d_{\mathrm{BL}}$ as $n \to \infty$, where $\rho_\xi^{(n)} = \sum_{L \in \mathcal{C}} \xi_L^{(n)}\rho_L/s_L$. Hence $\mathcal{T}_{\mathcal{B}^{\otimes(n-1)}}\nu_n \to G_\rho$ weakly for every such sequence if and only if $\abs{\mathcal{C}} = 1$, at rate $O_{\rho,\mathcal{B}}(1/n)$ when $\rho$ has fixed finite rank.
\end{theorem}

Within each class, unit occupation shifts become negligible against $\sqrt{n}$ bath fluctuations, and when $\abs{\mathcal{C}} = 1$ at fixed finite rank the exact mean cancels the linear GAP response to give the $1/n$ rate. Between distinct classes, observation supports are disjoint and confine each $\nu_n^{\mathrm{EIG}}$ conditional state to a single class. For eigenvectors $\ket{i}, \ket{j}$ in distinct classes, the admissible coherence modulus $\abs{\mel{i}{P}{j}}$ therefore vanishes on $\nu_n^{\mathrm{EIG}}$ yet has GAP mean $(\pi/4)\sqrt{\lambda_i\lambda_j} > 0$, proving necessity (SM Sec.~S4~\cite{OurSM}). To quantify convergence for any predetermined local basis $\mathcal{B}$, possibly varying with $n$, define $E_n(\rho, \mathcal{B}) = \sup_{\nu_n} d_{\mathrm{BL}}(\mathcal{T}_{\mathcal{B}^{\otimes(n-1)}}\nu_n, G_\rho)$ over exact-mean, block-invariant preparations at fixed finite rank $r \ge 2$ with smallest positive eigenvalue $\lambda_{\min}^+$ (equilibrium sources such as $G_{\rho^{\otimes n}}$ converge in every basis). Our Taylor bound, a two-copy agreement witness, and Pinsker's inequality yield (SM Sec.~S4~\cite{OurSM})
\begin{equation}
\label{eq:MI_law}
\begin{gathered}
\frac{\lambda_{\min}^+}{12}\,\mathcal{I}_n \le E_n(\rho, \mathcal{B}) \le \sqrt{2 b_n} + \frac{8}{(\lambda_{\min}^+)^2}\,\mathcal{I}_n, \\
\mathcal{I}_n = H(L) + O_{\rho,\mathcal{B}}(1/n) \qquad (\text{fixed }\mathcal{B}),
\end{gathered}
\end{equation}
where $H(L) = -\sum_{L\in\mathcal{C}} s_L\ln s_L$ is the entropy of the identifiable class $L = L(K_1)$ ($\mathcal{I}_n \ge H(L)$). Universal convergence thus holds if and only if $\mathcal{I}_n \to 0$, with residual information $H(L)$ (distinct from the operational conditional mutual information in Ref.~\cite{Mark2024}, as $A_n$ is latent). For nonflat spectra, $\mathbb{E}[\ln K_1 \mid A_n] = (\ln A_n)/n$ leaves an irreducible $\mathrm{Var}(\ln K_1)/n$ variance of the posterior mean of $\ln K_1$, detected by two-copy energy products for Gibbs states and fixing $E_n(\rho, \mathcal{B}) = \Theta_{\rho,\mathcal{B}}(1/n)$ for every fixed single-class basis, attained in order by $\nu_n^{\mathrm{EIG}}$.

For an $n$-dependent local basis $\mathcal{B}_n$ (channel $\bar{q}_n$) on a fixed nonflat finite-rank spectrum, Eq.~\eqref{eq:MI_law} reduces convergence to single-site overlaps. Assign each distinct positive pair $\{\alpha, \beta\}$ its common mass $\omega_n(\alpha, \beta) = \sum_y \min\{p_\alpha \bar{q}_n(y \mid \alpha),\, p_\beta \bar{q}_n(y \mid \beta)\}$, so $n\omega_n(\alpha, \beta)$ measures the number of ambiguous bath substitutions. Including pairs from largest to smallest mass (with ties) until their ratios generate all spectral ratios over the integers at weight $\omega_n^*$ yields $E_n(\rho, \mathcal{B}_n) \to 0$ if and only if $n\omega_n^* \to \infty$. Single-site probabilities also determine the exact convergence rate, separating slow algebraic count diffusion from fast exponential decay of finite residue obstructions such as parity. Beyond fixed finite rank, replacing relative entropy by a bounded classical Hellinger divergence provides a rank-independent criterion valid for infinite entropy and growing rank (SM Sec.~S4~\cite{OurSM}).

Whereas Eq.~\eqref{eq:MI_law} bounds the worst-case error, certifying a specific preparation $\nu_n$ requires only the two-copy agreement observable $f_{\mathrm{agr}}(P) = \frac{1}{2}\sum_{i=1}^r \mel{i}{P}{i}^2$ in a positive eigenbasis $\{\ket{i}\}_{i=1}^r$ of $\rho$. For $\mu_n = \mathcal{T}_{\mathcal{B}^{\otimes(n-1)}}\nu_n$ and $\Delta_n = \mu_n(f_{\mathrm{agr}}) - G_\rho(f_{\mathrm{agr}})$, the collision identity and Taylor remainder give (SM Sec.~S4~\cite{OurSM})
\begin{equation}
\label{eq:single_witness_cert}
\abs{\Delta_n} \le d_{\mathrm{BL}}(\mu_n, G_\rho) \le \sqrt{2 b_n} + \frac{96}{(\lambda_{\min}^+)^2}\bigl(\Delta_n + \sqrt{2 b_n}\bigr).
\end{equation}
Blockwise symmetry keeps $\mu_n$ within $\sqrt{2 b_n}$ of a diagonal-covariance GAP mixture of mean $\rho$. Its excess agreement is at least $1/12$ of its total posterior population variance, while the Taylor remainder bounds $d_{\mathrm{BL}}$ above by $8/(\lambda_{\min}^+)^2$ times that variance, giving the prefactor $96$. Thus $\Delta_n \to 0$ is necessary and sufficient for weak convergence of $\mu_n$ at fixed finite rank (and qualitatively at fixed infinite rank by truncation, though not as rank grows). Moreover, spherical Poincar\'e concentration proves that the projected ensemble of a typical draw $\ket{\Psi} \sim \nu_n$ converges weakly in probability to $G_\rho$ for single-class bases, with mean $d_{\mathrm{BL}}$ fluctuations $O(n^{-1/2})$ at fixed finite rank despite the $O(1/n)$ averaged bias (SM Sec.~S4~\cite{OurSM}).

\begin{figure}[t]
\centering
\includegraphics[width=0.93\columnwidth]{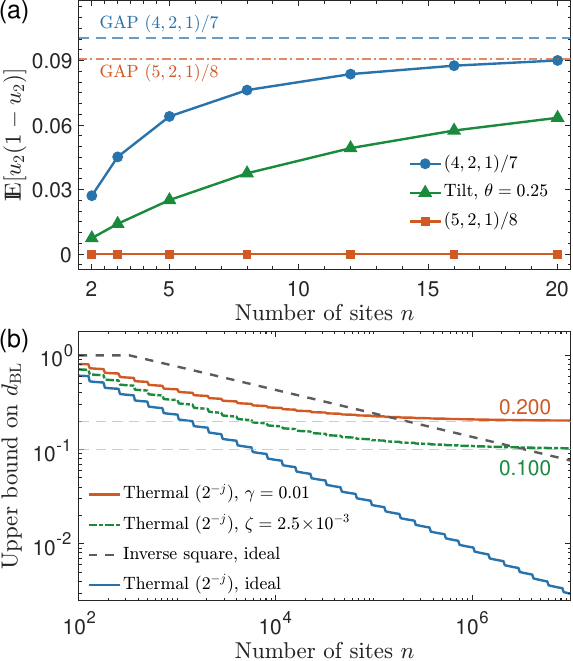}
\caption{Spectral resonances, tilted readout, and infinite-rank bounds. (a) Witness $\mathbb{E}[u_2(1 - u_2)]$ ($u_2 = \abs{\braket{2}{\psi}}^2$) for $\nu_n^{\mathrm{EIG}}$ in $\mathcal{B}_0 = \{\ket{+}, \ket{-}, \ket{2}\}$. Equal adjacent gaps for $(4,2,1)/7$ (blue circles) merge all levels, raising the witness from $4/147$ toward $0.1005$ (dashed blue); broken resonance for $(5,2,1)/8$ (orange squares) holds it at $0$ below $0.0908$ (dash-dotted orange). Tilting $\ket{+}$ and $\ket{2}$ by $\theta = 0.25$ rad on $(5,2,1)/8$ restores growth toward $0.0908$ (green triangles). (b) Ideal Theorem~\ref{thm:local_uniqueness} bounds for $\lambda_j = 2^{-j}$ (solid blue) and $6/(\pi^2 j^2)$ (dashed gray), and budgets $\gamma = 0.01$ (orange, limit $0.200$) and $\zeta = 2.5\times 10^{-3}$ (dash-dotted green, limit $0.100$) for $2^{-j}$, with gray asymptotes. Steps reflect discrete cutoffs.}
\label{fig:spectra}
\end{figure}

{\it Benchmarks}---We benchmark Theorems~\ref{thm:local_uniqueness} and \ref{thm:fixed_basis} using $\nu_n^{\mathrm{EIG}}$, which attains the worst-case finite-rank rate. On a qubit $\rho_p = (1 - p)P_{\ket{0}} + p P_{\ket{1}}$ ($0 < p < 1$, $p \neq 1/2$), $\nu_n^{\mathrm{EIG}}$ draws $J \sim \mathrm{Binomial}(n, p)$ and samples uniformly inside the $J$-excitation block (Fig.~\ref{fig:qubit}). Because $f(P_\psi) = u(1 - u)$ ($u = \abs{\braket{1}{\psi}}^2$) obeys $f_{\mathrm{agr}}(P_\psi) = \frac{1}{2} - f(P_\psi)$, the witness gap in Fig.~\ref{fig:qubit} equals $\Delta_n$ in Eq.~\eqref{eq:single_witness_cert}. Eigenbasis readout fixes the system bit and gives $0$, whereas Hadamard readout in $\{\ket{+}, \ket{-}\}$ ($\ket{\pm} = (\ket{0} \pm \ket{1})/\sqrt{2}$) conceals bath counts and yields $\mu_{\mathrm{F},n} = \mathbb{E}_J[G_{\rho_{J/n}}]$ identically because a Haar block is itself GAP and Born weighting preserves the adjusted Gaussian form~\cite{TumulkaCollapse}. Strict concavity of $g(p) = G_{\rho_p}(f)$ ($g''(p) < 0$, SM Sec.~S5~\cite{OurSM}) gives
\begin{equation}
\label{eq:qubit_1_over_n}
d_{\mathrm{BL}}(\mu_{\mathrm{F},n}, G_{\rho_p}) \ge g(p) - \mathbb{E}[g(J/n)] = \frac{c(p)}{n} + o(n^{-1}),
\end{equation}
with $c(p) = -g''(p)p(1 - p)/2$. At $p = 1/2$, all blocks merge into one Haar space and every basis gives $G_{I/2}$ (witness $1/6$); the jump in Fig.~\ref{fig:qubit}(a) reflects the symmetry discontinuity of $\nu_n^{\mathrm{EIG}}$, whereas $G_{\rho_p}$ is continuous. Writing $s = \min(p, 1 - p) \in (0, 1/2)$ and rotating the bath basis by $\theta \in [0, \pi/4]$ ($\eta = \sin^2\theta$) yields $E_n(\rho_p, \mathcal{B}_\theta) \asymp \sqrt{s}/[1 + n\min(s, \eta)]$ with absolute constants (SM Secs.~S4 and S5~\cite{OurSM}). Convergence is thus governed by the smaller of the rare population and flip probability. For Hadamard readout ($\eta = 1/2$), the global worst qubit error is $\Theta(n^{-1/2})$ at $s \sim 1/n$, while at $p = 1/4$ and $\eta = 0.01$ in Fig.~\ref{fig:qubit}(b) the witness gap stays near $g(1/4)$ for $n \ll \eta^{-1}$ before turning to $1/n$ decay.

Figure~\ref{fig:spectra}(a) demonstrates spectral compensation in a qutrit measured in $\mathcal{B}_0 = \{\ket{+}, \ket{-}, \ket{2}\}$, which resolves level $2$ while mixing levels $0$ and $1$. For $(4,2,1)/7$ (equal adjacent Gibbs energy gaps), the concealed ratio $4/2 = 2$ compensates $2/1 = 2$ ($\abs{\mathcal{C}} = 1$, $\mathcal{I}_n \to 0$). At $n = 2$, the collided block $\mathrm{span}\{\ket{02}, \ket{11}, \ket{20}\}$ prepares superpositions of levels $1$ and $2$ upon measuring $\ket{\pm}$, giving $\mathbb{E}[u_2(1 - u_2)] = 4/147$, which rises toward $0.1005$ with $n$. For $(5,2,1)/8$, broken resonance prevents $(5/2)^k = 2$ for integer $k$, locking the total level-$2$ count ($H(L) \approx 0.3768$ nats) and holding the witness at $0$ below its GAP value $0.0908$ for all $n \ge 2$. Tilting $\ket{+}$ and $\ket{2}$ by $\theta_n$ with $0 \le \sin^2\theta_n \le 1/3$ on $(5,2,1)/8$ restores universality if and only if $n\sin^2\theta_n \to \infty$, with both $E_n$ and the witness gap scaling as $(1 + n\sin^2\theta_n)^{-1}$ ($\theta = 0.25$ rad in Fig.~\ref{fig:spectra}(a)). Yet two convergent detectors can obey different rates. Under $\sin^2\theta_n = c(\ln n)/n$ with fixed $c > 0$, this tilted $(5,2,1)/8$ detector has $E_n \asymp 1/\ln n$ because the tilt controls a missing count direction. By contrast, mixing levels $\ket{0}$ and $\ket{2}$ of $(4,2,1)/7$ and tilting their symmetric superposition toward $\ket{1}$ already conceals energy steps of two, leaving only parity to be hidden; independent bath sites erase parity exponentially, giving $E_n \asymp 1/n + n^{-18c/7}$ and attaining optimal $1/n$ scaling for $c \ge 7/18$ (SM Sec.~S4~\cite{OurSM}).

Turning to infinite rank, Fig.~\ref{fig:spectra}(b) shows the analytical upper bounds of Theorem~\ref{thm:local_uniqueness}. Retaining $M(n) = \lceil 2\log_2 n\rceil$ bath levels for $\lambda_j = 2^{-j}$ and $M(n) = \lceil n^{3/2}\rceil$ for $6/(\pi^2 j^2)$ yields $O(\sqrt{(\ln n)/n})$ and $O(n^{-1/4})$ ideal decay, respectively. Subspace-preserving measurements with full-record total-variation error at most $\zeta$ add $2\sqrt{\zeta}$ to the explicit ideal Gaussian bound (SM Sec.~S3~\cite{OurSM}), so budgets $\gamma = 0.01$ and $\zeta = 2.5\times 10^{-3}$ approach distinct analytical plateaus at $0.200$ and $0.100$.

{\it Experimental tests}---Estimating $u(1 - u)$ for a reproducible pure state $\ket{\Psi}$ requires two identical copies, yielding independent bath records $\mathbf{Y}^{(1)}, \mathbf{Y}^{(2)}$ with probabilities $p_{\mathbf{y}}(\Psi) = \norm{x_{\mathbf{y}}(\Psi)}^2$. Simply postselecting $\mathbf{Y}^{(1)} = \mathbf{Y}^{(2)}$ weights matching records by $p_{\mathbf{y}}^2$ instead of $p_{\mathbf{y}}$. Measuring $\{P, I - P\}$ on both system copies ($P = P_{\ket{1}}$ for qubits, $P = P_{\ket{2}}$ for qutrits) and letting $C \in \{0, 1\}$ indicate observing $P$ on the first copy and $I - P$ on the second defines
\begin{equation}
\label{eq:unbiased_estimator}
\hat{f} = \begin{cases} C / p_{\mathbf{y}}(\Psi), & \mathbf{Y}^{(1)} = \mathbf{Y}^{(2)} = \mathbf{y},\; p_{\mathbf{y}}(\Psi) > 0, \\ 0, & \text{otherwise}, \end{cases}
\end{equation}
which counts unmatched trials as zero, is unbiased for known $p_{\mathbf{y}}(\Psi)$ (independently calibrated probabilities add controlled bias), and has conditional second moment at most $N_{\mathrm{act}}(\Psi)/4$ over $N_{\mathrm{act}}(\Psi)$ active records. Measuring the full eigenbasis on both copies and scoring matched bath records and matched $\mathrm{supp}(\rho)$ system outcomes by $1/[2 p_{\mathbf{y}}(\Psi)]$ estimates $f_{\mathrm{agr}}$; ensemble averages further require sampling preparations unless individual-state concentration suffices. On the Hadamard qubit benchmark, $\mathbb{E}[\hat{f}^2]$ scales as $2^{n-1}$, reflecting sampling barriers for nonlinear properties~\cite{Du2026}. Averaging all $\binom{m}{2}$ pairs among $m$ identical copies reduces the sufficient copy count at fixed conditional precision to $O(\sqrt{N_{\mathrm{act}}(\Psi)})$. A recurrence protocol avoids probability calibration at mean cost $N_{\mathrm{act}}(\Psi)$ additional copies, restricting direct tests to moderate baths or structured readouts (SM Sec.~S5~\cite{OurSM}).

{\it Discussion}---Single-site probabilities guide readout selection and bath-size scaling before many-body simulations, distinguishing slow count-diffusion decay from fast parity erasure and identifying how rare populations compete with readout error at low temperature. Comparing two readouts on one block-symmetric preparation while tracking both the reduced state and the two-copy witness separates first-moment drift~\cite{Chang2025} from exact-mean fluctuations and certifies full-ensemble convergence via Eq.~\eqref{eq:single_witness_cert}. Applying these diagnostics requires independent verification of merged-block symmetry, since vanishing spectral detuning drives $\kappa_n \to 1$ whenever equal-energy occupations remain unmixed (SM Sec.~S4~\cite{OurSM}).

More broadly, these static bounds complement Scrooge-moment and scrambling studies~\cite{McGinley2025,Mok2026}, conditional typicality~\cite{Goldstein2016CMP,Teufel2025,Igelspacher2026}, and R\'enyi-entropy filtering~\cite{Agote2026}, while generalizing Bayesian charge inference~\cite{Chang2025} to arbitrary spectra, infinite rank, and growing dimension. Replacing spectral-block unitaries by restricted symmetry groups offers a route to classify generalized Scrooge ensembles in charge-conserving and Gaussian systems~\cite{Liu2024,Chang2025,Manna2025,Lucas2023,Sun2026,Russotto2026}. Three open directions remain, namely scaling approximate block-moment order and accuracy with target precision (fixed-order global designs cannot ensure weak convergence, SM Sec.~S6~\cite{OurSM}), extending uniform rank-loss scaling to multilevel spectra, and generalizing spectral inference to mixed conditional states under coarse-graining or noise~\cite{Milekhin2025,YuKos2026}.

\begin{acknowledgments}
This work was supported by the Shanghai Science and Technology Project (No.~24LZ1401600).
\end{acknowledgments}

\nocite{Halvorson2004,Bengtsson2017,Mele2024,Powers1970,Tsybakov2009,Bonnefont2016,Nussbaum2009,Audenaert2008,AndroulakisJohn2024,Lindblad1975,MullerHermes2017}
\bibliography{Refs}

\end{document}


\title{Supplemental Material for ``Universality and Uniqueness of Scrooge Ensembles from Local Measurements''}

\author{Chenxu Wang}
\affiliation{School of Physics Science and Engineering, Tongji University, Shanghai 200092, China}

\author{Jinfu Gu}
\affiliation{School of Physics Science and Engineering, Tongji University, Shanghai 200092, China}

\author{Xingze Qiu}
\email{xingze@tongji.edu.cn}
\affiliation{School of Physics Science and Engineering, Tongji University, Shanghai 200092, China}

\date{\today}

\maketitle

This Supplemental Material provides complete proofs, quantitative stability bounds, and benchmark calculations supporting the main text. The theory rests on a clean physical separation. Independent unitary invariance in every positive eigenspace of the product mean drives the conditional pure states toward a Gaussian mixture, while a classical spectral-inference problem determines how much information the bath measurement and global spectral block retain about the system eigenvalue. Sections~\ref{sec:S1} and \ref{sec:S2} construct the Gaussian adjusted projected (GAP) ensemble, prove its quantitative continuity and Born-conditioning sensitivity, and formalize blockwise Haar randomization together with the exponential decay of $b_n$. Section~\ref{sec:S3} proves Theorem~1, the finite-rank $O_\rho(1/n)$ refinement, the mean-weight repair inequality, infinite-dimensional cutoff bounds, and a short cutoff-free uniqueness proof based on a single shared outcome. Section~\ref{sec:S4} proves Theorem~2, the mutual-information and class-entropy laws, exact coherence-modulus and agreement certification (including fixed countable rank), full-metric individual-draw concentration, rotated-readout crossovers, maximal symmetry defects under spectral detuning, the single-site convergence test and exact two-mechanism rate law for varying bases (including the parity threshold $c = 7/18$), and the rank-independent Hellinger criterion with its growing-rank threshold $r_n = o(n)$. Section~\ref{sec:S5} derives the qubit benchmarks, the spectrum-uniform qubit convergence law across rank loss, and the two-copy estimator analyses. Section~\ref{sec:S6} presents complementary global-basis proofs, weakly correlated backgrounds, the unit-sphere phase lift, and a fixed-order global $t$-design counterexample. Throughout this document, Eqs.~(1) through (7), Theorems~1 and 2, and Figs.~1 and 2 refer to the main text, while items prefixed with ``S'' refer to this Supplemental Material.

\medskip
\noindent\textbf{Conventions.} All Hilbert spaces are complex and separable, and operators called states are positive semidefinite with unit trace. The support of a positive operator is the orthogonal complement of its kernel. The symbol $P_x$ denotes the rank-one projector of a nonzero vector $x$, whereas $P_\alpha$ denotes the full eigenspace projector of a distinct positive eigenvalue $\alpha$ with multiplicity $m_\alpha = \Tr P_\alpha$ and sector weight $p_\alpha = m_\alpha \alpha$. Eigenvalues listed with multiplicity are denoted by $\lambda_j$, with level indices beginning at zero in two- and three-level benchmarks. At finite rank, $\lambda_{\min}^+ = \min_{\lambda_i > 0}\lambda_i$ denotes the smallest positive eigenvalue, and $\lambda_{\max}$ denotes the largest eigenvalue. Random spectral-block weights are written as $W = (W_a)$ with realized values $w = (w_a)$, whereas truncated reduced covariances in Sec.~\ref{sec:S3} are written as $R_w^{(M)}$. All logarithms without an indicated base are natural, so entropies and mutual informations are measured in nats. The squared Hellinger distance between discrete laws $P$ and $Q$ is defined as $\mathsf{H}^2(P, Q) = \sum_z (\sqrt{P(z)} - \sqrt{Q(z)})^2 \in [0, 2]$, and within-class squared Hellinger quantities carry the symbol $\mathsf{H}^2$ to remain distinct from Shannon entropies $H$. Zero-probability branches carry zero weight in every expectation and sum.

\tableofcontents

\section{GAP Ensemble, Continuity, and Conditioning}
\label{sec:S1}

This section establishes the analytic foundations used throughout the proofs. On a separable complex Hilbert space $\mathcal{H}$, a pure state up to global phase is represented by its rank-one projector $P_x = \ketbra{x}{x}/\norm{x}^2$ for nonzero $x \in \mathcal{H}$. A pure-state ensemble is a Borel probability distribution $\mu$ on the projective space $\mathbb{P}(\mathcal{H})$ equipped with the trace-distance topology, specified uniquely by expectations $\mu(f) = \int f(P)\,\dd\mu(P)$ of bounded continuous real test functions $f$. We first construct the circular complex Gaussian vector $Z_\rho$ on arbitrary separable Hilbert spaces and verify that the resulting adjusted projected law $G_\rho$ coincides with the Scrooge ensemble in finite dimensions, obeys Axioms A1 through A3, and satisfies exact GAP collapse under general bipartite covariances, while omitting A1 or A3 permits counterexamples. We then prove quantitative GAP continuity with a self-contained derivation of the noncommuting Powers-St{\o}rmer inequality and globally optimal H\"older exponent $1/2$, and conclude by establishing the sharp universal Lipschitz constant $\sqrt{2}$ of Born conditioning.

\subsection{Gaussian construction, Scrooge equivalence, and necessity of A1 and A3}

Let $\mathcal{H}$ be a separable complex Hilbert space with an orthonormal basis $\{e_j\}$, and let $\rho$ be a density operator on $\mathcal{H}$. Draw independent standard circularly symmetric complex Gaussian random variables $\{g_j\}$ whose real and imaginary parts are independent normal variables of mean $0$ and variance $1/2$. These variables satisfy
\begin{equation}
\mathbb{E}[g_j] = 0, \qquad \mathbb{E}[g_j^2] = 0, \qquad \mathbb{E}\bigl[\abs{g_j}^2\bigr] = 1.
\end{equation}
Define the centered circular complex Gaussian vector
\begin{equation}
\label{eq:S_Zrho}
Z_\rho = \sum_j g_j \sqrt{\rho}\,e_j \sim \mathcal{CN}(0, \rho).
\end{equation}
Choosing $\{e_j\}$ as an eigenbasis of $\rho$, omitting kernel terms, and writing $\ket{j}$ for the eigenvectors with positive eigenvalues $\lambda_j$ reduces Eq.~\eqref{eq:S_Zrho} directly to the eigenbasis form $Z_\rho = \sum_j g_j \sqrt{\lambda_j}\ket{j}$ in the main text.

To verify convergence in infinite dimensions without invoking an identity-covariance Gaussian vector, take any finite partial sum of Eq.~\eqref{eq:S_Zrho}. Orthogonality of $\{g_j\}$ in $L^2(\Omega)$ gives
\begin{equation}
\mathbb{E}\!\left[\norm{\sum_{j=M}^{N} g_j \sqrt{\rho}\,e_j}^2\right] = \sum_{j=M}^{N} \norm{\sqrt{\rho}\,e_j}^2 = \sum_{j=M}^{N} \mel{e_j}{\rho}{e_j}.
\end{equation}
Because $\sum_j \mel{e_j}{\rho}{e_j} = \Tr\rho = 1$, the partial sums form a Cauchy sequence in $L^2(\Omega; \mathcal{H})$, so Eq.~\eqref{eq:S_Zrho} converges in mean square. To confirm basis independence, pick any finite set of vectors $\{v_m\} \subset \mathcal{H}$. Mean-square convergence implies that the inner products $\braket{v_m}{Z_\rho}$ are jointly centered circular complex Gaussian with second moments
\begin{equation}
\mathbb{E}\bigl[\braket{v_m}{Z_\rho}\braket{Z_\rho}{v_k}\bigr] = \mel{v_m}{\rho}{v_k}, \qquad \mathbb{E}\bigl[\braket{v_m}{Z_\rho}\braket{v_k}{Z_\rho}\bigr] = 0.
\end{equation}
Since these moments depend only on $\rho$ and $\mathcal{H}$ is separable, the Hilbert-space distribution of $Z_\rho$ does not depend on $\{e_j\}$. Introducing the Born-weighted functional
\begin{equation}
B_f(x) = \begin{cases} \norm{x}^2 f(P_x), & x \neq 0, \\ 0, & x = 0, \end{cases}
\end{equation}
which obeys quadratic homogeneity $B_f(c x) = \abs{c}^2 B_f(x)$ for every $c \in \mathbb{C}$, the GAP measure $G_\rho$ on $\mathbb{P}(\mathcal{H})$ is defined by~\cite{Goldstein2006JSP,Tumulka2020}
\begin{equation}
\label{eq:S_gap_def}
G_\rho(f) = \mathbb{E}\bigl[B_f(Z_\rho)\bigr] = \mathbb{E}\bigl[\norm{Z_\rho}^2 f(P_{Z_\rho})\bigr].
\end{equation}
Setting $f \equiv 1$ gives $G_\rho(1) = \mathbb{E}[\norm{Z_\rho}^2] = \Tr\rho = 1$, confirming normalization. Weighting each drawn pure state by $\norm{Z_\rho}^2$ cancels the normalization denominator of $P_{Z_\rho}$, restores $\rho$ as the ensemble mean, and matches the quadratic Born weighting of projective measurement.

In finite dimension $d$, Eq.~\eqref{eq:S_gap_def} coincides with the Scrooge ensemble~\cite{Jozsa1994,Wootters2018}. Write $g \sim \mathcal{CN}(0, I_d)$ in polar form as $g = \norm{g} u$, where $u$ is uniformly distributed on the unit sphere $S^{2d-1} \subset \mathbb{C}^d$ (including global phase) independently of $\norm{g}$, while $\mathbb{E}[\norm{g}^2] = d$. The induced pure state $[u]$ follows the unitarily invariant Haar measure $h_d$ on $\mathbb{CP}^{d-1}$. Substituting $Z_\rho = \sqrt{\rho}\,g$ into Eq.~\eqref{eq:S_gap_def} yields
\begin{equation}
\label{eq:S_scrooge_equiv}
G_\rho(f) = \mathbb{E}\bigl[\norm{g}^2 \mel{u}{\rho}{u} f(P_{\sqrt{\rho}u})\bigr] = d \int_{\mathbb{CP}^{d-1}} \mel{u}{\rho}{u} f(P_{\sqrt{\rho}u})\,\dd h_d(u),
\end{equation}
taking the integrand as $0$ whenever $\sqrt{\rho}u = 0$. The discrete ensemble preparation theorem of Hughston, Jozsa, and Wootters~\cite{Hughston1993} extends to arbitrary continuous ensembles in Ref.~\cite{Halvorson2004}. For the canonical purification $\ket{\Omega_\rho} = \sum_j \sqrt{\lambda_j}\ket{j}_S\ket{j}_R$, the continuous Haar positive operator-valued measure $d P_u^{\mathsf{T}}\,\dd h_d(u)$ (transposed in the paired Schmidt basis) on the reference system $R$ resolves the identity because unitary invariance and unit trace give~\cite{Bengtsson2017,Mele2024}
\begin{equation}
\int_{\mathbb{CP}^{d-1}} P_u\,\dd h_d(u) = \frac{I_R}{d}.
\end{equation}
Measuring this continuous basis on $\ket{\Omega_\rho}$ prepares the conditional pure state $P_{\sqrt{\rho}u}$ with probability density $d\mel{u}{\rho}{u}$ relative to $h_d$, matching Eq.~\eqref{eq:S_scrooge_equiv} identically.

We next verify that $G_\rho$ satisfies Axioms A1 through A3 on arbitrary separable Hilbert spaces, along with exact GAP collapse on general bipartite states. For A1, multiplying $P_{Z_\rho}$ by $\norm{Z_\rho}^2$ cancels the denominator and yields
\begin{equation}
\int P\,\dd G_\rho(P) = \mathbb{E}\bigl[\ketbra{Z_\rho}{Z_\rho}\bigr] = \sum_j \sqrt{\rho}\ketbra{e_j}{e_j}\sqrt{\rho} = \rho.
\end{equation}
For A2, any unitary $U$ maps $Z_\rho$ to $U Z_\rho \sim \mathcal{CN}(0, U\rho U^\dagger)$ with unchanged norm $\norm{U Z_\rho} = \norm{Z_\rho}$, so the pushforward $U_* G_\rho$ under $P \mapsto U P U^\dagger$ equals $G_{U\rho U^\dagger}$. For a general bipartite state $\omega_{SE}$ and any predetermined complete orthonormal basis $\mathcal{B} = \{\ket{e_y}\}$ of $\mathcal{H}_E$, let $Z \sim \mathcal{CN}(0, \omega_{SE})$. Each measured system branch $Z_y = (I_S \otimes \bra{e_y})Z$ is centered circular complex Gaussian with unnormalized covariance
\begin{equation}
\label{eq:S_gen_branch_cov}
D_y \equiv \mathbb{E}\bigl[\ketbra{Z_y}{Z_y}\bigr] = (I_S \otimes \bra{e_y})\omega_{SE}(I_S \otimes \ket{e_y}).
\end{equation}
For any bounded continuous real test $f$, quadratic homogeneity cancels the normalization of the parent unit state $Z/\norm{Z}$ against the GAP weight $\norm{Z}^2$,
\begin{equation}
\norm{Z}^2 \sum_y B_f\!\left(\frac{Z_y}{\norm{Z}}\right) = \sum_y B_f(Z_y).
\end{equation}
Since $\sum_y \abs{B_f(Z_y)} \le \norm{f}_\infty \sum_y \norm{Z_y}^2 = \norm{f}_\infty \norm{Z}^2$ is integrable, Fubini's theorem exchanges expectation and countable summation,
\begin{equation}
\label{eq:S_gap_collapse}
(\mathcal{T}_{\mathcal{B}} G_{\omega_{SE}})(f) = \mathbb{E}\!\left[\sum_y B_f(Z_y)\right] = \sum_{y:\,\Tr D_y > 0} (\Tr D_y)\,G_{D_y / \Tr D_y}(f).
\end{equation}
Each positive-probability outcome $y$ thus occurs with Born probability $\Tr D_y$ and leaves the conditional pure-state law $G_{D_y / \Tr D_y}$, which is the GAP collapse property (Theorem~1 of Ref.~\cite{TumulkaCollapse}). Specializing to a product state $\omega_{SE} = \rho_S \otimes \tau_E$ gives $D_y = \tau_{yy}\rho_S$ with $\tau_{yy} = \mel{e_y}{\tau_E}{e_y} \ge 0$, so Eq.~\eqref{eq:S_gap_collapse} reduces to
\begin{equation}
(\mathcal{T}_{\mathcal{B}} G_{\rho_S \otimes \tau_E})(f) = \sum_y \tau_{yy}\,G_{\rho_S}(f) = (\Tr\tau_E)\,G_{\rho_S}(f) = G_{\rho_S}(f),
\end{equation}
confirming A3 even though branches for distinct outcomes $y$ can be correlated.

Neither A1 nor A3 can be omitted while keeping the other two axioms. First, omitting A1 permits the power-deformed family $\tilde{\mu}_\rho = G_{\rho^s / \Tr(\rho^s)}$ for any fixed $s > 1$. Because $s > 1$ ensures that $\rho^s$ is trace class with positive trace and factorizes on product states,
\begin{equation}
\frac{(\rho_S \otimes \tau_E)^s}{\Tr[(\rho_S \otimes \tau_E)^s]} = \frac{\rho_S^s}{\Tr(\rho_S^s)} \otimes \frac{\tau_E^s}{\Tr(\tau_E^s)},
\end{equation}
this family satisfies A2 and A3 yet violates A1 whenever $\rho$ has unequal positive eigenvalues. Second, omitting A3 permits the spectral-block Haar family of Ref.~\cite{Goldstein2006JSP},
\begin{equation}
\mu_\rho^{\mathrm{EIG}} = \sum_\alpha m_\alpha \alpha\, h_{\mathrm{Ran}(P_\alpha)},
\end{equation}
where $\alpha$ runs over distinct positive eigenvalues of $\rho$, $P_\alpha$ projects onto the $\alpha$-eigenspace of dimension $m_\alpha = \Tr P_\alpha$, and $h_{\mathrm{Ran}(P_\alpha)}$ is the Haar pure-state law inside $\mathrm{Ran}(P_\alpha)$. This rule satisfies A1 and A2 yet violates A3 on any qubit $\rho_p = (1 - p)P_{\ket{0}} + p P_{\ket{1}}$ with $0 < p < 1$ and $p \neq 1/2$. On one copy, $\mu_{\rho_p}^{\mathrm{EIG}}$ is supported strictly on $\{P_{\ket{0}}, P_{\ket{1}}\}$. On $\rho_p^{\otimes 2}$, however, the two-dimensional eigenspace $\mathrm{span}\{\ket{01}, \ket{10}\}$ carries probability $2p(1 - p) > 0$, and a Haar state inside it has both amplitudes nonzero almost surely. Measuring the second qubit in the Hadamard basis $\{\ket{+}, \ket{-}\}$ therefore prepares superpositions of $\ket{0}$ and $\ket{1}$ on the first qubit with positive probability, contradicting $\mu_{\rho_p}^{\mathrm{EIG}}$.

\subsection{Quantitative GAP continuity with optimal H\"older exponent}

Throughout this document, $\norm{A}_1 = \Tr\sqrt{A^\dagger A}$ and $\norm{A}_2 = \sqrt{\Tr(A^\dagger A)}$ denote the Schatten trace norm and Hilbert-Schmidt norm, respectively, while $\norm{A}_{\mathrm{op}}$ denotes the operator norm (for real vectors, $\norm{\cdot}_2$ denotes the Euclidean norm). Equip $\mathbb{P}(\mathcal{H})$ with the pure-state trace distance
\begin{equation}
\label{eq:S_dray}
d_{\mathrm{ray}}(P, Q) = \frac{1}{2}\norm{P - Q}_1 \in [0, 1],
\end{equation}
which equals $\sqrt{1 - \abs{\braket{\phi}{\psi}}^2}$ for unit representatives $\ket{\phi}$ and $\ket{\psi}$. Because $(\mathbb{P}(\mathcal{H}), d_{\mathrm{ray}})$ is a complete separable metric space, the bounded-Lipschitz distance
\begin{equation}
\label{eq:S_dBL}
d_{\mathrm{BL}}(\mu, \nu) = \sup_{\substack{\norm{f}_\infty \le 1 \\ \mathrm{Lip}(f) \le 1}} \abs{\mu(f) - \nu(f)},
\end{equation}
taken over real tests obeying $\abs{f(P)} \le 1$ and $\abs{f(P) - f(Q)} \le d_{\mathrm{ray}}(P, Q)$ for all $P, Q \in \mathbb{P}(\mathcal{H})$, metrizes weak convergence of Borel probability laws on $\mathbb{P}(\mathcal{H})$. In particular, $d_{\mathrm{BL}}(\mu, \nu) = 0$ implies $\mu = \nu$. Since $\mathrm{diam}(\mathbb{P}(\mathcal{H})) \le 1$, any real $1$-Lipschitz function $f$ obeys $\sup f - \inf f \le 1$. Subtracting its midpoint $m_f = (\sup f + \inf f)/2$ leaves $\mu(f) - \nu(f)$ unchanged for probability measures and gives a centered $1$-Lipschitz test $\tilde{f} = f - m_f$ satisfying $\norm{\tilde{f}}_\infty \le 1/2$, confirming $d_{\mathrm{BL}}(\mu, \nu) \le 1$ universally.

Our uniqueness proofs compare conditioned ensembles to $G_\rho$ by bounding how close their Gaussian covariances lie to $\rho$. The following lemma converts covariance proximity directly into bounded-Lipschitz proximity between GAP ensembles.

\begin{lemma}[Quantitative GAP continuity and globally optimal H\"older exponent]
\label{lem:S_gap_cont}
For any two density operators $\rho$ and $\sigma$ on a separable complex Hilbert space $\mathcal{H}$,
\begin{equation}
\label{eq:S_gap_cont}
d_{\mathrm{BL}}(G_\rho, G_\sigma) \le \sqrt{2}\norm{\sqrt{\rho} - \sqrt{\sigma}}_2 \le \sqrt{2\norm{\rho - \sigma}_1}.
\end{equation}
Moreover, the H\"older exponent $1/2$ is globally optimal across density operators of arbitrary rank (including the rank-deficient boundary, whereas stronger local smoothness holds on a fixed finite-rank positive support as proved in Sec.~\ref{sec:S3.2}).
\end{lemma}

\begin{proof}
Fix a centered $1$-Lipschitz test $\tilde{f}$ ($\norm{\tilde{f}}_\infty \le 1/2$, $\mathrm{Lip}(\tilde{f}) \le 1$). We first bound $\abs{B_{\tilde{f}}(z) - B_{\tilde{f}}(w)}$ for arbitrary vectors $z, w \in \mathcal{H}$, assuming without loss of generality that $p \equiv \norm{z}^2$ and $q \equiv \norm{w}^2$ obey $p \ge q \ge 0$. If $q = 0$, then $B_{\tilde{f}}(w) = 0$ and $\abs{B_{\tilde{f}}(z) - B_{\tilde{f}}(w)} \le p/2 \le \norm{z}^2/\sqrt{2}$. Assume now that $p \ge q > 0$, and set $h = d_{\mathrm{ray}}(P_z, P_w)$. Writing
\begin{equation}
B_{\tilde{f}}(z) - B_{\tilde{f}}(w) = (p - q)\tilde{f}(P_z) + q\bigl[\tilde{f}(P_z) - \tilde{f}(P_w)\bigr],
\end{equation}
the bounds $\abs{\tilde{f}(P_z)} \le 1/2$ and $\abs{\tilde{f}(P_z) - \tilde{f}(P_w)} \le h$ give
\begin{equation}
\abs{B_{\tilde{f}}(z) - B_{\tilde{f}}(w)} \le \frac{p - q}{2} + q h.
\end{equation}
Consider the Hermitian operator $zz^\dagger - ww^\dagger$ of rank at most $2$, whose two possibly nonzero eigenvalues $\lambda_+ \ge 0 \ge \lambda_-$ (padding with $\lambda_- = 0$ when $z$ and $w$ are collinear, where $h = 0$) obey
\begin{equation}
\lambda_+ + \lambda_- = p - q, \qquad \lambda_+ \lambda_- = -pq\!\left(1 - \frac{\abs{\braket{z}{w}}^2}{pq}\right) = -pq h^2.
\end{equation}
Its trace norm is therefore
\begin{equation}
\label{eq:S_rank2_norm}
\norm{zz^\dagger - ww^\dagger}_1 = \lambda_+ - \lambda_- = \sqrt{(\lambda_+ + \lambda_-)^2 - 4\lambda_+ \lambda_-} = \sqrt{(p - q)^2 + 4pq h^2}.
\end{equation}
Applying $u + v \le \sqrt{2(u^2 + v^2)}$ to $u = (p - q)/2$ and $v = q h$, together with $q^2 \le pq$, yields
\begin{equation}
\label{eq:S_rank2_Bf}
\abs{B_{\tilde{f}}(z) - B_{\tilde{f}}(w)} \le \frac{p - q}{2} + q h \le \frac{1}{\sqrt{2}}\sqrt{(p - q)^2 + 4q^2 h^2} \le \frac{1}{\sqrt{2}}\norm{zz^\dagger - ww^\dagger}_1.
\end{equation}
Factoring $zz^\dagger - ww^\dagger = (z - w)z^\dagger + w(z - w)^\dagger$ and using $\norm{ab^\dagger}_1 = \norm{a}\norm{b}$ gives the vector sensitivity estimate
\begin{equation}
\label{eq:S_vec_Bf}
\abs{B_{\tilde{f}}(z) - B_{\tilde{f}}(w)} \le \frac{\norm{z} + \norm{w}}{\sqrt{2}}\norm{z - w},
\end{equation}
which also holds directly when $q = 0$.

Now couple $Z_\rho = \sum_k g_k \sqrt{\rho}\,e_k$ and $Z_\sigma = \sum_k g_k \sqrt{\sigma}\,e_k$ through the same independent standard complex Gaussians $\{g_k\}$. Orthogonality of $\{g_k\}$ gives
\begin{equation}
\mathbb{E}\bigl[\norm{Z_\rho - Z_\sigma}^2\bigr] = \sum_k \norm{(\sqrt{\rho} - \sqrt{\sigma})e_k}^2 = \norm{\sqrt{\rho} - \sqrt{\sigma}}_2^2.
\end{equation}
To verify the Powers-St{\o}rmer inequality $\norm{\sqrt{\rho} - \sqrt{\sigma}}_2^2 \le \norm{\rho - \sigma}_1$~\cite{Powers1970} self-containedly even for noncommuting infinite-rank states, diagonalize the compact self-adjoint operator $D = \sqrt{\rho} - \sqrt{\sigma}$ in an orthonormal eigenbasis $\{v_j\}$ with real eigenvalues $d_j$. Writing $\rho - \sigma = \sqrt{\rho}D + D\sqrt{\sigma}$ gives the diagonal matrix elements
\begin{equation}
\mel{v_j}{\rho - \sigma}{v_j} = d_j \mel{v_j}{\sqrt{\rho} + \sqrt{\sigma}}{v_j}.
\end{equation}
Set $a_j \equiv \mel{v_j}{\sqrt{\rho}}{v_j} \ge 0$ and $b_j \equiv \mel{v_j}{\sqrt{\sigma}}{v_j} \ge 0$. Because $d_j = a_j - b_j$, we have
\begin{equation}
\abs{d_j} = \abs{a_j - b_j} \le a_j + b_j = \mel{v_j}{\sqrt{\rho} + \sqrt{\sigma}}{v_j}.
\end{equation}
Multiplying by $\abs{d_j}$ and decomposing the self-adjoint trace-class operator $A = \rho - \sigma$ into its positive and negative spectral parts $A = A_+ - A_-$ ($\abs{A} = A_+ + A_-$) yields
\begin{equation}
d_j^2 \le \abs{\mel{v_j}{A_+ - A_-}{v_j}} \le \mel{v_j}{A_+ + A_-}{v_j} = \mel{v_j}{\abs{\rho - \sigma}}{v_j}.
\end{equation}
Summing over the orthonormal basis $\{v_j\}$ gives
\begin{equation}
\label{eq:S_powers_stormer}
\mathbb{E}\bigl[\norm{Z_\rho - Z_\sigma}^2\bigr] = \norm{\sqrt{\rho} - \sqrt{\sigma}}_2^2 = \sum_j d_j^2 \le \Tr\abs{\rho - \sigma} = \norm{\rho - \sigma}_1.
\end{equation}
Combining Eqs.~\eqref{eq:S_vec_Bf} and \eqref{eq:S_powers_stormer} with Cauchy-Schwarz and $(\norm{Z_\rho} + \norm{Z_\sigma})^2 \le 2(\norm{Z_\rho}^2 + \norm{Z_\sigma}^2)$ gives
\begin{equation}
\abs{G_\rho(\tilde{f}) - G_\sigma(\tilde{f})} \le \frac{1}{\sqrt{2}}\sqrt{\mathbb{E}\bigl[(\norm{Z_\rho} + \norm{Z_\sigma})^2\bigr]}\sqrt{\mathbb{E}\bigl[\norm{Z_\rho - Z_\sigma}^2\bigr]} \le \sqrt{2}\norm{\sqrt{\rho} - \sqrt{\sigma}}_2 \le \sqrt{2\norm{\rho - \sigma}_1},
\end{equation}
using $\mathbb{E}[\norm{Z_\rho}^2] = \mathbb{E}[\norm{Z_\sigma}^2] = 1$. Taking the supremum over $\tilde{f}$ proves Eq.~\eqref{eq:S_gap_cont}.

To establish global optimality of the H\"older exponent $1/2$, take the pure state $\rho = P_{\ket{0}}$ and the nearby mixed state $\sigma_t = (1 - t)P_{\ket{0}} + t P_{\ket{1}}$ ($0 < t < 1$), which satisfy $\norm{\rho - \sigma_t}_1 = 2t$. Test against the $1$-Lipschitz function $f(P) = d_{\mathrm{ray}}(P, P_{\ket{0}}) = \sqrt{1 - \mel{0}{P}{0}}$, for which $G_\rho(f) = 0$. The Gaussian vector and its test value are
\begin{equation}
Z_{\sigma_t} = \sqrt{1 - t}\,g_1\ket{0} + \sqrt{t}\,g_2\ket{1}, \qquad f(P_{Z_{\sigma_t}}) = \frac{\sqrt{t}\,\abs{g_2}}{\norm{Z_{\sigma_t}}}.
\end{equation}
Multiplying by $\norm{Z_{\sigma_t}}^2$ and using $\norm{Z_{\sigma_t}} \ge \sqrt{1 - t}\,\abs{g_1}$ together with independence of $g_1, g_2$ and $\mathbb{E}[\abs{g_j}] = \sqrt{\pi}/2$ yields
\begin{equation}
G_{\sigma_t}(f) = \sqrt{t}\,\mathbb{E}\bigl[\abs{g_2}\norm{Z_{\sigma_t}}\bigr] \ge \sqrt{t(1 - t)}\,\mathbb{E}[\abs{g_2}]\mathbb{E}[\abs{g_1}] = \frac{\pi}{4}\sqrt{t(1 - t)}.
\end{equation}
Since $G_{\sigma_t}(f)$ scales as $\sqrt{t}$ while $\norm{\rho - \sigma_t}_1 = 2t$, no global uniform H\"older exponent exceeding $1/2$ can hold across density operators with changing support.
\end{proof}

\subsection{Optimal universal Lipschitz constant of Born conditioning}

To quantify stability when global preparations satisfy blockwise symmetry only approximately, we bound how much Born conditioning $\mathcal{T}_{\mathcal{B}}$ can amplify a distance between two joint pure-state laws. The rank-two inequality~\eqref{eq:S_rank2_Bf} yields the exact universal amplification factor $\sqrt{2}$.

\begin{lemma}[Optimal conditioning sensitivity $\sqrt{2}$]
\label{lem:S_cond_lip}
For any two separable complex Hilbert spaces $\mathcal{H}_S$ and $\mathcal{H}_E$, any predetermined complete orthonormal basis $\mathcal{B} = \{\ket{e_y}\}$ of $\mathcal{H}_E$, and any two Borel probability measures $\nu, \tilde{\nu}$ on $\mathbb{P}(\mathcal{H}_S \otimes \mathcal{H}_E)$,
\begin{equation}
\label{eq:S_cond_lip}
d_{\mathrm{BL}}(\mathcal{T}_{\mathcal{B}}\nu, \mathcal{T}_{\mathcal{B}}\tilde{\nu}) \le \sqrt{2}\,d_{\mathrm{BL}}(\nu, \tilde{\nu}).
\end{equation}
Moreover, the constant $\sqrt{2}$ is sharp across arbitrary joint pure-state laws.
\end{lemma}

\begin{proof}
Fix a centered $1$-Lipschitz test $\tilde{f}$ on $\mathbb{P}(\mathcal{H}_S)$ ($\norm{\tilde{f}}_\infty \le 1/2$, $\mathrm{Lip}(\tilde{f}) \le 1$). For any joint unit vector $\ket{v} \in \mathcal{H}_S \otimes \mathcal{H}_E$, set $v_y = (I_S \otimes \bra{e_y})\ket{v}$ and define the pullback function $F_{\mathcal{B}}(P_v) = \sum_y B_{\tilde{f}}(v_y)$. This function depends only on the projector $P_v$ and obeys $\abs{F_{\mathcal{B}}(P_v)} \le \frac{1}{2}\sum_y \norm{v_y}^2 = 1/2$. Introduce the classical-quantum measurement channel
\begin{equation}
\mathcal{M}_{\mathcal{B}}(\sigma) = \sum_y (I_S \otimes \bra{e_y})\sigma(I_S \otimes \ket{e_y}) \otimes \ketbra{y}{y}.
\end{equation}
For any two unit vectors $\ket{v}$ and $\ket{w}$, summing Eq.~\eqref{eq:S_rank2_Bf} over $y$ and applying trace-norm contractivity of $\mathcal{M}_{\mathcal{B}}$ gives
\begin{equation}
\label{eq:S_pullback_lip}
\abs{F_{\mathcal{B}}(P_v) - F_{\mathcal{B}}(P_w)} \le \frac{1}{\sqrt{2}}\sum_y \norm{v_y v_y^\dagger - w_y w_y^\dagger}_1 = \frac{1}{\sqrt{2}}\norm{\mathcal{M}_{\mathcal{B}}(P_v - P_w)}_1 \le \frac{1}{\sqrt{2}}\norm{P_v - P_w}_1 = \sqrt{2}\,d_{\mathrm{ray}}(P_v, P_w).
\end{equation}
Hence $F_{\mathcal{B}}/\sqrt{2}$ is bounded by $1/2$ and $1$-Lipschitz on $\mathbb{P}(\mathcal{H}_S \otimes \mathcal{H}_E)$, which yields
\begin{equation}
\abs{(\mathcal{T}_{\mathcal{B}}\nu)(\tilde{f}) - (\mathcal{T}_{\mathcal{B}}\tilde{\nu})(\tilde{f})} = \sqrt{2}\abs{\nu(F_{\mathcal{B}}/\sqrt{2}) - \tilde{\nu}(F_{\mathcal{B}}/\sqrt{2})} \le \sqrt{2}\,d_{\mathrm{BL}}(\nu, \tilde{\nu})
\end{equation}
and proves Eq.~\eqref{eq:S_cond_lip}.

To verify sharpness of $\sqrt{2}$, we balance a small shift in outcome probabilities against a small rotation of conditional states across two orthogonal planes. Let $\mathcal{H}_S = \mathbb{C}^2 \oplus \mathbb{C}^2$ be the orthogonal sum of two planes and let $\mathcal{H}_E = \mathbb{C}^2$ be measured in $\{\ket{0}, \ket{1}\}$. Choose unit vectors $(a, a')$ in the first plane and $(b, b')$ in the second with real overlaps $\braket{a}{a'} = \braket{b}{b'} = \sqrt{1 - t^2}$ ($0 < t < 1/2$). Then $d_{\mathrm{ray}}(P_a, P_{a'}) = d_{\mathrm{ray}}(P_b, P_{b'}) = t$, while every cross-plane trace distance equals $1$. Define two joint unit vectors
\begin{equation}
\ket{v} = \frac{1}{\sqrt{2}}\ket{a}\ket{0} + \frac{1}{\sqrt{2}}\ket{b}\ket{1}, \qquad \ket{w} = \sqrt{\frac{1}{2} + t}\,\ket{a'}\ket{0} + \sqrt{\frac{1}{2} - t}\,\ket{b'}\ket{1}.
\end{equation}
For point-mass laws $\nu = \delta_{P_v}$ and $\tilde{\nu} = \delta_{P_w}$, testing against $d_{\mathrm{ray}}(\cdot, P_v)$ gives $d_{\mathrm{BL}}(\nu, \tilde{\nu}) = d_{\mathrm{ray}}(P_v, P_w)$. Since
\begin{equation}
\abs{\braket{v}{w}}^2 = \frac{1}{2}(1 - t^2)\bigl(1 + \sqrt{1 - 4t^2}\bigr) = 1 - 2t^2 + O(t^4),
\end{equation}
we obtain $d_{\mathrm{BL}}(\nu, \tilde{\nu}) = \sqrt{2}\,t + O(t^3)$. Assign values $f_k$ equal to $1/2 - t$, $1/2$, $-1/2$, and $-1/2 + t$ on the four pure states $P_k \in \{P_a, P_{a'}, P_b, P_{b'}\}$, respectively. Because each within-plane difference equals $t$, all four values lie in $[-1/2, 1/2]$, and every cross-plane distance equals $1$, all pairwise differences obey $\abs{f_j - f_k} \le d_{\mathrm{ray}}(P_j, P_k)$. The clipped McShane extension
\begin{equation}
f(P) = \max\!\left\{-\frac{1}{2},\; \min\!\left\{\frac{1}{2},\; \min_k \bigl[f_k + d_{\mathrm{ray}}(P, P_k)\bigr]\right\}\right\}
\end{equation}
is therefore an admissible $1$-Lipschitz test on $\mathbb{P}(\mathcal{H}_S)$ bounded in $[-1/2, 1/2]$. Under $\mathcal{T}_{\mathcal{B}}$, its expectation increases by
\begin{equation}
(\mathcal{T}_{\mathcal{B}}\delta_{P_w})(f) - (\mathcal{T}_{\mathcal{B}}\delta_{P_v})(f) = \left[\left(\frac{1}{2} + t\right)\frac{1}{2} + \left(\frac{1}{2} - t\right)\left(-\frac{1}{2} + t\right)\right] - \left[\frac{1}{2}\left(\frac{1}{2} - t\right) - \frac{1}{4}\right] = 2t - t^2.
\end{equation}
Taking the ratio yields
\begin{equation}
\frac{d_{\mathrm{BL}}(\mathcal{T}_{\mathcal{B}}\delta_{P_v}, \mathcal{T}_{\mathcal{B}}\delta_{P_w})}{d_{\mathrm{BL}}(\delta_{P_v}, \delta_{P_w})} \ge \frac{2t - t^2}{\sqrt{2}\,t + O(t^3)} \longrightarrow \sqrt{2} \qquad (t \to 0^+),
\end{equation}
confirming sharpness of $\sqrt{2}$.
\end{proof}

\section{Spectral-Block Randomization and Decay of \texorpdfstring{$b_n$}{b(n)}}
\label{sec:S2}

This section formalizes the spectral-block structure of product means $\rho^{\otimes n}$ shared by Theorems~1 and 2 of the main text. Because unitary covariance (A2) acts on Hilbert-space vectors while ensembles live on phase-independent projectors, we first construct a measurable unit-vector lift and define blockwise Haar randomization across countably many finite-dimensional positive eigenspaces, including independent phase rotations on one-dimensional blocks. We then prove that the mean inverse block dimension $b_n$ decays exponentially for every mixed density operator, first by elementary submultiplicativity and then with exact min-entropy asymptotics $b_n \sim c_\rho \lambda_{\max}^n$. We also record an optional factor-of-four constant sharpening of the radial Gaussian coupling and evaluate $b_n$ on five explicit finite- and infinite-rank spectra.

\subsection{Measurable unit-vector lift and enumerated blockwise Haar randomization}

Let $\rho = \sum_\alpha \alpha P_\alpha$ be a mixed density operator on $\mathcal{H}$ with distinct positive one-site eigenvalues $\alpha_1 > \alpha_2 > \cdots > 0$, multiplicities $m_\alpha = \Tr P_\alpha$, and sector weights $p_\alpha = m_\alpha \alpha$ ($\sum_\alpha p_\alpha = 1$). On $\mathcal{H}^{\otimes n}$ ($n \ge 2$), enumerate the distinct positive numerical tensor-product eigenvalues of $\rho^{\otimes n}$ as $a_1, a_2, \dots \in (0, 1)$ (a finite list at finite rank, stopping all sums and rotations at the final index), with orthogonal spectral-block projectors $\Pi_{a_\ell}$ and multiplicities $d_{a_\ell} = \Tr\Pi_{a_\ell}$. Each projector $\Pi_{a_\ell}$ merges all product eigenstrings sharing the numerical eigenvalue $a_\ell$, including distinct occupation patterns whenever products collide. Because $\sum_{\ell \ge 1} d_{a_\ell} a_\ell = \Tr(\rho^{\otimes n}) = 1$, every positive spectral block has strictly finite dimension $d_a \le 1/a < \infty$, even when $\mathcal{H}$ is infinite dimensional.

To apply independent blockwise rotations directly to vectors representing a joint pure-state law $\nu_n$ on $\mathbb{P}(\mathcal{H}^{\otimes n})$, fix a countable orthonormal basis $\{b_j\}$ of $\mathcal{H}^{\otimes n}$. On the Borel set where $j$ is the first index obeying $\mel{b_j}{P}{b_j} > 0$, assign to each rank-one projector $P$ the unit representative
\begin{equation}
\ket{\Psi_n^0} = \frac{P\ket{b_j}}{\sqrt{\mel{b_j}{P}{b_j}}}.
\end{equation}
This fixes a measurable global phase for every pure state. Draw mutually independent Haar-random unitaries $U_{a_\ell} \in U(d_{a_\ell})$ on $\mathrm{Ran}(\Pi_{a_\ell})$ (including independent uniform phase factors $U_{a_\ell} \in U(1)$ when $d_{a_\ell} = 1$), independent of $\ket{\Psi_n^0}$, and set $U^{(N)} = (\bigoplus_{\ell=1}^N U_{a_\ell}) \oplus I_{\mathrm{rest}}$ for each $N \ge 1$. Define the kernel and block squared projections
\begin{equation}
W_0 = \norm{P_{\ker(\rho^{\otimes n})}\ket{\Psi_n^0}}^2, \qquad W_{a_\ell} = \norm{\Pi_{a_\ell}\ket{\Psi_n^0}}^2, \qquad W_0 + \sum_{\ell \ge 1} W_{a_\ell} = 1.
\end{equation}
For any $M > N$,
\begin{equation}
\norm{U^{(M)}\ket{\Psi_n^0} - U^{(N)}\ket{\Psi_n^0}}^2 \le 4 \sum_{\ell = N + 1}^{M} W_{a_\ell} \longrightarrow 0
\end{equation}
almost surely as $N \to \infty$, independently of $\{U_{a_\ell}\}$. Hence the strong limit $\ket{\Psi_n} = \lim_{N \to \infty} U^{(N)}\ket{\Psi_n^0}$ exists almost surely in $\mathcal{H}^{\otimes n}$ and defines the blockwise Haar-averaged pure-state law $\bar{\nu}_n$ through the representation in law
\begin{equation}
\label{eq:S_block_rep}
\ket{\Psi_n} = \ket{\Psi_0} + \sum_{\ell \ge 1} \sqrt{W_{a_\ell}}\ket{u_{a_\ell}}, \qquad \ket{\Psi_0} = P_{\ker(\rho^{\otimes n})}\ket{\Psi_n^0}.
\end{equation}
Conditioned first on $\ket{\Psi_n^0}$, the rotated active directions
\begin{equation}
\ket{u_{a_\ell}} = \frac{U_{a_\ell}\Pi_{a_\ell}\ket{\Psi_n^0}}{\sqrt{W_{a_\ell}}} \qquad (W_{a_\ell} > 0)
\end{equation}
are mutually independent Haar unit vectors on $\mathrm{Ran}(\Pi_{a_\ell})$ with independent uniform phases, whose joint law depends on $\ket{\Psi_n^0}$ solely through which weights are positive. Conditioning only on the realized weight sequence $W = w = (w_0, w_{a_1}, w_{a_2}, \dots)$ preserves this exact conditional independence. For empty blocks ($w_{a_\ell} = 0$) we assign independent auxiliary Haar unit vectors $\ket{u_{a_\ell}}$ without altering Eq.~\eqref{eq:S_block_rep}. Whenever $\nu_n$ is invariant under independent unitary rotations inside every positive eigenspace of $\rho^{\otimes n}$ (as implied by A2), every finite truncation $U^{(N)}$ preserves $\nu_n$, so dominated convergence on bounded continuous tests yields $\bar{\nu}_n = \nu_n$, justifying Eq.~\eqref{eq:S_block_rep} as a representation in law for $\nu_n$ without assuming independence of the raw phases of $\ket{\Psi_n^0}$. At exact mean $\rho^{\otimes n}$, $\mathbb{E}[W_0] = 0$ forces $W_0 = 0$ almost surely.

\subsection{Submultiplicative decay, exact min-entropy asymptotics, radial sharpening, and examples}

Let $K_1, \dots, K_n$ be independent draws from the distinct positive one-site eigenvalues of $\rho$ with $\Pr(K_s = \alpha) = p_\alpha = m_\alpha \alpha$, and set $A_n = \prod_{s=1}^n K_s$. Since every product eigenstate with numerical eigenvalue $a$ carries unconditional probability $a$, we have $\Pr(A_n = a) = d_a a$. The mean inverse spectral-block dimension therefore equals the sum of distinct positive numerical eigenvalues of $\rho^{\otimes n}$,
\begin{equation}
\label{eq:S_bn_def}
b_n \equiv \mathbb{E}\!\left[\frac{1}{d_{A_n}}\right] = \sum_{a \in \mathrm{spec}_+(\rho^{\otimes n})} a.
\end{equation}

An elementary argument establishes exponential decay of $b_n$ for every mixed density operator on any separable space without finite-entropy assumptions. Every element of $\mathrm{spec}_+(\rho^{\otimes(n+m)})$ is a product $a b$ with $a \in \mathrm{spec}_+(\rho^{\otimes n})$ and $b \in \mathrm{spec}_+(\rho^{\otimes m})$, so counting each distinct product once gives submultiplicativity $b_{n+m} \le b_n b_m$ with $b_1 \le \Tr\rho = 1$. Listing positive eigenvalues $\lambda_1 \ge \lambda_2 \ge \cdots > 0$ with multiplicity and noting $\lambda_i \lambda_j = \lambda_j \lambda_i$ yields
\begin{equation}
\label{eq:S_bn_submult}
b_2 \le \sum_{i \le j} \lambda_i \lambda_j = \frac{1}{2}\!\left[\left(\sum_i \lambda_i\right)^2 + \sum_i \lambda_i^2\right] = \frac{1 + \Tr(\rho^2)}{2} < 1, \qquad b_n \le \left(\frac{1 + \Tr(\rho^2)}{2}\right)^{\lfloor n/2 \rfloor}.
\end{equation}
The following proposition determines the exact exponential decay rate and characterizes the asymptotic prefactor.

\begin{proposition}[Exact exponential rate of $b_n$]
\label{prop:S_bn_rate}
Let $\rho$ be a mixed density operator with distinct positive one-site eigenvalues $\lambda_{\max} = \alpha_1 > \alpha_2 > \cdots > 0$. Then for every $n \ge 1$,
\begin{equation}
\label{eq:S_bn_sandwich}
\lambda_{\max}^n \le b_n \le C_\rho\,\lambda_{\max}^n, \qquad C_\rho \equiv \prod_{\ell \ge 2} \left(1 - \frac{\alpha_\ell}{\lambda_{\max}}\right)^{-1} < \infty,
\end{equation}
with the empty product interpreted as $1$ when all positive eigenvalues of $\rho$ are equal. Moreover, $b_n / \lambda_{\max}^n$ is nondecreasing and converges to $c_\rho = \sum_{x \in \mathcal{S}_\infty} x \in [1, C_\rho]$, where $\mathcal{S}_\infty$ is the set of distinct finite products generated by $\{\alpha_\ell/\lambda_{\max} : \ell \ge 2\}$ (including the empty product $1$). Hence $b_n \sim c_\rho \lambda_{\max}^n$ and
\begin{equation}
\lim_{n\to\infty}\left(-\frac{1}{n}\ln b_n\right) = S_\infty(\rho) \equiv -\ln\lambda_{\max}(\rho) > 0.
\end{equation}
\end{proposition}

\begin{proof}
Since $\lambda_{\max}^n \in \mathrm{spec}_+(\rho^{\otimes n})$, the lower bound $b_n \ge \lambda_{\max}^n$ is immediate. Set $r_\ell = \alpha_\ell / \lambda_{\max} \in (0, 1)$ for $\ell \ge 2$. Every distinct product eigenvalue $a \in \mathrm{spec}_+(\rho^{\otimes n})$ takes the form $a = \lambda_{\max}^n \prod_{\ell \ge 2} r_\ell^{k_\ell}$ for a finitely supported tuple of nonnegative integers $(k_\ell)_{\ell \ge 2}$ obeying $\sum_{\ell \ge 2} k_\ell \le n$. Summing over all finitely supported nonnegative tuples yields
\begin{equation}
\frac{b_n}{\lambda_{\max}^n} \le \sum_{(k_\ell)_{\ell \ge 2}} \prod_{\ell \ge 2} r_\ell^{k_\ell} = \prod_{\ell \ge 2} \left(1 - r_\ell\right)^{-1} = C_\rho.
\end{equation}
Repeated eigenvalues are omitted because only distinct values $\alpha_\ell$ generate distinct ratios. Whenever the tail $\ell \ge 2$ is nonempty, $\alpha_2 < \lambda_{\max}$ gives $r_{\max} = \sup_{\ell \ge 2} r_\ell = \alpha_2/\lambda_{\max} < 1$, while
\begin{equation}
\sum_{\ell \ge 2} r_\ell \le \frac{1}{\lambda_{\max}}\sum_{\ell \ge 2} m_{\alpha_\ell}\alpha_\ell \le \frac{1}{\lambda_{\max}} < \infty.
\end{equation}
Using $-\ln(1 - x) \le x/(1 - r_{\max})$ for $0 \le x \le r_{\max}$ confirms
\begin{equation}
\ln C_\rho \le \frac{1}{\lambda_{\max}(1 - \alpha_2/\lambda_{\max})}\sum_{\ell \ge 2} \alpha_\ell < \infty.
\end{equation}
Finally, set $\mathcal{S}_n = \{a / \lambda_{\max}^n : a \in \mathrm{spec}_+(\rho^{\otimes n})\}$. Appending one factor $\lambda_{\max}$ preserves the ratio and implies $\mathcal{S}_n \subseteq \mathcal{S}_{n+1}$ with $\bigcup_{n \ge 1} \mathcal{S}_n = \mathcal{S}_\infty$. Therefore $b_n / \lambda_{\max}^n = \sum_{x \in \mathcal{S}_n} x$ increases monotonically to $c_\rho = \sum_{x \in \mathcal{S}_\infty} x \in [1, C_\rho]$.
\end{proof}

\textit{Optional constant sharpening for radial Gaussian coupling.} In Eq.~(1) of the main text, the elementary inequality $(1 - \sqrt{x})^2 \le (1 - x)^2$ bounds $\mathbb{E}[(1 - r_a/\sqrt{d_a})^2]$ by $1/d_a$. A sharper constant follows from the normalized radial expectation
\begin{equation}
\mathcal{R}_d \equiv \mathbb{E}\!\left[\sqrt{\frac{r^2}{d}}\right] = \frac{\Gamma(d + 1/2)}{\sqrt{d}\,\Gamma(d)} \qquad \bigl(r^2 \sim \mathrm{Gamma}(d, 1)\bigr),
\end{equation}
which satisfies
\begin{equation}
\frac{\mathcal{R}_{d+1}}{\mathcal{R}_d} = \frac{d + 1/2}{\sqrt{d(d + 1)}} = \sqrt{1 + \frac{1}{4 d(d + 1)}}.
\end{equation}
Because $\mathcal{R}_d \to 1$ as $d \to \infty$ and $\ln(1 + u) \le u$ for $u \ge 0$, telescoping over $k \ge d$ gives
\begin{equation}
-\ln \mathcal{R}_d = \sum_{k=d}^\infty \ln\frac{\mathcal{R}_{k+1}}{\mathcal{R}_k} \le \sum_{k=d}^\infty \frac{1}{8 k(k + 1)} = \frac{1}{8 d}.
\end{equation}
Using $1 - \mathcal{R}_d \le -\ln \mathcal{R}_d$ then yields
\begin{equation}
\mathbb{E}\!\left[\left(1 - \frac{r}{\sqrt{d}}\right)^2\right] = 2(1 - \mathcal{R}_d) \le \frac{1}{4 d}.
\end{equation}
At exact mean without bath truncation, this tightens Eq.~(1) of the main text to $\mathbb{E}[\norm{\Psi_n - Z}^2] \le b_n/4$ and reduces the propagated Gaussian approximation term from $\sqrt{2 b_n}$ to $\sqrt{b_n/2}$. We retain the elementary estimate $\sqrt{2 b_n}$ in the fixed-target proofs below for transparency, while Secs.~\ref{sec:S4.5} and \ref{sec:S5.2} develop a spectrum-uniform radial coupling near rank loss.

Five explicit spectra illustrate Proposition~\ref{prop:S_bn_rate}, with the third and fourth supplying the infinite-rank spectra plotted in Fig.~2(b) of the main text.
\begin{enumerate}
\item \textit{Equal-eigenvalue rank-$d$ state $\rho = I_d/d$.} All $d^n$ eigenstrings share the single product eigenvalue $d^{-n}$, giving $b_n = d^{-n}$ and $c_\rho = C_\rho = 1$.
\item \textit{Merged three-level state $\lambda = (4, 2, 1)/7$.} Since $(4/7)(1/7) = (2/7)^2$, the distinct product eigenvalues of $\rho^{\otimes n}$ are $2^k / 7^n$ for $0 \le k \le 2n$. Summing them gives $b_n = (2^{2n+1} - 1)/7^n = (4/7)^n(2 - 4^{-n})$, so $c_\rho = 2 < C_\rho = 8/3$.
\item \textit{Thermal bosonic oscillator $\lambda_j = (1 - q)q^{j-1}$ ($j \ge 1$, $0 < q < 1$).} The distinct product eigenvalues of $\rho^{\otimes n}$ are $(1 - q)^n q^k$ for all integers $k \ge 0$, summing to $b_n = (1 - q)^n \sum_{k=0}^\infty q^k = (1 - q)^{n-1}$. At $q = 1/2$ (inverse temperature $\beta_T = (k_B T)^{-1}$ obeying $\beta_T\hbar\omega = \ln 2$), this gives $b_n = 2^{1-n}$ (Fig.~2(b) of the main text).
\item \textit{Inverse-square spectrum $\lambda_j = c/j^2$ ($j \ge 1$, $c = 6/\pi^2$).} Every product eigenvalue has the form $c^n / m^2$, where $m = \prod_{s=1}^n j_s$ is a positive integer. Choosing $(j_1, j_2, \dots, j_n) = (m, 1, \dots, 1)$ attains every integer $m \ge 1$, so $b_n = c^n \zeta(2) = c^{n-1}$ exactly, with $c_\rho = \zeta(2) = \pi^2/6 < C_\rho = \prod_{j=2}^\infty (1 - j^{-2})^{-1} = 2$ (Fig.~2(b) of the main text).
\item \textit{Infinite-entropy spectrum $\lambda_j = Z^{-1}[j(\ln j)^2]^{-1}$ ($j \ge 2$).} Integral comparison shows $Z = \sum_{j=2}^\infty [j(\ln j)^2]^{-1} < \infty$, while $S(\rho) = -\sum_{j=2}^\infty \lambda_j \ln\lambda_j$ diverges by comparison with $\sum_{j=2}^\infty [j \ln j]^{-1}$. Because $\lambda_{\max} = \lambda_2 < 1$, Proposition~\ref{prop:S_bn_rate} still gives exponential decay $b_n \le C_\rho \lambda_{\max}^n \to 0$.
\end{enumerate}

\section{Local Uniqueness, Stability, and Cutoff-Free Proof}
\label{sec:S3}

This section proves Theorem~1 (Eq.~(3) and its finite-rank $O_\rho(1/n)$ refinement in the main text) along with all local-basis extensions and a direct cutoff-free uniqueness proof. The stability proof compares three objects in sequence, namely blockwise Haar-averaged pure states, direction-preserving Gaussian vectors with covariances fixed by the random block weights, and the conditioned GAP mixture obtained in the local mutually unbiased product bath basis $\mathcal{F}_n$, while retaining every system level even when the bath basis carries a finite cutoff $M$. Section~\ref{sec:S3.1} defines $\mathcal{F}_n$, the preparation defects, and the ideal supremum $B_n$, proves the explicit infinite-dimensional stability estimate (Theorem~\ref{thm:S_local_full}), and evaluates the closed-form ideal curves in Fig.~2(b). Section~\ref{sec:S3.2} proves a global second-order Taylor remainder lemma on a fixed finite-rank positive support and establishes the explicit $O_\rho(1/n)$ bound (Proposition~\ref{prop:S_local_finrank}) compared with the first-order branch in Fig.~1(b). Section~\ref{sec:S3.3} proves the mean-weight repair inequality (Proposition~\ref{prop:S_weight_repair}, yielding Eq.~(3) of the main text and the tightened imperfect-mean limit in Fig.~2(b)), derives extensions to state-independent reference bases, imperfect bath settings, and pure targets (Corollary~\ref{cor:S_local_ext}), and establishes a refined infinite-rank bound requiring only vanishing single-site tail mass (Proposition~\ref{prop:S_refined_cutoff}). Section~\ref{sec:S3.4} presents a short cutoff-free uniqueness proof on arbitrary separable spaces using one shared measurement outcome.

\subsection{Local measurement basis, explicit stability estimate, and infinite-rank formulas}
\label{sec:S3.1}

Fix a mixed density operator $\rho = \sum_\alpha \alpha P_\alpha$ on $\mathcal{H}$ with ordered positive eigenvalues $\lambda_1 \ge \lambda_2 \ge \cdots > 0$ (counted with multiplicity) and corresponding eigenvectors $\{\ket{j}\}$. At tensor power $n \ge 2$, let $P_{\le M} = \sum_{j=1}^M \ketbra{j}{j}$ retain the top $M$ bath eigenvectors, taking $M = \mathrm{rank}(\rho)$ at finite rank and choosing $M(n)$ with $n\sum_{j > M(n)} \lambda_j \to 0$ at infinite rank. Set $P_E^{(M)} = P_{\le M}^{\otimes(n-1)}$ and define the single-site tail $\eta_M = 1 - \Tr(P_{\le M}\rho)$ and discarded joint bath mass
\begin{equation}
\label{eq:S_tn_def}
t_n = 1 - \Tr\!\left[(I_S \otimes P_E^{(M)})\rho^{\otimes n}\right] = 1 - (1 - \eta_M)^{n-1}.
\end{equation}
Because
\begin{equation}
1 - \exp\bigl[-(n - 1)\eta_M\bigr] \le t_n \le (n - 1)\eta_M,
\end{equation}
we have $t_n \to 0$ if and only if $(n - 1)\eta_M \to 0$. For any subnormalized trace-class operator $T \ge 0$ ($\Tr T \le 1$), define the mass-weighted Gaussian functional
\begin{equation}
\label{eq:S_GW_def}
\mathcal{G}_T(f) = \mathbb{E}_{Z \sim \mathcal{CN}(0, T)}\bigl[B_f(Z)\bigr], \qquad \mathcal{G}_0(f) = 0,
\end{equation}
which carries total weight $\mathcal{G}_T(1) = \Tr T$. Denote the set of retained product bath outcomes by $\mathcal{Y}_M = \{1, \dots, M\}^{n-1}$, of cardinality $N = M^{n-1}$. On the retained $M$-dimensional bath subspace $\mathrm{Ran}(P_{\le M})$, define the one-site discrete Fourier basis
\begin{equation}
\label{eq:S_fourier_def}
\ket{e_y} = \frac{1}{\sqrt{M}}\sum_{j=1}^M \exp\!\left[\frac{2\pi i (j - 1)(y - 1)}{M}\right]\ket{j} \qquad (y = 1, \dots, M),
\end{equation}
and complete it to an orthonormal basis on $\mathrm{Ran}(I - P_{\le M})$. Repeating this one-site basis on all $n - 1$ bath sites defines the product bath basis $\mathcal{F}_n = \{\ket{e_{\mathbf{y}}}\}$ (more generally, the proof requires only that every retained one-site outcome have squared overlap $1/M$ with every retained eigenvector). Define the three assumption defects of a candidate system law $\mu$ and joint law $\nu_n$ with respect to $\rho^{\otimes n}$ and $\mathcal{F}_n$ by
\begin{equation}
\label{eq:S_defects}
\gamma_n = \frac{1}{2}\norm{\mathbb{E}_{\nu_n}[P_\Psi] - \rho^{\otimes n}}_1, \qquad \kappa_n = d_{\mathrm{BL}}(\nu_n, \bar{\nu}_n), \qquad \varepsilon_n = d_{\mathrm{BL}}(\mu, \mathcal{T}_{\mathcal{F}_n}\nu_n).
\end{equation}
Define also the exact-mean, block-invariant worst-case error for $\mathcal{F}_n$,
\begin{equation}
\label{eq:S_Bn_sup_def}
B_n \equiv \sup_{\tilde{\nu}_n} d_{\mathrm{BL}}\!\left(\mathcal{T}_{\mathcal{F}_n}\tilde{\nu}_n, G_\rho\right),
\end{equation}
where the supremum runs over all joint pure-state laws $\tilde{\nu}_n$ on $\mathcal{H}^{\otimes n}$ obeying $\mathbb{E}_{\tilde{\nu}_n}[P_\Psi] = \rho^{\otimes n}$ and blockwise Haar invariance.

\begin{theorem}[Explicit infinite-dimensional local stability bound]
\label{thm:S_local_full}
Fix a mixed density operator $\rho = \sum_\alpha \alpha P_\alpha$ on a separable complex Hilbert space, a candidate single-site law $\mu$, and joint pure-state laws $\nu_n$ on $n \ge 2$ copies with defects~\eqref{eq:S_defects} for $\mathcal{F}_n$. Setting
\begin{equation}
\label{eq:S_qn_def}
q_n^{\mathrm{spec}}(\rho) \equiv \sum_\alpha \min\!\left\{\frac{1 - p_\alpha}{n},\; 2p_\alpha\right\},
\end{equation}
we have $d_{\mathrm{BL}}(\mu, G_\rho) \le 1$ and
\begin{equation}
\label{eq:S_local_full}
d_{\mathrm{BL}}(\mu, G_\rho) \le \varepsilon_n + \sqrt{2}\,\kappa_n + \sqrt{2(b_n + t_n + \gamma_n)} + \sqrt{2\Bigl[\bigl(\sqrt{q_n^{\mathrm{spec}}(\rho)} + \sqrt{t_n}\bigr)^2 + 2\gamma_n\Bigr]}.
\end{equation}
In particular, the exact-mean, block-invariant supremum $B_n$ of Eq.~\eqref{eq:S_Bn_sup_def} and Theorem~1 of the main text satisfies
\begin{equation}
\label{eq:S_Bn_ideal}
B_n \le B_n^{\mathrm{id}} \equiv \sqrt{2(b_n + t_n)} + \sqrt{2}\bigl(\sqrt{q_n^{\mathrm{spec}}(\rho)} + \sqrt{t_n}\bigr) \longrightarrow 0
\end{equation}
as $n \to \infty$ whenever $t_n \to 0$.
\end{theorem}

\begin{proof}
Fix any real $1$-Lipschitz test $f$ on $\mathbb{P}(\mathcal{H})$ and replace it once by its centered version $\tilde{f} = f - (\sup f + \inf f)/2$, which obeys $\norm{\tilde{f}}_\infty \le 1/2$ and $\mathrm{Lip}(\tilde{f}) \le 1$. This centered test $\tilde{f}$ stays fixed throughout the derivation without recentering against subnormalized intermediates.

\textit{Blockwise Haar averaging.} By the triangle inequality and Lemma~\ref{lem:S_cond_lip},
\begin{equation}
\label{eq:S_step1}
\abs{\mu(\tilde{f}) - (\mathcal{T}_{\mathcal{F}_n}\bar{\nu}_n)(\tilde{f})} \le \abs{\mu(\tilde{f}) - (\mathcal{T}_{\mathcal{F}_n}\nu_n)(\tilde{f})} + \abs{(\mathcal{T}_{\mathcal{F}_n}\nu_n)(\tilde{f}) - (\mathcal{T}_{\mathcal{F}_n}\bar{\nu}_n)(\tilde{f})} \le \varepsilon_n + \sqrt{2}\,\kappa_n.
\end{equation}
Averaging over independent blockwise Haar unitaries defines a trace-preserving quantum channel that fixes $\rho^{\otimes n}$. By trace-norm contractivity, $\bar{\nu}_n$ retains joint mean-state error at most $\gamma_n$.

\textit{Kernel leakage and mean block weights.} Represent a draw $\ket{\Psi} = \ket{\Psi_n}$ from $\bar{\nu}_n$ by Eq.~\eqref{eq:S_block_rep}, with random weights $W = (W_0, W_{a_1}, W_{a_2}, \dots)$ obeying $W_0 + \sum_{\ell \ge 1} W_{a_\ell} = 1$. Measuring the orthogonal spectral-block labels $\{P_{\ker(\rho^{\otimes n})}, \Pi_{a_1}, \Pi_{a_2}, \dots\}$ is a quantum channel, so trace-distance contractivity yields
\begin{equation}
\label{eq:S_block_tv}
\delta_n \equiv \frac{1}{2}\!\left(\mathbb{E}[W_0] + \sum_{\ell \ge 1}\abs{\mathbb{E}[W_{a_\ell}] - d_{a_\ell} a_\ell}\right) \le \gamma_n.
\end{equation}

\textit{Direction-preserving Gaussian coupling and bath truncation.} Given the realized weights $W = w$ and Haar unit vectors $\{\ket{u_{a_\ell}}\}$, draw mutually independent positive radii $r_{a_\ell}$ obeying $r_{a_\ell}^2 \sim \mathrm{Gamma}(d_{a_\ell}, 1)$, independent of all $W$ and $\{\ket{u_{a_\ell}}\}$, and set $g_{a_\ell} \equiv r_{a_\ell}\ket{u_{a_\ell}}$. Conditioned on $W = w$, the $g_{a_\ell}$ are independent standard complex Gaussians $\mathcal{CN}(0, I_{d_{a_\ell}})$ on $\mathrm{Ran}(\Pi_{a_\ell})$ sharing the exact directions $\ket{u_{a_\ell}}$. Form the conditionally Gaussian vector and its bath-truncated projection
\begin{equation}
\label{eq:S_ZY_def}
Z = \sum_{\ell \ge 1} \sqrt{\frac{W_{a_\ell}}{d_{a_\ell}}}\,g_{a_\ell}, \qquad Z^{(M)} = (I_S \otimes P_E^{(M)}) Z.
\end{equation}
Since $\mathbb{E}[\norm{Z}^2 \mid W = w] = \sum_{\ell \ge 1} w_{a_\ell} = 1 - w_0 \le 1$, the countable sum defining $Z$ converges in mean square. Because $I_S \otimes P_E^{(M)}$ is diagonal in the product eigenbasis, it commutes with every block projector $\Pi_a$. Define the retained fraction inside block $a$ by
\begin{equation}
h_a = \frac{1}{d_a}\Tr\!\left[(I_S \otimes P_E^{(M)})\Pi_a\right] \in [0, 1].
\end{equation}
Orthogonality across blocks and between $\mathrm{Ran}(I_S \otimes P_E^{(M)})$ and its complement gives
\begin{equation}
\mathbb{E}\bigl[\norm{\Psi - Z^{(M)}}^2 \mid W = w\bigr] = w_0 + \sum_{\ell \ge 1} w_{a_\ell}\left\{(1 - h_{a_\ell}) + h_{a_\ell}\,\mathbb{E}\!\left[\left(1 - \frac{r_{a_\ell}}{\sqrt{d_{a_\ell}}}\right)^2\right]\right\}.
\end{equation}
For every $x \ge 0$, factoring $1 - x = (1 - \sqrt{x})(1 + \sqrt{x})$ with $1 + \sqrt{x} \ge 1$ gives $(1 - \sqrt{x})^2 \le (1 - x)^2$. Applying this inequality to $x = r_a^2 / d_a$ (mean $1$ and variance $1/d_a$) bounds the radial expectation by $1/d_a$, giving
\begin{equation}
\label{eq:S_psi_Y}
\mathbb{E}\bigl[\norm{\Psi - Z^{(M)}}^2 \mid W = w\bigr] \le w_0 + \sum_{\ell \ge 1} w_{a_\ell}\left(1 - h_{a_\ell} + \frac{h_{a_\ell}}{d_{a_\ell}}\right).
\end{equation}
Every coefficient in Eq.~\eqref{eq:S_psi_Y} lies in $[0, 1]$. Under ideal block probabilities $p_0^* = 0$ and $p_a^* = d_a a$, using $\rho^{\otimes n} = \sum_{\ell \ge 1} a_\ell \Pi_{a_\ell}$ yields
\begin{equation}
\sum_{\ell \ge 1} d_{a_\ell} a_\ell (1 - h_{a_\ell}) = \sum_{\ell \ge 1} a_\ell \Tr\!\left[(I_S \otimes (I_E - P_E^{(M)}))\Pi_{a_\ell}\right] = \Tr\!\left[(I_S \otimes (I_E - P_E^{(M)}))\rho^{\otimes n}\right] = t_n,
\end{equation}
while $\sum_{\ell \ge 1} a_\ell h_{a_\ell} \le \sum_{\ell \ge 1} a_\ell = b_n$. Replacing ideal probabilities by actual mean weights shifts the expectation of any $[0, 1]$-valued function by at most their total variation distance $\delta_n \le \gamma_n$ from Eq.~\eqref{eq:S_block_tv}, giving
\begin{equation}
\label{eq:S_L2_gauss}
\mathbb{E}\bigl[\norm{\Psi - Z^{(M)}}^2\bigr] \le b_n + t_n + \gamma_n.
\end{equation}

\textit{Propagation through the measurement.} Write $\Psi_{\mathbf{y}} = (I_S \otimes \bra{e_{\mathbf{y}}})\ket{\Psi}$ and $Z_{\mathbf{y}}^{(M)} = (I_S \otimes \bra{e_{\mathbf{y}}})Z^{(M)}$ for all product bath basis vectors $\ket{e_{\mathbf{y}}} \in \mathcal{F}_n$. Applying Eq.~\eqref{eq:S_vec_Bf} branch by branch, summing over $\mathbf{y}$, and applying Cauchy-Schwarz over $\mathbf{y}$ and the probability space gives
\begin{align}
\abs{\mathbb{E}\!\left[\sum_{\mathbf{y}} B_{\tilde{f}}(\Psi_{\mathbf{y}})\right] - \mathbb{E}\!\left[\sum_{\mathbf{y}} B_{\tilde{f}}(Z_{\mathbf{y}}^{(M)})\right]}
&\le \frac{1}{\sqrt{2}}\,\mathbb{E}\!\left[\sum_{\mathbf{y}} (\norm{\Psi_{\mathbf{y}}} + \norm{Z_{\mathbf{y}}^{(M)}})\norm{\Psi_{\mathbf{y}} - Z_{\mathbf{y}}^{(M)}}\right] \nonumber \\
&\le \sqrt{\mathbb{E}\bigl[\norm{\Psi}^2 + \norm{Z^{(M)}}^2\bigr]}\sqrt{\mathbb{E}\bigl[\norm{\Psi - Z^{(M)}}^2\bigr]} \le \sqrt{2(b_n + t_n + \gamma_n)},
\label{eq:S_step4}
\end{align}
using $(u + v)^2 \le 2(u^2 + v^2)$, Parseval's identity $\sum_{\mathbf{y}} \norm{v_{\mathbf{y}}}^2 = \norm{v}^2$, $\mathbb{E}[\norm{\Psi}^2] = 1$, and $\mathbb{E}[\norm{Z^{(M)}}^2] = \mathbb{E}[\sum_\ell W_{a_\ell} h_{a_\ell}] \le 1$.

\textit{Equal-overlap Gaussian identity.} Conditional on $W = w$, $Z^{(M)}$ is centered complex Gaussian with diagonal covariance $(I_S \otimes P_E^{(M)})C_w(I_S \otimes P_E^{(M)})$ in the product eigenbasis, where $C_w = \sum_{\ell \ge 1} (w_{a_\ell}/d_{a_\ell})\Pi_{a_\ell}$. All branches $Z_{\mathbf{y}}^{(M)}$ outside $\mathrm{Ran}(P_E^{(M)})$ vanish. Every retained outcome $\mathbf{y} \in \mathcal{Y}_M$ obeys $\abs{\braket{e_{\mathbf{y}}}{\mathbf{j}}}^2 = 1/N$ for every retained bath eigenstring $\mathbf{j} \in \mathcal{Y}_M$, so every retained branch $Z_{\mathbf{y}}^{(M)}$ shares the conditional Gaussian covariance
\begin{equation}
\mathbb{E}\bigl[Z_{\mathbf{y}}^{(M)} (Z_{\mathbf{y}}^{(M)})^\dagger \mid W = w\bigr] = \frac{1}{N}\Tr_E\!\left[(I_S \otimes P_E^{(M)})C_w(I_S \otimes P_E^{(M)})\right] \equiv \frac{R_w^{(M)}}{N}.
\end{equation}
By quadratic homogeneity $B_{\tilde{f}}(N^{-1/2}Z_{R_w^{(M)}}) = N^{-1}B_{\tilde{f}}(Z_{R_w^{(M)}})$ and linearity of expectation,
\begin{equation}
\label{eq:S_step5}
\mathbb{E}\!\left[\sum_{\mathbf{y}} B_{\tilde{f}}(Z_{\mathbf{y}}^{(M)}) \,\middle|\, W = w\right] = \sum_{\mathbf{y} \in \mathcal{Y}_M} \frac{1}{N}\,\mathcal{G}_{R_w^{(M)}}(\tilde{f}) = \mathcal{G}_{R_w^{(M)}}(\tilde{f}),
\end{equation}
which uses only the marginal distribution of each branch and requires no independence across distinct $\mathbf{y}$.

\textit{Concentration of the reduced covariance.} Define $R_0^{(M)} = 0$ and the positive operators
\begin{equation}
R_a^{(M)} = \frac{1}{d_a}\Tr_E\!\left[(I_S \otimes P_E^{(M)})\Pi_a(I_S \otimes P_E^{(M)})\right],
\end{equation}
so that $R_w^{(M)} = w_0 R_0^{(M)} + \sum_{\ell \ge 1} w_{a_\ell} R_{a_\ell}^{(M)}$ is a convex combination of positive operators. Let $\Pi_b^E$ project onto the $b$-eigenspace of $\rho^{\otimes(n-1)}$ (setting $\Pi_b^E = 0$ when $b \notin \mathrm{spec}_+(\rho^{\otimes(n-1)})$). Since $\Pi_a = \sum_\alpha P_\alpha \otimes \Pi_{a/\alpha}^E$, every $R_a^{(M)}$ and $\tau_a = \Tr_E(\Pi_a)/d_a$ commutes with $\rho$, is scalar on each eigenspace $\mathrm{Ran}(P_\alpha)$, and obeys $0 \preceq R_a^{(M)} \preceq \tau_a$ with $\Tr(\tau_a - R_a^{(M)}) = 1 - h_a$. Every product eigenstring in block $a$ has unconditional probability $a$, while $\Pr(A_n = a) = d_a a$. Conditional on $A_n = a$, these $d_a$ eigenstrings are therefore equiprobable, each with conditional probability $1/d_a$. By site exchangeability, the eigenvalue on site $1$ has the same conditional distribution as the eigenvalue at a uniformly chosen site, giving
\begin{equation}
\label{eq:S_tau_a}
\tau_a = \sum_\alpha \frac{\bar{p}_{a,\alpha}}{m_\alpha}\,P_\alpha, \qquad \bar{p}_{a,\alpha} = \mathbb{E}[\hat{p}_{n,\alpha} \mid A_n = a],
\end{equation}
where $\hat{p}_{n,\alpha} = n^{-1}\sum_{s=1}^n \mathbf{1}_{\{K_s = \alpha\}}$ is the empirical frequency of eigenvalue $\alpha$. Computing the squared Hilbert-Schmidt distance between square roots gives
\begin{equation}
\norm{\sqrt{\tau_a} - \sqrt{\rho}}_2^2 = \sum_\alpha m_\alpha \left(\sqrt{\frac{\bar{p}_{a,\alpha}}{m_\alpha}} - \sqrt{\frac{p_\alpha}{m_\alpha}}\right)^2 = \sum_\alpha \bigl(\sqrt{\bar{p}_{a,\alpha}} - \sqrt{p_\alpha}\bigr)^2.
\end{equation}
By convexity of $x \mapsto (\sqrt{x} - \sqrt{p_\alpha})^2$ on $[0, \infty)$, conditional Jensen's inequality gives
\begin{equation}
\sum_{\ell \ge 1} d_{a_\ell} a_\ell \norm{\sqrt{\tau_{a_\ell}} - \sqrt{\rho}}_2^2 \le \sum_\alpha \mathbb{E}\!\left[\bigl(\sqrt{\hat{p}_{n,\alpha}} - \sqrt{p_\alpha}\bigr)^2\right].
\end{equation}
For each $\alpha$, combine the two elementary inequalities
\begin{equation}
\bigl(\sqrt{\hat{p}_{n,\alpha}} - \sqrt{p_\alpha}\bigr)^2 = \frac{(\hat{p}_{n,\alpha} - p_\alpha)^2}{(\sqrt{\hat{p}_{n,\alpha}} + \sqrt{p_\alpha})^2} \le \frac{(\hat{p}_{n,\alpha} - p_\alpha)^2}{p_\alpha}, \qquad \bigl(\sqrt{\hat{p}_{n,\alpha}} - \sqrt{p_\alpha}\bigr)^2 \le \hat{p}_{n,\alpha} + p_\alpha.
\end{equation}
Taking expectations yields $\mathrm{Var}(\hat{p}_{n,\alpha})/p_\alpha = (1 - p_\alpha)/n$ and $2p_\alpha$, respectively. Selecting the smaller bound for each $\alpha$ establishes
\begin{equation}
\sum_{\ell \ge 1} d_{a_\ell} a_\ell \norm{\sqrt{\tau_{a_\ell}} - \sqrt{\rho}}_2^2 \le \sum_\alpha \min\!\left\{\frac{1 - p_\alpha}{n},\; 2 p_\alpha\right\} = q_n^{\mathrm{spec}}(\rho).
\end{equation}
For $k$ distinct positive eigenvalues, the first branch alone gives $q_n^{\mathrm{spec}}(\rho) \le (k - 1)/n$, whereas on arbitrary separable spaces dominated convergence against $\sum_\alpha 2p_\alpha = 2$ ensures $q_n^{\mathrm{spec}}(\rho) \to 0$ as $n \to \infty$. Because $0 \preceq R_a^{(M)} \preceq \tau_a$ commute, $(\sqrt{u} - \sqrt{v})^2 \le u - v$ ($u \ge v \ge 0$) gives $\norm{\sqrt{\tau_a} - \sqrt{R_a^{(M)}}}_2^2 \le \Tr(\tau_a - R_a^{(M)}) = 1 - h_a$, whose ideal-weight average equals $t_n$. Applying the $L^2$ triangle inequality over the ideal block distribution yields
\begin{equation}
\left(\sum_{\ell \ge 1} d_{a_\ell} a_\ell \norm{\sqrt{R_{a_\ell}^{(M)}} - \sqrt{\rho}}_2^2\right)^{1/2} \le \sqrt{q_n^{\mathrm{spec}}(\rho)} + \sqrt{t_n}.
\end{equation}
Every block distance satisfies $0 \le \norm{\sqrt{R_a^{(M)}} - \sqrt{\rho}}_2^2 \le \Tr R_a^{(M)} + \Tr\rho \le 2$ (including $\norm{\sqrt{R_0^{(M)}} - \sqrt{\rho}}_2^2 = 1$). Replacing ideal probabilities by actual mean weights therefore increases the sum by at most $2\gamma_n$ via Eq.~\eqref{eq:S_block_tv}. Convexity of $T \mapsto \norm{\sqrt{T} - \sqrt{\rho}}_2^2$ on diagonal positive operators then gives
\begin{equation}
\label{eq:S_W_sqrt}
\mathbb{E}\bigl[\norm{\sqrt{R_W^{(M)}} - \sqrt{\rho}}_2^2\bigr] \le \mathbb{E}[W_0]\norm{\sqrt{\rho}}_2^2 + \sum_{\ell \ge 1} \mathbb{E}[W_{a_\ell}]\norm{\sqrt{R_{a_\ell}^{(M)}} - \sqrt{\rho}}_2^2 \le \bigl(\sqrt{q_n^{\mathrm{spec}}(\rho)} + \sqrt{t_n}\bigr)^2 + 2\gamma_n.
\end{equation}

\textit{Synchronous Gaussian coupling.} Draw a fresh sequence of independent standard complex Gaussians $\{g_k\}$ independent of $W$, and form $Z_{R_W^{(M)}} = \sum_k g_k \sqrt{R_W^{(M)}}\,e_k$ and $Z_\rho = \sum_k g_k \sqrt{\rho}\,e_k$. Their conditional second moments satisfy
\begin{equation}
\mathbb{E}\bigl[\norm{Z_{R_W^{(M)}}}^2 \mid W\bigr] = \Tr R_W^{(M)} \le 1, \qquad \mathbb{E}\bigl[\norm{Z_{R_W^{(M)}} - Z_\rho}^2 \mid W\bigr] = \norm{\sqrt{R_W^{(M)}} - \sqrt{\rho}}_2^2.
\end{equation}
Applying Eq.~\eqref{eq:S_vec_Bf} and Cauchy-Schwarz over both the Gaussian variables and $W$ yields
\begin{equation}
\label{eq:S_step7}
\abs{\mathbb{E}\bigl[\mathcal{G}_{R_W^{(M)}}(\tilde{f})\bigr] - G_\rho(\tilde{f})} \le \sqrt{2\,\mathbb{E}\bigl[\norm{\sqrt{R_W^{(M)}} - \sqrt{\rho}}_2^2\bigr]} \le \sqrt{2\Bigl[\bigl(\sqrt{q_n^{\mathrm{spec}}(\rho)} + \sqrt{t_n}\bigr)^2 + 2\gamma_n\Bigr]}.
\end{equation}
Combining Eqs.~\eqref{eq:S_step1}, \eqref{eq:S_step4}, \eqref{eq:S_step5}, and \eqref{eq:S_step7} and taking the supremum over $\tilde{f}$ proves Eq.~\eqref{eq:S_local_full}. Setting $\gamma_n = \kappa_n = \varepsilon_n = 0$ and taking the supremum over $\tilde{\nu}_n$ yields Eq.~\eqref{eq:S_Bn_ideal}. By Eq.~\eqref{eq:S_bn_submult} and summability of $p_\alpha$, both $b_n$ and $q_n^{\mathrm{spec}}(\rho)$ vanish as $n \to \infty$, so vanishing defects and $t_n \to 0$ along a common unbounded sequence force $\mu = G_\rho$. On an equal-eigenvalue state of rank $r$, exact joint mean and block invariance select the Haar law on the $r^n$-dimensional support, which equals $G_{\rho^{\otimes n}}$ and yields $\mathcal{T}_{\mathcal{F}_n}\tilde{\nu}_n = G_\rho$ identically at every $n \ge 2$ ($B_n = 0$).
\end{proof}

\textit{Closed-form evaluation for Fig.~2(b) of the main text.} For any nondegenerate infinite-rank spectrum $\lambda_1 > \lambda_2 > \cdots > 0$, the first branch $(1 - \lambda_j)/n$ in $q_n^{\mathrm{spec}}(\rho)$ is smaller than or equal to $2\lambda_j$ precisely when $\lambda_j \ge 1/(2n + 1)$. Letting $J_n$ count the eigenvalues obeying this inequality and setting $\eta_K = \sum_{j > K} \lambda_j$ ($\eta_0 = 1$ if $J_n = 0$), we obtain the exact formula
\begin{equation}
\label{eq:S_qn_exact}
q_n^{\mathrm{spec}}(\rho) = \frac{J_n - 1 + \eta_{J_n}}{n} + 2\eta_{J_n}.
\end{equation}
For the geometric thermal spectrum $\lambda_j = 2^{-j}$ ($\beta_T\hbar\omega = \ln 2$), we have $J_n = \lfloor\log_2(2n + 1)\rfloor$ and $\eta_K = 2^{-K}$, giving $q_n^{\mathrm{spec}}(\rho) = O((\ln n)/n)$. Choosing $M(n) = \lceil 2\log_2 n\rceil$ makes $t_n \le 1/n$ and yields the $O(\sqrt{(\ln n)/n})$ ideal upper bound $B_n^{\mathrm{id}}$ in Fig.~2(b). For the inverse-square spectrum $\lambda_j = c/j^2$ ($c = 6/\pi^2$), we have $J_n = \lfloor\sqrt{c(2n + 1)}\rfloor$ and $\eta_K = c\psi_1(K + 1) \sim c/K$ (where $\psi_1$ is the trigamma function), giving $q_n^{\mathrm{spec}}(\rho) \sim 2\sqrt{2c/n}$. Choosing $M(n) = \lceil n^{3/2}\rceil$ gives $t_n \sim c/\sqrt{n}$ and yields the $O(n^{-1/4})$ ideal upper bound in Fig.~2(b). These curves are analytical upper bounds rather than proven optimal infinite-rank convergence rates, and the discrete steps visible on the thermal curve arise solely from integer rounding in $J_n$ and $M(n)$.

\subsection{Second-order expansion and finite-rank refinement of Theorem~1}
\label{sec:S3.2}

Lemma~\ref{lem:S_gap_cont} bounds $\abs{\mathbb{E}[G_{R_W}(\tilde{f})] - G_\rho(\tilde{f})}$ by $\sqrt{2}$ times the root-mean-square Hilbert-Schmidt deviation of $\sqrt{R_W}$ from $\sqrt{\rho}$, which yields the first-order $O_\rho(n^{-1/2})$ branch plotted in Fig.~1(b). At fixed finite rank with exact mean, however, the root-mean-square posterior deviation around $\rho$ is bounded by $O_\rho(n^{-1/2})$ with zero mean ($\mathbb{E}[R_W] = \rho$), canceling the linear variation of $T \mapsto G_T(\tilde{f})$ around $\rho$ and leaving an $O_\rho(1/n)$ second-order response. To avoid differentiating a Lipschitz test function $\tilde{f}$ at possible cusps, we hold the vector $z$ fixed and differentiate the smooth complex Gaussian density in its covariance. The following lemma establishes a global quadratic remainder bound on the fixed support $\mathcal{H}_+ = \mathrm{supp}(\rho)$ ($\dim\mathcal{H}_+ = r \ge 2$), supplying the explicit $O_\rho(1/n)$ refinement plotted in Fig.~1(b) of the main text, the finite-rank upper bounds in Theorem~2 and Sec.~\ref{sec:S4}, and the finite-rank global stability bound in Sec.~\ref{sec:S6}.

\begin{lemma}[Second-order Taylor remainder for finite-rank GAP]
\label{lem:S_taylor}
Let $\rho$ be a density operator of finite rank $r \ge 2$ on $\mathcal{H}_+ = \mathrm{supp}(\rho)$, and let $\tilde{f}$ be any centered $1$-Lipschitz test ($\norm{\tilde{f}}_\infty \le 1/2$, $\mathrm{Lip}(\tilde{f}) \le 1$). Define $F(T) = G_T(\tilde{f})$ on the convex set of density operators $T$ supported on $\mathcal{H}_+$, set $\Delta = T - \rho$ (so $\Tr\Delta = 0$), and let $x \equiv \norm{\rho^{-1/2} \Delta \rho^{-1/2}}_2$ with inverses acting on $\mathcal{H}_+$. Then the Fr\'{e}chet derivative $DF_\rho$ exists on the space of traceless Hermitian operators on $\mathcal{H}_+$ and obeys
\begin{equation}
\label{eq:S_taylor_rem}
\abs{F(T) - F(\rho) - DF_\rho[\Delta]} \le 8 x^2
\end{equation}
globally for every density operator $T$ supported on $\mathcal{H}_+$, including singular $T$. The same bound holds with $x$ replaced by $\norm{\Delta}_2 / \lambda_{\min}^+$, where $\lambda_{\min}^+ = \min_{\lambda_i > 0} \lambda_i$.
\end{lemma}

\begin{proof}
Set $S_t = \rho + t\Delta$ for $t \in [0, 1]$ and $h(t) = F(S_t)$, noting that $\Tr S_t = 1$ for all $t$ since $\Tr\Delta = 0$. Assume first that $x \le 1/2$. Because $\norm{\rho^{-1/2}\Delta\rho^{-1/2}}_{\mathrm{op}} \le x \le 1/2$, we have $\frac{1}{2}\rho \preceq S_t \preceq \frac{3}{2}\rho$ on $[0, 1]$, so $S_t$ is uniformly strictly positive on $\mathcal{H}_+$. Express $h(t)$ as an integral over $z \in \mathbb{C}^r$ against the smooth Gaussian density
\begin{equation}
p_t(z) = \pi^{-r}(\det S_t)^{-1}\exp\bigl(-z^\dagger S_t^{-1} z\bigr).
\end{equation}
Set $L_t(z) = \partial_t \ln p_t(z)$ and $L_t'(z) = \partial_t^2 \ln p_t(z)$, so $\partial_t p_t = L_t p_t$ and
\begin{equation}
\partial_t^2 p_t(z) = \bigl[L_t(z)^2 + L_t'(z)\bigr]\,p_t(z).
\end{equation}
The matrix identities $\partial_t S_t^{-1} = -S_t^{-1}\Delta S_t^{-1}$ and $\partial_t \ln\det S_t = \Tr(S_t^{-1}\Delta)$ yield
\begin{align}
L_t(z) &= z^\dagger S_t^{-1} \Delta S_t^{-1} z - \Tr(S_t^{-1}\Delta), \nonumber \\
L_t'(z) &= \Tr\bigl[(S_t^{-1}\Delta)^2\bigr] - 2 z^\dagger S_t^{-1}\Delta S_t^{-1}\Delta S_t^{-1} z.
\end{align}
On $t \in [0, 1]$, the magnitudes of the first two $t$-derivatives of $B_{\tilde{f}}(z) p_t(z)$ are uniformly bounded by $C(1 + \norm{z}^6){\rm exp}(-c\norm{z}^2)$ for finite positive constants $C, c$ depending on $(\rho, \Delta)$, justifying differentiating twice under the integral sign at fixed $z$ without differentiating $\tilde{f}$.

Substitute $g = S_t^{-1/2} z \sim \mathcal{CN}(0, I_r)$ and define the whitened perturbation $\tilde{\Delta} = S_t^{-1/2}\Delta S_t^{-1/2}$ together with $q = \norm{z}^2 = g^\dagger S_t g$, which obeys $\mathbb{E}[q] = \Tr S_t = 1$. Then $L = g^\dagger \tilde{\Delta} g - \Tr\tilde{\Delta}$ and $L' = \Tr(\tilde{\Delta}^2) - 2 g^\dagger \tilde{\Delta}^2 g$. In an eigenbasis of $\tilde{\Delta}$ with real eigenvalues $\chi_i$, the variables $Y_i = \abs{g_i}^2 \overset{\mathrm{iid}}{\sim} \mathrm{Exp}(1)$ satisfy $\mathbb{E}[Y_i^k] = k!$ for $k = 1, 2, 3$, giving $\mathbb{E}[(Y_i - 1)^2] = 1$ and $\mathbb{E}[Y_i(Y_i - 1)^2] = 3$. Expanding
\begin{equation}
q = \sum_i (S_t)_{ii} Y_i + \sum_{i \neq j}(S_t)_{ij} g_i^* g_j,
\end{equation}
phase averaging removes all off-diagonal entries of $S_t$ and yields
\begin{align}
\mathbb{E}[Y_i L^2] &= \sum_{k \neq i} \chi_k^2\,\mathbb{E}[Y_i]\mathbb{E}\bigl[(Y_k - 1)^2\bigr] + \chi_i^2\,\mathbb{E}\bigl[Y_i(Y_i - 1)^2\bigr] = \Tr(\tilde{\Delta}^2) + 2 \chi_i^2, \\
\mathbb{E}\bigl[Y_i g^\dagger \tilde{\Delta}^2 g\bigr] &= \sum_{k \neq i} \chi_k^2\,\mathbb{E}[Y_i]\mathbb{E}[Y_k] + \chi_i^2\,\mathbb{E}[Y_i^2] = \Tr(\tilde{\Delta}^2) + \chi_i^2.
\end{align}
Summing against $(S_t)_{ii}$ and using $\sum_i (S_t)_{ii} = \Tr S_t = 1$ with $0 \preceq S_t \preceq I_r$ gives
\begin{align}
\mathbb{E}[q L^2] &= \Tr(\tilde{\Delta}^2) + 2\Tr(S_t \tilde{\Delta}^2) \le 3\norm{\tilde{\Delta}}_2^2, \\
\mathbb{E}\bigl[q\abs{L'}\bigr] &\le \Tr(\tilde{\Delta}^2)\mathbb{E}[q] + 2\mathbb{E}\bigl[q g^\dagger \tilde{\Delta}^2 g\bigr] = 3\Tr(\tilde{\Delta}^2) + 2\Tr(S_t \tilde{\Delta}^2) \le 5\norm{\tilde{\Delta}}_2^2.
\end{align}
Because $S_t \succeq \frac{1}{2}\rho$ implies $\norm{S_t^{-1/2}\rho^{1/2}}_{\mathrm{op}}^2 = \norm{\rho^{1/2}S_t^{-1}\rho^{1/2}}_{\mathrm{op}} \le 2$, submultiplicativity gives
\begin{equation}
\norm{\tilde{\Delta}}_2 = \norm{(S_t^{-1/2}\rho^{1/2})(\rho^{-1/2}\Delta\rho^{-1/2})(\rho^{1/2}S_t^{-1/2})}_2 \le 2x.
\end{equation}
Using $\abs{B_{\tilde{f}}(z)} \le \frac{1}{2}q$, we obtain
\begin{equation}
\label{eq:S_hdd}
\abs{h''(t)} \le \frac{1}{2}\mathbb{E}\bigl[q(L^2 + \abs{L'})\bigr] \le 4\norm{\tilde{\Delta}}_2^2 \le 16 x^2.
\end{equation}
Integrating Taylor's remainder kernel gives $\abs{h(1) - h(0) - h'(0)} = \abs{\int_0^1 (1 - t)h''(t)\,\dd t} \le 8 x^2$.

At $t = 0$, the linear functional $DF_\rho[\Delta] \equiv h'(0) = \mathbb{E}[B_{\tilde{f}}(Z_\rho) L_0(Z_\rho)]$ acts on all traceless Hermitian operators $\Delta$ on $\mathcal{H}_+$ and obeys
\begin{equation}
\abs{DF_\rho[\Delta]} \le \frac{1}{2}\sqrt{\mathbb{E}[q]\,\mathbb{E}[q L_0^2]} \le \frac{\sqrt{3}}{2}\norm{\rho^{-1/2}\Delta\rho^{-1/2}}_2 = \frac{\sqrt{3}}{2}x \le x.
\end{equation}
On the open ball $\norm{\Delta}_2 < \lambda_{\min}^+ / 2$, every $\rho + \Delta \succeq \frac{1}{2}\rho \succ 0$ is a valid density operator with $x \le \norm{\Delta}_2/\lambda_{\min}^+ < 1/2$, so the uniform quadratic remainder
\begin{equation}
\abs{F(\rho + \Delta) - F(\rho) - DF_\rho[\Delta]} \le \frac{8\norm{\Delta}_2^2}{(\lambda_{\min}^+)^2} = o(\norm{\Delta}_2)
\end{equation}
confirms that $DF_\rho$ is the Fr\'{e}chet derivative of $F$ at $\rho$. Whenever $x > 1/2$ (including singular $T$ on the boundary of the density operators on $\mathcal{H}_+$), the bound $\abs{F(T) - F(\rho)} \le 1$ gives
\begin{equation}
\abs{F(T) - F(\rho) - DF_\rho[\Delta]} \le 1 + x < 4x^2 + 2x^2 < 8x^2,
\end{equation}
proving Eq.~\eqref{eq:S_taylor_rem} globally. Because $\norm{\rho^{-1/2}\Delta\rho^{-1/2}}_2 \le \norm{\Delta}_2/\lambda_{\min}^+$, the same bound holds with $x = \norm{\Delta}_2/\lambda_{\min}^+$.
\end{proof}

\begin{proposition}[Finite-rank second-order local stability bound]
\label{prop:S_local_finrank}
In Theorem~1 of the main text, if $\rho$ has fixed finite rank $r \ge 2$ and $\nu_n$ ($n \ge 2$) has exact joint mean $\rho^{\otimes n}$ ($\gamma_n = t_n = 0$), then
\begin{equation}
\label{eq:S_local_finrank}
d_{\mathrm{BL}}(\mu, G_\rho) \le \min\left\{1,\; \varepsilon_n + \sqrt{2}\,\kappa_n + B_n^{\mathrm{fin}}\right\}, \qquad B_n^{\mathrm{fin}} \equiv \sqrt{2 b_n} + \min\!\left(\sqrt{2 q_n^{\mathrm{spec}}(\rho)},\; \frac{8}{n}\sum_\alpha \frac{1 - p_\alpha}{\alpha}\right).
\end{equation}
In particular, $B_n \le B_n^{\mathrm{fin}} = O_\rho(1/n)$.
\end{proposition}

\begin{proof}
Under $\gamma_n = t_n = 0$, Eq.~\eqref{eq:S_step5} gives $R_W^{(M)} = R_W = \sum_a W_a \tau_a$ with $\mathbb{E}[R_W] = \rho$. Applying Lemma~\ref{lem:S_taylor} to $T = R_W$ and taking expectations cancels the linear variation because $\mathbb{E}[DF_\rho[R_W - \rho]] = DF_\rho[\mathbb{E}(R_W - \rho)] = 0$, leaving
\begin{equation}
\abs{\mathbb{E}[G_{R_W}(\tilde{f})] - G_\rho(\tilde{f})} \le 8\,\mathbb{E}\!\left[\norm{\rho^{-1/2}(R_W - \rho)\rho^{-1/2}}_2^2\right].
\end{equation}
By convexity over $W$, $\mathbb{E}[W_a] = d_a a$, Eq.~\eqref{eq:S_tau_a}, and conditional Jensen's inequality,
\begin{equation}
\label{eq:S_whitened_var}
\mathbb{E}\!\left[\norm{\rho^{-1/2}(R_W - \rho)\rho^{-1/2}}_2^2\right] \le \sum_\alpha m_\alpha\,\mathbb{E}\!\left[\left(\frac{\hat{p}_{n,\alpha}/m_\alpha - p_\alpha/m_\alpha}{p_\alpha/m_\alpha}\right)^2\right] = \sum_\alpha \frac{m_\alpha\,\mathrm{Var}(\hat{p}_{n,\alpha})}{p_\alpha^2} = \frac{1}{n}\sum_\alpha \frac{1 - p_\alpha}{\alpha},
\end{equation}
using $\mathrm{Var}(\hat{p}_{n,\alpha}) = p_\alpha(1 - p_\alpha)/n$ and $p_\alpha = m_\alpha \alpha$. Combining Eqs.~\eqref{eq:S_whitened_var} and \eqref{eq:S_step7} with Eqs.~\eqref{eq:S_step1}, \eqref{eq:S_step4}, and \eqref{eq:S_step5} yields Eq.~\eqref{eq:S_local_finrank}.
\end{proof}

\subsection{Mean-weight repair, extensions, and refined infinite-rank cutoff}
\label{sec:S3.3}

In Theorem~\ref{thm:S_local_full}, the joint mean error $\gamma_n$ enters two separate bounds conservatively, producing the asymptotic plateau $(2 + \sqrt{2})\sqrt{\gamma} \approx 0.341$ at $\gamma = 0.01$. We now prove a cleaner mean-weight repair inequality that transfers any uniform exact-mean bound to imperfect preparations at cost $2\sqrt{\delta_n} \le 2\sqrt{\gamma_n}$, proving Eq.~(3) of the main text and tightening the $\gamma = 0.01$ plateau in Fig.~2(b) to $0.200$.

\begin{proposition}[Mean-weight repair transfer and proof of Theorem~1 of the main text]
\label{prop:S_weight_repair}
Suppose a predetermined bath basis $\mathcal{B}$ satisfies the uniform exact-mean, block-invariant bound $d_{\mathrm{BL}}(\mathcal{T}_{\mathcal{B}}\tilde{\nu}_n, L_n) \le \tilde{B}_n$ against a reference law $L_n$. Then for any candidate law $\mu$ and any joint law $\nu_n$ on $\mathcal{H}^{\otimes n}$ with defects $\gamma_n$, $\kappa_n$, and $\varepsilon_n = d_{\mathrm{BL}}(\mu, \mathcal{T}_{\mathcal{B}}\nu_n)$,
\begin{equation}
\label{eq:S_weight_repair}
d_{\mathrm{BL}}(\mu, L_n) \le \min\bigl\{1,\; \varepsilon_n + \sqrt{2}\,\kappa_n + 2\sqrt{\delta_n} + \tilde{B}_n\bigr\} \le \min\bigl\{1,\; \varepsilon_n + \sqrt{2}\,\kappa_n + 2\sqrt{\gamma_n} + \tilde{B}_n\bigr\},
\end{equation}
where $\delta_n \le \gamma_n$ is the block-weight total variation distance in Eq.~\eqref{eq:S_block_tv}. Setting $\mathcal{B} = \mathcal{F}_n$, $L_n = G_\rho$, and $\tilde{B}_n = B_n$ (bounded by Eq.~\eqref{eq:S_Bn_ideal} in general and Proposition~\ref{prop:S_local_finrank} at fixed finite rank) proves Eq.~(3) and Theorem~1 of the main text.
\end{proposition}

\begin{proof}
By the triangle inequality and Lemma~\ref{lem:S_cond_lip}, replacing $\mu$ by $\mathcal{T}_{\mathcal{B}}\bar{\nu}_n$ incurs error at most $\varepsilon_n + \sqrt{2}\,\kappa_n$. Represent a draw $\ket{\Psi_n}$ from $\bar{\nu}_n$ by Eq.~\eqref{eq:S_block_rep} with mean block weights $\bar{w}_a = \mathbb{E}[W_a]$ (including $\bar{w}_0 = \mathbb{E}[W_0]$) and ideal weights $p_a^* = d_a a$ ($p_0^* = 0$). If $\delta_n = 0$, then $\bar{\nu}_n$ already has exact mean $\rho^{\otimes n}$ and Eq.~\eqref{eq:S_weight_repair} holds directly. Whenever $\delta_n > 0$, define a row-stochastic transition matrix $K$ as follows. For every row with $\bar{w}_a = 0$, set $K_{a \to a} = 1$ and set the excess fraction $e_a = 0$. For every row with $\bar{w}_a > 0$, retain diagonal fraction
\begin{equation}
K_{a \to a} = \min\!\left(1,\, \frac{p_a^*}{\bar{w}_a}\right), \qquad e_a = 1 - K_{a \to a} = \max\!\left(0,\, 1 - \frac{p_a^*}{\bar{w}_a}\right),
\end{equation}
and redistribute $e_a$ to deficit labels $b$ ($p_b^* > \bar{w}_b$) in proportion to $(p_b^* - \bar{w}_b)/\delta_n$, setting $K_{a \to b} = e_a(p_b^* - \bar{w}_b)/\delta_n$. Direct summation verifies $\bar{w} K = p^*$. Setting $W' = W K$ gives $\mathbb{E}[W'_a] = p_a^*$ (hence $W'_0 = 0$) and
\begin{equation}
\mathbb{E}\norm{W - W'}_1 = \mathbb{E}\!\left[\sum_a \abs{W_a(1 - K_{a\to a}) - \sum_{c \neq a} W_c K_{c\to a}}\right] \le 2\sum_a \bar{w}_a(1 - K_{a\to a}) = 2\delta_n.
\end{equation}
Preserving all Haar directions $\ket{u_a}$ (and drawing independent auxiliary Haar unit vectors on previously empty blocks) defines the repaired unit state
\begin{equation}
\ket{\Psi'_n} = \sum_{a > 0} \sqrt{W'_a}\ket{u_a},
\end{equation}
whose law $\tilde{\nu}_n$ is block invariant with exact mean $\rho^{\otimes n}$. By orthogonality across blocks and $(\sqrt{s} - \sqrt{t})^2 \le \abs{s - t}$, we have $\mathbb{E}[\norm{\Psi_n - \Psi'_n}^2] \le \mathbb{E}\norm{W - W'}_1 \le 2\delta_n$. Propagating this coupling through $\mathcal{B}$ via Eq.~\eqref{eq:S_vec_Bf}, Parseval's identity, and Cauchy-Schwarz costs at most $\sqrt{2 \cdot 2\delta_n} = 2\sqrt{\delta_n} \le 2\sqrt{\gamma_n}$, proving Eq.~\eqref{eq:S_weight_repair}.
\end{proof}

\begin{corollary}[State-independent reference basis, imperfect bath settings, and pure targets]
\label{cor:S_local_ext}
\begin{enumerate}
\item Suppose Axioms A1 and A2 hold across all density operators on $\mathcal{H}$ and $\mathcal{H}^{\otimes n}$, and on every identical power $\rho^{\otimes n}$ heredity holds in one common state-independent local product basis $\mathcal{B}_{\mathrm{ref}}^{\otimes(n-1)}$. Then $\mu_\rho = G_\rho$ for every $\rho$.
\item Suppose the implemented bath basis $\mathcal{F}_n^{\mathrm{act}}$ preserves the retained subspace (forming a union of orthonormal bases on $\mathrm{Ran}(P_E^{(M)})$ and $\mathrm{Ran}(I_E - P_E^{(M)})$), and its full retained product-outcome distribution $q_{\mathbf{y}}(\mathbf{j}) = \abs{\braket{e_{\mathbf{y}}}{\mathbf{j}}}^2$ on every retained eigenstring $\mathbf{j} \in \mathcal{Y}_M$ deviates from uniform $u_N(\mathbf{y}) = 1/N$ on $\mathcal{Y}_M$ by at most $\zeta$ in total variation,
\begin{equation}
\mathrm{TV}\bigl(q(\cdot \mid \mathbf{j}), u_N\bigr) = \frac{1}{2}\sum_{\mathbf{y}\in\mathcal{Y}_M} \abs{q_{\mathbf{y}}(\mathbf{j}) - \frac{1}{N}} \le \zeta.
\end{equation}
Setting $\varepsilon_n^{\mathrm{act}} = d_{\mathrm{BL}}(\mu, \mathcal{T}_{\mathcal{F}_n^{\mathrm{act}}}\nu_n)$, both the explicit stability estimate in Eq.~\eqref{eq:S_local_full} and the mean-repaired bounds of Proposition~\ref{prop:S_weight_repair} using $\tilde{B}_n = B_n^{\mathrm{id}}$ (or $\tilde{B}_n = B_n^{\mathrm{fin}}$ at fixed finite rank) hold with $\varepsilon_n$ replaced by $\varepsilon_n^{\mathrm{act}}$ and an additive term $2\sqrt{\zeta}$ inside the cap at $1$.
\item For a pure target $\rho = P_\phi$, any complete bath basis $\mathcal{B}$, and $\varepsilon_n = d_{\mathrm{BL}}(\mu, \mathcal{T}_{\mathcal{B}}\nu_n)$, we have $d_{\mathrm{BL}}(\mu, G_{P_\phi}) \le \varepsilon_n + \sqrt{\gamma_n}$, requiring neither block symmetry nor mutual unbiasedness.
\end{enumerate}
\end{corollary}

\begin{proof}
For part 1, fix a mixed $\rho$ and at each $n$ choose a one-site unitary $V_n$ mapping $\mathcal{B}_{\mathrm{ref}}$ onto the completed one-site Fourier basis at cutoff $M(n)$. Set $\rho'_n = V_n^\dagger \rho V_n$. By A2, $\ket{\Psi_n} = V_n^{\otimes n}\ket{\Psi'_n}$ follows $\mu_{\rho^{\otimes n}}$ when $\ket{\Psi'_n} \sim \mu_{(\rho'_n)^{\otimes n}}$, and measuring $\ket{\Psi_n}$ in $(V_n\mathcal{B}_{\mathrm{ref}})^{\otimes(n-1)}$ yields system branches $V_n[(I_S \otimes \bra{e_{\mathbf{y}}})\ket{\Psi'_n}]$. Applying reference-basis heredity at $(\rho'_n)^{\otimes n}$ and A2 gives $\mathcal{T}_{(V_n\mathcal{B}_{\mathrm{ref}})^{\otimes(n-1)}}\mu_{\rho^{\otimes n}} = (V_n)_*\mu_{\rho'_n} = \mu_\rho$, so Theorem~\ref{thm:S_local_full} forces $\mu_\rho = G_\rho$. This argument uses simultaneous rotations $V_n^{\otimes n}$ and heredity at the rotated targets $\rho'_n$, so it does not conflict with nonuniversality of a fixed detector at one fixed target in Theorem~2.

For part 2, modify Eq.~\eqref{eq:S_step5} for any block-invariant preparation with realized weights $w$ (either $\bar{\nu}_n$ directly in Eq.~\eqref{eq:S_local_full}, or the mean-repaired law $\tilde{\nu}_n$ with repaired weights $w'$ inside Proposition~\ref{prop:S_weight_repair}). Decompose the retained diagonal covariance in the retained bath eigenbasis as
\begin{equation}
(I_S \otimes P_E^{(M)})C_w(I_S \otimes P_E^{(M)}) = \sum_{\mathbf{j}\in\mathcal{Y}_M} C_{\mathbf{j}} \otimes \ketbra{\mathbf{j}}{\mathbf{j}}, \qquad \sum_{\mathbf{j}\in\mathcal{Y}_M} C_{\mathbf{j}} = R_w^{(M)}.
\end{equation}
Under $\mathcal{F}_n^{\mathrm{act}}$, each retained outcome $\mathbf{y} \in \mathcal{Y}_M$ has system Gaussian covariance $D_{\mathbf{y}} = \sum_{\mathbf{j}\in\mathcal{Y}_M} q_{\mathbf{y}}(\mathbf{j}) C_{\mathbf{j}}$, obeying
\begin{equation}
\label{eq:S_imperfect_tv}
\sum_{\mathbf{y}\in\mathcal{Y}_M} \norm{D_{\mathbf{y}} - \frac{R_w^{(M)}}{N}}_1 \le 2\zeta_w, \qquad \zeta_w \equiv \sum_{\mathbf{j}\in\mathcal{Y}_M} \Tr(C_{\mathbf{j}})\,\mathrm{TV}\bigl(q(\cdot \mid \mathbf{j}), u_N\bigr) \le \zeta\,\Tr\bigl(R_w^{(M)}\bigr).
\end{equation}
Coupling $Z_{D_{\mathbf{y}}}$ and $Z_{R_w^{(M)}/N}$ for each $\mathbf{y} \in \mathcal{Y}_M$ via Eqs.~\eqref{eq:S_vec_Bf} and \eqref{eq:S_powers_stormer} gives
\begin{align}
\abs{\sum_{\mathbf{y}\in\mathcal{Y}_M} \mathcal{G}_{D_{\mathbf{y}}}(\tilde{f}) - \mathcal{G}_{R_w^{(M)}}(\tilde{f})}
&\le \frac{1}{\sqrt{2}}\sum_{\mathbf{y}\in\mathcal{Y}_M} \Bigl(\sqrt{\Tr D_{\mathbf{y}}} + \sqrt{\Tr(R_w^{(M)}/N)}\Bigr)\sqrt{\norm{D_{\mathbf{y}} - R_w^{(M)}/N}_1} \nonumber \\
&\le \sqrt{\sum_{\mathbf{y}\in\mathcal{Y}_M} \Bigl(\Tr D_{\mathbf{y}} + \Tr(R_w^{(M)}/N)\Bigr)}\sqrt{\sum_{\mathbf{y}\in\mathcal{Y}_M} \norm{D_{\mathbf{y}} - R_w^{(M)}/N}_1} \le 2\sqrt{\Tr\bigl(R_w^{(M)}\bigr)\,\zeta_w} \le 2\sqrt{\zeta_w}.
\end{align}
Using $\zeta_w \le \zeta$ yields the additive term $2\sqrt{\zeta}$. Note that $\zeta$ controls the full retained product-outcome distribution; for a product of single-site bases with individual total-variation errors $\zeta_i$ ($i = 2, \dots, n$), subadditivity gives $\zeta \le \min\{1, \sum_{i=2}^n \zeta_i\}$, so fixed single-site errors can accumulate with $n$. Keeping $\zeta_w$ before taking expectation replaces $2\sqrt{\zeta}$ by $2\sqrt{\bar{\zeta}}$, where
\begin{equation}
\label{eq:S_zeta_bar}
\bar{\zeta} = \mathbb{E}[\zeta_W] = \sum_{\mathbf{j}\in\mathcal{Y}_M} \mathbb{E}\bigl[\Tr(C_{\mathbf{j}})\bigr]\,\mathrm{TV}\bigl(q(\cdot \mid \mathbf{j}), u_N\bigr),
\end{equation}
evaluated under the repaired weights $W'$ when applied after mean-weight repair. In Fig.~2(b) of the main text, $\zeta = 2.5 \times 10^{-3}$ gives the analytical readout-budget plateau $2\sqrt{\zeta} = 0.100$, cleanly separated from the mean-repair plateau $2\sqrt{\gamma} = 0.200$ at $\gamma = 0.01$.

For part 3, let $\tilde{\rho}_n = \mathbb{E}_{\nu_n}[P_\Psi]$ and $\tilde{\rho}_S = \Tr_E(\tilde{\rho}_n)$ be the mean state of $\nu_S = \mathcal{T}_{\mathcal{B}}\nu_n$. Partial-trace contractivity gives $\frac{1}{2}\norm{\tilde{\rho}_S - P_\phi}_1 \le \gamma_n$, hence $1 - \Tr(P_\phi \tilde{\rho}_S) \le \gamma_n$. By Jensen's inequality on $d_{\mathrm{ray}}(P_\psi, P_\phi) = \sqrt{1 - \abs{\braket{\phi}{\psi}}^2}$,
\begin{equation}
d_{\mathrm{BL}}(\nu_S, \delta_{P_\phi}) \le \mathbb{E}_{\psi\sim\nu_S}\bigl[d_{\mathrm{ray}}(P_\psi, P_\phi)\bigr] \le \sqrt{1 - \Tr(P_\phi \tilde{\rho}_S)} \le \sqrt{\gamma_n},
\end{equation}
yielding $d_{\mathrm{BL}}(\mu, G_{P_\phi}) \le \varepsilon_n + \sqrt{\gamma_n}$.
\end{proof}

\textit{Refined infinite-rank cutoff without discarding tail records.} Theorem~\ref{thm:S_local_full} discards an entire bath record whenever any bath site falls outside $\mathrm{Ran}(P_{\le M})$, requiring $n\eta_M \to 0$. Retaining those tail outcomes replaces $n\eta_M \to 0$ by the much weaker requirement $\eta_M \to 0$.

\begin{proposition}[Infinite-rank bound under vanishing single-site tail mass]
\label{prop:S_refined_cutoff}
Fix a mixed density operator $\rho = \sum_\alpha \alpha P_\alpha$ on a separable complex Hilbert space and a finite collection $F$ of complete positive spectral sectors with total mass $s = \sum_{\alpha \in F} p_\alpha = 1 - \eta$ ($\eta \in (0, 1)$). Let $\mathcal{B}_F$ be a one-site orthonormal basis that is mutually unbiased to an eigenbasis on $\mathrm{Ran}(\sum_{\alpha \in F} P_\alpha)$ and coincides with an eigenbasis on its orthogonal complement. Then for every exact-mean, block-invariant joint law $\nu_n$ ($n \ge 2$) on $\rho^{\otimes n}$,
\begin{equation}
\label{eq:S_refined_cutoff}
d_{\mathrm{BL}}\!\left(\mathcal{T}_{\mathcal{B}_F^{\otimes(n-1)}}\nu_n, G_\rho\right) \le \sqrt{2 b_n} + \sqrt{2\bigl[q_n^{\mathrm{spec}}(\rho) + 3\eta\bigr]}.
\end{equation}
\end{proposition}

\begin{proof}
Applying direction-preserving Gaussian coupling without truncating the state ($t_n = \gamma_n = 0$ in Eqs.~\eqref{eq:S_L2_gauss} and \eqref{eq:S_step4}) costs at most $\sqrt{2 b_n}$. In the classical reference model of Sec.~\ref{sec:S4.1}, draw independent sector labels $(K_1, \dots, K_n)$ with $\Pr(K_r = \alpha) = p_\alpha$, set $A_n = \prod_{r=1}^n K_r$, and draw bath outcomes $\mathbf{Y} = (Y_2, \dots, Y_n)$ independently from $\bar{q}(y \mid \alpha) = \norm{P_\alpha e_y}^2/m_\alpha$. By Eqs.~\eqref{eq:S_sigma_wy} and \eqref{eq:S_Hn_def} (taking the single full-spectrum average without coset splitting), the squared Hilbert-Schmidt root error of the Gaussianized conditioned covariance around $\rho$ is bounded by
\begin{equation}
\mathbb{E}_{W,\mathbf{Y}}\!\left[\norm{\sqrt{\sigma_{W,\mathbf{Y}}} - \sqrt{\rho}}_2^2\right] \le \mathsf{H}_{\mathrm{tot}}^2 \equiv \sum_\alpha p_\alpha\,\mathsf{H}^2(Q_\alpha, Q),
\end{equation}
where $Q_\alpha = \mathcal{L}(A_n, \mathbf{Y} \mid K_1 = \alpha)$ and $Q = \mathcal{L}(A_n, \mathbf{Y})$. Let $Q_F = \mathcal{L}(A_n, \mathbf{Y} \mid K_1 \in F) = s^{-1}\sum_{\alpha \in F} p_\alpha Q_\alpha$ and $p_\alpha^F = p_\alpha/s$ ($\alpha \in F$). By Bayes's theorem, the within-$F$ Hellinger error satisfies
\begin{equation}
\mathsf{H}_F^2 \equiv \sum_{\alpha \in F} p_\alpha^F\,\mathsf{H}^2(Q_\alpha, Q_F) = \sum_{\alpha \in F} \mathbb{E}_{Q_F}\!\left[\left(\sqrt{\Pr(K_1 = \alpha \mid A_n, \mathbf{Y}, K_1 \in F)} - \sqrt{p_\alpha^F}\right)^2\right].
\end{equation}
On the event $\{K_1 \in F\}$, reveal the bath index set $I_F$ of cardinality $M_F \sim \mathrm{Binomial}(n - 1, s)$ together with all exact bath labels outside $F$, forming an enlarged $\sigma$-algebra $\mathscr{G}_F \supseteq \sigma(A_n, \mathbf{Y})$,
\begin{equation}
I_F = \{r \in \{2, \dots, n\} : K_r \in F\}, \qquad \mathscr{G}_F = \sigma\bigl(A_n, \mathbf{Y}, I_F, (K_r)_{r \in \{2, \dots, n\} \setminus I_F}\bigr).
\end{equation}
Under $\mathcal{B}_F$, outcomes on $I_F$ are uniform and carry no information about which $\alpha \in F$ occurred, while outcomes outside $F$ depend only on the already revealed bath labels $(K_r)_{r \in \{2, \dots, n\} \setminus I_F}$. Conditional on $\{K_1 \in F\}$ and $\mathscr{G}_F$, the $M_F + 1$ labels $\{K_1\} \cup \{K_r : r \in I_F\}$ follow the conditional law obtained from independent $p^F$-distributed draws by fixing their product, which is exchangeable. Two applications of conditional Jensen's inequality together with $\mathbb{E}[(M_F + 1)^{-1}] = [1 - (1 - s)^n]/(ns) \le 1/(ns)$ yield
\begin{equation}
\mathsf{H}_F^2 \le \sum_{\alpha \in F} \mathbb{E}_{M_F}\!\left[\min\!\left\{\frac{1 - p_\alpha^F}{M_F + 1},\; 2 p_\alpha^F\right\}\right] \le \sum_{\alpha \in F} \min\!\left\{\frac{1 - p_\alpha/s}{n s},\; \frac{2 p_\alpha}{s}\right\}.
\end{equation}
Because $Q \ge s Q_F$, the Hellinger affinity satisfies
\begin{equation}
\sum_\alpha p_\alpha \sum_z \sqrt{Q_\alpha(z) Q(z)} \ge s^{3/2}\sum_{\alpha \in F} p_\alpha^F \sum_z \sqrt{Q_\alpha(z) Q_F(z)} = s^{3/2}\!\left(1 - \frac{\mathsf{H}_F^2}{2}\right),
\end{equation}
which gives $\mathsf{H}_{\mathrm{tot}}^2 \le 2(1 - s^{3/2}) + s^{3/2}\mathsf{H}_F^2$. By convexity of $s \mapsto s^{3/2}$ on $[0, 1]$, we have $1 - s^{3/2} \le \frac{3}{2}(1 - s) = \frac{3}{2}\eta$. Moreover, since $s \in (0, 1]$ implies $1 - p_\alpha/s \le 1 - p_\alpha$ and $s^{1/2} \le 1$, we obtain
\begin{equation}
s^{3/2} \mathsf{H}_F^2 \le \sum_{\alpha \in F} \min\!\left\{s^{1/2}\frac{1 - p_\alpha/s}{n},\; 2 s^{1/2} p_\alpha\right\} \le \sum_{\alpha \in F} \min\!\left\{\frac{1 - p_\alpha}{n},\; 2 p_\alpha\right\} \le q_n^{\mathrm{spec}}(\rho).
\end{equation}
Thus $\mathsf{H}_{\mathrm{tot}}^2 \le 3\eta + q_n^{\mathrm{spec}}(\rho)$. Applying Lemma~\ref{lem:S_gap_cont} and Jensen's inequality proves Eq.~\eqref{eq:S_refined_cutoff}. In particular, the same $O(\sqrt{(\ln n)/n})$ and $O(n^{-1/4})$ upper-bound orders for $\lambda_j = 2^{-j}$ and $\lambda_j = 6/(\pi^2 j^2)$ can be achieved using smaller retained dimensions $\lceil\log_2 n\rceil$ and $\lceil\sqrt{n}\rceil$, respectively.
\end{proof}

\subsection{Short cutoff-free uniqueness proof using a single shared outcome}
\label{sec:S3.4}

If only qualitative continuity-free uniqueness is sought on an arbitrary separable Hilbert space, one can avoid bath truncation, quantitative perturbation theory, and spectral-class decomposition altogether. This direct construction is especially natural at infinite rank, where no orthonormal basis can have equal nonzero overlaps with every eigenvector of $\rho$.

\textit{One shared outcome.} For any mixed density operator $\rho = \sum_j \lambda_j \ketbra{j}{j}$ on $\mathrm{supp}(\rho)$, define the unit vector
\begin{equation}
\label{eq:S_estar_def}
\ket{e_*} = \sum_j \sqrt{\lambda_j}\ket{j},
\end{equation}
normalized because $\sum_j \lambda_j = \Tr\rho = 1$, and complete $\ket{e_*}$ arbitrarily to an orthonormal basis $\mathcal{B} = \{\ket{e_y}\}$ of $\mathcal{H}$. On the maximally mixed state of every positive spectral sector $\alpha$, the single outcome $*$ occurs with strictly positive probability
\begin{equation}
\bar{q}(* \mid \alpha) = \frac{\norm{P_\alpha e_*}^2}{m_\alpha} = \frac{m_\alpha \alpha}{m_\alpha} = \alpha > 0.
\end{equation}
In the classical model, draw $n$ independent sector labels $K_1, \dots, K_n$ from $p_\alpha$, set $A_n = \prod_{s=1}^n K_s$, and draw independent outcomes $Y_1, \dots, Y_n$ conditional on the labels via $\bar{q}(y \mid \alpha) = \norm{P_\alpha e_y}^2 / m_\alpha$. Here $Y_1$ is purely an auxiliary variable on site $1$ that never corresponds to a physical system measurement. Write $z = (A_n, Y_2, \dots, Y_n)$ and $Q_\alpha = \mathcal{L}(z \mid K_1 = \alpha)$. Because $Y_1$ is conditionally independent of $z$ given $K_1 = \alpha$, imposing the auxiliary event $Y_1 = *$ leaves $Q_\alpha$ completely unchanged,
\begin{equation}
Q_\alpha = \mathcal{L}(z \mid K_1 = \alpha, Y_1 = *).
\end{equation}

\textit{Exchangeable count contraction.} Let $N$ be the empirical histogram counting how many times each pair $(\alpha', y')$ appears among the $n$ independent pairs $(K_1, Y_1), \dots, (K_n, Y_n)$, and let $N_{(\alpha,*)}$ count the occurrences of $(\alpha, *)$. Given $N$, site $1$ is uniformly distributed among the $n$ sites by exchangeability, so $\Pr((K_1, Y_1) = (\alpha, *) \mid N) = N_{(\alpha,*)}/n$. By Bayes's rule, conditioning the first pair to be $(\alpha, *)$ multiplies the unconditional histogram law $P_{\mathrm{hist}}$ by the likelihood ratio
\begin{equation}
D_\alpha(N) = \frac{N_{(\alpha,*)}}{n p_\alpha \alpha},
\end{equation}
which has mean $1$ and variance $(1 - p_\alpha \alpha)/(n p_\alpha \alpha)$ because $N_{(\alpha,*)} \sim \mathrm{Binomial}(n, p_\alpha \alpha)$. Now apply one common stochastic map to any histogram $N$. Compute the product $A_n$ of all $n$ eigenvalue entries, delete one occurrence of $*$ from the outcome multiset, and place the remaining $n - 1$ outcomes in a uniformly random order (assigning an arbitrary fixed output if $N$ contains no $*$, an event of probability zero under the conditioned law). Because the $n - 1$ bath pairs are independent and identically distributed, this map pushes the conditioned histogram law $D_\alpha P_{\mathrm{hist}}$ forward to $Q_\alpha$, while pushing the unconditional law $P_{\mathrm{hist}}$ forward to a common reference law $Q_*$ independent of $\alpha$. Total variation contraction under stochastic maps and Cauchy-Schwarz therefore give
\begin{equation}
2\,\mathrm{TV}(Q_\alpha, Q_*) \le \mathbb{E}_{P_{\mathrm{hist}}}\bigl[\abs{D_\alpha - 1}\bigr] \le \sqrt{\mathrm{Var}(D_\alpha)} = \sqrt{\frac{1 - p_\alpha \alpha}{n p_\alpha \alpha}} \longrightarrow 0 \qquad (n \to \infty).
\end{equation}
No uniform lower bound on $p_\alpha \alpha$ across rare sectors is needed. Writing $Q = \sum_\alpha p_\alpha Q_\alpha$ and $\pi_\alpha(z) = \Pr(K_1 = \alpha \mid z) = p_\alpha Q_\alpha(z)/Q(z)$, Bayes's formula, the triangle inequality $\mathrm{TV}(Q_\alpha, Q) \le \mathrm{TV}(Q_\alpha, Q_*) + \mathrm{TV}(Q_*, Q)$, and convexity of $\mathrm{TV}(Q_*, \cdot)$ yield
\begin{equation}
\label{eq:S_short_post_L1}
\mathbb{E}_Q\bigl[\norm{\pi(z) - p}_1\bigr] = 2\sum_\alpha p_\alpha\,\mathrm{TV}(Q_\alpha, Q) \le 4\sum_\alpha p_\alpha\,\mathrm{TV}(Q_\alpha, Q_*) \longrightarrow 0
\end{equation}
as $n \to \infty$ by dominated convergence, since every term satisfies $\mathrm{TV}(Q_\alpha, Q_*) \le 1$ and $\sum_\alpha p_\alpha = 1$.

\textit{Return to pure-state ensembles.} For any exact-mean, block-invariant joint law $\nu_n$ on $\rho^{\otimes n}$, apply the untruncated Gaussian coupling $Z$ of Eq.~\eqref{eq:S_ZY_def} ($h_a = 1$, $t_n = \gamma_n = 0$). Equations~\eqref{eq:S_psi_Y} through \eqref{eq:S_step4} bound the resulting $d_{\mathrm{BL}}$ error by $\sqrt{2 b_n}$. As derived in Sec.~\ref{sec:S4.1}, the Gaussianized conditioned law equals $\mathbb{E}_{W,\mathbf{Y}}[G_{\sigma_{W,\mathbf{Y}}}]$, where the normalized posterior covariance is a convex mixture of the block covariances,
\begin{equation}
\sigma_{w,\mathbf{y}} = \sum_{a:\,q_a(\mathbf{y}) > 0} \lambda_{a \mid w,\mathbf{y}}\,\sigma_{a,\mathbf{y}}, \qquad \sigma_{a,\mathbf{y}} = \sum_\alpha \frac{\pi_\alpha(a, \mathbf{y})}{m_\alpha}\,P_\alpha, \qquad \lambda_{a \mid w,\mathbf{y}} = \frac{w_a q_a(\mathbf{y})}{p_w(\mathbf{y})}.
\end{equation}
Averaging the record-weighted mixing probabilities over $W$ via $\mathbb{E}[W_a] = d_a a$ recovers the classical reference joint law
\begin{equation}
\mathbb{E}_W\bigl[p_W(\mathbf{y})\lambda_{a \mid W,\mathbf{y}}\bigr] = d_a a\,q_a(\mathbf{y}) = Q(a, \mathbf{y}),
\end{equation}
and consequently $\mathbb{E}_{W,\mathbf{Y}}[\sigma_{W,\mathbf{Y}}] = \rho$. Convexity of the trace norm and Lemma~\ref{lem:S_gap_cont} therefore give
\begin{equation}
d_{\mathrm{BL}}\!\left(\mathcal{T}_{\mathcal{B}^{\otimes(n-1)}}\nu_n, G_\rho\right) \le \sqrt{2 b_n} + \sqrt{2\,\mathbb{E}_{W,\mathbf{Y}}\bigl[\norm{\sigma_{W,\mathbf{Y}} - \rho}_1\bigr]} \le \sqrt{2 b_n} + \sqrt{2\,\mathbb{E}_Q\bigl[\norm{\pi(z) - p}_1\bigr]} \longrightarrow 0.
\end{equation}
Under Axiom A3, $\mathcal{T}_{\mathcal{B}^{\otimes(n-1)}}\mu_{\rho^{\otimes n}} = \mu_\rho$ holds for every $n \ge 2$, proving $\mu_\rho = G_\rho$ without continuity, finite entropy, or bath truncation. Section~\ref{sec:S4.1} extends this exact counting mechanism to pairs of eigenvalues that share only a subset of detector outcomes.

\section{Fixed-Basis Classification, Rates, and Certification}
\label{sec:S4}

This section proves Theorem~2, the mutual-information and spectral-class entropy laws (Eq.~(4) of the main text), the single-witness certification theorem (Eq.~(5) of the main text) with its countable-rank extension, full-metric individual-draw concentration, rotated-readout crossovers, maximal symmetry defects under spectral detuning, the single-site convergence test and exact two-mechanism rate law for varying local bases, and the rank-independent Hellinger criterion for arbitrary and growing rank. When a single bath outcome is compatible with two distinct eigenvalues $\alpha$ and $\beta$, exchanging those hidden labels leaves the observed bath record unchanged while scaling the unobserved product eigenvalue by $\beta/\alpha$. Section~\ref{sec:S4.1} formalizes the resulting spectral classes, proves Theorem~2 through a joint-convexity reduction and a count-based exchangeability Hellinger bound yielding both general convergence and the fixed single-class finite-rank $O(1/n)$ rate, analyzes multi-class limits, and establishes cutoff-free infinite-rank convergence and approximate-mean stability (Corollary~\ref{cor:S_cutoff_free_fixed}). Section~\ref{sec:S4.2} proves the explicit positive common-overlap bound (Proposition~\ref{prop:S_common_overlap}), establishes the mutual-information law, class-entropy identity, preparation-dependent information law, exact coherence-modulus Hellinger identity, and single-witness certification (Proposition~\ref{prop:S_universal_lower}), characterizes infinite-rank regimes, proves the range-centered logarithmic-spectrum witness (Corollary~\ref{cor:S_scalar_lower}) and full-metric individual-draw concentration (Proposition~\ref{prop:S_individual_conc}), and derives the rotated-qubit, three-level arithmetic, tilted-qutrit, and maximal spectral-detuning analyses supporting Figs.~1(b) and 2(a) (Corollaries~\ref{cor:S_qubit_rot} and \ref{cor:S_weak_rotation}). Section~\ref{sec:S4.3} establishes the single-site overlap criterion for varying local bases (Corollary~\ref{cor:S_moving_basis}). Section~\ref{sec:S4.4} proves the exact two-mechanism rate law for varying local bases separating algebraic count diffusion from exponential residue decay (Proposition~\ref{prop:S_varying_rate}), together with the $(4, 2, 1)/7$ parity threshold $c = 7/18$. Section~\ref{sec:S4.5} proves the rank-independent Hellinger criterion (Theorem~\ref{thm:S_hellinger_criterion}), the growing-rank threshold $r_n = o(n)$ (Corollary~\ref{cor:S_growing_rank}), and a growing-rank counterexample showing why Eq.~(5) requires fixed rank.

\subsection{Spectral classes, count-based proof of Theorem~2, and cutoff-free stability}
\label{sec:S4.1}

Fix a mixed density operator $\rho = \sum_\alpha \alpha P_\alpha$ on $\mathcal{H}$ and one complete orthonormal basis $\mathcal{B} = \{\ket{e_y}\}_{y \in \mathcal{Y}}$ repeated on all $n - 1$ bath sites. Define the sector-averaged channel
\begin{equation}
\bar{q}(y \mid \alpha) = \frac{\norm{P_\alpha e_y}^2}{m_\alpha},
\end{equation}
which equals the outcome distribution on the maximally mixed state in $\mathrm{Ran}(P_\alpha)$, sums to $1$ over $y \in \mathcal{Y}$, and does not depend on the eigenbasis chosen inside each degenerate eigenspace. Let $\mathsf{M}_\rho = \langle\mathrm{spec}_+(\rho)\rangle_\times \le (\mathbb{R}_{>0}, \times)$ denote the countable multiplicative subgroup generated by the positive eigenvalues of $\rho$, and let $\Gamma_{\mathcal{B}} \le \mathsf{M}_\rho$ be the subgroup generated by exact finite products and inverses of all ratios $\beta/\alpha$ for which some outcome $y \in \mathcal{Y}$ satisfies $\bar{q}(y \mid \alpha)\bar{q}(y \mid \beta) > 0$. Only exact algebraic products and inverses are included, with no topological closure. Intersecting cosets in $\mathsf{M}_\rho/\Gamma_{\mathcal{B}}$ with $\mathrm{spec}_+(\rho)$ partitions the positive spectrum into disjoint spectral classes indexed by the nonempty coset image $\mathcal{C} \subset \mathsf{M}_\rho/\Gamma_{\mathcal{B}}$. Sums over $\alpha \in L$ implicitly range over $L \cap \mathrm{spec}_+(\rho)$. For each $L \in \mathcal{C}$, define the subnormalized class operator $\rho_L = \sum_{\alpha \in L} \alpha P_\alpha$, class weight $s_L = \Tr\rho_L > 0$, and class-support projector $P_L = \sum_{\alpha \in L} P_\alpha$ (converging strongly when infinite), setting $\rho_L = 0$, $P_L = 0$, and $s_L = 0$ for any coset $L \notin \mathcal{C}$.

For any two discrete probability distributions $P$ and $Q$ on a countable space, define the squared Hellinger distance~\cite{Tsybakov2009}
\begin{equation}
\label{eq:S_hellinger_def}
\mathsf{H}^2(P, Q) \equiv \sum_z \bigl(\sqrt{P(z)} - \sqrt{Q(z)}\bigr)^2 = 2\left(1 - \sum_z \sqrt{P(z) Q(z)}\right) \in [0, 2].
\end{equation}
Since $\mathsf{H}(P, Q) = \norm{\sqrt{P} - \sqrt{Q}}_{\ell^2}$, it obeys the triangle inequality and bijection invariance. Under any stochastic map with transition probabilities $T(z' \mid z)$, Cauchy-Schwarz bounds the transformed overlap at each $z'$ from below by $\sum_z T(z' \mid z)\sqrt{P(z) Q(z)}$; summing over $z'$ proves data-processing contraction $\mathsf{H}^2(T P, T Q) \le \mathsf{H}^2(P, Q)$. Recording a mixture index in both arguments and discarding it then shows that $\mathsf{H}^2(P, Q)$ is jointly convex in $(P, Q)$.

\begin{proof}[Proof of Theorem~2 of the main text and the fixed single-class $O(1/n)$ rate]
Let $\nu_n$ ($n \ge 2$) be a sequence of exact-mean, block-invariant joint laws on $\rho^{\otimes n}$ with random block weights $W = (W_a)$ obeying $\mathbb{E}[W_a] = d_a a$.

\textit{Classical representation of Gaussianized branches.} Applying direction-preserving Gaussian coupling without bath truncation ($t_n = \gamma_n = 0$) incurs $d_{\mathrm{BL}}$ error at most $\sqrt{2 b_n}$ by Eqs.~\eqref{eq:S_L2_gauss} and \eqref{eq:S_step4}. For each positive block $a$, expand $\Pi_a = \sum_{\alpha_1 \cdots \alpha_n = a} P_{\alpha_1} \otimes \cdots \otimes P_{\alpha_n}$ over all ordered factorizations of the numerical eigenvalue $a$. For any product bath record $\mathbf{y} = (y_2, \dots, y_n) \in \mathcal{Y}^{n-1}$ with $\ket{e_{\mathbf{y}}} = \bigotimes_{s=2}^n \ket{e_{y_s}}$, the unnormalized block branch covariance evaluates to
\begin{align}
C_{a,\mathbf{y}} \equiv \frac{1}{d_a}(I_S \otimes \bra{e_{\mathbf{y}}})\Pi_a(I_S \otimes \ket{e_{\mathbf{y}}})
&= \frac{1}{d_a}\sum_{\alpha_1 \cdots \alpha_n = a} P_{\alpha_1} \prod_{s=2}^n \norm{P_{\alpha_s}e_{y_s}}^2 \nonumber \\
&= \sum_{\alpha} \frac{1}{m_\alpha}\left(\frac{1}{d_a a}\sum_{\substack{\alpha_2,\dots,\alpha_n \\ \alpha\alpha_2\cdots\alpha_n = a}} p_\alpha \prod_{s=2}^n p_{\alpha_s}\bar{q}(y_s \mid \alpha_s)\right) P_\alpha.
\end{align}
In the classical reference model, draw independent sector labels $(K_1, \dots, K_n)$ with $\Pr(K_s = \alpha) = p_\alpha$, set $A_n = \prod_{s=1}^n K_s$ ($\Pr(A_n = a) = d_a a$), and draw bath letters $Y_s$ ($s = 2,\dots,n$) independently given $K_s$ from $\bar{q}(\cdot \mid K_s)$. The parenthetical sum equals $\Pr(K_1 = \alpha, \mathbf{Y} = \mathbf{y} \mid A_n = a)$, so
\begin{equation}
\label{eq:S_Cay}
C_{a,\mathbf{y}} = \sum_\alpha \frac{\Pr(K_1 = \alpha,\, \mathbf{Y} = \mathbf{y} \mid A_n = a)}{m_\alpha}\,P_\alpha.
\end{equation}
Taking the trace yields the block record probability $q_a(\mathbf{y}) \equiv \Tr C_{a,\mathbf{y}} = \Pr(\mathbf{Y} = \mathbf{y} \mid A_n = a)$. For $q_a(\mathbf{y}) > 0$, normalization gives
\begin{equation}
\sigma_{a,\mathbf{y}} = \frac{C_{a,\mathbf{y}}}{q_a(\mathbf{y})} = \sum_\alpha \frac{\Pr(K_1 = \alpha \mid A_n = a, \mathbf{Y} = \mathbf{y})}{m_\alpha}\,P_\alpha.
\end{equation}
Define the auxiliary weight-conditioned distribution $\Pr_w$ at realized block weights $w$ by drawing $A_n = a$ with probability $w_a$ and then sampling $(K_1, \dots, K_n, \mathbf{Y})$ from the reference conditional law given $A_n = a$. Because $\mathbb{E}[W_a] = d_a a = \Pr(A_n = a)$, averaging $\Pr_W$ over $W$ reproduces the reference law identically. The Gaussianized unnormalized branch covariance $C_{w,\mathbf{y}} = \sum_a w_a C_{a,\mathbf{y}}$ has outcome probability $p_w(\mathbf{y}) \equiv \Tr C_{w,\mathbf{y}} = \sum_a w_a q_a(\mathbf{y})$ and normalized posterior covariance
\begin{equation}
\label{eq:S_sigma_wy}
\sigma_{w,\mathbf{y}} = \frac{C_{w,\mathbf{y}}}{p_w(\mathbf{y})} = \sum_{a:\,q_a(\mathbf{y}) > 0} \frac{w_a q_a(\mathbf{y})}{p_w(\mathbf{y})}\,\sigma_{a,\mathbf{y}} \qquad \bigl(p_w(\mathbf{y}) > 0\bigr).
\end{equation}
By quadratic homogeneity applied branch by branch, the Gaussianized conditioned ensemble equals $\mathbb{E}_{W,\mathbf{Y}}[G_{\sigma_{W,\mathbf{Y}}}]$, where $(W, \mathbf{Y})$ follows $\mathcal{L}(\dd w)\,p_w(\mathbf{y})$. For the single-block source $\nu_n^{\mathrm{EIG}}$, each draw occupies one Haar block (equal to $G_{\Pi_a/d_a}$), so multiplying the vector by an independent unit-mean-square radius leaves all Born expectations exact, making $\mathcal{T}_{\mathcal{B}^{\otimes(n-1)}}\nu_n^{\mathrm{EIG}} = \mathbb{E}_{A_n,\mathbf{Y}}[G_{\sigma_{A_n,\mathbf{Y}}}]$ exact at every $n \ge 2$~\cite{TumulkaCollapse}.

\textit{Joint-convexity reduction to within-class Hellinger distance.} Any positive-probability bath outcome $y_s$ ($\mel{e_{y_s}}{\rho}{e_{y_s}} > 0$) obeys $\bar{q}(y_s \mid \alpha) > 0$ only for eigenvalues $\alpha$ inside one unique coset $D(y_s) \in \mathsf{M}_\rho/\Gamma_{\mathcal{B}}$, because any two overlapping eigenvalues have their ratio in $\Gamma_{\mathcal{B}}$. Every positive-probability bath record $\mathbf{y}$ therefore fixes a unique bath coset $D(\mathbf{y}) = \prod_{s=2}^n D(y_s) \in \mathsf{M}_\rho/\Gamma_{\mathcal{B}}$, and any compatible block $a$ with $q_a(\mathbf{y}) > 0$ confines $K_1$ to the unique system class $L(a, \mathbf{y}) \equiv [a]_{\Gamma_{\mathcal{B}}} \cdot D(\mathbf{y})^{-1} \in \mathcal{C}$. For $p_w(\mathbf{y}) > 0$, define the conditional block weights and class weights
\begin{equation}
\label{eq:S_xi_def}
\lambda_{a \mid w,\mathbf{y}} \equiv \frac{w_a q_a(\mathbf{y})}{p_w(\mathbf{y})}, \qquad \xi_L^{(n)}(w, \mathbf{y}) \equiv \Pr_w(K_1 \in L \mid \mathbf{Y} = \mathbf{y}) = \sum_{\substack{a:\,q_a(\mathbf{y}) > 0 \\ L(a,\mathbf{y}) = L}} \lambda_{a \mid w,\mathbf{y}}.
\end{equation}
These weights are determined by the preparation weights $w$ and bath record $\mathbf{y}$, sum to $1$ over $L \in \mathcal{C}$, and satisfy $\mathbb{E}_{W,\mathbf{Y}}[\xi_L^{(n)}] = \Pr(K_1 \in L) = s_L$. Defining $\rho_\xi^{(n)}(w, \mathbf{y}) \equiv \sum_{L \in \mathcal{C}} \xi_L^{(n)}(w, \mathbf{y})\,\rho_L / s_L$, both $\sigma_{w,\mathbf{y}}$ and $\rho_\xi^{(n)}$ share the exact same mixture weights $\lambda_{a \mid w,\mathbf{y}}$,
\begin{equation}
\sigma_{w,\mathbf{y}} = \sum_{a:\,q_a(\mathbf{y}) > 0} \lambda_{a \mid w,\mathbf{y}}\,\sigma_{a,\mathbf{y}}, \qquad \rho_\xi^{(n)}(w, \mathbf{y}) = \sum_{a:\,q_a(\mathbf{y}) > 0} \lambda_{a \mid w,\mathbf{y}}\,\frac{\rho_{L(a,\mathbf{y})}}{s_{L(a,\mathbf{y})}}.
\end{equation}
Because all operators in these sums are diagonal in a common eigenbasis of $\rho$, $\norm{\sqrt{A} - \sqrt{B}}_2^2$ equals the squared Hellinger distance between their diagonal probability vectors, which is jointly convex in $(A, B)$. Applying joint convexity, multiplying by $p_w(\mathbf{y})$, summing over $\mathbf{y}$, and averaging over $W$ via $\mathbb{E}_W[p_W(\mathbf{y})\lambda_{a \mid W,\mathbf{y}}] = d_a a\,q_a(\mathbf{y}) = \Pr(A_n = a, \mathbf{Y} = \mathbf{y})$ yields
\begin{equation}
\mathbb{E}_{W,\mathbf{Y}}\!\left[\norm{\sqrt{\sigma_{W,\mathbf{Y}}} - \sqrt{\rho_\xi^{(n)}(W,\mathbf{Y})}}_2^2\right] \le \sum_{(a,\mathbf{y}):\,\Pr(A_n=a,\mathbf{Y}=\mathbf{y})>0} \Pr(A_n=a, \mathbf{Y}=\mathbf{y})\norm{\sqrt{\sigma_{a,\mathbf{y}}} - \sqrt{\frac{\rho_{L(a,\mathbf{y})}}{s_{L(a,\mathbf{y})}}}}_2^2.
\end{equation}
Denote the reference conditional joint laws of $z = (A_n, \mathbf{Y})$ on $\mathsf{M}_\rho \times \mathcal{Y}^{n-1}$ by
\begin{equation}
Q_\alpha = \mathcal{L}(A_n, \mathbf{Y} \mid K_1 = \alpha), \qquad Q_L = \mathcal{L}(A_n, \mathbf{Y} \mid K_1 \in L) = \frac{1}{s_L}\sum_{\beta \in L} p_\beta Q_\beta.
\end{equation}
On every pair $(a, \mathbf{y})$ in class $L = L(a, \mathbf{y})$, we have $\Pr(A_n = a, \mathbf{Y} = \mathbf{y}) = s_L Q_L(a, \mathbf{y})$ and Bayes's rule gives
\begin{equation}
\Pr(K_1 = \alpha \mid A_n = a, \mathbf{Y} = \mathbf{y}) = \frac{p_\alpha Q_\alpha(a, \mathbf{y})}{s_L Q_L(a, \mathbf{y})} \qquad (\alpha \in L).
\end{equation}
Substituting into the squared Hilbert-Schmidt distance cancels both $m_\alpha$ and $s_L$,
\begin{align}
s_L Q_L(a, \mathbf{y})\norm{\sqrt{\sigma_{a,\mathbf{y}}} - \sqrt{\frac{\rho_L}{s_L}}}_2^2
&= s_L Q_L(a, \mathbf{y})\sum_{\alpha \in L} m_\alpha \left(\sqrt{\frac{p_\alpha Q_\alpha(a, \mathbf{y})}{s_L m_\alpha Q_L(a, \mathbf{y})}} - \sqrt{\frac{p_\alpha}{s_L m_\alpha}}\right)^2 \nonumber \\
&= \sum_{\alpha \in L} p_\alpha \bigl(\sqrt{Q_\alpha(a, \mathbf{y})} - \sqrt{Q_L(a, \mathbf{y})}\bigr)^2.
\end{align}
Summing over $z = (a, \mathbf{y})$ defines the within-class squared Hellinger distance $\mathsf{H}_{n,\Gamma}^2$. Writing $P(\alpha, z) = p_\alpha Q_\alpha(z)$ for the joint law of $(K_1, A_n, \mathbf{Y})$ and $P^\star(\alpha, z) = p_\alpha Q_{L(\alpha)}(z)$ for its class-conditionally independent counterpart ($L(\alpha) = [\alpha]_{\Gamma_{\mathcal{B}}}$), convexity of $\mathsf{H}^2(Q_\alpha, \cdot)$ gives
\begin{equation}
\label{eq:S_Hn_def}
\mathbb{E}_{W,\mathbf{Y}}\!\left[\norm{\sqrt{\sigma_{W,\mathbf{Y}}} - \sqrt{\rho_\xi^{(n)}(W,\mathbf{Y})}}_2^2\right] \le \mathsf{H}_{n,\Gamma}^2 \equiv \sum_{L\in\mathcal{C}} \sum_{\alpha\in L} p_\alpha\,\mathsf{H}^2(Q_\alpha, Q_L) = \mathsf{H}^2(P, P^\star) \le \sum_{L\in\mathcal{C}} \frac{1}{s_L}\sum_{\alpha,\beta\in L} p_\alpha p_\beta\,\mathsf{H}^2(Q_\alpha, Q_\beta).
\end{equation}
Applying Lemma~\ref{lem:S_gap_cont} and Jensen's inequality yields the quantitative multi-class bound
\begin{equation}
\label{eq:S_eq5_bound}
d_{\mathrm{BL}}\!\left(\mathcal{T}_{\mathcal{B}^{\otimes(n-1)}}\nu_n,\; \mathbb{E}\bigl[G_{\rho_\xi^{(n)}}\bigr]\right) \le \sqrt{2 b_n} + \sqrt{2 \mathsf{H}_{n,\Gamma}^2}.
\end{equation}

\textit{Count-based Hellinger bound for concealed ratios.} Let $Q_{\mathrm{bath}} = \mathcal{L}(A_{\mathrm{bath}}, \mathbf{Y})$ be the joint law of $A_{\mathrm{bath}} = \prod_{s=2}^n K_s$ and $\mathbf{Y}$ on $\mathsf{M}_\rho \times \mathcal{Y}^{n-1}$. For each multiplier $c \in \mathsf{M}_\rho$, the scaling bijection $S_c(a, \mathbf{y}) = (c a, \mathbf{y})$ obeys $Q_\alpha = S_{\alpha*} Q_{\mathrm{bath}}$. Take any nontrivial generator $g = \beta/\alpha$ with $\alpha \neq \beta$, witnessed by an outcome $y_0$ obeying $p_s = p_\alpha \bar{q}(y_0 \mid \alpha) > 0$ and $p_t = p_\beta \bar{q}(y_0 \mid \beta) > 0$. Because $\alpha \neq \beta$, the single-site events $s = (\alpha, y_0)$ and $t = (\beta, y_0)$ are disjoint with combined probability $p_{st} \equiv p_s + p_t \in (0, 1]$.

Draw $n$ independent classical pairs $(K_1, Y_1), \dots, (K_n, Y_n)$ (including a fictitious auxiliary outcome $Y_1 \sim \bar{q}(\cdot \mid K_1)$ at site $1$), denote their joint law by $P_{\mathrm{iid}}$, and let $N_s$ and $N_t$ count occurrences of $s$ and $t$ among all $n$ sites. As in Sec.~\ref{sec:S3.4}, conditioning a uniformly selected site to realize $s$ or $t$ defines two count-weighted laws $P_s$ and $P_t$ whose densities relative to $P_{\mathrm{iid}}$ are
\begin{equation}
\label{eq:S_count_densities}
\phi_s = \frac{N_s}{n p_s}, \qquad \phi_t = \frac{N_t}{n p_t}.
\end{equation}
Under both $P_s$ and $P_t$, apply the same stochastic map that computes $A_n = \prod_{r=1}^n K_r$, deletes one copy of the common outcome $y_0$ from the $n$-site outcome multiset, and places the remaining $n - 1$ outcomes in a uniformly random order. Because the remaining $n - 1$ pairs are independent and identically distributed, this map pushes $P_s$ forward to $Q_\alpha$ and $P_t$ forward to $Q_\beta$. Hellinger data-processing contraction therefore gives
\begin{equation}
\mathsf{H}^2(Q_\alpha, Q_\beta) \le \mathsf{H}^2(P_s, P_t) = \mathbb{E}_{P_{\mathrm{iid}}}\!\left[\bigl(\sqrt{\phi_s} - \sqrt{\phi_t}\bigr)^2\right].
\end{equation}
Condition on $M = N_s + N_t \sim \mathrm{Binomial}(n, p_{st})$. On $M = 0$, $\phi_s = \phi_t = 0$ contributes zero. Conditioned on $M = m > 0$, $N_s \sim \mathrm{Binomial}(m, q)$ with $q = p_s / p_{st}$ and $N_t = m - N_s$. Thus $\phi_s + \phi_t$ is a convex combination of $m/(n p_s)$ and $m/(n p_t)$ obeying
\begin{equation}
\phi_s + \phi_t \ge \frac{m}{n\max(p_s, p_t)},
\end{equation}
while $\phi_s - \phi_t = (N_s - m q)p_{st}/(n p_s p_t)$ has conditional second moment
\begin{equation}
\mathbb{E}\bigl[(\phi_s - \phi_t)^2 \mid M = m\bigr] = \frac{m q(1 - q) p_{st}^2}{n^2 p_s^2 p_t^2} = \frac{m}{n^2 p_s p_t}.
\end{equation}
Applying $(\sqrt{\phi_s} - \sqrt{\phi_t})^2 \le (\phi_s - \phi_t)^2 / (\phi_s + \phi_t)$ cancels $m$ and yields
\begin{equation}
\mathbb{E}\bigl[(\sqrt{\phi_s} - \sqrt{\phi_t})^2 \mid M = m\bigr] \le \frac{\max(p_s, p_t)}{n p_s p_t} = \frac{1}{n\min(p_s, p_t)}
\end{equation}
for every $m \ge 1$. Multiplying by $\Pr(M > 0) = 1 - (1 - p_s - p_t)^n$ gives the single-generator bound
\begin{equation}
\label{eq:S_shift_H}
\mathsf{H}^2(S_{g*} Q_{\mathrm{bath}}, Q_{\mathrm{bath}}) = \mathsf{H}^2(Q_\alpha, Q_\beta) \le \frac{1 - (1 - p_s - p_t)^n}{n\min(p_s, p_t)} \le \frac{1}{n\min(p_s, p_t)}.
\end{equation}
For any pair $\alpha, \beta \in L$, express $\beta/\alpha \in \Gamma_{\mathcal{B}}$ as a finite word of nontrivial generators and their inverses (note that $g^{-1} = \alpha/\beta$ is witnessed by the same outcome $y_0$). Summing $1/\sqrt{\min(p_s, p_t)}$ along that word defines a finite constant $C_{\alpha\beta} < \infty$ ($C_{\alpha\alpha} = 0$) independent of $n$. Taking square roots in Eq.~\eqref{eq:S_shift_H} and applying the Hellinger triangle inequality and scaling invariance yields
\begin{equation}
\label{eq:S_H2_pair}
\mathsf{H}(Q_\alpha, Q_\beta) = \mathsf{H}(S_{(\beta/\alpha)*} Q_{\mathrm{bath}}, Q_{\mathrm{bath}}) \le \frac{C_{\alpha\beta}}{\sqrt{n}}, \qquad \mathsf{H}^2(Q_\alpha, Q_\beta) \le \frac{C_{\alpha\beta}^2}{n}.
\end{equation}
Since $\sum_{L \in \mathcal{C}} s_L^{-1}\sum_{\alpha,\beta \in L} p_\alpha p_\beta = 1$ and $\mathsf{H}^2 \le 2$, dominated convergence gives $\mathsf{H}_{n,\Gamma}^2 \to 0$ on arbitrary separable spaces. At fixed finite rank, finitely many pairs give $\mathsf{H}_{n,\Gamma}^2 = O_{\rho,\mathcal{B}}(1/n)$, so Eq.~\eqref{eq:S_eq5_bound} attains order $O_{\rho,\mathcal{B}}(n^{-1/2})$ in general multi-class regimes.

\textit{Fixed single-class finite-rank $O(1/n)$ rate.} Assume now that $\rho$ has fixed finite rank $r \ge 2$ and $\abs{\mathcal{C}} = 1$ ($s_L = 1$), and write $Q = \sum_\beta p_\beta Q_\beta$. For any exact-mean, block-invariant joint law $\nu_n$ ($n \ge 2$), direction-preserving Gaussian coupling costs at most $\sqrt{2 b_n}$, leaving $\mathbb{E}_{W,\mathbf{Y}}[G_{\sigma_{W,\mathbf{Y}}}]$ with $\mathbb{E}_{W,\mathbf{Y}}[\sigma_{W,\mathbf{Y}}] = \rho$. Define the likelihood ratio $L_\alpha(a, \mathbf{y}) = Q_\alpha(a, \mathbf{y}) / Q(a, \mathbf{y})$ whenever $Q(a, \mathbf{y}) > 0$ (and $L_\alpha = 1$ otherwise). Because $Q \ge p_\alpha Q_\alpha$, we have $0 \le L_\alpha \le 1/p_\alpha$ everywhere, so
\begin{equation}
(L_\alpha - 1)^2 = (\sqrt{L_\alpha} - 1)^2(\sqrt{L_\alpha} + 1)^2 \le \left(1 + \frac{1}{\sqrt{p_\alpha}}\right)^2 (\sqrt{L_\alpha} - 1)^2.
\end{equation}
Since the posterior $\pi_\alpha \equiv \Pr(K_1 = \alpha \mid A_n, \mathbf{Y})$ obeys $\pi_\alpha = p_\alpha L_\alpha$, taking the $Q$-expectation and applying Eq.~\eqref{eq:S_H2_pair} gives
\begin{equation}
\label{eq:S_post_var_H}
\mathbb{E}_Q\!\left[\left(\frac{\pi_\alpha - p_\alpha}{p_\alpha}\right)^2\right] = \mathbb{E}_Q\bigl[(L_\alpha - 1)^2\bigr] \le \left(1 + \frac{1}{\sqrt{p_\alpha}}\right)^2 \mathsf{H}^2(Q_\alpha, Q) \le \frac{(1 + p_\alpha^{-1/2})^2}{n}\sum_\beta p_\beta C_{\alpha\beta}^2.
\end{equation}
Applying Jensen's inequality for the convex functional $T \mapsto \norm{\rho^{-1/2}(T - \rho)\rho^{-1/2}}_2^2$ to Eq.~\eqref{eq:S_sigma_wy}, multiplying by $p_w(\mathbf{y})$, summing over $\mathbf{y}$, and averaging over $W$ via $\mathbb{E}[W_a] = \Pr(A_n = a)$ yields
\begin{equation}
\mathbb{E}_{W,\mathbf{Y}}\!\left[\norm{\rho^{-1/2}(\sigma_{W,\mathbf{Y}} - \rho)\rho^{-1/2}}_2^2\right] \le \mathbb{E}_Q\!\left[\sum_\alpha m_\alpha\left(\frac{\pi_\alpha - p_\alpha}{p_\alpha}\right)^2\right] \le \min\!\left\{K_\rho\,\mathsf{H}_{n,\Gamma}^2,\; \frac{\mathcal{C}_{\rho,\mathcal{B}}}{n}\right\},
\end{equation}
where (using $m_\alpha / p_\alpha = 1/\alpha$)
\begin{equation}
K_\rho \equiv \max_\alpha \frac{(1 + p_\alpha^{-1/2})^2}{\alpha}, \qquad \mathcal{C}_{\rho,\mathcal{B}} \equiv \sum_\alpha m_\alpha\left(1 + \frac{1}{\sqrt{p_\alpha}}\right)^2 \sum_\beta p_\beta C_{\alpha\beta}^2 < \infty.
\end{equation}
Applying Lemma~\ref{lem:S_taylor} cancels the first-order term because $\mathbb{E}_{W,\mathbf{Y}}[\sigma_{W,\mathbf{Y}} - \rho] = 0$, proving
\begin{equation}
\label{eq:S_single_coset_rate}
d_{\mathrm{BL}}\!\left(\mathcal{T}_{\mathcal{B}^{\otimes(n-1)}}\nu_n, G_\rho\right) \le \min\left\{1,\; \sqrt{2 b_n} + \frac{8\,\mathcal{C}_{\rho,\mathcal{B}}}{n}\right\} = O_{\rho,\mathcal{B}}(1/n).
\end{equation}
By Proposition~\ref{prop:S_weight_repair}, any candidate $\mu$ and joint law $\nu_n$ with defects $\gamma_n$, $\kappa_n$, and $\varepsilon_n = d_{\mathrm{BL}}(\mu, \mathcal{T}_{\mathcal{B}^{\otimes(n-1)}}\nu_n)$ immediately obey
\begin{equation}
d_{\mathrm{BL}}(\mu, G_\rho) \le \varepsilon_n + \sqrt{2}\,\kappa_n + 2\sqrt{\gamma_n} + O_{\rho,\mathcal{B}}(1/n).
\end{equation}

\textit{Multi-class necessity and possible limits.} Consider the multi-class regime $\abs{\mathcal{C}} \ge 2$. For $\nu_n^{\mathrm{EIG}}$, every draw occupies one block $a$, and every compatible bath record $\mathbf{y}$ fixes the bath coset $D(\mathbf{y})$, confining the conditioned system pure state to the single class $L(a, \mathbf{y}) = [a]_{\Gamma_{\mathcal{B}}} \cdot D(\mathbf{y})^{-1}$. For any two distinct classes $L_1 \neq L_2$, the continuous witness $f(P) = \Tr(P_{L_1} P)\Tr(P_{L_2} P)$ vanishes identically on $\mathcal{T}_{\mathcal{B}^{\otimes(n-1)}}\nu_n^{\mathrm{EIG}}$ at every $n \ge 2$, whereas $G_\rho(f) > 0$ because the Gaussian vector has nonzero norm on both class subspaces almost surely. This proves failure of universal convergence whenever $\abs{\mathcal{C}} \ge 2$ (a direct quantitative proof via the coherence modulus $\abs{\mel{i}{P}{j}}$ appears in Sec.~\ref{sec:S4.2}). In addition, fixing $\Gamma_{\mathcal{B}}$ for $(\rho, \mathcal{B})$ and defining on every density operator $\sigma$ the covariant exact-mean rule $\mu_\sigma^\Gamma = \sum_{C:\,s_C > 0} s_C G_{\sigma_C / s_C}$ (grouping positive eigenspaces of $\sigma$ into cosets $C \in \mathbb{R}_{>0}/\Gamma_{\mathcal{B}}$ with $s_C = \Tr\sigma_C$), each joint coset component $(\rho^{\otimes n})_C$ of trace $s_C^{(n)} > 0$ factorizes under any positive-probability bath record $\mathbf{y}$ as
\begin{align}
(I_S \otimes \bra{e_{\mathbf{y}}})(\rho^{\otimes n})_C(I_S \otimes \ket{e_{\mathbf{y}}})
&= \left(\prod_{s=2}^n \sum_{\alpha_s \in D(y_s)} \alpha_s \norm{P_{\alpha_s}e_{y_s}}^2\right)\!\left(\sum_{\alpha_1 \in C \cdot D(\mathbf{y})^{-1}} \alpha_1 P_{\alpha_1}\right) \nonumber \\
&= p_{\mathrm{bath}}(\mathbf{y})\,\rho_{C \cdot D(\mathbf{y})^{-1}},
\end{align}
where $p_{\mathrm{bath}}(\mathbf{y}) = \prod_{s=2}^n \mel{e_{y_s}}{\rho}{e_{y_s}}$ sums to $1$ over $\mathbf{y}$ (with $\rho_L = 0$ if $L \notin \mathcal{C}$). Conditioning $G_{(\rho^{\otimes n})_C / s_C^{(n)}}$ in $\mathcal{B}^{\otimes(n-1)}$ yields system Gaussian covariance $[p_{\mathrm{bath}}(\mathbf{y})/s_C^{(n)}]\,\rho_{C \cdot D(\mathbf{y})^{-1}}$. Since $C = L \cdot D(\mathbf{y})$ has $s_C^{(n)} > 0$ for every $L \in \mathcal{C}$ and positive-probability $\mathbf{y}$, summing over all active $C$ and $\mathbf{y}$ gives
\begin{equation}
\bigl(\mathcal{T}_{\mathcal{B}^{\otimes(n-1)}}\mu_{\rho^{\otimes n}}^\Gamma\bigr)(f) = \sum_{\mathbf{y}} p_{\mathrm{bath}}(\mathbf{y}) \sum_{L \in \mathcal{C}} s_L G_{\rho_L/s_L}(f) = \mu_\rho^\Gamma(f).
\end{equation}
Thus $\mu_\sigma^\Gamma$ obeys exact restricted heredity in $\mathcal{B}^{\otimes(n-1)}$ at $\rho^{\otimes n}$ for every $n \ge 2$ yet satisfies $\mu_\rho^\Gamma \neq G_\rho$, and alternating it with $\nu_n = G_{\rho^{\otimes n}}$ produces a block-invariant, exact-mean sequence that fails to converge.

Two structural remarks close the multi-class analysis. First, under $\nu_n = G_{\rho^{\otimes n}}$, writing $Z = \sum_a \sqrt{a}\,g_a$ with $T_a = \norm{g_a}^2 \sim \mathrm{Gamma}(d_a, 1)$ and $S = \sum_a a T_a$ gives $\mathrm{Var}_{\mathrm{G}}(S) = \sum_a d_a a^2 = [\Tr(\rho^2)]^n \le b_n$. The GAP block weights $W_a = a T_a / S$ therefore satisfy
\begin{equation}
\label{eq:S_gap_w_conc}
\mathbb{E}_{\mathrm{GAP}}\!\left[\sum_a \abs{W_a - d_a a}\right] = \mathbb{E}_{\mathrm{G}}\!\left[\sum_a \abs{a T_a - d_a a S}\right] \le \sum_a a\sqrt{d_a} + \sqrt{\mathrm{Var}_{\mathrm{G}}(S)} \le 2\sqrt{b_n},
\end{equation}
so passing from $a$ to $(L, \mathbf{Y})$ and controlling the record marginal yields $\mathbb{E}_{W,\mathbf{Y}}[\sum_L \abs{\xi_L^{(n)} - s_L}] \le 4\sqrt{b_n} \to 0$. Second, on countable $\mathcal{C}$, fix $\delta > 0$ and choose increasing finite subsets $F_k \subset \mathcal{C}$ with $\sum_{L \notin F_k} s_L \le \delta 2^{-2k}$. Because $\mathbb{E}[\sum_{L \notin F_k} \xi_L^{(n)}] = \sum_{L \notin F_k} s_L$, Markov's inequality and a union bound give $\Pr(\xi^{(n)} \in \mathcal{K}_\delta) \ge 1 - \delta$ uniformly in $n$, where
\begin{equation}
\mathcal{K}_\delta \equiv \left\{x \in \ell^1(\mathcal{C}) : x_L \ge 0,\; \sum_{L \in \mathcal{C}} x_L = 1,\; \sum_{L \notin F_k} x_L \le 2^{-k} \text{ for all } k \ge 1\right\}
\end{equation}
is closed and totally bounded, hence compact in $\ell^1(\mathcal{C})$. Along any convergent subsequence of conditioned outputs, extract a further subsequence along which $\xi^{(n_j)}$ converges in distribution in $\ell^1(\mathcal{C})$ to a random probability vector $\xi$ with $\mathbb{E}[\xi_L] = s_L$. By Lemma~\ref{lem:S_gap_cont} and orthogonal supports across $L \in \mathcal{C}$, the map $x \mapsto G_{\rho_x}(f)$ is bounded and continuous in $\ell^1(\mathcal{C})$, so Eq.~\eqref{eq:S_eq5_bound} confirms that every subsequential weak limit takes the necessary form $\mathbb{E}[G_{\sum_L \xi_L \rho_L/s_L}]$ (realizability of arbitrary distributions of $\xi$ with mean $s_L$ beyond the endpoint examples constructed above is not claimed).
\end{proof}

Two direct consequences confirm cutoff-free convergence at infinite rank and transfer single-class convergence to imperfect joint means.

\begin{corollary}[Cutoff-free infinite-rank fixed bases and approximate-mean stability]
\label{cor:S_cutoff_free_fixed}
\begin{enumerate}
\item For any infinite-rank density operator $\rho = \sum_{j \ge 1} \lambda_j \ketbra{j}{j}$ on $\mathrm{supp}(\rho)$, completing the unit vector $\ket{e_*} = \sum_{j \ge 1} \sqrt{\lambda_j}\ket{j}$ of Eq.~\eqref{eq:S_estar_def} arbitrarily to an orthonormal basis $\mathcal{B}$ of $\mathcal{H}$ gives $\bar{q}(* \mid \alpha) = \alpha > 0$ for every positive eigenvalue $\alpha$, hence $\abs{\mathcal{C}} = 1$. Alternatively, setting $\ket{v} = \sum_{j \ge 1} v_j\ket{j}$ with $v_j = \sqrt{(1/3)(2/3)^{j-1}}$ and completing the Householder basis $\ket{e_y} = (I_{\mathrm{supp}(\rho)} - 2\ketbra{v}{v})\ket{y}$ ($y \ge 1$) on $\ker\rho$ gives $\abs{\braket{j}{e_y}} > 0$ for all $j, y \ge 1$ (since $v_j^2 \le 1/3 < 1/2$). In either basis, $\mathcal{T}_{\mathcal{B}^{\otimes(n-1)}}\nu_n \to G_\rho$ weakly for every exact-mean, block-invariant sequence $\nu_n$ ($n \ge 2$), without any bath cutoff $M(n)$.
\item For any mixed density operator $\rho$ on a separable complex Hilbert space, any fixed single-class complete basis $\mathcal{B}$ ($\abs{\mathcal{C}} = 1$), any candidate law $\mu$, and any joint law $\nu_n$ ($n \ge 2$) with defects $\gamma_n$, $\kappa_n$, and $\varepsilon_n = d_{\mathrm{BL}}(\mu, \mathcal{T}_{\mathcal{B}^{\otimes(n-1)}}\nu_n)$, Proposition~\ref{prop:S_weight_repair} and Eq.~\eqref{eq:S_eq5_bound} yield
\begin{equation}
\label{eq:S_single_coset_stab}
d_{\mathrm{BL}}(\mu, G_\rho) \le \min\Bigl\{1,\; \varepsilon_n + \sqrt{2}\,\kappa_n + 2\sqrt{\gamma_n} + \sqrt{2 b_n} + \sqrt{2 \mathsf{H}_{n,\Gamma}^2}\Bigr\}.
\end{equation}
\end{enumerate}
\end{corollary}

\subsection{Common overlap, information laws, certification, concentration, and crossovers}
\label{sec:S4.2}

We now turn to explicit quantitative bounds, information laws, full-metric individual-draw concentration, and operational witnesses across arbitrary predetermined local bases. First, whenever all positive eigenspaces share a nonzero common bath-outcome weight $\vartheta_{\mathrm{spec}}$ (distinct from the pairwise prior-weighted overlap $\omega_n(\alpha, \beta)$ in Sec.~\ref{sec:S4.3}), a direct flag-splitting argument gives an explicit $O(1/n)$ upper bound that depends on the basis solely through $n\vartheta_{\mathrm{spec}}$ and handles $n$-dependent small mixing angles uniformly.

\begin{proposition}[Explicit finite-rank bound under positive common overlap]
\label{prop:S_common_overlap}
Fix a mixed density operator $\rho = \sum_\alpha \alpha P_\alpha$ of fixed finite rank $r \ge 2$ and a complete orthonormal basis $\mathcal{B} = \{\ket{e_y}\}$ with positive common overlap
\begin{equation}
\vartheta_{\mathrm{spec}} \equiv \sum_y \min_\alpha \bar{q}(y \mid \alpha) > 0.
\end{equation}
Then for any candidate law $\mu$ and any joint law $\nu_n$ ($n \ge 2$) with exact joint mean $\rho^{\otimes n}$, block-symmetry defect $\kappa_n$, and heredity defect $\varepsilon_n = d_{\mathrm{BL}}(\mu, \mathcal{T}_{\mathcal{B}^{\otimes(n-1)}}\nu_n)$,
\begin{equation}
\label{eq:S_common_overlap}
d_{\mathrm{BL}}(\mu, G_\rho) \le \min\left\{1,\; \varepsilon_n + \sqrt{2}\,\kappa_n + \sqrt{2 b_n} + 8\!\left(\sum_\alpha \frac{1 - p_\alpha}{\alpha}\right)\frac{1 - (1 - \vartheta_{\mathrm{spec}})^n}{n\vartheta_{\mathrm{spec}}}\right\}.
\end{equation}
\end{proposition}

\begin{proof}
Blockwise averaging and direction-preserving Gaussian coupling cost at most $\varepsilon_n + \sqrt{2}\,\kappa_n + \sqrt{2 b_n}$, leaving $\mathbb{E}_{W,\mathbf{Y}}[G_{\sigma_{W,\mathbf{Y}}}]$ with $\mathbb{E}_{W,\mathbf{Y}}[\sigma_{W,\mathbf{Y}}] = \rho$. Set $q_0(y) = \min_\alpha \bar{q}(y \mid \alpha)/\vartheta_{\mathrm{spec}}$. If $\vartheta_{\mathrm{spec}} = 1$, then $\mathbf{Y}$ is independent of $(K_1, \dots, K_n)$, so $\sigma_{w,\mathbf{y}} = R_w$ and Proposition~\ref{prop:S_local_finrank} gives Eq.~\eqref{eq:S_common_overlap} directly. For $0 < \vartheta_{\mathrm{spec}} < 1$, decompose the channel as
\begin{equation}
\bar{q}(y \mid \alpha) = \vartheta_{\mathrm{spec}} q_0(y) + (1 - \vartheta_{\mathrm{spec}}) q_1(y \mid \alpha),
\end{equation}
where $q_1(\cdot \mid \alpha)$ is a valid probability distribution. Draw independent Bernoulli flags $F_s \in \{0, 1\}$ ($s = 2, \dots, n$) with $\Pr(F_s = 1) = \vartheta_{\mathrm{spec}}$, independent of $(K_1, \dots, K_n)$. Generate $Y_s$ from $q_0$ when $F_s = 1$ (uninformative sites $I_0 = \{s \ge 2 : F_s = 1\}$, with $M_0 = \abs{I_0} \sim \mathrm{Binomial}(n - 1, \vartheta_{\mathrm{spec}})$) and from $q_1(\cdot \mid K_s)$ when $F_s = 0$ (informative sites $I_1$). Define nested $\sigma$-algebras
\begin{equation}
\label{eq:S_nested_sigma}
\mathscr{F} \equiv \sigma(A_n, \mathbf{Y}) \subseteq \mathscr{G} \equiv \sigma\bigl(A_n, \mathbf{Y}, (F_s)_{s=2}^n, ((1 - F_s)K_s)_{s=2}^n\bigr).
\end{equation}
Setting $X_\alpha = \mathbf{1}_{\{K_1 = \alpha\}}$, conditional Jensen's inequality gives
\begin{equation}
\mathbb{E}\!\left[\bigl(\mathbb{E}[X_\alpha \mid \mathscr{F}] - p_\alpha\bigr)^2\right] \le \mathbb{E}\!\left[\bigl(\mathbb{E}[X_\alpha \mid \mathscr{G}] - p_\alpha\bigr)^2\right].
\end{equation}
Conditional on $\mathscr{G}$, the outcomes on $I_0$ carry no spectral information and the $M_0 + 1$ labels $\{K_1\} \cup \{K_s : s \in I_0\}$ follow the exchangeable conditional law obtained from independent draws by fixing their product. Thus $\mathbb{E}[X_\alpha \mid \mathscr{G}] = \mathbb{E}[\hat{p}_{M_0+1,\alpha} \mid \mathscr{G}]$, and a second conditional Jensen step gives
\begin{equation}
\mathbb{E}\!\left[\bigl(\Pr(K_1 = \alpha \mid A_n, \mathbf{Y}) - p_\alpha\bigr)^2\right] \le \mathbb{E}\!\left[\mathrm{Var}(\hat{p}_{M_0+1,\alpha} \mid M_0)\right] = p_\alpha(1 - p_\alpha)\,\mathbb{E}\!\left[\frac{1}{M_0 + 1}\right].
\end{equation}
Evaluating the binomial reciprocal expectation
\begin{equation}
\label{eq:S_binom_recip}
\mathbb{E}\!\left[\frac{1}{M_0 + 1}\right] = \int_0^1 (1 - \vartheta_{\mathrm{spec}} + \vartheta_{\mathrm{spec}} u)^{n - 1}\,\dd u = \frac{1 - (1 - \vartheta_{\mathrm{spec}})^n}{n\vartheta_{\mathrm{spec}}},
\end{equation}
applying convexity to Eq.~\eqref{eq:S_sigma_wy}, averaging over $(W, \mathbf{Y})$, and invoking Lemma~\ref{lem:S_taylor} eliminates the linear term and proves Eq.~\eqref{eq:S_common_overlap}.
\end{proof}

Next, we remove both the fixed-basis and single-class assumptions to prove the tightened mutual-information law, the spectral-class entropy identity (Eq.~(4) of the main text), the preparation-dependent information law, and the single two-copy witness certification theorem (Eq.~(5) of the main text).

\begin{proposition}[Mutual-information law, class-entropy identity, and single-witness certification]
\label{prop:S_universal_lower}
Fix a mixed density operator $\rho$ of finite rank $r \ge 2$ with positive eigenbasis $\{\ket{i}\}_{i=1}^r$, eigenvalue vector $\lambda = (\lambda_1, \dots, \lambda_r)$ (counted with multiplicity), and $\lambda_{\min}^+ = \min_{1 \le i \le r} \lambda_i > 0$. Fix any predetermined complete orthonormal one-site basis $\mathcal{B}$ repeated on the $n - 1$ bath sites (possibly varying with $n$). Draw independent eigenindices $I_1, \dots, I_n$ with $\Pr(I_s = i) = \lambda_i$, set $K_s = \lambda_{I_s}$ and $A_n = \prod_{s=1}^n K_s$, and draw bath outcomes $Y_s$ ($s = 2, \dots, n$) independently from $\bar{q}(\cdot \mid K_s)$. Define the worst-case error
\begin{equation}
E_n(\rho, \mathcal{B}) = \sup_{\nu_n} d_{\mathrm{BL}}\!\left(\mathcal{T}_{\mathcal{B}^{\otimes(n-1)}}\nu_n, G_\rho\right)
\end{equation}
over all exact-mean, block-invariant joint laws $\nu_n$, the Euclidean posterior variance $\mathcal{V}_n = \mathbb{E}\norm{V - \lambda}_2^2$ with $V_i = \Pr(I_1 = i \mid A_n, \mathbf{Y})$, and the classical reference mutual information (in nats, with $D(v \| \lambda) = \sum_{i:\,v_i > 0} v_i \ln(v_i/\lambda_i)$)
\begin{equation}
\mathcal{I}_n = I(I_1{:} A_n, \mathbf{Y}) = I(K_1{:} A_n, \mathbf{Y}) = I(K_1{:} A_n \mid \mathbf{Y}) = \mathbb{E}_V\bigl[D(V \| \lambda)\bigr].
\end{equation}
Then the following four statements hold.
\begin{enumerate}
\item \textit{Tightened bidirectional bounds.} We have $\lambda_{\min}^+ \mathcal{I}_n \le \mathcal{V}_n \le \mathcal{I}_n$ and
\begin{equation}
\label{eq:S_MI_sandwich}
\frac{\lambda_{\min}^+}{12}\,\mathcal{I}_n \le \frac{\mathcal{V}_n}{12} \le d_{\mathrm{BL}}\!\left(\mathcal{T}_{\mathcal{B}^{\otimes(n-1)}}\nu_n^{\mathrm{EIG}}, G_\rho\right) \le E_n(\rho, \mathcal{B}) \le \sqrt{2 b_n} + \frac{8\,\mathcal{V}_n}{(\lambda_{\min}^+)^2} \le \sqrt{2 b_n} + \frac{8}{(\lambda_{\min}^+)^2}\,\mathcal{I}_n.
\end{equation}
In particular, along any sequence of predetermined local bases $\mathcal{B}_n$, universal weak convergence $E_n(\rho, \mathcal{B}_n) \to 0$ holds if and only if $\mathcal{V}_n \to 0$, equivalently $\mathcal{I}_n \to 0$.
\item \textit{Class-entropy identity, constraint decomposition, and optimal $1/n$ rate.} For any fixed basis $\mathcal{B}$ with identifiable spectral class $L = L(K_1)$ of Shannon entropy $H(L) = -\sum_{L \in \mathcal{C}} s_L\ln s_L$, we have $\mathcal{I}_n \ge H(L)$ and
\begin{equation}
\label{eq:S_entropy_identities}
\mathcal{I}_n = H(L) + O_{\rho,\mathcal{B}}(1/n), \qquad \mathcal{I}_n = H(A_n) - H(A_{n-1}) + I(K_1{:} \mathbf{Y} \mid A_n).
\end{equation}
Whenever $\rho$ has unequal positive eigenvalues, setting $\bar{l} = r^{-1}\sum_{i=1}^r \ln\lambda_i$ gives
\begin{equation}
\label{eq:S_Vn_lower}
\mathcal{V}_n \ge \frac{\mathrm{Var}(\ln\lambda_{I_1})}{n \sum_{i=1}^r (\ln\lambda_i - \bar{l})^2} > 0,
\end{equation}
so $\sqrt{2 b_n}$ is exponentially negligible compared to $\mathcal{V}_n$ and $\mathcal{I}_n$ at large $n$. Thus $E_n(\rho, \mathcal{B}_n)$ is bounded above and below by positive $\rho$-dependent multiples of either $\mathcal{V}_n$ or $\mathcal{I}_n$ at large $n$, and for any fixed single-class basis Eq.~\eqref{eq:S_single_coset_rate} yields $E_n(\rho, \mathcal{B}) = \Theta_{\rho,\mathcal{B}}(1/n)$, realized in order by $\nu_n^{\mathrm{EIG}}$ (whereas equal positive eigenvalues give $E_n = \mathcal{V}_n = \mathcal{I}_n = 0$ identically).
\item \textit{Preparation-dependent information law.} For any specific exact-mean, block-invariant preparation $\nu_n$ with random spectral weights $W = (W_a)$, set $\mu_n = \mathcal{T}_{\mathcal{B}^{\otimes(n-1)}}\nu_n$ and define $\mathcal{J}_n = I(K_1{:} W, \mathbf{Y}) \le \mathcal{I}_n$ under the auxiliary law $(W, A_n, K_1, \mathbf{Y})$. Then
\begin{equation}
\label{eq:S_Jn_law}
\max\!\left\{0,\; \frac{\lambda_{\min}^+}{12}\,\mathcal{J}_n - \sqrt{2 b_n}\right\} \le d_{\mathrm{BL}}(\mu_n, G_\rho) \le \sqrt{2 b_n} + \frac{8}{(\lambda_{\min}^+)^2}\,\mathcal{J}_n.
\end{equation}
\item \textit{Single two-copy witness certification.} For the admissible two-copy eigenbasis-agreement observable $f_{\mathrm{agr}}(P) = \frac{1}{2}\sum_{i=1}^r \mel{i}{P}{i}^2$ and gap $\Delta_n = \mu_n(f_{\mathrm{agr}}) - G_\rho(f_{\mathrm{agr}})$, we have $\Delta_n + \sqrt{2 b_n} \ge 0$ and
\begin{equation}
\label{eq:S_single_cert}
\abs{\Delta_n} \le d_{\mathrm{BL}}(\mu_n, G_\rho) \le \sqrt{2 b_n} + \frac{96}{(\lambda_{\min}^+)^2}\bigl(\Delta_n + \sqrt{2 b_n}\bigr).
\end{equation}
Hence within the exact-mean, block-invariant source class, $\mu_n \to G_\rho$ weakly if and only if $\Delta_n \to 0$.
\end{enumerate}
\end{proposition}

\begin{proof}
Because $K_1, \dots, K_n$ are independent and $\mathbf{Y}$ depends only on $(K_2, \dots, K_n)$, we have $I(K_1{:} \mathbf{Y}) = 0$, so the chain rule gives $\mathcal{I}_n = I(K_1{:} A_n, \mathbf{Y}) = I(K_1{:} A_n \mid \mathbf{Y})$. Moreover, $(A_n, \mathbf{Y})$ depends on $(I_1, \dots, I_n)$ only through $(K_1, \dots, K_n)$, so $I_1$ and $(A_n, \mathbf{Y})$ are conditionally independent given $K_1$. Consequently $I(I_1{:} A_n, \mathbf{Y}) = I(K_1{:} A_n, \mathbf{Y})$, and conditioning on $(A_n, \mathbf{Y})$ and $K_1 = \alpha$ leaves $I_1$ uniform over the $m_\alpha$ degenerate indices of $\mathrm{Ran}(P_\alpha)$, giving $V_i = \Pr(K_1 = \lambda_i \mid A_n, \mathbf{Y})/m_{\lambda_i}$ and $\sigma_{A_n, \mathbf{Y}} = \mathrm{diag}(V)$ identically. Direction-preserving Gaussian coupling (costing $\sqrt{2 b_n}$), convexity of $\norm{T - \rho}_2^2$ applied to Eq.~\eqref{eq:S_sigma_wy}, and Lemma~\ref{lem:S_taylor} with $x \le \norm{T - \rho}_2/\lambda_{\min}^+$ yield
\begin{equation}
E_n(\rho, \mathcal{B}) \le \sqrt{2 b_n} + \frac{8\,\mathcal{V}_n}{(\lambda_{\min}^+)^2}.
\end{equation}

To prove the lower bound via $f_{\mathrm{agr}}(P) = \frac{1}{2}\sum_{i=1}^r \mel{i}{P}{i}^2$, first verify admissibility. Appending the kernel weights $p_0 = \Tr(P_{\ker\rho} P)$ and $q_0 = \Tr(P_{\ker\rho} Q)$ to $p_i = \mel{i}{P}{i}$ and $q_i = \mel{i}{Q}{i}$ ($i = 1, \dots, r$) forms complete probability distributions $\tilde{p}, \tilde{q}$ obeying $t \equiv \mathrm{TV}(\tilde{p}, \tilde{q}) \le d_{\mathrm{ray}}(P, Q)$. Because $p_i + q_i \le 2$, separating positive and negative differences gives
\begin{equation}
0 \le \frac{1}{2}\sum_{i \ge 1:\,p_i > q_i}(p_i^2 - q_i^2) \le t, \qquad 0 \le \frac{1}{2}\sum_{i \ge 1:\,p_i < q_i}(q_i^2 - p_i^2) \le t,
\end{equation}
so $\abs{f_{\mathrm{agr}}(P) - f_{\mathrm{agr}}(Q)} \le t \le d_{\mathrm{ray}}(P, Q)$ and $0 \le f_{\mathrm{agr}}(P) \le 1/2$.

Now let $U$ be any random probability vector on $\{1, \dots, r\}$ with $\mathbb{E}[U] = \lambda$. Draw $X_1, \dots, X_r \overset{\mathrm{iid}}{\sim} \mathrm{Exp}(1)$ independently of $U$, and define
\begin{equation}
D_X = \mathrm{diag}(X_1, \dots, X_r), \qquad s_v = \mathbf{1}^{\mathsf{T}} D_X v, \qquad u = \frac{D_X\lambda}{s_\lambda}, \qquad R = D_X U - u s_U.
\end{equation}
Under $G_{\mathrm{diag}(v)}$, the GAP weight cancels one factor of $s_v$ from the denominator, giving $F_{\mathrm{agr}}(v) \equiv G_{\mathrm{diag}(v)}(f_{\mathrm{agr}}) = \frac{1}{2}\mathbb{E}_X[\norm{D_X v}_2^2 / s_v]$. Expanding
\begin{equation}
\frac{\norm{R}_2^2}{s_U} = \frac{\norm{D_X U}_2^2}{s_U} - 2 u^{\mathsf{T}} D_X U + s_U \norm{u}_2^2
\end{equation}
and averaging over $U$ at fixed $X$ (using $\mathbb{E}[U] = \lambda$, so $-2 u^{\mathsf{T}} D_X\lambda + s_\lambda \norm{u}_2^2 = -\norm{D_X\lambda}_2^2 / s_\lambda$) gives the exact collision identity
\begin{equation}
\label{eq:S_collision_identity}
\mathbb{E}_U\bigl[F_{\mathrm{agr}}(U)\bigr] - F_{\mathrm{agr}}(\lambda) = \frac{1}{2}\,\mathbb{E}_{X,U}\!\left[\frac{\norm{R}_2^2}{s_U}\right].
\end{equation}
At fixed $U$, the $i$-th entry of $s_\lambda R$ is $s_\lambda R_i = \sum_{j=1}^r X_i X_j (\lambda_j U_i - U_j \lambda_i)$. The diagonal term $j = i$ vanishes identically, while $\mathbb{E}_X[X_i X_j] = 1$ for $j \neq i$ gives $\mathbb{E}_X[s_\lambda R_i] = U_i - \lambda_i$. Applying Cauchy-Schwarz to $\mathbb{E}_X[(s_\lambda \sqrt{s_U})(R_i/\sqrt{s_U})]$ and summing over $i$ yields
\begin{equation}
\norm{U - \lambda}_2^2 \le \mathbb{E}_X[s_\lambda^2 s_U]\,\mathbb{E}_X\!\left[\frac{\norm{R}_2^2}{s_U}\right].
\end{equation}
By H\"older's inequality and convexity of $x \mapsto x^3$ ($\mathbb{E}[X_i^3] = 6$), we have $\mathbb{E}_X[s_\lambda^2 s_U] \le (\mathbb{E}_X[s_\lambda^3])^{2/3}(\mathbb{E}_X[s_U^3])^{1/3} \le 6$. Averaging over $U$ and substituting into Eq.~\eqref{eq:S_collision_identity} yields the dimension-independent lower bound
\begin{equation}
\label{eq:S_agr_var_bound}
\mathbb{E}_U\bigl[F_{\mathrm{agr}}(U)\bigr] - F_{\mathrm{agr}}(\lambda) \ge \frac{1}{12}\,\mathbb{E}\norm{U - \lambda}_2^2.
\end{equation}
For $\nu_n^{\mathrm{EIG}}$, exact single-block GAP collapse~\cite{TumulkaCollapse} makes its conditioned output equal $\mathbb{E}_V[G_{\mathrm{diag}(V)}]$ identically, so setting $U = V$ proves $d_{\mathrm{BL}}(\mathcal{T}_{\mathcal{B}^{\otimes(n-1)}}\nu_n^{\mathrm{EIG}}, G_\rho) \ge \mathcal{V}_n / 12$.

To tighten the Pinsker comparison between $\mathcal{V}_n$ and $\mathcal{I}_n = \mathbb{E}_V[D(V \| \lambda)]$, let $x = v - \lambda$ for any probability vector $v$, and split $x = x_+ - x_-$ into nonnegative parts. Because $\sum_i x_i = 0$, the positive and negative parts carry equal $\ell^1$ mass, $\sum_i (x_+)_i = \sum_i (x_-)_i = \frac{1}{2}\norm{x}_1$. Applying $\sum a_i^2 \le (\sum a_i)^2$ to each part gives
\begin{equation}
\norm{x}_2^2 = \sum_i (x_+)_i^2 + \sum_i (x_-)_i^2 \le \left(\sum_i (x_+)_i\right)^2 + \left(\sum_i (x_-)_i\right)^2 = 2\left(\frac{1}{2}\norm{x}_1\right)^2 = \frac{1}{2}\norm{x}_1^2.
\end{equation}
Combining this inequality with Pinsker's inequality~\cite{Tsybakov2009} $D(v \| \lambda) \ge \frac{1}{2}\norm{v - \lambda}_1^2$ yields $D(v \| \lambda) \ge \norm{v - \lambda}_2^2$, hence $\mathcal{V}_n \le \mathcal{I}_n$. Conversely, using $\ln u \le u - 1$ for $u > 0$ and $\sum_i (v_i - \lambda_i) = 0$,
\begin{equation}
D(v \| \lambda) = \sum_{i:\,v_i > 0} v_i \ln\frac{v_i}{\lambda_i} \le \sum_{i=1}^r v_i\!\left(\frac{v_i}{\lambda_i} - 1\right) = \sum_{i=1}^r \frac{(v_i - \lambda_i)^2}{\lambda_i} \le \frac{\norm{v - \lambda}_2^2}{\lambda_{\min}^+},
\end{equation}
yielding $\lambda_{\min}^+ \mathcal{I}_n \le \mathcal{V}_n$ and completing part 1.

For part 2, write $Z_n = (A_n, \mathbf{Y})$. Because every positive-probability observation $Z_n$ identifies $L = L(K_1)$ uniquely, we have $H(L \mid Z_n) = 0$ and $I(L{:} Z_n) = H(L)$. Since $L$ is a deterministic function of $K_1$, the chain rule gives
\begin{equation}
\mathcal{I}_n = I(K_1, L{:} Z_n) = I(L{:} Z_n) + I(K_1{:} Z_n \mid L) = H(L) + \sum_{L\in\mathcal{C}}\sum_{\alpha \in L} p_\alpha\,D(Q_\alpha \| Q_L) \ge H(L).
\end{equation}
For each $\alpha \in L$, the likelihood ratio $r(z) = Q_\alpha(z)/Q_L(z)$ obeys $0 \le r(z) \le s_L / p_\alpha$ because $Q_L \ge (p_\alpha/s_L)Q_\alpha$. Using $\ln r \le r - 1$ implies $r\ln r - (r - 1) \le (r - 1)^2$, so taking the $Q_L$-expectation (with $\mathbb{E}_{Q_L}[r - 1] = 0$) and applying Eq.~\eqref{eq:S_H2_pair} gives
\begin{equation}
D(Q_\alpha \| Q_L) \le \mathbb{E}_{Q_L}\bigl[(r - 1)^2\bigr] = \mathbb{E}_{Q_L}\bigl[(\sqrt{r} - 1)^2(\sqrt{r} + 1)^2\bigr] \le \left(1 + \sqrt{\frac{s_L}{p_\alpha}}\right)^2 \mathsf{H}^2(Q_\alpha, Q_L) = O_{\rho,\mathcal{B}}(1/n),
\end{equation}
proving $\mathcal{I}_n = H(L) + O_{\rho,\mathcal{B}}(1/n)$. For the second identity in Eq.~\eqref{eq:S_entropy_identities}, the chain rule gives $\mathcal{I}_n = I(K_1{:} A_n) + I(K_1{:} \mathbf{Y} \mid A_n)$. Since $A_n = K_1 A_{\mathrm{bath}}$ with $K_1$ independent of $A_{\mathrm{bath}} = \prod_{s=2}^n K_s$, we have $H(A_n \mid K_1) = H(A_{\mathrm{bath}}) = H(A_{n-1})$, hence $I(K_1{:} A_n) = H(A_n) - H(A_{n-1})$. When $\rho$ has unequal positive eigenvalues, set $l_i = \ln\lambda_i$, $L_s = l_{I_s}$, and $S = \ln A_n = \sum_{s=1}^n L_s$, giving $v \equiv \mathrm{Var}(L_1) > 0$. Conditional on $A_n$ alone, $(L_1, \dots, L_n)$ are exchangeable with sum $S$, so $\mathbb{E}[L_1 \mid A_n] = S/n$ and $\mathrm{Var}(\mathbb{E}[L_1 \mid A_n]) = v/n$. Conditioning on $\mathbf{Y}$ cannot decrease the variance of a conditional expectation, so $\mathrm{Var}(l^{\mathsf{T}} V) = \mathrm{Var}(\mathbb{E}[L_1 \mid A_n, \mathbf{Y}]) \ge v/n$. Shifting $l$ by $\bar{l}\mathbf{1}$ (using $\mathbf{1}^{\mathsf{T}}(V - \lambda) = 0$) and applying Cauchy-Schwarz gives
\begin{equation}
\label{eq:S_log_var_cs}
\frac{v}{n} \le \mathrm{Var}(l^{\mathsf{T}} V) = \mathbb{E}\!\left[\bigl((l - \bar{l}\mathbf{1})^{\mathsf{T}}(V - \lambda)\bigr)^2\right] \le \left(\sum_{i=1}^r (l_i - \bar{l})^2\right)\mathcal{V}_n,
\end{equation}
proving Eq.~\eqref{eq:S_Vn_lower}. Since $b_n$ decays exponentially for fixed $\rho$, $\sqrt{2 b_n} = o(1/n)$ is negligible at large $n$, giving $E_n(\rho, \mathcal{B}_n) = \Theta_\rho(\mathcal{V}_n) = \Theta_\rho(\mathcal{I}_n)$ and $E_n(\rho, \mathcal{B}) = \Theta_{\rho,\mathcal{B}}(1/n)$ for every fixed single-class basis.

For parts 3 and 4, construct the auxiliary joint law by sampling $W = (W_a)$, drawing $A_n = a$ with probability $W_a$, and then sampling $(I_1, \dots, I_n, \mathbf{Y})$ from the reference law conditional on $A_n = a$. Define $U_i = \Pr(I_1 = i \mid W, \mathbf{Y})$, which obeys $\mathbb{E}[U] = \lambda$ and $\sigma_{W,\mathbf{Y}} = \mathrm{diag}(U)$. The Gaussianized ensemble equals $\tilde{\mu}_n = \mathbb{E}_{W,\mathbf{Y}}[G_{\mathrm{diag}(U)}]$ and obeys $d_{\mathrm{BL}}(\mu_n, \tilde{\mu}_n) \le \sqrt{2 b_n}$. Under this auxiliary law, $(I_1, \mathbf{Y})$ and $W$ are conditionally independent given $A_n$, so $(W, \mathbf{Y})$ is a stochastic postprocessing of $(A_n, \mathbf{Y})$. The resulting Markov chain $I_1 \to (A_n, \mathbf{Y}) \to (W, \mathbf{Y})$ gives $U = \mathbb{E}[V \mid W, \mathbf{Y}]$ and $\mathcal{J}_n = I(I_1{:} W, \mathbf{Y}) = I(K_1{:} W, \mathbf{Y}) \le \mathcal{I}_n$. Applying Lemma~\ref{lem:S_taylor}, Eq.~\eqref{eq:S_agr_var_bound}, and $\lambda_{\min}^+ \mathcal{J}_n \le \mathbb{E}\norm{U - \lambda}_2^2 \le \mathcal{J}_n$ yields Eq.~\eqref{eq:S_Jn_law}. In particular, for deterministic equilibrium weights $W_a = d_a a$, $W$ is constant and $I(K_1{:} \mathbf{Y}) = 0$, giving $\mathcal{J}_n = 0$ and exponential convergence in every basis. Finally, because $f_{\mathrm{agr}}$ is admissible, $d_{\mathrm{BL}}(\mu_n, \tilde{\mu}_n) \le \sqrt{2 b_n}$ gives $\abs{\Delta_n} \le d_{\mathrm{BL}}(\mu_n, G_\rho)$ and $\tilde{\mu}_n(f_{\mathrm{agr}}) - G_\rho(f_{\mathrm{agr}}) \le \Delta_n + \sqrt{2 b_n}$. Combining with Eq.~\eqref{eq:S_agr_var_bound} yields
\begin{equation}
0 \le \frac{1}{12}\,\mathbb{E}\norm{U - \lambda}_2^2 \le \Delta_n + \sqrt{2 b_n}.
\end{equation}
Substituting this bound into $d_{\mathrm{BL}}(\mu_n, G_\rho) \le \sqrt{2 b_n} + \frac{8}{(\lambda_{\min}^+)^2}\mathbb{E}\norm{U - \lambda}_2^2$ proves Eq.~\eqref{eq:S_single_cert}.
\end{proof}

\textit{Exact coherence-modulus Hellinger identity.} For any two distinct positive eigenindices $i \neq j$ of a finite- or infinite-rank state $\rho$, consider the coherence-modulus test $f_{ij}(P) = \abs{\mel{i}{P}{j}}$. Because $P - Q$ has eigenvalues $\pm d_{\mathrm{ray}}(P, Q)$ for pure states $P, Q$, we have $\abs{f_{ij}(P) - f_{ij}(Q)} \le \norm{P - Q}_{\mathrm{op}} = d_{\mathrm{ray}}(P, Q)$ and $0 \le f_{ij}(P) \le 1/2$, so $f_{ij}$ is admissible. Under $G_{\mathrm{diag}(v)}$ with $Z_v = \sum_k \sqrt{v_k}\,g_k\ket{k}$, the GAP factor $\norm{Z_v}^2$ cancels the normalization denominator exactly and independence of $g_i, g_j$ ($\mathbb{E}[\abs{g_k}] = \sqrt{\pi}/2$) yields $G_{\mathrm{diag}(v)}(f_{ij}) = (\pi/4)\sqrt{v_i v_j}$. For $\mu_n^{\mathrm{EIG}} = \mathcal{T}_{\mathcal{B}^{\otimes(n-1)}}\nu_n^{\mathrm{EIG}} = \mathbb{E}_z[G_{\mathrm{diag}(V(z))}]$ with $V_k(z) = \lambda_k Q_{\lambda_k}(z)/Q(z)$, the denominator $Q(z)$ cancels inside the sum over $z = (a, \mathbf{y})$, leaving the Hellinger affinity and the exact finite-$n$ identity
\begin{equation}
\label{eq:S_coh_hellinger}
G_\rho(f_{ij}) - \mu_n^{\mathrm{EIG}}(f_{ij}) = \frac{\pi}{4}\sqrt{\lambda_i \lambda_j}\!\left(1 - \sum_z \sqrt{Q_{\lambda_i}(z) Q_{\lambda_j}(z)}\right) = \frac{\pi}{8}\sqrt{\lambda_i \lambda_j}\,\mathsf{H}^2(Q_{\lambda_i}, Q_{\lambda_j}).
\end{equation}
Whenever $\lambda_i$ and $\lambda_j$ belong to distinct spectral classes, $Q_{\lambda_i}$ and $Q_{\lambda_j}$ have disjoint supports, so $\mathsf{H}^2(Q_{\lambda_i}, Q_{\lambda_j}) = 2$ and $G_\rho(f_{ij}) - \mu_n^{\mathrm{EIG}}(f_{ij}) = (\pi/4)\sqrt{\lambda_i\lambda_j} > 0$ at every $n \ge 2$, giving the direct necessity proof for Theorem~2 cited in the main text. Equation~\eqref{eq:S_coh_hellinger} is also used in Sec.~\ref{sec:S5.2} to prove the spectrum-uniform qubit lower bound.

\textit{Infinite-rank posterior-variance criterion, countable-rank certification, and entropy regimes.} Keep a fixed infinite-rank spectrum $\lambda = (\lambda_1, \lambda_2, \dots)$, allow $\mathcal{B}_n$ to vary with $n$, and define $\mathcal{V}_n = \mathbb{E}\norm{V - \lambda}_{\ell^2}^2$. Each truncated agreement observable $f_{\mathrm{agr}}^{(m)}(P) = \frac{1}{2}\sum_{i \le m} \mel{i}{P}{i}^2$ is $1$-Lipschitz in $[0, 1/2]$, and its pointwise limit $f_{\mathrm{agr}}(P) = \frac{1}{2}\sum_{i=1}^\infty \mel{i}{P}{i}^2$ is therefore also admissible. Retaining the full denominators $s_U = \sum_{i=1}^\infty U_i X_i$ and $s_\lambda = \sum_{i=1}^\infty \lambda_i X_i$ (which have mean $1$ and finite third moment at most $6$ by Jensen's inequality), Eq.~\eqref{eq:S_agr_var_bound} holds for every truncation $m$. Passing to $m \to \infty$ by monotone convergence gives
\begin{equation}
\label{eq:S_inf_cert_lower}
\frac{1}{12}\,\mathbb{E}\norm{U - \lambda}_{\ell^2}^2 \le \Delta_n + \sqrt{2 b_n}
\end{equation}
for any exact-mean, block-invariant preparation $\nu_n$, and in particular $E_n(\rho, \mathcal{B}_n) \ge \mathcal{V}_n / 12$ for $\nu_n^{\mathrm{EIG}}$. Conversely, setting $\eta_m = \sum_{i > m}\lambda_i$, Cauchy-Schwarz and $\mathbb{E}[U_i] = \lambda_i$ yield
\begin{equation}
\mathbb{E}\norm{U - \lambda}_{\ell^1} \le \sum_{i \le m} \mathbb{E}\abs{U_i - \lambda_i} + \sum_{i > m} \mathbb{E}(U_i + \lambda_i) \le \sqrt{m\,\mathbb{E}\norm{U - \lambda}_{\ell^2}^2} + 2\eta_m.
\end{equation}
Applying Lemma~\ref{lem:S_gap_cont} and Eq.~\eqref{eq:S_inf_cert_lower} gives
\begin{equation}
\label{eq:S_inf_cert_upper}
d_{\mathrm{BL}}(\mu_n, G_\rho) \le \sqrt{2 b_n} + \sqrt{2\!\left[\sqrt{12 m(\Delta_n + \sqrt{2 b_n})} + 2\eta_m\right]},
\end{equation}
and similarly $E_n(\rho, \mathcal{B}_n) \le \sqrt{2 b_n} + \sqrt{2(\sqrt{m\mathcal{V}_n} + 2\eta_m)}$. Taking $n \to \infty$ at fixed $m$ and then $m \to \infty$ proves both
\begin{equation}
E_n(\rho, \mathcal{B}_n) \longrightarrow 0 \;\Longleftrightarrow\; \mathcal{V}_n \longrightarrow 0 \qquad\text{and}\qquad d_{\mathrm{BL}}(\mu_n, G_\rho) \longrightarrow 0 \;\Longleftrightarrow\; \Delta_n \longrightarrow 0
\end{equation}
for every fixed target $\rho$ on a separable Hilbert space without any entropy assumption (whereas fixed rank is essential when $\rho$ varies with $n$, as shown in Sec.~\ref{sec:S4.5}).

When the sector Shannon entropy $H(K_1)$ is finite, $E_n(\rho, \mathcal{B}_n) \to 0$ is also equivalent to $\mathcal{I}_n \to 0$. Pinsker's inequality gives $\mathcal{V}_n \le \mathcal{I}_n$. For the converse, coarsen all sectors beyond the first $m$ into one symbol to form a finite-alphabet variable $K_1^{(m)}$. When $\mathcal{V}_n \to 0$, the mean $\ell^1$ deviation of the posterior of $K_1^{(m)}$ vanishes, so continuity and boundedness of entropy on the finite simplex yield $I(K_1^{(m)}{:} A_n, \mathbf{Y}) \to 0$ at fixed $m$, while the chain rule bounds the remaining information by $H(K_1 \mid K_1^{(m)}) \to 0$ as $m \to \infty$. By contrast, whenever $H(K_1) = \infty$, we have $\mathcal{I}_n = \infty$ at every finite $n \ge 2$ for every basis $\mathcal{B}_n$. Fix any sector $\alpha_0$ with $p_{\alpha_0} > 0$ and define the binary bath flag $B = \mathbf{1}_{\{K_2 = \dots = K_n = \alpha_0\}}$, which is independent of $K_1$ and obeys $\Pr(B = 1) = p_{\alpha_0}^{n-1} > 0$. Revealing $B$ adds at most $H(B) \le \ln 2$ nats, while on $B = 1$ the global product determines $K_1 = A_n / \alpha_0^{n-1}$ identically. Hence for every finite coarsening $K_1^{(m)}$,
\begin{equation}
\mathcal{I}_n + \ln 2 \ge I(K_1^{(m)}{:} A_n, \mathbf{Y}, B) = I(K_1^{(m)}{:} A_n, \mathbf{Y} \mid B) \ge p_{\alpha_0}^{n-1} H(K_1^{(m)}) \longrightarrow \infty \qquad (m \to \infty).
\end{equation}
Yet any infinite-entropy state (such as $\lambda_j \propto [j(\ln j)^2]^{-1}$, $j \ge 2$) still obeys $E_n \to 0$ in the fixed basis of Corollary~\ref{cor:S_cutoff_free_fixed}(1). The finite-rank comparison in Eq.~(4) is therefore nonuniform near rank loss, and unmodified relative entropy need not characterize convergence at infinite sector entropy. Section~\ref{sec:S4.5} resolves both limitations through a bounded Hellinger divergence.

Returning to finite rank, Eq.~\eqref{eq:S_Vn_lower} links the worst-case error to the full Euclidean posterior variance $\mathcal{V}_n$, whose denominator $\sum_{i=1}^r (\ln\lambda_i - \bar{l})^2$ can grow linearly with the rank $r$. Multiplying rescaled logarithmic-eigenvalue scores on two copies removes this rank factor and yields an operational energy witness for Gibbs states.

\begin{corollary}[Range-centered logarithmic-spectrum witness without rank growth]
\label{cor:S_scalar_lower}
In the setting of Proposition~\ref{prop:S_universal_lower} for any finite-rank $\rho$ with unequal positive eigenvalues and any predetermined single-site basis $\mathcal{B}$, let $\lambda_{\max} = \max_{1 \le i \le r} \lambda_i$, $\lambda_{\min}^+ = \min_{1 \le i \le r} \lambda_i > 0$, and $\Lambda_\rho = \ln(\lambda_{\max}/\lambda_{\min}^+) > 0$. Define the range-centered normalized log-spectrum observable $O_{\log} = \sum_{i=1}^r a_i \ketbra{i}{i}$ on $\mathcal{H}_+$ (extended by $0$ on $\ker\rho$) with
\begin{equation}
a_i = \frac{\ln\lambda_i - \frac{1}{2}(\ln\lambda_{\max} + \ln\lambda_{\min}^+)}{\Lambda_\rho} \in \left[-\frac{1}{2},\, \frac{1}{2}\right],
\end{equation}
and the two-copy product witness $f_{\log}(P) = [\Tr(O_{\log} P)]^2 = \Tr[(O_{\log} \otimes O_{\log}) P^{\otimes 2}]$. Then $f_{\log}$ is an admissible $1$-Lipschitz test and
\begin{equation}
\label{eq:S_scalar_lower}
d_{\mathrm{BL}}\!\left(\mathcal{T}_{\mathcal{B}^{\otimes(n-1)}}\nu_n^{\mathrm{EIG}}, G_\rho\right) \ge \mathbb{E}_V\bigl[G_{\mathrm{diag}(V)}(f_{\log})\bigr] - G_\rho(f_{\log}) \ge \frac{\mathrm{Var}(\ln\lambda_{I_1})}{6 n \Lambda_\rho^2}.
\end{equation}
For a positive-temperature Gibbs state $\rho = {\rm exp}(-\beta_T H)/Z$ ($\beta_T > 0$) on $\mathcal{H}_+$, $a_i$ is affine in the eigenenergies $E_i$, so $f_{\log}(P)$ is the two-copy product witness of range-centered normalized energy.
\end{corollary}

\begin{proof}
Since every eigenvalue of $O_{\log}$ lies in $[-1/2, 1/2]$ (including $0$ on $\ker\rho$), we have $\norm{O_{\log}}_{\mathrm{op}} = 1/2$. For any two pure-state projectors $P, Q \in \mathbb{P}(\mathcal{H})$, $\abs{\Tr(O_{\log} P)} \le 1/2$ and $\abs{\Tr[O_{\log}(P - Q)]} \le \norm{O_{\log}}_{\mathrm{op}}\norm{P - Q}_1 = d_{\mathrm{ray}}(P, Q)$, so
\begin{equation}
\abs{f_{\log}(P) - f_{\log}(Q)} = \abs{\Tr(O_{\log} P) + \Tr(O_{\log} Q)}\,\abs{\Tr[O_{\log}(P - Q)]} \le d_{\mathrm{ray}}(P, Q),
\end{equation}
with $0 \le f_{\log}(P) \le 1/4 \le 1$. Draw exponential random variables $X = (X_1, \dots, X_r)$ with $X_i \overset{\mathrm{iid}}{\sim} \mathrm{Exp}(1)$ independently of the posterior $V$, set $s_v = \sum_{i=1}^r v_i X_i$ and $m_v = \sum_{i=1}^r a_i v_i X_i$ (giving $F_{\log}(v) \equiv G_{\mathrm{diag}(v)}(f_{\log}) = \mathbb{E}_X[m_v^2 / s_v]$), and define the residual $\tilde{R} = m_V - (m_\lambda / s_\lambda) s_V$. Expanding $\tilde{R}^2 / s_V$ and averaging over $V$ at fixed $X$ via $\mathbb{E}[V] = \lambda$ yields
\begin{equation}
\label{eq:S_scalar_gap}
\mathbb{E}_V[F_{\log}(V)] - F_{\log}(\lambda) = \mathbb{E}_{X,V}\!\left[\frac{\tilde{R}^2}{s_V}\right].
\end{equation}
At fixed $V$, diagonal terms $i = j$ cancel in $s_\lambda \tilde{R} = \sum_{i,j=1}^r X_i X_j a_i (\lambda_j V_i - \lambda_i V_j)$, while $\mathbb{E}_X[X_i X_j] = 1$ for $i \neq j$ gives $\mathbb{E}_X[s_\lambda \tilde{R}] = a^{\mathsf{T}}(V - \lambda)$. Writing $l_i = \ln\lambda_i$ so that $a^{\mathsf{T}} V = l^{\mathsf{T}} V / \Lambda_\rho + \mathrm{const}$, Cauchy-Schwarz together with $\mathbb{E}_X[s_\lambda^2 s_V] \le 6$ and Eq.~\eqref{eq:S_log_var_cs} yields
\begin{equation}
\mathbb{E}_{X,V}\!\left[\frac{\tilde{R}^2}{s_V}\right] \ge \frac{\mathrm{Var}(a^{\mathsf{T}}V)}{6} = \frac{\mathrm{Var}(l^{\mathsf{T}}V)}{6\Lambda_\rho^2} \ge \frac{\mathrm{Var}(\ln\lambda_{I_1})}{6 n \Lambda_\rho^2},
\end{equation}
proving Eq.~\eqref{eq:S_scalar_lower}. For a positive-temperature Gibbs state $\rho = {\rm exp}(-\beta_T H)/Z$ ($\beta_T > 0$), $\ln\lambda_i = -\beta_T E_i - \ln Z$ matches $\lambda_{\max}$ with $E_{\min}$ and $\lambda_{\min}^+$ with $E_{\max}$, giving
\begin{equation}
a_i = -\frac{E_i - \frac{1}{2}(E_{\max} + E_{\min})}{E_{\max} - E_{\min}},
\end{equation}
whose square in $f_{\log}$ removes the sign and yields the two-copy range-centered normalized energy product.
\end{proof}

We now show that blockwise Haar symmetry also yields concentration for the projected ensemble of a typical individual global draw $\ket{\Psi} \sim \nu_n$, both test by test on arbitrary separable spaces and in the full bounded-Lipschitz metric at fixed finite rank.

\begin{proposition}[Individual-draw concentration for single-class local bases]
\label{prop:S_individual_conc}
Under the assumptions of Theorem~2 of the main text with a single spectral class ($\abs{\mathcal{C}} = 1$), let $\mu_{\Psi,\mathcal{B}} = \sum_{\mathbf{y}} \norm{x_{\mathbf{y}}(\Psi)}^2 \delta_{P_{x_{\mathbf{y}}(\Psi)}}$ be the projected ensemble of an individual realization $\ket{\Psi} \sim \nu_n$. Then for every centered $1$-Lipschitz test $\tilde{f}$ ($\norm{\tilde{f}}_\infty \le 1/2$, $\mathrm{Lip}(\tilde{f}) \le 1$),
\begin{equation}
\label{eq:S_indiv_bound}
\mathbb{E}_{\Psi\sim\nu_n}\bigl[\abs{\mu_{\Psi,\mathcal{B}}(\tilde{f}) - G_\rho(\tilde{f})}\bigr] \le 2\sqrt{2 b_n} + \sqrt{2 \mathsf{H}_{n,\Gamma}^2} \longrightarrow 0,
\end{equation}
establishing weak convergence in probability of the random measure $\mu_{\Psi,\mathcal{B}}$ to $G_\rho$. Moreover, if $\rho$ has fixed finite rank $r \ge 2$, then the full bounded-Lipschitz expectation obeys
\begin{equation}
\label{eq:S_indiv_full_dBL}
\mathbb{E}_{\Psi\sim\nu_n}\bigl[d_{\mathrm{BL}}(\mu_{\Psi,\mathcal{B}}, G_\rho)\bigr] \le C_r\,b_n^{1/(8r + 4)} + \sqrt{2 b_n} + \sqrt{2 \mathsf{H}_{n,\Gamma}^2} = O_{\rho,\mathcal{B}}(n^{-1/2})
\end{equation}
for a finite constant $C_r$ depending only on $r$, and the $n^{-1/2}$ order is sharp.
\end{proposition}

\begin{proof}
Set $F(\Psi) = \mu_{\Psi,\mathcal{B}}(\tilde{f}) = \sum_{\mathbf{y}} B_{\tilde{f}}(x_{\mathbf{y}}(\Psi))$ and let $\bar{\mu}_W = \mathbb{E}[\mu_{\Psi,\mathcal{B}} \mid W]$. Represent $\ket{\Psi} = \sum_a \sqrt{W_a}\ket{u_a}$ by Eq.~\eqref{eq:S_block_rep}, where given $W = w$, the active directions $\ket{u_a}$ are mutually independent uniform unit vectors on the real unit spheres $S^{2 d_a - 1} \subset \mathbb{C}^{d_a}$. Changing one direction $u_a$ to $u_a'$ while keeping all other blocks fixed shifts $\Psi$ by $\sqrt{w_a}\norm{u_a - u_a'}$. Combining Eq.~\eqref{eq:S_pullback_lip} with $d_{\mathrm{ray}}(P_\Psi, P_{\Psi'}) \le \norm{\Psi - \Psi'}$ bounds the Lipschitz constant of $u_a \mapsto F(\Psi)$ on $S^{2 d_a - 1}$ by $\sqrt{2 w_a}$. On $S^{m - 1}$ ($m = 2 d_a \ge 2$), the Poincar\'{e} inequality has spectral gap $m - 1 = 2 d_a - 1$~\cite{Bonnefont2016}. Tensorizing the variance bound over the independent Haar directions (passing to the $L^2$ limit when countably many blocks are active) gives
\begin{equation}
\mathrm{Var}(F(\Psi) \mid W = w) \le \sum_a \frac{2 w_a}{2 d_a - 1} \le \sum_a \frac{2 w_a}{d_a}.
\end{equation}
Averaging over $W$ via $\mathbb{E}[W_a] = d_a a$ yields $\mathbb{E}[\mathrm{Var}(F(\Psi) \mid W)] \le 2 b_n$, so Cauchy-Schwarz gives
\begin{equation}
\label{eq:S_indiv_fluc}
\mathbb{E}\bigl[\abs{\mu_{\Psi,\mathcal{B}}(\tilde{f}) - \bar{\mu}_W(\tilde{f})}\bigr] \le \sqrt{2 b_n}.
\end{equation}
Next, applying direction-preserving Gaussian coupling at fixed $W = w$ costs at most $\sqrt{2\sum_a w_a/d_a}$, while Lemma~\ref{lem:S_gap_cont} and Jensen's inequality bound the distance between $\mathbb{E}_{\mathbf{Y}\mid w}[G_{\sigma_{w,\mathbf{Y}}}]$ and $G_\rho$ by $\sqrt{2\,\mathbb{E}_{\mathbf{Y}\mid w}[\norm{\sqrt{\sigma_{w,\mathbf{Y}}} - \sqrt{\rho}}_2^2]}$. Averaging over $W$ via Jensen's inequality and Eq.~\eqref{eq:S_Hn_def} yields
\begin{equation}
\label{eq:S_indiv_bias}
\mathbb{E}_W\bigl[d_{\mathrm{BL}}(\bar{\mu}_W, G_\rho)\bigr] \le \sqrt{2 b_n} + \sqrt{2 \mathsf{H}_{n,\Gamma}^2}.
\end{equation}
Combining Eqs.~\eqref{eq:S_indiv_fluc} and \eqref{eq:S_indiv_bias} proves Eq.~\eqref{eq:S_indiv_bound}, and choosing a countable convergence-determining family of $1$-Lipschitz tests on the separable space $\mathbb{P}(\mathcal{H})$ establishes weak convergence in probability of $\mu_{\Psi,\mathcal{B}}$ to $G_\rho$.

At fixed finite rank $r \ge 2$, exact mean $\rho^{\otimes n}$ confines both $\mu_{\Psi,\mathcal{B}}$ and $\bar{\mu}_W$ almost surely to the compact projective support $\mathbb{P}(\mathcal{H}_+) \cong \mathbb{CP}^{r-1}$. For any $\epsilon \in (0, 1/4]$, the unit sphere $S^{2r - 1} \subset \mathbb{C}^r$ admits a Euclidean $\epsilon$-net of cardinality $M \le (3/\epsilon)^{2r}$, whose projection gives a $d_{\mathrm{ray}}$ $\epsilon$-net $\{P_1, \dots, P_M\}$ of $\mathbb{CP}^{r-1}$ since $d_{\mathrm{ray}}(P_u, P_v) \le \norm{u - v}$. Define nonnegative $(1/\epsilon)$-Lipschitz bump functions $\phi_k(P) = \max\{0,\, 2 - d_{\mathrm{ray}}(P, P_k)/\epsilon\}$ ($k = 1, \dots, M$) and their sum $S(P) = \sum_{k=1}^M \phi_k(P)$, which obeys $S(P) \ge 1$ everywhere (as some $P_k$ lies within $\epsilon$ of $P$) and $\mathrm{Lip}(S) \le M/\epsilon$. The resulting partition of unity $\psi_k(P) = \phi_k(P)/S(P) \in [0, 1]$ satisfies
\begin{equation}
\abs{\psi_k(P) - \psi_k(Q)} \le \frac{\abs{\phi_k(P) - \phi_k(Q)}}{S(P)} + \psi_k(Q)\frac{\abs{S(P) - S(Q)}}{S(P)} \le \frac{M + 1}{\epsilon}\,d_{\mathrm{ray}}(P, Q).
\end{equation}
For any centered $1$-Lipschitz test $\tilde{f}$ ($\norm{\tilde{f}}_\infty \le 1/2$), since $\psi_k(P) > 0$ only when $d_{\mathrm{ray}}(P, P_k) < 2\epsilon$, the linear combination $g_{\tilde{f}}(P) = \sum_{k=1}^M \tilde{f}(P_k)\psi_k(P)$ obeys $\abs{\tilde{f}(P) - g_{\tilde{f}}(P)} \le 2\epsilon$ uniformly. Taking the supremum over $\tilde{f}$ therefore gives
\begin{equation}
d_{\mathrm{BL}}(\mu_{\Psi,\mathcal{B}}, \bar{\mu}_W) \le 4\epsilon + \frac{1}{2}\sum_{k=1}^M \abs{\mu_{\Psi,\mathcal{B}}(\psi_k) - \bar{\mu}_W(\psi_k)}.
\end{equation}
Because $\tilde{\psi}_k = \frac{\epsilon}{M + 1}(\psi_k - 1/2)$ is centered and $1$-Lipschitz, applying Eq.~\eqref{eq:S_indiv_fluc} to each $k$ and summing yields
\begin{equation}
\mathbb{E}\bigl[d_{\mathrm{BL}}(\mu_{\Psi,\mathcal{B}}, \bar{\mu}_W)\bigr] \le 4\epsilon + \frac{M(M + 1)}{2\epsilon}\sqrt{2 b_n} \le 4\epsilon + 3^{4r}\epsilon^{-(4r + 1)}\sqrt{2 b_n}.
\end{equation}
Choosing $\epsilon = \min\{1/4,\; b_n^{1/(8r + 4)}\}$ balances the two terms at order $C_r\,b_n^{1/(8r + 4)}$ (decaying exponentially in $n$). Adding Eq.~\eqref{eq:S_indiv_bias} proves Eq.~\eqref{eq:S_indiv_full_dBL}. Sharpness of the $O(n^{-1/2})$ order follows on the qubit $\nu_n^{\mathrm{EIG}}$ ($0 < p < 1$, $p \neq 1/2$) under Hadamard readout with centered test $\tilde{f}(P) = \mel{1}{P}{1} - 1/2$, where $\mathbb{E}[\mu_{\Psi,\mathcal{B}}(\tilde{f}) \mid J] = J/n - 1/2$ gives
\begin{equation}
\mathbb{E}\bigl[d_{\mathrm{BL}}(\mu_{\Psi,\mathcal{B}}, G_{\rho_p})\bigr] \ge \mathbb{E}\bigl[\abs{\mu_{\Psi,\mathcal{B}}(\tilde{f}) - G_{\rho_p}(\tilde{f})}\bigr] \ge \mathbb{E}\!\left[\abs{\frac{J}{n} - p}\right] \sim \sqrt{\frac{2 p(1 - p)}{\pi n}},
\end{equation}
even though the averaged ensemble bias decays as $O(1/n)$.
\end{proof}

Combining Proposition~\ref{prop:S_common_overlap} with Proposition~\ref{prop:S_universal_lower} determines the two-sided finite-size resolution crossover for a rotated qubit bath basis at fixed $p$, explaining the $\eta = 0.01$ curve in Fig.~1(b) of the main text (Sec.~\ref{sec:S5.2} strengthens this uniformly over all $p \in (0, 1) \setminus \{1/2\}$).

\begin{corollary}[Two-sided finite-size scaling for a rotated qubit bath basis]
\label{cor:S_qubit_rot}
Fix a mixed qubit $\rho_p = (1 - p)P_{\ket{0}} + p P_{\ket{1}}$ with unequal eigenvalues ($0 < p < 1$, $p \neq 1/2$) and measure every bath qubit in the rotated orthonormal basis $\mathcal{B}_\theta = \{\ket{e_0(\theta)}, \ket{e_1(\theta)}\}$ with
\begin{equation}
\ket{e_0(\theta)} = \cos\theta\ket{0} + \sin\theta\ket{1}, \qquad \ket{e_1(\theta)} = -\sin\theta\ket{0} + \cos\theta\ket{1} \qquad \bigl(\theta \in [0, \pi/4]\bigr),
\end{equation}
and flip probability $\eta = \sin^2\theta \in [0, 1/2]$ (for arbitrary real angles $\theta$, replace $\sin^2\theta$ by the relabeling-invariant effective flip probability $\eta_{\mathrm{eff}} = \min\{\sin^2\theta, \cos^2\theta\}$). Let $V_1 = \Pr(X_1 = 1 \mid J, \mathbf{Y})$ be the scalar posterior excitation probability of site $1$ and let $g(q) = G_{\rho_q}(u(1 - u))$ be the qubit GAP witness of Sec.~\ref{sec:S5.1}. Then for all $n \ge 2$ and uniformly over $\theta \in [0, \pi/4]$,
\begin{equation}
\label{eq:S_qubit_rot_scale}
\frac{v^2}{6\bigl[v + (n - 1)\bigl(\eta - \eta^2(2p - 1)^2\bigr)\bigr]} \le E_n(\rho_p, \mathcal{B}_\theta) \le \frac{M_p + 2 C_p}{1 + n\eta},
\end{equation}
where $v = p(1 - p)$, $C_p = 8[p/(1 - p) + (1 - p)/p]$, and $M_p = \sup_{n \ge 2} n\sqrt{2 b_n} < \infty$. Moreover, the experimentally relevant EIG witness gap plotted in Fig.~1(b) obeys the matching uniform two-sided scaling
\begin{equation}
\label{eq:S_qubit_witness_rot}
\frac{8 v^2}{15\bigl[v + (n - 1)\bigl(\eta - \eta^2(2p - 1)^2\bigr)\bigr]} \le g(p) - \mathbb{E}[g(V_1)] \le E_n(\rho_p, \mathcal{B}_\theta) \le \frac{M_p + 2 C_p}{1 + n\eta}.
\end{equation}
Hence along any sequence $\theta_n \in [0, \pi/4]$, $E_n(\rho_p, \mathcal{B}_{\theta_n}) \to 0$ holds if and only if $n\sin^2\theta_n \to \infty$ (resolution crossover at $\theta \sim n^{-1/2}$).
\end{corollary}

\begin{proof}
For the upper bound, the case $\eta = 0$ is immediate from $E_n \le 1 < M_p + 2 C_p$. For $\eta \in (0, 1/2]$, the channel $\bar{q}(y \mid x)$ is a binary symmetric channel with flip probability $\eta$, giving common overlap $\vartheta_{\mathrm{spec}} = 2\eta$. Applying Proposition~\ref{prop:S_common_overlap} with $\varepsilon_n = \kappa_n = 0$ yields
\begin{equation}
E_n(\rho_p, \mathcal{B}_\theta) \le \sqrt{2 b_n} + C_p\,\frac{1 - (1 - 2\eta)^n}{2 n \eta}.
\end{equation}
Since $1 - (1 - 2\eta)^n \le \min\{1, 2n\eta\}$, setting $u = 2n\eta > 0$ gives
\begin{equation}
\frac{1 - (1 - 2\eta)^n}{2 n \eta} \le \min\!\left\{1,\, \frac{1}{u}\right\} \le \frac{2}{1 + u} \le \frac{2}{1 + n\eta}.
\end{equation}
Moreover, $\eta \le 1/2$ and $n \ge 2$ imply $1 + n\eta \le n$, so $\sqrt{2 b_n} \le M_p / n \le M_p / (1 + n\eta)$, proving the upper bound in Eq.~\eqref{eq:S_qubit_rot_scale}.

For the lower bound, let $X_1, \dots, X_n \overset{\mathrm{iid}}{\sim} \mathrm{Bernoulli}(p)$ denote the eigenlabels, with total excitation count $J = \sum_{s=1}^n X_s$ (which is in bijection with $A_n$ since $p \neq 1/2$). Realize the bath outcomes as $Y_s = X_s \oplus Z_s$ ($s = 2, \dots, n$), where $Z_s \overset{\mathrm{iid}}{\sim} \mathrm{Bernoulli}(\eta)$ are independent of $(X_1, \dots, X_n)$. For $V_1 = \Pr(X_1 = 1 \mid J, \mathbf{Y}) = \mathbb{E}[X_1 \mid J, \mathbf{Y}]$, construct the $(J, \mathbf{Y})$-measurable statistic
\begin{equation}
D \equiv J - \sum_{s=2}^n Y_s = X_1 + \sum_{s=2}^n W_s, \qquad W_s \equiv X_s - Y_s.
\end{equation}
Each independent bath term $W_s$ takes values $0$, $+1$, and $-1$ with probabilities $1 - \eta$, $p\eta$, and $(1 - p)\eta$, respectively, giving $\mathbb{E}[W_s] = \eta(2p - 1)$, $\mathbb{E}[W_s^2] = \eta$, and $\mathrm{Var}(W_s) = \eta - \eta^2(2p - 1)^2$. Since $X_1$ is independent of all $W_s$, we obtain $\mathrm{Cov}(X_1, D) = \mathrm{Var}(X_1) = v$ and $\mathrm{Var}(D) = v + (n - 1)[\eta - \eta^2(2p - 1)^2]$. Because $D$ is determined by $(J, \mathbf{Y})$, the tower property gives $\mathrm{Cov}(V_1, D) = \mathrm{Cov}(X_1, D) = v$, and Cauchy-Schwarz yields $\mathrm{Var}(V_1) \ge v^2 / \mathrm{Var}(D)$. For a qubit, the Euclidean posterior variance is $\mathcal{V}_n = 2\,\mathrm{Var}(V_1)$, so Proposition~\ref{prop:S_universal_lower} gives $E_n(\rho_p, \mathcal{B}_\theta) \ge \mathcal{V}_n / 12 = \mathrm{Var}(V_1)/6$, establishing Eq.~\eqref{eq:S_qubit_rot_scale}. Furthermore, as proved in Sec.~\ref{sec:S5.1}, the uniform curvature bound $-g''(p) \ge 16/15$ makes $g(p) + \frac{8}{15}p^2$ concave on $[0, 1]$, so Jensen's inequality gives $g(p) - \mathbb{E}[g(V_1)] \ge \frac{8}{15}\mathrm{Var}(V_1)$, proving Eq.~\eqref{eq:S_qubit_witness_rot}.

To evaluate the exact rotated-basis witness gap $g(p) - \mathbb{E}[g(V_1)]$ plotted for $\eta = 0.01$ in Fig.~1(b) of the main text, note by exchangeability that $(J, \mathbf{Y})$ enters $V_1$ solely through $(J, H)$, where $H = \sum_{s=2}^n Y_s \sim \mathrm{Binomial}(n - 1, p_Y)$ with $p_Y = p(1 - \eta) + (1 - p)\eta$. Conditional on $H = h$, the bath excitation count $K = \sum_{s=2}^n X_s$ is the sum of two independent binomials $\mathrm{Binomial}(h, q_1)$ and $\mathrm{Binomial}(n - 1 - h, q_0)$ with $q_1 = p(1 - \eta)/p_Y$ and $q_0 = p\eta/(1 - p_Y)$. Their discrete convolution determines $p_{K\mid H}(k \mid h) \equiv \Pr(K = k \mid H = h)$ (vanishing outside $0 \le k \le n - 1$), yielding on every positive-probability pair $(j, h)$
\begin{equation}
\label{eq:S_rot_posterior}
V_1(j, h) = \frac{p\,p_{K\mid H}(j - 1 \mid h)}{(1 - p)\,p_{K\mid H}(j \mid h) + p\,p_{K\mid H}(j - 1 \mid h)} \qquad (0 \le j \le n).
\end{equation}
Averaging $g(V_1(J, H))$ over $(J, H)$ and subtracting from $g(p)$ produces the exact rotated-basis curve in Fig.~1(b).
\end{proof}

\textit{Three-level examples (Fig.~2(a) of the main text).} Consider three nondegenerate levels $\{\ket{0}, \ket{1}, \ket{2}\}$ measured in $\mathcal{B}_0 = \{\ket{+}, \ket{-}, \ket{2}\}$ with $\ket{\pm} = (\ket{0} \pm \ket{1})/\sqrt{2}$. Outcomes $\ket{\pm}$ have zero overlap with $\ket{2}$, while outcome $\ket{2}$ has zero overlap with $\{\ket{0}, \ket{1}\}$; hence $\vartheta_{\mathrm{spec}} = 0$. For $\lambda = (4, 2, 1)/7$ (equal adjacent Gibbs energy gaps $E_1 - E_0 = E_2 - E_1$), the concealed bath ratio $4/2 = 2$ generates $\Gamma_{\mathcal{B}_0} = \{2^k : k \in \mathbb{Z}\}$ and compensates the system ratio $2/1 = 2$, placing all three eigenvalues into one spectral class ($\abs{\mathcal{C}} = 1$, $H(L) = 0$) and yielding $O_{\rho,\mathcal{B}}(1/n)$ convergence by Eq.~\eqref{eq:S_single_coset_rate}. For $\lambda = (5, 2, 1)/8$, the concealed ratio $5/2$ generates $\Gamma_{\mathcal{B}_0} = \{(5/2)^k : k \in \mathbb{Z}\}$; since $2 \notin \Gamma_{\mathcal{B}_0}$, level $2$ forms a separate class ($\abs{\mathcal{C}} = 2$, $s_1 = 7/8$, $s_2 = 1/8$) with asymptotic mutual information $H(L) = -\frac{7}{8}\ln\frac{7}{8} - \frac{1}{8}\ln\frac{1}{8} \approx 0.37677016$ nats, and universal convergence fails.

To compute the exact curves in Fig.~2(a), prepare $\nu_n^{\mathrm{EIG}}$ on $\rho^{\otimes n}$ and measure the third-level witness $f_2(P_\psi) = u_2(1 - u_2)$ with $u_2 = \abs{\braket{2}{\psi}}^2$. Given product eigenvalue $a$, the source is Haar on $\mathrm{Ran}(\Pi_a)$, equal to $G_{\Pi_a/d_a}$; conditional on bath record $\mathbf{y}$, the system pure state follows $G_{\sigma_{a,\mathbf{y}}}$ with probability $q_a(\mathbf{y})$~\cite{TumulkaCollapse}. For any diagonal qutrit state $\mathrm{diag}(v)$ ($v_i \ge 0$, $v_0 + v_1 + v_2 = 1$), setting $U_i = v_i \abs{g_i}^2$ with $\abs{g_i}^2 \overset{\mathrm{iid}}{\sim} \mathrm{Exp}(1)$ and inserting $(U_0 + U_1 + U_2)^{-1} = \int_0^\infty {\rm exp}[-t(U_0 + U_1 + U_2)]\,\dd t$ yields
\begin{equation}
\label{eq:S_qutrit_laplace}
F_2(v) \equiv G_{\mathrm{diag}(v)}(f_2) = \mathbb{E}\!\left[\frac{U_2(U_0 + U_1)}{U_0 + U_1 + U_2}\right] = \int_0^\infty \frac{v_2}{1 + t v_2}\left(\frac{v_0}{1 + t v_0} + \frac{v_1}{1 + t v_1}\right)\prod_{i=0}^2 (1 + t v_i)^{-1}\,\dd t,
\end{equation}
giving GAP benchmarks $F_2((4,2,1)/7) \approx 0.10051297$ and $F_2((5,2,1)/8) \approx 0.09077034$. For $(5,2,1)/8$, unique prime factorization of $5^{N_0} 2^{N_1}$ fixes the total level-$2$ count $N_2$ in every block; subtracting the observed bath count $h$ of $\ket{2}$ fixes $u_2 \in \{0, 1\}$, so the witness vanishes identically for all $n \ge 2$. For $(4,2,1)/7$ at $n = 2$, the collided block $\mathrm{Ran}(\Pi_{4/49}) = \mathrm{span}\{\ket{02}, \ket{11}, \ket{20}\}$ has weight $12/49$. Averaged over the Haar draw inside it, outcomes $\ket{\pm}$ occur with combined probability $2/3$ and leave Haar-uniform conditional states on $\mathrm{span}\{\ket{1}, \ket{2}\}$ (witness $1/6$), giving $(12/49)(2/3)(1/6) = 4/147 \approx 0.02721088$. At general $n \ge 2$, the product eigenvalues of $(4,2,1)/7$ are $2^k/7^n$ ($0 \le k \le 2n$). For each bath count $h \in \{0, \dots, n - 1\}$ of $\ket{2}$ ($m = n - 1 - h$ remaining bath sites) and exponent $k$, setting $s_0 = 2, s_1 = 1, s_2 = 0$ yields the unnormalized weights
\begin{equation}
W_{h,k}(i) = \binom{n - 1}{h}\binom{m}{j_i}\frac{2^{m + j_i}}{7^{n - 1}}\,\lambda_i, \qquad j_i = k - s_i - m \in \{0, \dots, m\},
\end{equation}
with $W_{h,k}(i) = 0$ outside $0 \le j_i \le m$. Setting $p_{h,k} = \sum_{i=0}^2 W_{h,k}(i)$ and $v_{h,k} = W_{h,k} / p_{h,k}$ ($p_{h,k} > 0$), the exact witness $\sum_{h,k:\,p_{h,k}>0} p_{h,k} F_2(v_{h,k})$ evaluates at representative system sizes to $0.04526599$ ($n = 3$), $0.06409148$ ($n = 5$), $0.08073661$ ($n = 10$), and $0.09012727$ ($n = 20$), with Fig.~2(a) displaying $n = 2, 3, 5, 8, 12, 16, 20$.

To isolate detector selectivity without altering either the target spectrum or the preparation blocks, we now tilt the basis $\mathcal{B}_0$ on the blocked spectrum $(5, 2, 1)/8$, establishing the full two-sided crossover including the intermediate regime $n\sin^2\theta_n = O(1)$.

\begin{corollary}[Tilted three-level readout and complete two-sided crossover]
\label{cor:S_weak_rotation}
Keep $\rho = \mathrm{diag}(5, 2, 1)/8$ and $\mathcal{B}_0 = (\ket{+}, \ket{-}, \ket{2})$ fixed. Let the real rotation $V_\theta$ send $\ket{+}$ to $\cos\theta\ket{+} + \sin\theta\ket{2}$ and $\ket{2}$ to $-\sin\theta\ket{+} + \cos\theta\ket{2}$ while fixing $\ket{-}$, and measure $\mathcal{B}_\theta = V_\theta \mathcal{B}_0$ on every bath site. For $0 \le t = \sin^2\theta \le 1/3$, both the worst-case error $E_n(\rho, \mathcal{B}_\theta)$ and the EIG witness gap obey the uniform two-sided scaling
\begin{equation}
\label{eq:S_qutrit_crossover}
\frac{v^2}{6\bigl[v + (n - 1)(9t/16 - 25 t^2/256)\bigr]} \le F_2(\lambda) - \mathbb{E}[F_2(V)] \le E_n(\rho, \mathcal{B}_\theta) \le \sqrt{2 b_n} + \frac{C'_\rho}{1 + n t},
\end{equation}
with $v = 7/64$ and finite constant $C'_\rho \ge 1$. Consequently, along any sequence $\theta_n$ obeying $0 \le \sin^2\theta_n \le 1/3$, universal weak convergence holds if and only if $n\sin^2\theta_n \to \infty$. Conversely, if $n\sin^2\theta_n \to 0$, the conditioned law of every exact-mean source approaches its $\theta = 0$ output, and the third-level witness of $\nu_n^{\mathrm{EIG}}$ obeys
\begin{equation}
\label{eq:S_weak_witness}
0 \le \bigl(\mathcal{T}_{\mathcal{B}_{\theta_n}^{\otimes(n-1)}}\nu_n^{\mathrm{EIG}}\bigr)(f_2) \le \min\!\left\{\frac{1}{4},\; \frac{9}{16}(n - 1)\sin^2\theta_n\right\} \longrightarrow 0.
\end{equation}
\end{corollary}

\begin{proof}
Under $\mathcal{B}_\theta$, indexing rows by input levels $i \in \{0, 1, 2\}$ (eigenvalues $\lambda_i$) and columns by outcomes $y \in \{+_\theta, -_\theta, 2_\theta\}$, the outcome probability matrix $[\bar{q}(y \mid \lambda_i)]$ equals
\begin{equation}
\label{eq:S_qutrit_qmat}
\bigl[\bar{q}(y \mid \lambda_i)\bigr] =
\begin{pmatrix}
(1 - t)/2 & 1/2 & t/2 \\
(1 - t)/2 & 1/2 & t/2 \\
t & 0 & 1 - t
\end{pmatrix}.
\end{equation}
At $t = 0$, the upper bound in Eq.~\eqref{eq:S_qutrit_crossover} holds immediately from $E_n \le 1 \le C'_\rho$. For $0 < t \le 1/3$, summing the three column minima gives $\vartheta_{\mathrm{spec}} = t + 0 + t/2 = \frac{3}{2}t > 0$. Applying Proposition~\ref{prop:S_common_overlap} with $\varepsilon_n = \kappa_n = 0$ and $[1 - (1 - 3t/2)^n]/(3nt/2) \le 2/(1 + nt)$ proves the upper bound in Eq.~\eqref{eq:S_qutrit_crossover}.

For the lower bound in Eq.~\eqref{eq:S_qutrit_crossover}, set $X_s = \mathbf{1}_{\{I_s = 2\}}$ ($\Pr(X_s = 1) = 1/8$, variance $v = 7/64$) and $B_s = \mathbf{1}_{\{Y_s = 2_\theta\}}$. Because $A_n$ determines the exact total level-$2$ count $N_2 = \sum_{s=1}^n X_s$, the statistic
\begin{equation}
D \equiv N_2 - \sum_{s=2}^n B_s = X_1 + \sum_{s=2}^n W_s, \qquad W_s \equiv X_s - B_s,
\end{equation}
is $(A_n, \mathbf{Y})$-measurable. Each bath term $W_s$ equals $+1$ with probability $(1/8)t = t/8$ and $-1$ with probability $(7/8)(t/2) = 7t/16$, giving $\mathbb{E}[W_s] = -5t/16$, $\mathbb{E}[W_s^2] = 9t/16$, and $\mathrm{Var}(W_s) = 9t/16 - 25t^2/256$. For the posterior $V_2 = \mathbb{E}[X_1 \mid A_n, \mathbf{Y}]$, the tower property gives $\mathrm{Cov}(V_2, D) = \mathrm{Cov}(X_1, D) = v$, so Cauchy-Schwarz yields
\begin{equation}
\mathrm{Var}(V_2) \ge \frac{v^2}{v + (n - 1)(9t/16 - 25t^2/256)}.
\end{equation}
Because $f_2(P) = \Tr(P_{\ket{2}}P) - [\Tr(P_{\ket{2}}P)]^2$ and exact mean consistency fixes $\mathbb{E}_V[G_{\mathrm{diag}(V)}(\Tr(P_{\ket{2}}P))] = \mathbb{E}[V_2] = \lambda_2 = G_\rho(\Tr(P_{\ket{2}}P))$, the witness gap equals $F_2(\lambda) - \mathbb{E}_V[F_2(V)] = \mathbb{E}_V[G_{\mathrm{diag}(V)}(u_2^2)] - G_\rho(u_2^2)$. Applying the scalar collision calculation of Corollary~\ref{cor:S_scalar_lower} with $a = (0, 0, 1)$ gives $F_2(\lambda) - \mathbb{E}_V[F_2(V)] \ge \mathrm{Var}(V_2)/6$, establishing Eq.~\eqref{eq:S_qutrit_crossover}.

For $n\sin^2\theta_n \to 0$ (restricting to the principal branch $\theta_n \in [-\pi/2, \pi/2]$ without changing the projective basis), couple the $\mathcal{B}_{\theta_n}$ and $\mathcal{B}_0$ measurements on any exact-mean joint law $\nu_n$ by applying $U = I_S \otimes (V_{\theta_n}^\dagger)^{\otimes(n-1)}$ to $\ket{\Psi}$ before measuring $\mathcal{B}_0$. Since $\rho$ has no coherence between $\ket{+}$ and $\ket{2}$, we have $\Tr(\rho V_{\theta_n}^\dagger) = 1 - w_*(1 - \cos\theta_n)$ with $w_* = \Tr[\rho(P_{\ket{+}} + P_{\ket{2}})] = 9/16$. Lemma~\ref{lem:S_cond_lip} and $d_{\mathrm{ray}}(P_\Psi, P_{U\Psi}) \le \norm{\Psi - U\Psi}$ yield
\begin{equation}
\label{eq:S_weak_rotation}
d_{\mathrm{BL}}\!\left(\mathcal{T}_{\mathcal{B}_{\theta_n}^{\otimes(n-1)}}\nu_n,\; \mathcal{T}_{\mathcal{B}_0^{\otimes(n-1)}}\nu_n\right) \le \sqrt{2\,\mathbb{E}\norm{\Psi - U\Psi}^2} = 2\sqrt{1 - \bigl[1 - w_*(1 - \cos\theta_n)\bigr]^{n - 1}} \le \sqrt{\frac{9}{4}(n - 1)}\,\abs{\sin\theta_n},
\end{equation}
using $1 - \cos\theta \le \sin^2\theta$ on $[-\pi/2, \pi/2]$. For $\nu_n^{\mathrm{EIG}}$, classifying each bath site as level $2$ whenever its outcome is $V_\theta\ket{2}$ gives total single-site misclassification probability
\begin{equation}
\frac{1}{8}\sin^2\theta + \frac{7}{8}\cdot\frac{1}{2}\sin^2\theta = \frac{9}{16}\sin^2\theta.
\end{equation}
By a union bound, the probability of any misclassification across all $n - 1$ bath sites is at most $\frac{9}{16}(n - 1)\sin^2\theta$. On the complementary error-free event, subtracting the estimated bath count from $N_2$ recovers $X_1$ exactly; clipping outside $\{0, 1\}$ gives a valid $(A_n, \mathbf{Y})$-measurable decision rule. Since $u_2(1 - u_2) \le \min(u_2, 1 - u_2)$ and $u \mapsto \min(u, 1 - u)$ is concave, $G_{\mathrm{diag}(V)}(f_2) \le \min(V_2, 1 - V_2)$. Taking expectation gives the minimum binary classification error, which cannot exceed the error of the explicit counting rule, proving Eq.~\eqref{eq:S_weak_witness}.

To evaluate the exact $\theta = 0.25$ rad curve in Fig.~2(a), retain the total occupations $\mathbf{N} = (N_0, N_1, N_2)$ ($\sum_i N_i = n$) and bath outcome count triple $\mathbf{c} = (c_+, c_-, c_2)$ ($\sum c_y = n - 1$). With outcome vectors $a = ((1 - t)/2, 1/2, t/2)$ for levels $\{0, 1\}$ and $b = (t, 0, 1 - t)$ for level $2$, define the generating-function coefficient
\begin{equation}
R_k(\mathbf{c}) = \begin{cases} [\mathbf{z}^{\mathbf{c}}]\,(a \cdot \mathbf{z})^{n - 1 - k}(b \cdot \mathbf{z})^k, & 0 \le k \le n - 1, \\ 0, & \text{otherwise}, \end{cases}
\end{equation}
extracting the coefficient of $z_+^{c_+} z_-^{c_-} z_2^{c_2}$ (zero for impossible counts). With multinomial block probability $P(\mathbf{N}) = \frac{n!}{N_0! N_1! N_2!}\lambda_0^{N_0}\lambda_1^{N_1}\lambda_2^{N_2}$, forming the unnormalized posterior weights
\begin{equation}
W_i(\mathbf{N}, \mathbf{c}) = P(\mathbf{N})\,\frac{N_i}{n}\,R_{N_2 - \mathbf{1}_{\{i=2\}}}(\mathbf{c}) \qquad (i = 0, 1, 2),
\end{equation}
and summing $w(\mathbf{N}, \mathbf{c}) = \sum_{i=0}^2 W_i(\mathbf{N}, \mathbf{c})$ evaluates the exact third-level witness to
\begin{equation}
\bigl(\mathcal{T}_{\mathcal{B}_\theta^{\otimes(n-1)}}\nu_n^{\mathrm{EIG}}\bigr)(f_2) = \sum_{\mathbf{N},\mathbf{c}:\,w > 0} w(\mathbf{N}, \mathbf{c})\,F_2\!\left(\frac{W(\mathbf{N}, \mathbf{c})}{w(\mathbf{N}, \mathbf{c})}\right).
\end{equation}
At $n = 2$, only the two blocks $\mathrm{span}\{\ket{i2}, \ket{2i}\}$ ($i = 0, 1$) of combined probability $7/32$ contribute. Within either block, outcomes $+_\theta$ and $2_\theta$ occur with probabilities $(1 + t)/4$ and $(2 - t)/4$, leaving two-level GAP states whose symmetry $g(p) = g(1 - p)$ (Sec.~\ref{sec:S5.1}) gives the closed-form check
\begin{equation}
\bigl(\mathcal{T}_{\mathcal{B}_\theta}\nu_2^{\mathrm{EIG}}\bigr)(f_2) = \frac{7}{64}\!\left[\frac{1 + t}{2}\,g\!\left(\frac{2 t}{1 + t}\right) + \left(1 - \frac{t}{2}\right)g\!\left(\frac{t}{2 - t}\right)\right].
\end{equation}
At $\theta = 0.25$ rad ($t = \sin^2(0.25) \approx 0.06120872$), the exact witness evaluates to $0.00746675$ ($n = 2$), $0.01413592$ ($n = 3$), $0.02518937$ ($n = 5$), $0.04404174$ ($n = 10$), and $0.06346053$ ($n = 20$).
\end{proof}

\textit{Spectral detuning drives the block-symmetry defect to its maximum $\kappa_n \to 1$.} Consider the detuned sequence $\rho_{h_n} = \mathrm{diag}(4 + h_n, 2, 1)/(7 + h_n)$ with $h_n = 1/n$ ($n \ge 2$) around the resonant reference $\rho_0 = \mathrm{diag}(4, 2, 1)/7$. Since $4 + 1/n = (4n + 1)/n$ has odd numerator $4n + 1 \ge 9$ coprime to both $2$ and $n$, it carries an odd prime factor dividing neither $2$ nor $n$. Unique prime factorization ensures that $(4 + 1/n)^{N_0} 2^{N_1}$ identifies all occupation counts $\mathbf{N} = (N_0, N_1, N_2)$ uniquely, splitting all merged blocks of $\rho_0^{\otimes n}$. Consequently, in the untilted basis $\mathcal{B}_0$, $\nu_n = \nu_n^{\mathrm{EIG}}(\rho_{h_n}^{\otimes n})$ yields zero third-level witness at every $n \ge 2$, remaining at distance at least $F_0 \equiv F_2((4,2,1)/7) \approx 0.100513$ from $G_{\rho_0}$, even though the joint mean error relative to $\rho_0^{\otimes n}$ vanishes,
\begin{equation}
1 - \sum_j \sqrt{p_j q_j} = \frac{1}{2}\sum_j \bigl(\sqrt{p_j} - \sqrt{q_j}\bigr)^2 = O(n^{-2}), \qquad \gamma_n \le \sqrt{1 - \left(\sum_j \sqrt{p_j q_j}\right)^{2n}} = O(n^{-1/2}) \longrightarrow 0,
\end{equation}
where $p$ and $q$ are the one-site eigenvalue vectors at $h = 0$ and $h = 1/n$.

In fact, the block-symmetry defect $\kappa_n = d_{\mathrm{BL}}(\nu_n, \bar{\nu}_n)$ relative to the merged blocks of $\rho_0^{\otimes n}$ converges to the maximal possible value $1$. Let $P_{\mathbf{N}}$ project onto the fixed-occupation subspace $\mathcal{H}_{\mathbf{N}}$ of dimension $d_{\mathbf{N}} = n!/(N_0! N_1! N_2!)$, and define the $1$-Lipschitz distance to the union of all occupation subspaces,
\begin{equation}
F(P_\psi) = \min_{\mathbf{N}} \sqrt{1 - \Tr(P_{\mathbf{N}} P_\psi)} = \sqrt{1 - \max_{\mathbf{N}} \Tr(P_{\mathbf{N}} P_\psi)} \in [0, 1].
\end{equation}
Every draw from $\nu_n$ lies inside a single $\mathcal{H}_{\mathbf{N}}$, so $\nu_n(F) = 0$. Under the resonant blockwise Haar average $\bar{\nu}_n$, each merged block $\Pi_k$ ($k = 2N_0 + N_1 \in \{0, \dots, 2n\}$, dimension $d_k = \sum_{\mathbf{N} \in k} d_{\mathbf{N}}$) distributes the random squared projections $Y_{\mathbf{N}} = \Tr(P_{\mathbf{N}} P_\psi)$ according to $\mathrm{Dirichlet}((d_{\mathbf{N}})_{\mathbf{N} \in k})$, with means $q_{\mathbf{N}\mid k} = d_{\mathbf{N}}/d_k$ and variance sum $\sum_{\mathbf{N} \in k} \mathrm{Var}(Y_{\mathbf{N}} \mid k) = (1 - \sum_{\mathbf{N} \in k} q_{\mathbf{N}\mid k}^2)/(d_k + 1) \le 1/(d_k + 1)$. Using $\max_{\mathbf{N}} Y_{\mathbf{N}} \le \max_{\mathbf{N}} q_{\mathbf{N}\mid k} + (\sum_{\mathbf{N} \in k}(Y_{\mathbf{N}} - q_{\mathbf{N}\mid k})^2)^{1/2}$ and Cauchy-Schwarz yields
\begin{equation}
\mathbb{E}_{\bar{\nu}_n}\!\left[\max_{\mathbf{N}} Y_{\mathbf{N}} \,\middle|\, K = k\right] \le \max_{\mathbf{N} \in k} q_{\mathbf{N}\mid k} + \frac{1}{\sqrt{d_k + 1}}.
\end{equation}
Replacing the detuned block law $\Pr_n(K = k)$ by the resonant block law $\Pr_0(K = k)$ shifts expectations of $[0, 1]$-valued functions by at most $\gamma_n$, and under $\rho_0^{\otimes n}$ we have $\Pr_0(K = k) q_{\mathbf{N}\mid k} = \Pr_0(\mathbf{N})$, giving
\begin{equation}
\mathbb{E}_{\bar{\nu}_n}\!\left[\max_{\mathbf{N}} Y_{\mathbf{N}}\right] \le 2\gamma_n + \sum_{k=0}^{2n} \max_{\mathbf{N} \in k} \Pr_0(\mathbf{N}) + \sqrt{b_n(\rho_0)}.
\end{equation}
For the fixed trinomial $\Pr_0$ with probabilities $(4/7, 2/7, 1/7)$, Stirling's bound gives $\max_{\mathbf{N}} \Pr_0(\mathbf{N}) = O(1/n)$. Inside the window $\abs{k - \mathbb{E}_0[K]} \le n^{2/3}$ (at most $2 n^{2/3} + 1$ terms), the sum is $O(n^{-1/3})$; outside it, bounding $\max_{\mathbf{N} \in k} \Pr_0(\mathbf{N}) \le \Pr_0(K = k)$ and applying Chebyshev's inequality gives at most $\mathrm{Var}_0(K)/n^{4/3} = O(n^{-1/3})$. Since $\sqrt{1 - x} \ge 1 - x$ on $[0, 1]$, we obtain $\bar{\nu}_n(F) \ge 1 - \mathbb{E}_{\bar{\nu}_n}[\max_{\mathbf{N}} Y_{\mathbf{N}}] \to 1$, proving
\begin{equation}
\label{eq:S_kappa_to_one}
1 \ge \kappa_n \ge \abs{\bar{\nu}_n(F) - \nu_n(F)} \longrightarrow 1.
\end{equation}
Thus vanishing spectral detuning can drive the block-symmetry defect to its maximum whenever distinct occupations of equal total energy remain unmixed, whereas preparations with both $\gamma_n \to 0$ and $\kappa_n \to 0$ relative to the merged blocks of $\rho_0^{\otimes n}$ still converge to $G_{\rho_0}$ by Eq.~\eqref{eq:S_single_coset_stab}.

\subsection{Single-site overlap test for varying local bases}
\label{sec:S4.3}

Evaluating $\mathcal{I}_n$ directly requires a joint distribution over $n$ sites. The following corollary reduces universal convergence at fixed finite rank to overlap probabilities on a single bath site, even when the repeated local basis $\mathcal{B}_n$ varies with $n$. Crucially, the proof preserves all exact integer relations in the multiplicative ratio group, including finite cyclic torsion factors in quotient groups such as parity obstructions.

\begin{corollary}[Single-site criterion for varying local bases]
\label{cor:S_moving_basis}
Suppose $\rho$ has finite rank and $k \ge 2$ distinct positive eigenvalues, and let $\mathcal{B}_n$ be a predetermined complete orthonormal single-site basis repeated on all $n - 1$ bath sites with sector channel $\bar{q}_n(y \mid \alpha)$. For each unordered pair of distinct positive eigenvalues $\{\alpha, \beta\}$, define the common mass and bottleneck generating weight
\begin{equation}
\label{eq:S_pairmass}
\omega_n(\alpha, \beta) = \sum_y \min\bigl\{p_\alpha \bar{q}_n(y \mid \alpha),\; p_\beta \bar{q}_n(y \mid \beta)\bigr\}, \qquad \omega_n^* = \max_{D} \min_{\{\alpha,\beta\} \in D} \omega_n(\alpha, \beta),
\end{equation}
where $D$ ranges over sets of unordered pairs whose ratios generate the multiplicative group $R = \langle\beta/\alpha : \alpha, \beta \in \mathrm{spec}_+(\rho)\rangle_\times$ of all positive eigenvalue ratios (inverses included). Then
\begin{equation}
\label{eq:S_moving_basis}
E_n(\rho, \mathcal{B}_n) \longrightarrow 0 \quad\Longleftrightarrow\quad n\omega_n^* \longrightarrow \infty.
\end{equation}
Whenever $\omega_n^* > 0$, the error obeys $E_n(\rho, \mathcal{B}_n) \le \sqrt{2 b_n} + O_\rho(1/(n\omega_n^*))$.
\end{corollary}

\begin{proof}
\textit{Sufficiency.} Fix any pair $\{\alpha, \beta\}$ with $\omega = \omega_n(\alpha, \beta) > 0$ and write $\ell_y = \min\{p_\alpha \bar{q}_n(y \mid \alpha),\, p_\beta \bar{q}_n(y \mid \beta)\}$, so $\sum_y \ell_y = \omega$. Augment each single-site pair $(K, Y)$ with a binary flag $F \in \{0, 1\}$ that marks the common probability mass shared by $\alpha$ and $\beta$. Set
\begin{equation}
\Pr(F = 1 \mid K = \gamma, Y = y) = \begin{cases} \ell_y / [p_\gamma \bar{q}_n(y \mid \gamma)], & \gamma \in \{\alpha, \beta\},\; p_\gamma \bar{q}_n(y \mid \gamma) > 0, \\ 0, & \text{otherwise}. \end{cases}
\end{equation}
Then the two disjoint single-site events $s = \{K = \alpha, F = 1\}$ and $t = \{K = \beta, F = 1\}$ carry equal probabilities $p_s = p_t = \omega$ with combined probability $p_{st} = 2\omega \in (0, 1]$, and under either event $Y$ follows the identical conditional distribution $\ell_y/\omega$ independently of $K$.

Draw $n$ independent triples $(K_1, Y_1, F_1), \dots, (K_n, Y_n, F_n)$ under $P_{\mathrm{iid}}$, let $N_s$ and $N_t$ count occurrences of $s$ and $t$, and form the count-weighted laws $P_s$ and $P_t$ with densities $\phi_s = N_s/(n\omega)$ and $\phi_t = N_t/(n\omega)$ as in Eq.~\eqref{eq:S_count_densities}. Thus $P_s$ forces one uniformly chosen site $R$ to satisfy $(K_R, F_R) = (\alpha, 1)$ while keeping the remaining $n - 1$ triples independent and identically distributed, and $P_t$ similarly forces $(K_R, F_R) = (\beta, 1)$. Apply one common stochastic map to both laws. Compute $A_n = \prod_{r=1}^n K_r$, pick one site $J$ uniformly from $\{r : F_r = 1\}$ (outputting a fixed dummy value on the $P_s$- and $P_t$-null event that no site has $F_r = 1$), delete $Y_J$, and output $(A_n, \tilde{\mathbf{Y}})$ where $\tilde{\mathbf{Y}}$ is a uniformly random permutation of the remaining $n - 1$ outcomes $(Y_r)_{r \neq J}$. Conditioned on $(R, (K_r, F_r)_{r=1}^n)$, all outcomes $Y_r$ on sites with $F_r = 1$ (including $r = R$) are independent draws from $\ell_y/\omega$ independent of all other outcomes. Deleting $Y_J$ therefore induces the exact same conditional distribution for $\tilde{\mathbf{Y}}$ as deleting $Y_R$, so this common map pushes $P_s$ forward to $Q_\alpha$ and $P_t$ forward to $Q_\beta$. By Hellinger data-processing contraction and the exact calculation of Eqs.~\eqref{eq:S_count_densities} through \eqref{eq:S_shift_H} with $p_s = p_t = \omega$ and $p_{st} = 2\omega$,
\begin{equation}
\label{eq:S_pair_H_omega}
\mathsf{H}^2(Q_\alpha, Q_\beta) \le \mathsf{H}^2(P_s, P_t) \le \frac{1 - (1 - 2\omega)^n}{n\omega} \le \frac{1}{n\omega}.
\end{equation}
For each generating set $D$, choose one finite word representing every ratio of two positive eigenvalues of $\rho$. Because there are finitely many generating sets and pairs at fixed finite rank, all word lengths are bounded by a constant depending only on $\rho$. Choosing a maximizing set $D$ and applying scaling invariance and the Hellinger triangle inequality bounds every pair distance by $\mathsf{H}(Q_\alpha, Q_\beta) = O_\rho((n\omega_n^*)^{-1/2})$. Applying Eq.~\eqref{eq:S_post_var_H} and Lemma~\ref{lem:S_taylor} proves $E_n(\rho, \mathcal{B}_n) \le \sqrt{2 b_n} + O_\rho(1/(n\omega_n^*)) \to 0$.

\textit{Necessity.} Suppose $n\omega_n^*$ fails to diverge, so $n\omega_n^* \le C < \infty$ along a subsequence. Extract a further subsequence on which the set $D_> = \{\{\alpha, \beta\} : \omega_n(\alpha, \beta) > \omega_n^*\}$ is constant. By maximality of $\omega_n^*$, the ratios from $D_>$ generate a proper subgroup $R_0 \subsetneq R$. Because $R/R_0$ is a nontrivial finitely generated abelian group, it possesses a nontrivial cyclic factor (finite or infinite), yielding a nontrivial unit-circle character $\chi : R \to S^1$ obeying $\chi|_{R_0} \equiv 1$ (sending a finite cyclic generator to a primitive root of unity, or an infinite cyclic generator to $-1$, and all other factors to $1$).

Fix a reference eigenvalue $\alpha_0 \in \mathrm{spec}_+(\rho)$ and define $h(\alpha) = \chi(\alpha/\alpha_0)$. Because the ratios $\alpha/\alpha_0$ generate $R$, $h$ is nonconstant on $\mathrm{spec}_+(\rho)$, so $v_h \equiv \mathrm{Var}(h(K_1)) = \mathbb{E}[\abs{h(K_1) - \mathbb{E}h(K_1)}^2] > 0$. For each outcome $y$, define the maximum-a-posteriori decoder $a(y) \in \arg\max_\alpha p_\alpha \bar{q}_n(y \mid \alpha)$ (breaking ties deterministically). Whenever $h(K) \neq h(a(Y))$, the true label contributes the smaller joint mass (or the common mass in a tie) for that outcome, and $\{\alpha, \beta\} \notin D_>$ since $h(\alpha) \neq h(\beta)$ implies $\beta/\alpha \notin R_0$. Summing over at most $\binom{k}{2}$ pairs bounds the single-site decoding error by
\begin{equation}
\Pr\bigl[h(K) \neq h(a(Y))\bigr] \le \sum_{\{\alpha,\beta\}:\,h(\alpha) \neq h(\beta)} \omega_n(\alpha, \beta) \le \binom{k}{2}\omega_n^*.
\end{equation}
Define the $(A_n, \mathbf{Y})$-measurable unit-modulus statistic
\begin{equation}
T(z) = \chi(A_n / \alpha_0^n)\prod_{s=2}^n \overline{h(a(Y_s))} = h(K_1)\prod_{s=2}^n h(K_s)\overline{h(a(Y_s))}.
\end{equation}
Each independent bath factor equals $1$ when $h(K_s) = h(a(Y_s))$ and lies within distance $2$ of $1$ otherwise, so its expectation has modulus at least $1 - 2\binom{k}{2}\omega_n^*$ (positive for large $n$ along the subsequence). Writing $h(K_1) = \sum_{i=1}^r h(\lambda_i)\mathbf{1}_{\{I_1 = i\}}$ gives $\mathbb{E}[h(K_1) \mid z] - \mathbb{E}h(K_1) = \sum_{i=1}^r h(\lambda_i)(V_i - \lambda_i)$, so $\abs{h(\lambda_i)} = 1$ and Cauchy-Schwarz imply
\begin{equation}
\mathbb{E}\abs{\mathbb{E}[h(K_1) \mid z] - \mathbb{E}h(K_1)}^2 \le r\,\mathbb{E}\norm{V - \lambda}_2^2 = r\mathcal{V}_n.
\end{equation}
By independence across sites, $\abs{T(z)} = 1$, and Cauchy-Schwarz,
\begin{equation}
v_h\!\left(1 - 2\binom{k}{2}\omega_n^*\right)^{n - 1} \le \abs{\mathbb{E}\bigl[(h(K_1) - \mathbb{E}h(K_1))\overline{T(z)}\bigr]} \le \sqrt{\mathbb{E}\abs{\mathbb{E}[h(K_1) \mid z] - \mathbb{E}h(K_1)}^2} \le \sqrt{r\mathcal{V}_n}.
\end{equation}
Along the subsequence where $n\omega_n^* \le C$, taking the limit inferior yields
\begin{equation}
\liminf_{n\to\infty}\sqrt{r\mathcal{V}_n} \ge \liminf_{n\to\infty} v_h\!\left(1 - \frac{2\binom{k}{2}C}{n}\right)^{n - 1} = v_h\,{\rm exp}\!\left[-2\binom{k}{2}C\right] > 0.
\end{equation}
Proposition~\ref{prop:S_universal_lower} therefore excludes $E_n(\rho, \mathcal{B}_n) \to 0$.
\end{proof}

\subsection{Exact convergence rate for varying local bases and the parity threshold}
\label{sec:S4.4}

Corollary~\ref{cor:S_moving_basis} determines when $E_n(\rho, \mathcal{B}_n) \to 0$, yet its upper bound $O_\rho(1/(n\omega_n^*))$ can be far looser than the true convergence rate whenever the last mass $\omega_n^*$ is needed only to erase a finite residue obstruction (such as parity) rather than to widen a continuous count direction. The following proposition gives the exact two-sided convergence order in terms of single-site probabilities alone.

\begin{proposition}[Exact rate law for varying local bases]
\label{prop:S_varying_rate}
Fix a finite-rank density operator $\rho$ with $k \ge 2$ distinct positive eigenvalues. Because $R = \langle\beta/\alpha : \alpha, \beta \in \mathrm{spec}_+(\rho)\rangle_\times \subset (\mathbb{R}_{>0}, \times)$ is a finitely generated torsion-free abelian group of rank $d \ge 1$, fix a $\mathbb{Z}$-basis of $R$ and a reference eigenvalue $\alpha_0 \in \mathrm{spec}_+(\rho)$ so that each $\alpha/\alpha_0$ maps to an integer coordinate vector $x_\alpha \in \mathbb{Z}^d$. For any predetermined local basis $\mathcal{B}_n$ (channel $\bar{q}_n$), sort the pairwise common masses $\omega_n(\alpha, \beta)$ of Eq.~\eqref{eq:S_pairmass} in nonincreasing order and let $u_n$ be the largest threshold such that the differences $\{x_\beta - x_\alpha : \omega_n(\alpha, \beta) \ge u_n\}$ span $\mathbb{Q}^d$ (taking $u_n = 0$ if all masses vanish). Let $H \le \mathbb{Z}^d$ be the finite-index subgroup generated over $\mathbb{Z}$ by all pairs obeying $\omega_n(\alpha, \beta) \ge u_n$, with finite quotient group $G = \mathbb{Z}^d / H$. For each nonconstant character $\chi : G \to S^1$ (lifted to $\mathbb{Z}^d$ via the quotient projection), define the single-site squared predictability
\begin{equation}
\label{eq:S_achi_def}
a_\chi \equiv \mathbb{E}_Y\!\left[\abs{\mathbb{E}[\chi(x_K) \mid Y]}^2\right] = \sum_{y:\,p_Y(y) > 0} \frac{\abs{\sum_\alpha p_\alpha \bar{q}_n(y \mid \alpha)\,\chi(x_\alpha)}^2}{\sum_\alpha p_\alpha \bar{q}_n(y \mid \alpha)} \in [0, 1],
\end{equation}
where $p_Y(y) = \sum_\alpha p_\alpha \bar{q}_n(y \mid \alpha)$. Then there exist positive constants $c_\rho, C_\rho$ depending only on $\rho$ (independent of $n$ and $\mathcal{B}_n$) such that for every $n \ge 2$,
\begin{equation}
\label{eq:S_varying_rate}
c_\rho\!\left(\frac{1}{1 + n u_n} + \max_{\chi \in \widehat{G} \setminus \{1\}} a_\chi^{n - 1}\right) \le E_n(\rho, \mathcal{B}_n) \le C_\rho\!\left(\frac{1}{1 + n u_n} + \max_{\chi \in \widehat{G} \setminus \{1\}} a_\chi^{n - 1}\right),
\end{equation}
with the maximum taken as $0$ whenever $G$ is trivial ($H = \mathbb{Z}^d$).
\end{proposition}

\begin{proof}
Because $\rho$ is fixed, there are only finitely many subsets of the $\binom{k}{2}$ unordered pairs of distinct eigenvalues, hence only finitely many possible rational-spanning subgroups $H \le \mathbb{Z}^d$ with uniformly bounded quotient size $\abs{G} \le D_{\max}(\rho) < \infty$. Because $b_n$ decays exponentially for fixed $\rho$, $\sqrt{2 b_n} = O_\rho(1/n) \le O_\rho((1 + n u_n)^{-1})$. By Proposition~\ref{prop:S_universal_lower}, it suffices to match the lower bound on $\mathcal{V}_n$ and the upper bound on $\max_{\alpha,\beta} \mathsf{H}^2(Q_\alpha, Q_\beta)$ for $n \ge 4$ (for $n \in \{2, 3\}$, both sides are bounded above and below by positive $\rho$-dependent constants via Eq.~\eqref{eq:S_Vn_lower} and $E_n \le 1$). Write $S_n = \sum_{s=1}^n x_{K_s} \in \mathbb{Z}^d$ (in bijection with $A_n$) and $S_{\mathrm{bath}} = \sum_{s=2}^n x_{K_s}$.

\textit{Lower bound.} First, consider the strict upper set $D_{>u_n} = \{\{\alpha, \beta\} : \omega_n(\alpha, \beta) > u_n\}$. By definition of $u_n$, the differences from $D_{>u_n}$ do not span $\mathbb{Q}^d$. Choose a nonzero linear functional $\ell : \mathbb{R}^d \to \mathbb{R}$ from a finite $\rho$-dependent catalog such that $\ell(x_\beta - x_\alpha) = 0$ on $D_{>u_n}$ while $v_\ell \equiv \mathrm{Var}(\ell(x_{K_1})) > 0$ (possible because all $x_\beta - x_\alpha$ span $\mathbb{Q}^d$). Let $a(y) \in \arg\max_\alpha p_\alpha \bar{q}_n(y \mid \alpha)$ be the single-site maximum-a-posteriori decoder, and form the $(S_n, \mathbf{Y})$-measurable statistic $D = \ell(S_n) - \sum_{s=2}^n \ell(x_{a(Y_s)}) = \ell(x_{K_1}) + \sum_{s=2}^n W_s$, where $W_s = \ell(x_{K_s}) - \ell(x_{a(Y_s)})$. Whenever $W_s \neq 0$, the pair $\{K_s, a(Y_s)\}$ lies outside $D_{>u_n}$ and contributes its smaller joint mass, giving $\Pr(W_s \neq 0) \le \binom{k}{2} u_n$. Writing $M_\ell = \max_{\alpha,\beta} \abs{\ell(x_\beta - x_\alpha)}$, we obtain $\mathrm{Var}(W_s) \le M_\ell^2 \binom{k}{2} u_n$ and $\mathrm{Var}(D) \le v_\ell + (n - 1) M_\ell^2 \binom{k}{2} u_n$. Because $\mathrm{Cov}(\mathbb{E}[\ell(x_{K_1}) \mid S_n, \mathbf{Y}], D) = v_\ell$, Cauchy-Schwarz yields
\begin{equation}
r M_\ell^2 \mathcal{V}_n \ge \mathrm{Var}\bigl(\mathbb{E}[\ell(x_{K_1}) \mid S_n, \mathbf{Y}]\bigr) \ge \frac{v_\ell^2}{v_\ell + (n - 1) M_\ell^2 \binom{k}{2} u_n} \gtrsim_\rho \frac{1}{1 + n u_n}.
\end{equation}

Second, take any nonconstant character $\chi \in \widehat{G} \setminus \{1\}$, set $v_\chi \equiv \mathrm{Var}(\chi(x_{K_1})) > 0$ and $m_\chi(y) = \mathbb{E}[\chi(x_K) \mid Y = y]$, and construct the $(S_n, \mathbf{Y})$-measurable statistic
\begin{equation}
T = \chi(S_n)\prod_{s=2}^n \overline{m_\chi(Y_s)} = \chi(x_{K_1})\prod_{s=2}^n \chi(x_{K_s})\overline{m_\chi(Y_s)}.
\end{equation}
Since $\abs{\chi} = 1$ and the bath pairs are independent and identically distributed, $\mathbb{E}[\abs{T}^2] = \prod_{s=2}^n \mathbb{E}[\abs{m_\chi(Y_s)}^2] = a_\chi^{n - 1}$. By the tower property at each bath site, $\mathbb{E}[\overline{\chi(x_{K_s})} m_\chi(Y_s)] = \mathbb{E}[\abs{m_\chi(Y_s)}^2] = a_\chi$, so $\mathbb{E}[(\chi(x_{K_1}) - \mathbb{E}\chi(x_{K_1}))\overline{T}] = v_\chi a_\chi^{n - 1}$. Applying Cauchy-Schwarz (trivial if $a_\chi = 0$) gives
\begin{equation}
(v_\chi a_\chi^{n - 1})^2 \le \mathbb{E}\abs{\mathbb{E}[\chi(x_{K_1}) \mid S_n, \mathbf{Y}] - \mathbb{E}\chi(x_{K_1})}^2\,\mathbb{E}[\abs{T}^2] \le r \mathcal{V}_n\,a_\chi^{n - 1},
\end{equation}
hence $\mathcal{V}_n \ge (v_\chi^2 / r)\,a_\chi^{n - 1}$. Combining both lower bounds via Proposition~\ref{prop:S_universal_lower} proves the lower inequality in Eq.~\eqref{eq:S_varying_rate}.

\textit{Upper bound.} If $u_n = 0$, then $(1 + n u_n)^{-1} = 1 \ge E_n$ trivially; assume therefore $u_n > 0$ and $n \ge 4$. Fix any pair $\alpha, \beta$ with translation $g = x_\beta - x_\alpha \in \mathbb{Z}^d$ and quotient residue $r_g = g + H \in G$. For any bath record $\mathbf{y} = (y_2, \dots, y_n)$, let $P_{\mathbf{y}} = \mathcal{L}(S_{\mathrm{bath}} \mid \mathbf{Y} = \mathbf{y})$ on $\mathbb{Z}^d$, so $\mathsf{H}^2(Q_\alpha, Q_\beta) = \mathbb{E}_{\mathbf{Y}}[\mathsf{H}^2(S_{g*} P_{\mathbf{Y}}, P_{\mathbf{Y}})]$. Decompose $P_{\mathbf{y}} = \sum_{c \in G} w_{\mathbf{y}}(c) P_{\mathbf{y}}^{(c)}$ across the disjoint cosets $c \in G = \mathbb{Z}^d / H$, where $w_{\mathbf{y}}(c) = \Pr(S_{\mathrm{bath}} \in c \mid \mathbf{Y} = \mathbf{y})$ and $P_{\mathbf{y}}^{(c)} = \mathcal{L}(S_{\mathrm{bath}} \mid \mathbf{Y} = \mathbf{y}, S_{\mathrm{bath}} \in c)$. Because distinct cosets have disjoint supports,
\begin{equation}
\mathsf{H}^2(S_{g*} P_{\mathbf{y}}, P_{\mathbf{y}}) = \mathsf{H}^2\bigl(w_{\mathbf{y}}(\cdot - r_g), w_{\mathbf{y}}(\cdot)\bigr) + \sum_{c \in G} \sqrt{w_{\mathbf{y}}(c) w_{\mathbf{y}}(c - r_g)}\,\mathsf{H}^2\bigl(S_{g*} P_{\mathbf{y}}^{(c - r_g)}, P_{\mathbf{y}}^{(c)}\bigr).
\end{equation}
For any $x, y \ge 0$, assuming $x \le y$ gives $x y - x^2 = x(y - x) \le \frac{1}{2}x^2 + \frac{1}{2}(y - x)^2$, hence $\sqrt{u v} \le \frac{3}{2}\min(u, v) + \frac{1}{2}(\sqrt{u} - \sqrt{v})^2$. Using $\mathsf{H}^2 \le 2$ on the second term therefore yields
\begin{equation}
\label{eq:S_minweight_split}
\mathsf{H}^2(S_{g*} P_{\mathbf{y}}, P_{\mathbf{y}}) \le 2\,\mathsf{H}^2\bigl(w_{\mathbf{y}}(\cdot - r_g), w_{\mathbf{y}}(\cdot)\bigr) + \frac{3}{2}\sum_{c \in G} \min\bigl\{w_{\mathbf{y}}(c),\, w_{\mathbf{y}}(c - r_g)\bigr\}\,\mathsf{H}^2\bigl(S_{g*} P_{\mathbf{y}}^{(c - r_g)}, P_{\mathbf{y}}^{(c)}\bigr).
\end{equation}

To bound the first term of Eq.~\eqref{eq:S_minweight_split}, compare $w_{\mathbf{y}}$ to the uniform distribution $\mathrm{Unif}_G$ on $G$ via the triangle inequality, $(\sqrt{u} - \abs{G}^{-1/2})^2 \le \abs{G}(u - \abs{G}^{-1})^2$, and finite-group Parseval's identity,
\begin{equation}
\mathsf{H}^2\bigl(w_{\mathbf{y}}(\cdot - r_g), w_{\mathbf{y}}(\cdot)\bigr) \le 4\,\mathsf{H}^2(w_{\mathbf{y}}, \mathrm{Unif}_G) \le 4\abs{G}\sum_{c \in G}\!\left(w_{\mathbf{y}}(c) - \frac{1}{\abs{G}}\right)^2 = 4\sum_{\chi \in \widehat{G} \setminus \{1\}} \prod_{s=2}^n \abs{m_\chi(y_s)}^2.
\end{equation}
Averaging over $\mathbf{Y}$ gives $4\sum_{\chi \neq 1} a_\chi^{n - 1} \le 4(\abs{G} - 1)\max_{\chi \neq 1} a_\chi^{n - 1}$.

To bound the second term of Eq.~\eqref{eq:S_minweight_split}, we construct a bounded-displacement coupling between any two nonempty residue-conditioned distributions $P_A^{(a)}$ and $P_A^{(a')}$ ($a, a' \in G$) on a subset of bath sites $A \subset \{2, \dots, n\}$ at fixed $\mathbf{y}_A$. Set $d_G = \abs{G}$, and draw independent sequences $X = (X_s)_{s \in A}$ and $X' = (X'_s)_{s \in A}$ from the product conditional law $\prod_{s \in A} \mathcal{L}(x_{K_s} \mid Y_s = y_s)$ conditioned on the event $\{S_A \in a,\, S'_A \in a'\}$, so that the sums $S_A = \sum_{s \in A} X_s$ and $S'_A = \sum_{s \in A} X'_s$ have exact marginals $P_A^{(a)}$ and $P_A^{(a')}$. Reveal the unordered pair $\{X_s, X'_s\}$ at every site $s \in A$. For each unequal pair type $\tau = \{u_\tau, v_\tau\}$ ($u_\tau \neq v_\tau$, at most $\binom{k}{2}$ types, with one fixed ordering), let $N_\tau$ count sites carrying type $\tau$ and let $B_\tau$ count occurrences of $(u_\tau, v_\tau)$, so $B'_\tau = N_\tau - B_\tau$ counts $(v_\tau, u_\tau)$. Reveal also every residue $r_\tau = B_\tau \bmod d_G$, and denote the revealed configuration by $\mathcal{E}$. Because $d_G(u_\tau - v_\tau) \in H$ for every $\tau$, $\mathcal{E}$ already determines both cosets $S_A + H$ and $S'_A + H$. Conditioning on $\{S_A \in a,\, S'_A \in a'\}$ together with $\mathcal{E}$ therefore coincides with conditioning the unconditioned product law solely on $\mathcal{E}$. Under this conditioning, the individual orientations across sites are fair coins, so the conditional marginal law of $(B_\tau)_\tau$ given $\mathcal{E}$ is a product of independent $\mathrm{Binomial}(N_\tau, 1/2)$ variables restricted to $r_\tau \pmod{d_G}$, while by binomial symmetry $N_\tau - B_\tau$ gives the conditional marginal law of $(B'_\tau)_\tau$ given $\mathcal{E}$ as a product of independent $\mathrm{Binomial}(N_\tau, 1/2)$ variables restricted to $r'_\tau = (N_\tau - r_\tau) \bmod d_G$.

Fix one type $\tau$ and write $r'_\tau \equiv r_\tau + \delta_\tau \pmod{d_G}$ with $0 \le \delta_\tau < d_G$. Along the arithmetic progression $x_m = r_\tau + m d_G$, the binomial ratio
\begin{equation}
\frac{\binom{N_\tau}{x_m + \delta_\tau}}{\binom{N_\tau}{x_m}} = \prod_{j=0}^{\delta_\tau - 1}\frac{N_\tau - x_m - j}{x_m + j + 1}
\end{equation}
is nonincreasing in $m$ (on $[0, \infty]$ including boundary zeros), giving the monotone likelihood ratio property and hence stochastic dominance $B'_\tau \le_{\mathrm{st}} B_\tau + \delta_\tau$ between the two conditional marginals. Exchanging roles with shift $d_G - \delta_\tau$ similarly gives $B_\tau - (d_G - \delta_\tau) \le_{\mathrm{st}} B'_\tau$. Replacing the original anticorrelated counts $(B_\tau, N_\tau - B_\tau)$ conditionally on $\mathcal{E}$ by independent quantile-coupled pairs $(\tilde{B}_\tau, \tilde{B}'_\tau)$ (using one common $\mathrm{Uniform}(0, 1)$ variable for each type $\tau$) preserves both conditional marginals given $\mathcal{E}$ identically while ensuring $\abs{\tilde{B}'_\tau - \tilde{B}_\tau} \le d_G$ almost surely. Letting $C_0$ be the sum over equal-pair sites, the reconstructed sums
\begin{equation}
\tilde{S}_A = C_0 + \sum_\tau \bigl[N_\tau v_\tau + \tilde{B}_\tau(u_\tau - v_\tau)\bigr], \qquad \tilde{S}'_A = C_0 + \sum_\tau \bigl[N_\tau v_\tau + \tilde{B}'_\tau(u_\tau - v_\tau)\bigr]
\end{equation}
preserve the exact marginals $P_A^{(a)}$ and $P_A^{(a')}$ after averaging over $\mathcal{E}$, and their difference $\tilde{S}'_A - \tilde{S}_A = \sum_\tau (\tilde{B}'_\tau - \tilde{B}_\tau)(u_\tau - v_\tau)$ lies almost surely in the symmetric finite set
\begin{equation}
\Delta_{\mathrm{fin}} = \left\{\sum_\tau c_\tau (u_\tau - v_\tau) : c_\tau \in \mathbb{Z},\; \abs{c_\tau} \le d_G\right\} \subset \mathbb{Z}^d,
\end{equation}
which depends only on $\rho$.

Now partition the $n - 1 \ge 3$ bath sites into two halves $A$ and $B$ of sizes $m_A = \lfloor (n - 1)/2 \rfloor \ge 1$ and $m_B = \lceil (n - 1)/2 \rceil \ge 2$. Fix one coset representative $g_c \in \mathbb{Z}^d$ for each $c \in G$ (with $g_0 = 0$) and form the finite subgroup-translation set
\begin{equation}
H_{\mathrm{fin}} = \bigl\{x + g_c \in H : x \in \Delta_{\mathrm{fin}},\; c \in G\bigr\} \cup \bigl\{x + g - g_c \in H : x \in \Delta_{\mathrm{fin}},\; c \in G\bigr\},
\end{equation}
which depends only on $\rho$. For each $c \in G$ with $w_{\mathbf{y}}(c) > 0$ and $w_{\mathbf{y}}(c - r_g) > 0$, decompose $P_{\mathbf{y}}^{(c)} = \sum_{a \in G} p_c(a)\,(P_A^{(a)} * P_B^{(c - a)})$ and $P_{\mathbf{y}}^{(c - r_g)} = \sum_{a' \in G} q_c(a')\,(P_A^{(a')} * P_B^{(c - r_g - a')})$, where $p_c(a) = w_A(a) w_B(c - a)/w_{\mathbf{y}}(c)$ and $q_c(a') = w_A(a') w_B(c - r_g - a')/w_{\mathbf{y}}(c - r_g)$. Applying joint convexity of $\mathsf{H}^2$ to the product coupling $p_c(a) q_c(a')$, splitting $g = g_1 + g_2$ with $g_1 = g_{a - a'}$ and $g_2 = g - g_1$, and applying the Hellinger triangle inequality through the intermediate convolution $P_A^{(a)} * S_{g_2*} P_B^{(c - r_g - a')}$ gives
\begin{align}
\mathsf{H}^2\bigl(S_{g*} P_{\mathbf{y}}^{(c - r_g)}, P_{\mathbf{y}}^{(c)}\bigr)
&\le 2\sum_{a,a' \in G} p_c(a) q_c(a')\,\mathsf{H}^2\bigl(S_{g_1*} P_A^{(a')} * P_B^{(c - r_g - a')},\; P_A^{(a)} * P_B^{(c - r_g - a')}\bigr) \nonumber \\
&\quad + 2\sum_{a,a' \in G} p_c(a) q_c(a')\,\mathsf{H}^2\bigl(P_A^{(a)} * S_{g_2*} P_B^{(c - r_g - a')},\; P_A^{(a)} * P_B^{(c - a)}\bigr).
\end{align}
In the first sum, couple $P_A^{(a)}$ and $P_A^{(a')}$ by our bounded-displacement coupling $(\tilde{S}_A, \tilde{S}'_A)$ so that $D_A \equiv (\tilde{S}'_A + g_1) - \tilde{S}_A \in H_{\mathrm{fin}}$, and absorb $D_A$ into the independent second factor $P_B^{(c - r_g - a')}$; joint convexity and translation invariance bound each term by $\sum_{h \in H_{\mathrm{fin}}} \mathsf{H}^2(S_{h*} P_B^{(c - r_g - a')}, P_B^{(c - r_g - a')})$. Symmetrically, in the second sum, coupling $P_B^{(c - a)}$ and $P_B^{(c - r_g - a')}$ yields $D_B \equiv (\tilde{S}'_B + g_2) - \tilde{S}_B \in H_{\mathrm{fin}}$, which is absorbed into $P_A^{(a)}$ to bound each term by $\sum_{h \in H_{\mathrm{fin}}} \mathsf{H}^2(S_{h*} P_A^{(a)}, P_A^{(a)})$. Now multiply by $\min\{w_{\mathbf{y}}(c), w_{\mathbf{y}}(c - r_g)\}$ and sum over $c \in G$. For the $B$-terms, use $\min \le w_{\mathbf{y}}(c - r_g)$ to cancel the denominator of $q_c(a')$, sum $p_c(a)$ over $a$ to $1$, and sum $w_A(a')$ over $a'$ at fixed $b' = c - r_g - a'$ to $1$, obtaining
\begin{equation}
\sum_{h \in H_{\mathrm{fin}}} \sum_{b' \in G} w_B(b')\,\mathsf{H}^2\bigl(S_{h*} P_B^{(b')}, P_B^{(b')}\bigr) = \sum_{h \in H_{\mathrm{fin}}} \mathsf{H}^2(S_{h*} P_B, P_B),
\end{equation}
where the equality holds because every $h \in H_{\mathrm{fin}} \subset H$ preserves every coset $b' \in G$. Using $\min \le w_{\mathbf{y}}(c)$ symmetrically recombines the $A$-terms into $\sum_{h \in H_{\mathrm{fin}}} \mathsf{H}^2(S_{h*} P_A, P_A)$. Finally, average over $\mathbf{Y}$ and express each $h \in H_{\mathrm{fin}}$ as a bounded-length word of generators from $H$ (each having common mass at least $u_n$). Applying Eq.~\eqref{eq:S_pair_H_omega} to the $(m + 1)$-site system formed by site $1$ and a half-bath of size $m \in \{m_A, m_B\}$ (which satisfies $m + 1 \ge \lfloor (n - 1)/2 \rfloor + 1 \ge n/2$ for all $n \ge 4$) bounds each generator shift by $\min\{2, 1/[(m + 1) u_n]\} \le \min\{2, 2/(n u_n)\} \le 4/(1 + n u_n)$. Applying the Hellinger triangle inequality bounds the averaged second term of Eq.~\eqref{eq:S_minweight_split} by $O_\rho((1 + n u_n)^{-1})$. Combining with the character bound and Lemma~\ref{lem:S_taylor} proves Eq.~\eqref{eq:S_varying_rate}.
\end{proof}

\textit{Outer-level mixing and exact parity threshold $c = 7/18$ on $(4, 2, 1)/7$.} Take $\rho = \mathrm{diag}(4, 2, 1)/7$ with integer exponents $x = (2, 1, 0)$ (so $R = \{2^m : m \in \mathbb{Z}\} \cong \mathbb{Z}$). Mix the outer levels $\ket{0}, \ket{2}$ into $\ket{\pm_{02}} = (\ket{0} \pm \ket{2})/\sqrt{2}$ and tilt $\ket{+_{02}}$ toward $\ket{1}$ by angle $\theta$ ($0 \le t = \sin^2\theta \le 1/5$), forming the basis
\begin{equation}
\mathcal{B}_\theta^{\mathrm{par}} = \bigl\{\cos\theta\ket{+_{02}} + \sin\theta\ket{1},\; -\sin\theta\ket{+_{02}} + \cos\theta\ket{1},\; \ket{-_{02}}\bigr\}.
\end{equation}
The channel rows for levels $(0, 1, 2)$ are $((1 - t)/2, t/2, 1/2)$, $(t, 1 - t, 0)$, and $((1 - t)/2, t/2, 1/2)$, giving pairwise common masses $\omega(\{0, 2\}) = 1/7$, $\omega(\{0, 1\}) = 4t/7$, and $\omega(\{1, 2\}) = 5t/14$. Hence $u_n = 1/7$ spans $\mathbb{Q}$ with $H = 2\mathbb{Z}$ and parity quotient $G = \mathbb{Z}/2\mathbb{Z}$, whose sole nonconstant character is $\chi(m) = (-1)^m$. For the three outcomes $y = 1, 2, 3$, the even- and odd-exponent joint masses $(e_y, o_y)$ are $(5(1 - t)/14, 4t/14)$, $(5t/14, 4(1 - t)/14)$, and $(5/14, 0)$, respectively. Evaluating Eq.~\eqref{eq:S_achi_def} yields
\begin{equation}
1 - a_\chi = 1 - \sum_{y=1}^3 \frac{(e_y - o_y)^2}{e_y + o_y} = \sum_{y=1}^3 \frac{4 e_y o_y}{e_y + o_y} = \frac{360 t(1 - t)}{7(5 - t)(4 + t)} = \frac{18}{7}\,t + O(t^2).
\end{equation}
Under the shrinking-angle schedule $t_n = \sin^2\theta_n = c(\ln n)/n$ with fixed $c > 0$, we have $a_\chi^{n - 1} = n^{-18c/7}[1 + o(1)]$, so Proposition~\ref{prop:S_varying_rate} gives
\begin{equation}
E_n(\rho, \mathcal{B}_{\theta_n}^{\mathrm{par}}) \asymp \frac{1}{n} + n^{-18c/7},
\end{equation}
which attains the optimal $O(1/n)$ convergence rate for $c \ge 7/18$. By contrast, under the exact same schedule $t_n = c(\ln n)/n$, the tilted nonresonant $(5, 2, 1)/8$ detector of Corollary~\ref{cor:S_weak_rotation} has $u_n \asymp t_n$ and trivial quotient, giving only logarithmic decay $E_n \asymp 1/\ln n$.

\subsection{Rank-independent Hellinger criterion and growing-rank threshold}
\label{sec:S4.5}

To handle arbitrary infinite-rank targets, spectra approaching rank loss, and sequences of targets whose rank grows with $n$, we replace the unbounded relative entropy $\mathcal{I}_n$ by the bounded classical Hellinger divergence
\begin{equation}
\label{eq:S_DH_def}
\mathcal{D}_n^{\mathrm{H}} \equiv \mathbb{E}_V\!\left[\sum_i \bigl(\sqrt{V_i} - \sqrt{\lambda_i}\bigr)^2\right] = \mathsf{H}^2(P_{I_1, A_n, \mathbf{Y}}, P_{I_1} P_{A_n, \mathbf{Y}}) \in [0, 2].
\end{equation}

\begin{theorem}[Rank-independent Hellinger convergence criterion]
\label{thm:S_hellinger_criterion}
For every density operator $\rho$ on a separable complex Hilbert space and every predetermined complete orthonormal local bath basis $\mathcal{B}$ repeated on $n - 1$ bath sites ($n \ge 2$),
\begin{equation}
\label{eq:S_hellinger_sandwich}
\frac{\pi}{8}\,\mathcal{D}_n^{\mathrm{H}} \le E_n(\rho, \mathcal{B}) \le r_n(\rho) + \sqrt{2\,\mathcal{D}_n^{\mathrm{H}}},
\end{equation}
where the radial Gaussian coupling error $r_n(\rho)$ satisfies $r_n(\rho) \le \sqrt{2 b_n}$ for every $\rho$ and obeys the spectrum-uniform bound
\begin{equation}
\label{eq:S_unif_radial}
\sup_\rho r_n(\rho) \le \frac{C}{\sqrt{n}}
\end{equation}
for an absolute constant $C < \infty$. Consequently, along any sequence of targets $\rho_n$ and predetermined local bases $\mathcal{B}_n$,
\begin{equation}
E_n(\rho_n, \mathcal{B}_n) \longrightarrow 0 \quad\Longleftrightarrow\quad \mathcal{D}_n^{\mathrm{H}} \longrightarrow 0.
\end{equation}
\end{theorem}

\begin{proof}
For a pure target, $\mathcal{D}_n^{\mathrm{H}} = E_n = 0$ identically; assume $\rho$ is mixed with positive eigenvalues $\{\lambda_i\}$ and eigenvectors $\{\ket{i}\}$.

\textit{Lower bound.} Define the test function
\begin{equation}
f_\lambda(P_\psi) \equiv \left(\sum_i \sqrt{\lambda_i}\abs{\braket{i}{\psi}}\right)^2 = \sup_{\{\phi_i\}} \Tr(P_{\ket{\phi}} P_\psi), \qquad \ket{\phi} = \sum_i \sqrt{\lambda_i}\,{\rm exp}(i\phi_i)\ket{i}.
\end{equation}
Because every unit vector $\ket{\phi}$ yields a $1$-Lipschitz function $P \mapsto \Tr(P_{\ket{\phi}} P) \in [0, 1]$ in $d_{\mathrm{ray}}$, taking the supremum over phases $\{\phi_i\}$ preserves $0 \le f_\lambda \le 1$ and $\mathrm{Lip}(f_\lambda) \le 1$. Under $G_{\mathrm{diag}(v)}$ with $Z_v = \sum_i \sqrt{v_i}\,g_i\ket{i}$, the GAP weight cancels $\norm{Z_v}^2$ and Tonelli's theorem (for nonnegative summands, valid at infinite rank) gives
\begin{equation}
G_{\mathrm{diag}(v)}(f_\lambda) = \mathbb{E}\!\left[\left(\sum_i \sqrt{\lambda_i v_i}\abs{g_i}\right)^2\right] = \left(1 - \frac{\pi}{4}\right)\sum_i \lambda_i v_i + \frac{\pi}{4}\left(\sum_i \sqrt{\lambda_i v_i}\right)^2,
\end{equation}
using $\mathbb{E}[\abs{g_i}^2] = 1$ and $\mathbb{E}[\abs{g_i}] = \sqrt{\pi}/2$. Setting $A(v, \lambda) = \sum_i \sqrt{\lambda_i v_i} \in [0, 1]$ and averaging over $V$ ($\mathbb{E}[V] = \lambda$) cancels the linear term and gives
\begin{equation}
G_\rho(f_\lambda) - \mu_n^{\mathrm{EIG}}(f_\lambda) = \frac{\pi}{4}\,\mathbb{E}_V\bigl[1 - A(V, \lambda)^2\bigr] \ge \frac{\pi}{4}\,\mathbb{E}_V\bigl[1 - A(V, \lambda)\bigr] = \frac{\pi}{8}\,\mathcal{D}_n^{\mathrm{H}},
\end{equation}
using $1 - A^2 = (1 + A)(1 - A) \ge 1 - A$ and $\mathsf{H}^2(V, \lambda) = 2[1 - A(V, \lambda)]$.

\textit{Upper bound and spectrum-uniform radial estimate.} For any exact-mean, block-invariant preparation $\nu_n$, Gaussianizing $\Psi_n$ to $Z$ leaves $\mathbb{E}_{W,\mathbf{Y}}[G_{\mathrm{diag}(U)}]$ with $U = \mathbb{E}[V \mid W, \mathbf{Y}]$. By joint convexity of $\mathsf{H}^2$, Lemma~\ref{lem:S_gap_cont}, and Jensen's inequality,
\begin{equation}
d_{\mathrm{BL}}\!\left(\mathbb{E}_{W,\mathbf{Y}}[G_{\mathrm{diag}(U)}], G_\rho\right) \le \sqrt{2\,\mathbb{E}[\mathsf{H}^2(U, \lambda)]} \le \sqrt{2\,\mathbb{E}[\mathsf{H}^2(V, \lambda)]} = \sqrt{2\,\mathcal{D}_n^{\mathrm{H}}}.
\end{equation}
It remains to bound the radial Gaussianization error $r_n(\rho) \equiv \sup_{\nu_n} d_{\mathrm{BL}}(\mathcal{T}_{\mathcal{B}^{\otimes(n-1)}}\nu_n, \mathbb{E}_{W,\mathbf{Y}}[G_{\mathrm{diag}(U)}])$ uniformly over all mixed $\rho$.

In Case~A ($\lambda_{\max} \le 3/4$), we have $\Tr(\rho^2) \le \lambda_{\max} \le 3/4$, so Eq.~\eqref{eq:S_bn_submult} gives $b_2 \le 7/8$ and $r_n(\rho) \le \sqrt{2 b_n} \le \sqrt{2}(7/8)^{\lfloor n/2 \rfloor/2} = O(n^{-1/2})$ uniformly.

In Case~B ($q \equiv \lambda_{\max} > 3/4$, $p \equiv 1 - q \in (0, 1/4)$), the largest eigenvalue $q$ is nondegenerate (with eigenvector $\ket{0}$) and the top spectral block $\Pi_{q^n} = P_{\ket{0}}^{\otimes n}$ is one dimensional. Let $\tilde{Z}$ be the intermediate vector obtained by applying Gaussian radial rescaling to all blocks $a \neq q^n$ while keeping the top block $\Pi_{q^n}$ unchanged. Since every distinct eigenvalue $a \neq q^n$ of $\rho^{\otimes n}$ has at least one non-$\ket{0}$ factor, summing over all possible products of the smaller eigenvalues (allowing overcounting) gives
\begin{equation}
\mathbb{E}\left[\norm{\Psi_n - \tilde{Z}}^2\right] \le \sum_{a \neq q^n} a \le \sum_{j=1}^n q^{n - j} p^j \le \frac{p q^{n - 1}}{1 - p/q} \le \frac{3}{2} p q^{n - 1}.
\end{equation}
By Eq.~\eqref{eq:S_step4}, replacing $\Psi_n$ by $\tilde{Z}$ shifts any centered $1$-Lipschitz test by at most $\sqrt{3 p q^{n - 1}}$.

Now pass from $\tilde{Z}$ to the fully Gaussian vector $Z$ by rescaling only the one-dimensional top block $\Pi_{q^n}$ by an independent normalized radius $\sqrt{x_0}$ ($x_0 \sim \mathrm{Exp}(1)$). Because $\mathbb{E}[\norm{\tilde{Z}}^2] = \mathbb{E}[\norm{Z}^2] = 1$, shifting any $1$-Lipschitz test $f$ by $-f(P_{\ket{0}})$ leaves the expectation difference unchanged and anchors $f(P_{\ket{0}}) = 0$, so $\abs{f(P_x)} \le d_{\mathrm{ray}}(P_x, P_{\ket{0}}) = \norm{v}/\norm{x}$ when $x = a\ket{0} + v$ ($v \perp \ket{0}$). Modifying only the top block transforms each system branch from $x_{\mathbf{y}} = a_{\mathbf{y}}\ket{0} + v_{\mathbf{y}}$ to $x'_{\mathbf{y}} = a'_{\mathbf{y}}\ket{0} + v_{\mathbf{y}}$, keeping the orthogonal component $v_{\mathbf{y}}$ identical. For any $x = a\ket{0} + v$ and $x' = a'\ket{0} + v$ with $\norm{x} \ge \norm{x'} > 0$, direct expansion gives the exact identity
\begin{equation}
\norm{x}^2\norm{x'}^2 - \abs{\braket{x}{x'}}^2 = (\abs{a}^2 + \norm{v}^2)(\abs{a'}^2 + \norm{v}^2) - \abs{a^* a' + \norm{v}^2}^2 = \norm{v}^2\abs{a - a'}^2,
\end{equation}
whence $d_{\mathrm{ray}}(P_x, P_{x'}) = \norm{v}\abs{a - a'}/(\norm{x}\norm{x'})$. Writing $B_f(x) - B_f(x') = (\norm{x}^2 - \norm{x'}^2)f(P_x) + \norm{x'}^2[f(P_x) - f(P_{x'})]$ and using $\norm{x} + \norm{x'} \le 2\norm{x}$ and $\norm{x'} \le \norm{x}$ yields
\begin{equation}
\label{eq:S_anchor_Bf}
\abs{B_f(x) - B_f(x')} \le 2\norm{v}\abs{a - a'} + \frac{\norm{x'}}{\norm{x}}\norm{v}\abs{a - a'} \le 3\norm{v}\abs{a - a'},
\end{equation}
which also holds directly when $x' = 0$ (since then $v = 0$). Summing Eq.~\eqref{eq:S_anchor_Bf} over $\mathbf{y}$ and applying Cauchy-Schwarz and Parseval's identity (noting $\mathbb{E}[\sum_{\mathbf{y}} \norm{v_{\mathbf{y}}}^2] = \Tr[(I - P_{\ket{0}})\rho] = p$ and $\mathbb{E}[\sum_{\mathbf{y}} \abs{a_{\mathbf{y}} - a'_{\mathbf{y}}}^2] = \mathbb{E}[\norm{\tilde{Z} - Z}^2] \le \mathbb{E}[W_{q^n}] = q^n$) gives
\begin{equation}
\abs{\mathbb{E}\!\left[\sum_{\mathbf{y}} B_f(x_{\mathbf{y}})\right] - \mathbb{E}\!\left[\sum_{\mathbf{y}} B_f(x'_{\mathbf{y}})\right]} \le 3\sqrt{p q^n}.
\end{equation}
Combining both stages, since $q > 3/4$ implies $\sqrt{3/q} + 3 < 5$ and $q = 1 - p \le {\rm exp}(-p)$, we obtain
\begin{equation}
\label{eq:S_radial_unif_p}
r_n(\rho) \le \sqrt{3 p q^{n - 1}} + 3\sqrt{p q^n} \le 5\sqrt{p}\,{\rm exp}\!\left(-\frac{n p}{2}\right) \le \frac{5}{\sqrt{e n}},
\end{equation}
using $u\,{\rm exp}(-u) \le e^{-1}$ for $u \ge 0$. Combining Cases~A and B proves Eq.~\eqref{eq:S_unif_radial} and Theorem~\ref{thm:S_hellinger_criterion}.
\end{proof}

\begin{corollary}[Sharp growing-rank threshold for nonresonant spectra]
\label{cor:S_growing_rank}
Let $\rho_n$ be a sequence of density operators of positive rank $r_n \ge 2$ whose positive eigenvalues satisfy $c/r_n \le \lambda_i \le C/r_n$ for fixed constants $0 < c \le C < \infty$ and exhibit no accidental product collisions beyond permutations (so the numerical product eigenvalue $A_n$ determines the empirical occupation counts $(N_1, \dots, N_{r_n})$ uniquely). Measuring every bath site in a discrete Fourier basis $\mathcal{F}_n$ on $\mathrm{supp}(\rho_n)$ yields
\begin{equation}
E_n(\rho_n, \mathcal{F}_n) \longrightarrow 0 \quad\Longleftrightarrow\quad r_n = o(n).
\end{equation}
\end{corollary}

\begin{proof}
Under $\mathcal{F}_n$, the bath record is independent of $(I_1, \dots, I_n)$, while $A_n$ determines $(N_1, \dots, N_{r_n}) \sim \mathrm{Multinomial}(n, \lambda)$, giving $V_i = N_i/n$ by exchangeability. For the upper bound, $(\sqrt{x} - \sqrt{y})^2 \le (x - y)^2/y$ yields
\begin{equation}
\mathcal{D}_n^{\mathrm{H}} \le \sum_{i=1}^{r_n} \frac{\mathrm{Var}(N_i/n)}{\lambda_i} = \sum_{i=1}^{r_n} \frac{1 - \lambda_i}{n} = \frac{r_n - 1}{n},
\end{equation}
so $r_n = o(n)$ forces $E_n \to 0$ by Theorem~\ref{thm:S_hellinger_criterion}. Conversely, retaining only the event $\{N_i = 0\}$ in each summand of Eq.~\eqref{eq:S_DH_def} gives
\begin{equation}
\mathcal{D}_n^{\mathrm{H}} \ge \sum_{i=1}^{r_n} \lambda_i\,\Pr(N_i = 0) = \sum_{i=1}^{r_n} \lambda_i (1 - \lambda_i)^n \ge \left(1 - \frac{C}{r_n}\right)^n
\end{equation}
whenever $r_n > C$. If $r_n/n$ stays bounded below by $\delta > 0$ along a subsequence, then $\liminf \mathcal{D}_n^{\mathrm{H}} \ge {\rm exp}(-C/\delta) > 0$, excluding $E_n \to 0$ by Theorem~\ref{thm:S_hellinger_criterion}.
\end{proof}

\textit{Necessity of fixed rank in single-observable certification (Eq.~(5) of the main text).} Take the comparable nonresonant sequence of Corollary~\ref{cor:S_growing_rank} with $r_n = n^2$ under $\nu_n^{\mathrm{EIG}}$ and Fourier readout. By Corollary~\ref{cor:S_growing_rank}, $\mathcal{D}_n^{\mathrm{H}} \ge (1 - C/n^2)^n \to 1$, so $E_n$ remains bounded away from zero and $\mu_n^{\mathrm{EIG}}$ does not converge to $G_{\rho_n}$. Nevertheless, for any probability vector $v$, Cauchy-Schwarz and $\sum_i v_i^2 X_i^2 \le (\sum_i v_i X_i)\sqrt{\sum_i v_i^2 X_i^2}$ give $F_{\mathrm{agr}}(v) \le \frac{1}{2}\mathbb{E}[\sqrt{\sum_i v_i^2 X_i^2}] \le \frac{1}{2}\sqrt{2\sum_i v_i^2}$. For $V_i = N_i/n$, we have $\mathbb{E}[\sum_i V_i^2] = 1/n + (1 - 1/n)\sum_i \lambda_i^2 = O(1/n)$, so $0 \le \Delta_n \le \mathbb{E}[F_{\mathrm{agr}}(V)] = O(n^{-1/2}) \to 0$. Thus vanishing of the two-copy agreement gap certifies full-ensemble convergence at any fixed finite or countable rank, but does not suffice when the effective rank grows faster than $n$.

\section{Qubit Benchmarks, Uniform Scaling, and Estimators}
\label{sec:S5}

This section analyzes the qubit benchmarks and operational two-copy estimators supporting Fig.~1 and Eqs.~(6) and (7) of the main text. Section~\ref{sec:S5.1} derives the exact Hadamard qubit GAP mixture, strict concavity of $g(p)$, the nonasymptotic finite-size lower bound, the leading asymptotic coefficient in Eq.~(6), the $p = 1/2$ symmetry discontinuity, and the $n = 356$ crossing between the two analytical upper bounds in Fig.~1(b). Section~\ref{sec:S5.2} proves the spectrum-uniform qubit convergence law across arbitrary mixed populations and local bases (Proposition~\ref{prop:S_unif_qubit}), unifying the rotated-basis and rank-loss regimes, and evaluates the exact Poisson limit along $p_n = 1/n$. Section~\ref{sec:S5.3} explains why Axiom A3 excludes ray-dependent adaptive bases and analyzes the unbiased two-copy estimators for $u(1 - u)$ and $f_{\mathrm{agr}}$, their calibration-bias bounds, the exponential variance lower bound on the Hadamard benchmark, the all-pairs U-statistic estimator with matching square-root scaling bounds, and the calibration-free recurrence protocol.

\subsection{Exact qubit mixture, concavity, \texorpdfstring{$n = 356$}{n = 356} crossover, and proof of Eq.~(6)}
\label{sec:S5.1}

Let $\rho_p = (1 - p)P_{\ket{0}} + p P_{\ket{1}}$ for $p \in [0, 1]$, and fix $0 < p < 1$ with $p \neq 1/2$. On $\rho_p^{\otimes n}$, strings of Hamming weight $j \in \{0, \dots, n\}$ share the distinct product eigenvalue $a_j = (1 - p)^{n-j} p^j$ with multiplicity $d_j = \binom{n}{j}$ and block probability $\Pr(J = j) = \binom{n}{j} p^j (1 - p)^{n-j}$. The single-block source $\nu_n^{\mathrm{EIG}}$ draws $J = j$ with this binomial law and samples a Haar unit vector $\ket{u_j}$ uniformly inside that $d_j$-dimensional block, obeying exact joint mean $\rho_p^{\otimes n}$ and exact block invariance ($\gamma_n = \kappa_n = 0$).

Measuring all $n - 1$ bath qubits in the computational eigenbasis reveals $k$ bath excitations inside block $j$ and fixes the system bit to $j - k \in \{0, 1\}$, leaving the classical mixture $(1 - p)\delta_{P_{\ket{0}}} + p\delta_{P_{\ket{1}}}$ at every $n$. Measuring all $n - 1$ bath qubits in the Hadamard basis $\{\ket{+}, \ket{-}\}^{\otimes(n-1)}$ ($\ket{\pm} = (\ket{0} \pm \ket{1})/\sqrt{2}$) instead produces an exact GAP mixture~\cite{TumulkaCollapse}. Since each draw occupies only a single block $j$, multiplying $\ket{u_j}$ by an independent normalized Gaussian radius $r_j/\sqrt{d_j}$ ($\mathbb{E}[r_j^2/d_j] = 1$) preserves the expectation of every quadratically homogeneous Born sum $B_f$ identically. Because the reduced block state is $\tau_j = (1 - j/n)P_{\ket{0}} + (j/n)P_{\ket{1}} \equiv \rho_{j/n}$, averaging Eq.~(2) of the main text over $J$ yields ($0 < p < 1$, $p \neq 1/2$)
\begin{equation}
\label{eq:S_binom_gap}
\mu_{\mathrm{F},n} = \sum_{j=0}^n \binom{n}{j} p^j(1 - p)^{n-j}\,G_{\rho_{j/n}}.
\end{equation}

At exact degeneracy $p = 1/2$, all $2^n$ strings share eigenvalue $2^{-n}$ and merge into one $2^n$-dimensional Haar block, so $\nu_n^{\mathrm{EIG}}$ becomes Haar on $(\mathbb{C}^2)^{\otimes n}$ and every bath basis gives $G_{I/2}$ exactly. Consider the two-copy witness $f(P_\psi) = u(1 - u)$ ($u = \abs{\braket{1}{\psi}}^2$). Notice that $f_{\mathrm{agr}}(P_\psi) = \frac{1}{2}[(1 - u)^2 + u^2] = \frac{1}{2} - f(P_\psi)$, so the qubit witness gap $g(p) - \mu_n(f)$ coincides identically with the certification gap $\Delta_n = \mu_n(f_{\mathrm{agr}}) - G_{\rho_p}(f_{\mathrm{agr}})$ in Eq.~(5) of the main text. Because $\abs{u - u'} \le d_{\mathrm{ray}}(P_\psi, P_{\psi'})$ and $\abs{1 - 2u} \le 1$, the test $f$ is $1$-Lipschitz in $d_{\mathrm{ray}}$. Under $G_{\rho_p}$, writing $Z = \sqrt{1 - p}\,g_0\ket{0} + \sqrt{p}\,g_1\ket{1}$ with $X = \abs{g_0}^2, Y = \abs{g_1}^2 \overset{\mathrm{iid}}{\sim} \mathrm{Exp}(1)$ gives
\begin{equation}
\label{eq:S_gp_def}
g(p) \equiv G_{\rho_p}(f) = \mathbb{E}\!\left[\frac{p(1 - p)XY}{(1 - p)X + pY}\right], \qquad g(0) = g(1) = 0.
\end{equation}
Setting $S = X + Y \sim \mathrm{Gamma}(2, 1)$ ($\mathbb{E}[S] = 2$) and $U = X/S \sim \mathrm{Uniform}(0, 1)$ independent of $S$ evaluates Eq.~\eqref{eq:S_gp_def} in closed form for $0 < p < 1$ and $p \neq 1/2$,
\begin{equation}
g(p) = 2p(1 - p)\int_0^1 \frac{u(1 - u)}{(1 - p)u + p(1 - u)}\,\dd u = \frac{p(1 - p)}{(1 - 2p)^2} - \frac{2p^2(1 - p)^2}{(1 - 2p)^3}\ln\frac{1 - p}{p},
\end{equation}
with removable singularity at $p = 1/2$, stable series $g(p) = 1/6 - 2(1 - 2p)^2/15 + O((1 - 2p)^4)$ near $p = 1/2$, and $g(1/4) \approx 0.13203059$. Taking $p \to 1/2$ in Eq.~\eqref{eq:S_binom_gap} gives $\mathbb{E}[g(J/n)] = 0.12851529$ at $n = 4$ and $0.15984915$ at $n = 20$ (open circles in Fig.~1(a)), while at exact degeneracy the value is $1/6$ for either $n$. The discontinuity reflects the symmetry change of $\nu_n^{\mathrm{EIG}}$, whereas $G_{\rho_p}$ varies continuously.

Differentiating $h(q) = q(1 - q)XY / [(1 - q)X + qY]$ twice in $q$ yields
\begin{equation}
h''(q) = -\frac{2 X^2 Y^2}{[(1 - q)X + qY]^3} < 0.
\end{equation}
On any compact interval $[p - \delta, p + \delta] \subset (0, 1)$, the denominator is bounded below by $c_\delta(X + Y)$, so $h''$ and $h'''$ are uniformly dominated by integrable multiples of $X + Y$. Differentiating under the expectation is justified and gives
\begin{equation}
\label{eq:S_gdd}
g''(p) = -2\,\mathbb{E}\!\left[\frac{X^2 Y^2}{[(1 - p)X + pY]^3}\right] = -4\int_0^1 \frac{u^2(1 - u)^2}{[p + (1 - 2p)u]^3}\,\dd u < 0.
\end{equation}
Normalizing the symmetric weight $u^2(1 - u)^2$ by its integral $\int_0^1 u^2(1 - u)^2\,\dd u = 1/30$ defines a probability density on $[0, 1]$ under which $p + (1 - 2p)u$ has mean $1/2$. Applying Jensen's inequality to the convex function $x \mapsto x^{-3}$ gives the uniform curvature lower bound
\begin{equation}
-g''(p) \ge 4 \cdot \frac{1}{30} \cdot \left(\frac{1}{2}\right)^{-3} = \frac{16}{15} \qquad \bigl(p \in (0, 1)\bigr).
\end{equation}
Equivalently, $g(p) + \frac{8}{15}p^2$ is concave on $[0, 1]$, yielding the nonasymptotic lower bound valid at every $n \ge 2$ and $p \in (0, 1) \setminus \{1/2\}$,
\begin{equation}
d_{\mathrm{BL}}(\mu_{\mathrm{F},n}, G_{\rho_p}) \ge g(p) - \mathbb{E}\bigl[g(J/n)\bigr] \ge \frac{8}{15}\,\mathrm{Var}(J/n) = \frac{8 p(1 - p)}{15 n}.
\end{equation}
For the exact leading asymptotic coefficient, expand $g(J/n)$ to second order around $p$ with a third-order remainder on $E_\delta = \{\abs{J/n - p} \le \delta\}$. Using the centered binomial moments
\begin{equation}
\mathbb{E}\!\left[\frac{J}{n} - p\right] = 0, \qquad \mathbb{E}\!\left[\left(\frac{J}{n} - p\right)^2\right] = \frac{p(1 - p)}{n}, \qquad \mathbb{E}\!\left[\abs{\frac{J}{n} - p}^3\right] = O(n^{-3/2}),
\end{equation}
and bounding the complement $E_\delta^c$ via Markov's inequality on $\mathbb{E}[(J/n - p)^4] = O(n^{-2})$ yields
\begin{equation}
d_{\mathrm{BL}}(\mu_{\mathrm{F},n}, G_{\rho_p}) \ge g(p) - \mathbb{E}[g(J/n)] = \frac{-g''(p)p(1 - p)}{2n} + O(n^{-3/2}),
\end{equation}
proving Eq.~(6) of the main text. At $p = 1/4$, quadrature of Eq.~\eqref{eq:S_gdd} gives $c(1/4) = -g''(1/4)p(1 - p)/2 \approx 0.12710276$.

At $p = 1/4$, we have $q_n^{\mathrm{spec}}(\rho) = 1/n$ and $\sum_\alpha (1 - p_\alpha)/\alpha = 10/3$. In Fig.~1(b) of the main text, taking $\mu = \mu_{\mathrm{F},n}$ at each $n$ sets $\varepsilon_n = 0$ (retaining the general radial addend $\sqrt{2 b_n}$ conservatively to display the Theorem~1 bounds). The first-order branch $\sqrt{2 b_n} + \sqrt{2/n}$ and second-order branch $\sqrt{2 b_n} + 80/(3n)$ cross at the continuous root
\begin{equation}
\frac{80}{3n} = \sqrt{\frac{2}{n}} \;\Longrightarrow\; n = \frac{3200}{9} \approx 355.56,
\end{equation}
so $n = 356$ is the first integer number of sites where the second-order analytical upper bound drops strictly below the first-order bound (blue square in Fig.~1(b), marking a crossing between two analytical proof bounds rather than a physical transition).

\subsection{Spectrum-uniform qubit convergence law and moving-target scaling}
\label{sec:S5.2}

Corollary~\ref{cor:S_qubit_rot} fixes the qubit population $p$ while varying the bath rotation angle $\theta$. We now establish a single law uniform simultaneously over the target spectrum, the local bath basis, and the number of sites $n$.

\begin{proposition}[Spectrum-uniform qubit convergence law]
\label{prop:S_unif_qubit}
For any mixed qubit $\rho_p = (1 - p)P_{\ket{0}} + p P_{\ket{1}}$ with unequal eigenvalues ($s = \min(p, 1 - p) \in (0, 1/2)$) and any predetermined complete orthonormal one-site bath basis $\mathcal{B} = \{\ket{e_y}\}$ with one-site prior-weighted overlap (Bayes error)
\begin{equation}
\omega \equiv \sum_y \min\bigl\{(1 - p)\abs{\braket{e_y}{0}}^2,\; p\abs{\braket{e_y}{1}}^2\bigr\} \in [0, s],
\end{equation}
there exist absolute constants $c, C > 0$, independent of $n \ge 2$, $p$, and $\mathcal{B}$, such that
\begin{equation}
\label{eq:S_unif_qubit}
c\,\frac{\sqrt{s}}{1 + n\omega} \le d_{\mathrm{BL}}\!\left(\mathcal{T}_{\mathcal{B}^{\otimes(n-1)}}\nu_n^{\mathrm{EIG}}, G_{\rho_p}\right) \le E_n(\rho_p, \mathcal{B}) \le C\,\frac{\sqrt{s}}{1 + n\omega}.
\end{equation}
For the rotated qubit basis $\mathcal{B}_\theta$ ($\theta \in [0, \pi/4]$, $\eta = \sin^2\theta \in [0, 1/2]$), we have $\omega = \min(s, \eta)$ and hence
\begin{equation}
\label{eq:S_unif_qubit_rot}
E_n(\rho_p, \mathcal{B}_\theta) \asymp \frac{\sqrt{s}}{1 + n\min(s, \eta)} \qquad \bigl(0 < s < 1/2,\; 0 \le \eta \le 1/2\bigr),
\end{equation}
while at exact degeneracy $p = 1/2$ all excitation blocks merge and $E_n(\rho_{1/2}, \mathcal{B}) = 0$ identically. In particular, under Hadamard readout ($\eta = 1/2$), the global worst error across all qubit spectra satisfies
\begin{equation}
\sup_{0 < p < 1} E_n(\rho_p, \mathcal{F}) = \Theta(n^{-1/2}),
\end{equation}
attained at $s \sim 1/n$.
\end{proposition}

\begin{proof}
By exchanging $\ket{0}$ and $\ket{1}$ if necessary, assume $0 < p = s < 1/2$. Denote $q_i(y) = \abs{\braket{e_y}{i}}^2$ ($i = 0, 1$) and $Q_i = \mathcal{L}(J, \mathbf{Y} \mid X_1 = i)$, with $Q = (1 - p)Q_0 + p Q_1$. For the rotated basis $\mathcal{B}_\theta$, we have $q_0 = (1 - \eta, \eta)$ and $q_1 = (\eta, 1 - \eta)$ with $p < 1/2$ and $\eta \le 1/2$, so $(1 - p)(1 - \eta) \ge p\eta$ and
\begin{equation}
\omega = p\eta + \min\bigl\{(1 - p)\eta,\; p(1 - \eta)\bigr\} = \min(p, \eta).
\end{equation}

\textit{Lower bound.} Let $b(y) \in \{0, 1\}$ be the single-site Bayes decoder choosing $1$ when $p q_1(y) > (1 - p)q_0(y)$ and $0$ otherwise, so $\Pr(X_s \neq b(Y_s)) = \omega$. Form the $(J, \mathbf{Y})$-measurable statistic $T = J - \sum_{s=2}^n b(Y_s) = X_1 + \sum_{s=2}^n W_s$, where $W_s = X_s - b(Y_s) \in \{-1, 0, 1\}$ satisfies $\mathrm{Var}(W_s) \le \mathbb{E}[W_s^2] = \omega$. Under $Q_0$ and $Q_1$, the conditional means $\mu_0 = (n - 1)\mathbb{E}[W_2]$ and $\mu_1 = 1 + \mu_0$ differ by $1$. Setting $a = \mu_0 + 1/2$ gives $\mathbb{E}_{Q_i}[(T - a)^2] = \mathrm{Var}(T \mid X_1 = i) + 1/4 \le (n - 1)\omega + 1/4$ for $i = 0, 1$. Factoring $Q_1 - Q_0 = (\sqrt{Q_1} + \sqrt{Q_0})(\sqrt{Q_1} - \sqrt{Q_0})$ and applying Cauchy-Schwarz together with $(\sqrt{u} + \sqrt{v})^2 \le 2(u + v)$ yields
\begin{equation}
1 = \sum_z (T(z) - a)\bigl(Q_1(z) - Q_0(z)\bigr) \le \sqrt{2\sum_z (T(z) - a)^2[Q_0(z) + Q_1(z)]}\,\mathsf{H}(Q_0, Q_1) \le \sqrt{1 + 4(n - 1)\omega}\,\mathsf{H}(Q_0, Q_1).
\end{equation}
Hence $\mathsf{H}^2(Q_0, Q_1) \ge [1 + 4(n - 1)\omega]^{-1} \ge [4(1 + n\omega)]^{-1}$. Substituting into the exact coherence-modulus identity~\eqref{eq:S_coh_hellinger} and using $\sqrt{1 - p} > 1/\sqrt{2}$ gives
\begin{equation}
d_{\mathrm{BL}}\!\left(\mathcal{T}_{\mathcal{B}^{\otimes(n-1)}}\nu_n^{\mathrm{EIG}}, G_{\rho_p}\right) \ge \frac{\pi}{8}\sqrt{p(1 - p)}\,\mathsf{H}^2(Q_0, Q_1) \ge \frac{\pi}{32\sqrt{2}}\,\frac{\sqrt{p}}{1 + n\omega},
\end{equation}
proving the lower bound in Eq.~\eqref{eq:S_unif_qubit}.

\textit{Upper bound.} For any admissible $1$-Lipschitz test $f$ on $\mathbb{P}(\mathbb{C}^2)$, anchor $f$ by subtracting $f(P_{\ket{0}})$ so that $f(P_{\ket{0}}) = 0$ and $\abs{f(P_\psi)} \le d_{\mathrm{ray}}(P_\psi, P_{\ket{0}}) = \sqrt{u}$ ($u = \abs{\braket{1}{\psi}}^2$). Let $\bar{f}(u)$ be the phase average of $f$ over the relative phase of $\ket{\psi}$, which obeys $\abs{\bar{f}(u)} \le \sqrt{u}$. Substituting the Haar population $v \sim \mathrm{Uniform}(0, 1)$ into Eq.~\eqref{eq:S_scrooge_equiv} and changing variables to $u = t v / [(1 - t)(1 - v) + t v]$ evaluates $F(t) \equiv G_{\rho_t}(f)$ as
\begin{equation}
F(t) = \int_0^1 \bar{f}(u)\,D_t(u)\,\dd u, \qquad D_t(u) = \frac{2 t^2 (1 - t)^2}{[t + (1 - 2t)u]^3} \qquad \bigl(t \in (0, 1)\bigr).
\end{equation}
For $0 < t \le 3/4$, every $u \in [0, 1]$ satisfies $t + (1 - 2t)u \ge \min(t, 1 - t) \ge t/3$. Differentiating $\ln D_t(u)$ twice gives
\begin{equation}
\partial_t \ln D_t(u) = \frac{2}{t} - \frac{2}{1 - t} - \frac{3(1 - 2u)}{t + (1 - 2t)u}, \qquad \partial_t^2 \ln D_t(u) = -\frac{2}{t^2} - \frac{2}{(1 - t)^2} + \frac{3(1 - 2u)^2}{[t + (1 - 2t)u]^2}.
\end{equation}
Using $1 - t \ge t/3$ and $t + (1 - 2t)u \ge t/3$ bounds $\abs{\partial_t \ln D_t(u)} \le 17/t$ and $\abs{\partial_t^2 \ln D_t(u)} \le 47/t^2$, hence $\abs{\partial_t^2 D_t(u)} \le (17^2 + 47)D_t(u)/t^2 = 336 D_t(u)/t^2$. By mean consistency of $G_{\rho_t}$ and Cauchy-Schwarz, $\int_0^1 \sqrt{u}\,D_t(u)\,\dd u \le \sqrt{\int_0^1 u D_t(u)\,\dd u} = \sqrt{t}$. Differentiating under the integral sign therefore yields
\begin{equation}
\abs{F(t)} \le \sqrt{t}, \qquad \abs{F'(t)} \le 17 t^{-1/2}, \qquad \abs{F''(t)} \le 336 t^{-3/2} \qquad (0 < t \le 3/4).
\end{equation}

We now verify a global weighted Taylor remainder on $t \in [0, 1]$ for $0 < p < 1/2$. Set $r = \sqrt{t/p} \ge 0$. Whenever $\abs{t - p} \le p/2$, the segment between $p$ and $t$ lies in $[p/2, 3p/2] \subset (0, 3/4)$, so $\abs{F''(s)} \le 672\sqrt{2}\,p^{-3/2}$ and Taylor's theorem gives
\begin{equation}
\abs{F(t) - F(p) - F'(p)(t - p)} \le 336\sqrt{2}\,p^{-3/2}(t - p)^2 = 336\sqrt{2}\,\sqrt{p}(r + 1)^2(r - 1)^2 \le 2400\sqrt{p}(r - 1)^2,
\end{equation}
since $(1 + \sqrt{3/2})^2 < 5$. Whenever $\abs{t - p} > p/2$, the bounds on $F$ and $F'$ yield
\begin{equation}
\abs{F(t) - F(p) - F'(p)(t - p)} \le \sqrt{p}\bigl(r + 1 + 17\abs{r^2 - 1}\bigr).
\end{equation}
If $r < 1/\sqrt{2}$, then $r + 1 + 17(1 - r^2) \le 19$ while $(r - 1)^2 > (1 - 1/\sqrt{2})^2 > 1/12$, bounding the right-hand side by $228\sqrt{p}(r - 1)^2$. If $r > \sqrt{3/2}$, setting $y = r - 1 > \sqrt{3/2} - 1$ gives
\begin{equation}
\frac{r + 1 + 17(r^2 - 1)}{y^2} = \frac{2}{y^2} + \frac{35}{y} + 17 < 228.
\end{equation}
Combining both regimes establishes, for every $t \in [0, 1]$,
\begin{equation}
\label{eq:S_qubit_weighted_taylor}
\abs{F(t) - F(p) - F'(p)(t - p)} \le 2400\sqrt{p}\left(\sqrt{\frac{t}{p}} - 1\right)^2.
\end{equation}

For any exact-mean, block-invariant preparation $\nu_n$, let $U = \mathbb{E}[V_1 \mid W, \mathbf{Y}]$ ($\mathbb{E}[U] = p$). Averaging Eq.~\eqref{eq:S_qubit_weighted_taylor} cancels the linear term, while conditional Jensen's inequality, Bayes's rule ($V_1/p = Q_1/Q$), convexity of $\mathsf{H}^2$, and Eq.~\eqref{eq:S_pair_H_omega} (using $\min\{2, 1/(n\omega)\} \le 3/(1 + n\omega)$) yield
\begin{equation}
\abs{\mathbb{E}[F(U)] - F(p)} \le 2400\sqrt{p}\,\mathbb{E}\!\left[\left(\sqrt{\frac{V_1}{p}} - 1\right)^2\right] = 2400\sqrt{p}\,\mathsf{H}^2(Q_1, Q) \le 2400\sqrt{p}\,\mathsf{H}^2(Q_1, Q_0) \le \frac{7200\sqrt{p}}{1 + n\omega}.
\end{equation}
Finally, bound the radial Gaussianization error $r_n(\rho_p)$. For $0 < p < 1/4$, Eq.~\eqref{eq:S_radial_unif_p} from Theorem~\ref{thm:S_hellinger_criterion} together with ${\rm exp}(-np/2) \le 2/(1 + np)$ and $\omega \le p$ gives $r_n(\rho_p) \le 5\sqrt{p}\,{\rm exp}(-np/2) \le 10\sqrt{p}/(1 + n\omega)$. For $1/4 \le p < 1/2$, we have $b_n \le (n + 1)(3/4)^n$, so setting $M_0 \equiv \sup_{n \ge 2} n\sqrt{2(n + 1)(3/4)^n} < \infty$ gives $r_n(\rho_p) \le \sqrt{2 b_n} \le M_0/n \le 2 M_0\sqrt{p}/(1 + n\omega)$, since $\omega < 1/2$ implies $1 + n\omega \le n$ for $n \ge 2$ and $2\sqrt{p} \ge 1$. Adding the two contributions proves Eq.~\eqref{eq:S_unif_qubit}. Under Hadamard readout ($\eta = 1/2$, $\omega = s$), setting $x = n s$ gives $\sqrt{s}/(1 + n s) = n^{-1/2}\sqrt{x}/(1 + x)$, which attains its maximum $1/(2\sqrt{n})$ at $x = 1$ ($s = 1/n$).
\end{proof}

\textit{Exact moving-target Poisson limit along $p_n = 1/n$.} To evaluate the exact asymptotic prefactor at the worst spectral scale $p_n = 1/n$ ($n > 2$), test $\mu_{\mathrm{F},n}$ against the $1$-Lipschitz trace distance $f_0(P_\psi) = d_{\mathrm{ray}}(P_\psi, P_{\ket{0}}) = \sqrt{u}$. Under $G_{\rho_p}$,
\begin{equation}
F_0(p) \equiv G_{\rho_p}(f_0) = \sqrt{p}\,\mathbb{E}\!\left[\sqrt{Y\bigl((1 - p)X + pY\bigr)}\right].
\end{equation}
Setting $h_0(p) = F_0(p)/\sqrt{p}$ for $p > 0$ with continuous limit $h_0(0) = \mathbb{E}[\sqrt{X}]\mathbb{E}[\sqrt{Y}] = \pi/4$ (by dominated convergence against $\sqrt{Y(X + Y)}$, noting $h_0(p) \le 1$), $J \sim \mathrm{Binomial}(n, 1/n)$ converges in distribution to $Z \sim \mathrm{Poisson}(1)$ while $\sup_n \mathbb{E}[(\sqrt{J})^2] = 1$ gives uniform integrability of $\sqrt{J}$. Writing $\sqrt{n}\,F_0(J/n) = \sqrt{J}\,h_0(J/n)$ ($0$ at $J = 0$) and letting $n \to \infty$ gives
\begin{equation}
\lim_{n\to\infty} \sqrt{n}\bigl[F_0(1/n) - \mathbb{E}[F_0(J/n)]\bigr] = \frac{\pi}{4}\bigl(1 - \mathbb{E}[\sqrt{Z}]\bigr) \approx 0.178134 > 0,
\end{equation}
strictly positive by Jensen's inequality. Conversely, any pure-state law $\nu$ with mean $\rho_{1/n}$ satisfies $d_{\mathrm{BL}}(\nu, \delta_{P_{\ket{0}}}) \le \mathbb{E}_\nu[\sqrt{1 - \mel{0}{P_\psi}{0}}] \le \sqrt{1/n}$, so the triangle inequality gives $d_{\mathrm{BL}}(\mu_{\mathrm{F},n}, G_{\rho_{1/n}}) \le 2/\sqrt{n}$.

\subsection{Adaptive readout and operational two-copy estimators}
\label{sec:S5.3}

\textit{Why Axiom A3 excludes ray-dependent adaptive bases.} On the two-qubit background $(I_2/2)\otimes(I_2/2)$, $G_{I_4/4}$ is Haar on $\mathbb{C}^4$. Write a sampled unit vector as $\ket{\Psi} = \sum_{i,j=0}^1 X_{ij}\ket{i}_S\ket{j}_E$. Because $\det X$ is a nonzero polynomial, $X$ is invertible almost surely. Choosing the first bath basis vector adaptively from the hidden pure-state realization $[\Psi]$ via $\overline{e_0} = X^{-1}\ket{0}/\norm{X^{-1}\ket{0}}$ (whose projector is phase independent) produces system branch $x_0 = X\overline{e_0} = \ket{0}/\norm{X^{-1}\ket{0}}$ with Born probability $p_0 = \norm{X^{-1}\ket{0}}^{-2} > 0$. This yields an atomic mass $\Pr(P_{\psi_S} = P_{\ket{0}}) \ge \mathbb{E}[p_0] > 0$, contradicting the atomless Bloch-sphere law $G_{I_2/2}$. This prohibition applies specifically to bases depending on the hidden global wave function (including learning the hidden realization from repeated copies before choosing the basis); fixed sequential protocols whose later bath choices depend solely on earlier outcomes of that protocol define a predetermined orthonormal basis of $\mathcal{H}_E$ and preserve the GAP identity.

\textit{Unbiased two-copy estimators (Eq.~(7) of the main text), agreement normalization, and calibration bias.} Fix one reproducible global pure state $\ket{\Psi}$ specified by a classical preparation label and prepare two identical copies of $\ket{\Psi}$ (drawing two independent global states from an ensemble generally alters the estimand). Measuring the same bath basis $\mathcal{B}$ on both copies produces independent bath records $\mathbf{Y}^{(1)}, \mathbf{Y}^{(2)}$ with $\Pr(\mathbf{Y}^{(1)} = \mathbf{Y}^{(2)} = \mathbf{y} \mid \Psi) = p_{\mathbf{y}}^2$, where $p_{\mathbf{y}} = p_{\mathbf{y}}(\Psi) = \norm{x_{\mathbf{y}}(\Psi)}^2$. Measure both system copies with a binary projective test $\{P, I - P\}$ ($P = P_{\ket{1}}$ for qubits, $P = P_{\ket{2}}$ for qutrits) and let $C \in \{0, 1\}$ indicate observing $P$ on the first copy and $I - P$ on the second. Conditional on $\mathbf{Y}^{(1)} = \mathbf{Y}^{(2)} = \mathbf{y}$ and $\Psi$, we have $\mathbb{E}[C \mid \mathbf{Y}^{(1)} = \mathbf{Y}^{(2)} = \mathbf{y}, \Psi] = u_{\mathbf{y}}(1 - u_{\mathbf{y}}) \equiv f_{\mathbf{y}} \le 1/4$ with $u_{\mathbf{y}} = \Tr(P P_{x_{\mathbf{y}}(\Psi)})$. For $\hat{f}$ in Eq.~(7) of the main text (counting unmatched trials $\mathbf{Y}^{(1)} \neq \mathbf{Y}^{(2)}$ as zero),
\begin{equation}
\mathbb{E}[\hat{f} \mid \Psi] = \sum_{\mathbf{y}:\,p_{\mathbf{y}} > 0} p_{\mathbf{y}}^2 \cdot \frac{f_{\mathbf{y}}}{p_{\mathbf{y}}} = \sum_{\mathbf{y}:\,p_{\mathbf{y}} > 0} p_{\mathbf{y}} f_{\mathbf{y}} \equiv F(\Psi), \qquad \mathbb{E}[\hat{f}^2 \mid \Psi] = \sum_{\mathbf{y}:\,p_{\mathbf{y}} > 0} f_{\mathbf{y}} \le \frac{N_{\mathrm{act}}(\Psi)}{4},
\end{equation}
where $N_{\mathrm{act}}(\Psi) = \abs{\{\mathbf{y} : p_{\mathbf{y}}(\Psi) > 0\}}$ counts positive-probability bath records. Similarly, to estimate $f_{\mathrm{agr}}(P) = \frac{1}{2}\sum_{i=1}^r \mel{i}{P}{i}^2$, measure both system copies in a complete eigenbasis of $\rho$ yielding indices $(I^{(1)}, I^{(2)})$ and set
\begin{equation}
\widehat{f}_{\mathrm{agr}} = \begin{cases} \mathbf{1}_{\{I^{(1)} = I^{(2)} \le r\}} / [2 p_{\mathbf{y}}(\Psi)], & \mathbf{Y}^{(1)} = \mathbf{Y}^{(2)} = \mathbf{y},\; p_{\mathbf{y}}(\Psi) > 0, \\ 0, & \text{otherwise}, \end{cases}
\end{equation}
where the factor $1/2$ matches the normalization of $f_{\mathrm{agr}}$ and yields $\mathbb{E}[\widehat{f}_{\mathrm{agr}} \mid \Psi] = \mu_{\Psi,\mathcal{B}}(f_{\mathrm{agr}})$ for known $p_{\mathbf{y}}(\Psi)$. Under fixed (or independently collected) positive calibration estimates $\tilde{p} = (\tilde{p}_{\mathbf{y}})$, on the calibration event where $\abs{\tilde{p}_{\mathbf{y}} - p_{\mathbf{y}}}/p_{\mathbf{y}} \le \delta_{\mathrm{cal}} < 1$ holds uniformly over active records, the conditional bias given $(\Psi, \tilde{p})$ obeys
\begin{equation}
\label{eq:S_cal_bias}
\abs{\mathbb{E}[\hat{f}_{\mathrm{cal}} \mid \Psi, \tilde{p}] - F(\Psi)} = \abs{\sum_{\mathbf{y}:\,p_{\mathbf{y}} > 0} p_{\mathbf{y}} f_{\mathbf{y}}\!\left(\frac{p_{\mathbf{y}}}{\tilde{p}_{\mathbf{y}}} - 1\right)} \le \frac{\delta_{\mathrm{cal}}}{4(1 - \delta_{\mathrm{cal}})}.
\end{equation}
Reusing the same trial outcomes to fit $\tilde{p}_{\mathbf{y}}$ violates this conditional derivation, and inverting noisy independent probability estimates can still leave residual bias unless the complement of the calibration event is separately controlled.

\textit{Exponential variance on the Hadamard qubit benchmark.} On the Hadamard qubit EIG benchmark ($0 < p < 1$, $p \neq 1/2$), conditional on any interior excitation block $1 \le J \le n - 1$, Haar-almost every global state $\ket{\Psi}$ satisfies $N_{\mathrm{act}}(\Psi) = 2^{n - 1}$. Given $J$ ($v = J/n$), for each fixed bath record $\mathbf{y}$ the normalized population $u_{\mathbf{y}}$ has the distribution of $v Y / [(1 - v)X + v Y]$ with $X, Y \overset{\mathrm{iid}}{\sim} \mathrm{Exp}(1)$. Using $(1 - v)X + v Y \le X + Y$ yields
\begin{equation}
\mathbb{E}[f_{\mathbf{y}} \mid J] \ge v(1 - v)\,\mathbb{E}\!\left[\frac{X Y}{(X + Y)^2}\right] = \frac{v(1 - v)}{6}.
\end{equation}
Summing over all $2^{n-1}$ records and averaging over $J \sim \mathrm{Binomial}(n, p)$ (where $\mathbb{E}[v(1 - v)] = p(1 - p)(1 - 1/n)$) gives the exponential second-moment and conditional-variance lower bounds
\begin{equation}
\label{eq:S_exp_var}
\mathbb{E}\bigl[\hat{f}^2\bigr] \ge \frac{2^{n - 1}}{6}\,p(1 - p)\!\left(1 - \frac{1}{n}\right), \qquad \mathbb{E}\bigl[\mathrm{Var}(\hat{f} \mid \Psi)\bigr] \ge \frac{2^{n - 1}}{6}\,p(1 - p)\!\left(1 - \frac{1}{n}\right) - \frac{1}{16},
\end{equation}
using $F(\Psi)^2 \le 1/16$, consistent with general sampling barriers for nonlinear ensemble properties~\cite{Du2026}.

\textit{All-pairs U-statistic estimator with matching scaling bounds.} Using $m \ge 2$ independent identical preparations of $\ket{\Psi}$ with bath records $\mathbf{Y}^{(i)}$ and binary system outcomes $B_i \in \{0, 1\}$ ($B_i = 1$ for $P$), define the symmetrized pairwise kernel and all-pairs U-statistic
\begin{equation}
h_{ij} = \frac{\mathbf{1}_{\{\mathbf{Y}^{(i)} = \mathbf{Y}^{(j)},\; B_i \neq B_j\}}}{2 p_{\mathbf{Y}^{(i)}}}, \qquad \widehat{F}_m = \binom{m}{2}^{-1}\sum_{1 \le i < j \le m} h_{ij}.
\end{equation}
Then $\mathbb{E}[\widehat{F}_m \mid \Psi] = F(\Psi)$ is strictly unbiased, and $\mathbb{E}[h_{12}^2 \mid \Psi] = \frac{1}{2}\sum_{\mathbf{y}:\,p_{\mathbf{y}} > 0} f_{\mathbf{y}} \le N_{\mathrm{act}}(\Psi)/8$. Evaluating the single-trial projection $g_1(\mathbf{Y}^{(1)}, B_1) = \mathbb{E}[h_{12} \mid \mathbf{Y}^{(1)}, B_1, \Psi]$ gives $g_1(\mathbf{y}, 1) = (1 - u_{\mathbf{y}})/2$ and $g_1(\mathbf{y}, 0) = u_{\mathbf{y}}/2$, hence
\begin{equation}
\mathbb{E}[g_1^2 \mid \Psi] = \sum_{\mathbf{y}} p_{\mathbf{y}}\!\left[u_{\mathbf{y}}\frac{(1 - u_{\mathbf{y}})^2}{4} + (1 - u_{\mathbf{y}})\frac{u_{\mathbf{y}}^2}{4}\right] = \frac{F(\Psi)}{4},
\end{equation}
so $\zeta_1 \equiv \mathrm{Var}(g_1 \mid \Psi) = F(\Psi)/4 - F(\Psi)^2 \le 1/64$. Substituting $\zeta_1 \le 1/64$ and $\zeta_2 \equiv \mathrm{Var}(h_{12} \mid \Psi) \le N_{\mathrm{act}}(\Psi)/8$ into the exact degree-$2$ U-statistic variance identity yields
\begin{equation}
\label{eq:S_ustat_var}
\mathrm{Var}(\widehat{F}_m \mid \Psi) = \frac{4(m - 2)}{m(m - 1)}\,\zeta_1 + \frac{2}{m(m - 1)}\,\zeta_2 \le \frac{1}{16 m} + \frac{N_{\mathrm{act}}(\Psi)}{4 m(m - 1)}.
\end{equation}
For finite active support and known $p_{\mathbf{y}}(\Psi)$, using $m = O(\epsilon^{-2} + \sqrt{N_{\mathrm{act}}(\Psi)}/\epsilon)$ identical preparations is therefore sufficient to reach conditional root-mean-square accuracy $\epsilon$. Conversely, on the Hadamard qubit EIG benchmark ($N = 2^{n-1}$), Eq.~\eqref{eq:S_exp_var} and $F(\Psi)^2 \le 1/16$ give
\begin{equation}
\mathbb{E}_\Psi\bigl[\mathrm{Var}(\widehat{F}_m \mid \Psi)\bigr] \ge \frac{2}{m(m - 1)}\,\mathbb{E}_\Psi[\zeta_2] \ge \frac{2}{m(m - 1)}\!\left[\frac{N p(1 - p)}{12}\!\left(1 - \frac{1}{n}\right) - \frac{1}{16}\right],
\end{equation}
confirming that $m = \Omega(\sqrt{N}/\epsilon)$ copies are also necessary for this calibrated all-pairs estimator at fixed precision $\epsilon$ and fixed nonflat $p$.

\textit{Calibration-free recurrence protocol.} To avoid probability calibration entirely, prepare $\ket{\Psi}$ once, record the first bath outcome $\mathbf{Y}^{(1)} = \mathbf{y}$ ($p_{\mathbf{y}} > 0$), and measure $\{P, I - P\}$ on its system to obtain $B_1 \in \{0, 1\}$. Repeat the identical preparation $\ket{\Psi}$ and bath measurement $\mathcal{B}$ until $\mathbf{y}$ recurs (requiring a geometric number $T$ of additional copies after the first, including the returning trial, with conditional mean $1/p_{\mathbf{y}}$ and conditional second moment $(2 - p_{\mathbf{y}})/p_{\mathbf{y}}^2$), measure $\{P, I - P\}$ on the returning system to obtain $B_2$, and output $C_{\mathrm{wait}} = \mathbf{1}_{\{(B_1, B_2) = (1, 0)\}}$. Then $\mathbb{E}[C_{\mathrm{wait}} \mid \Psi] = F(\Psi)$ is strictly unbiased with variance at most $1/4$, while summing nonnegative terms gives the mean and second moment of the additional copy count $T$,
\begin{equation}
\label{eq:S_wait_moments}
\mathbb{E}[T \mid \Psi] = \sum_{\mathbf{y}:\,p_{\mathbf{y}} > 0} p_{\mathbf{y}} \cdot \frac{1}{p_{\mathbf{y}}} = N_{\mathrm{act}}(\Psi), \qquad \mathbb{E}[T^2 \mid \Psi] = \sum_{\mathbf{y}:\,p_{\mathbf{y}} > 0} \frac{2 - p_{\mathbf{y}}}{p_{\mathbf{y}}},
\end{equation}
which remain well defined even when $N_{\mathrm{act}}(\Psi) = \infty$ (where $T < \infty$ almost surely yet the mean cost diverges). Imposing a finite repetition cap $L \ge 1$ (outputting $C_L = 0$ if $\mathbf{y}$ fails to recur within $L$ extra attempts) induces downward bias controlled uniformly by $p(1 - p)^L \le (e L)^{-1}$,
\begin{equation}
0 \le \mathbb{E}[C_{\mathrm{wait}} - C_L \mid \Psi] = \sum_{\mathbf{y}:\,p_{\mathbf{y}} > 0} p_{\mathbf{y}} f_{\mathbf{y}} (1 - p_{\mathbf{y}})^L \le \frac{N_{\mathrm{act}}(\Psi)}{4 e L}.
\end{equation}
On infinite active support the finite-count upper bound becomes vacuous, although the exact bias still vanishes as $L \to \infty$ by dominated convergence. To estimate the ensemble average over global preparations, completed trial values must be averaged under the original preparation law without weighting by their waiting times.

\section{Global-Basis Proofs, Correlations, Phase Lift, and Design Limits}
\label{sec:S6}

This section presents five complementary results linking our local-basis theorems to global bath bases, correlated backgrounds, spherical wave-function laws, and finite-order designs. Section~\ref{sec:S6.1} proves the all-background single-reference-basis equivalence under full covariance A2 and contrasts its quantifiers with Corollary~\ref{cor:S_local_ext}(1) and Theorem~2. Section~\ref{sec:S6.2} provides an independent global Haar-averaging uniqueness proof and its global stability bounds. Section~\ref{sec:S6.3} proves a measured mutual-information stability bound for weakly correlated nonproduct backgrounds on separable Hilbert spaces, together with an example in which the measurement removes all subsystem information despite nonzero system-bath correlations. Section~\ref{sec:S6.4} presents an alternative finite-dimensional spectral-compression proof, lifts projective pure-state uniqueness to unit-sphere wave-function laws, and constructs a fixed-order global $t$-design counterexample showing why fixed-order moment matching cannot replace full block invariance.

\subsection{All-background single-reference-basis equivalence}
\label{sec:S6.1}

Suppose Axiom A2 holds on all separable spaces and, for each environment space $\mathcal{H}_E$, heredity $\mathcal{T}_{\mathcal{B}_{\mathrm{ref}}}\mu_{\rho_S \otimes \tau_E} = \mu_{\rho_S}$ holds in one fixed reference basis $\mathcal{B}_{\mathrm{ref}} = \{\ket{e_y}\}$ across all product states $\rho_S \otimes \tau_E$. For any other basis $\mathcal{B} = \{V\ket{e_y}\}$ (unitary $V$ on $\mathcal{H}_E$) and $\ket{\Psi} \sim \mu_{\rho_S \otimes \tau_E}$, set $\ket{\Psi'} = (I_S \otimes V^\dagger)\ket{\Psi}$. By A2, $[\Psi'] \sim \mu_{\rho_S \otimes (V^\dagger \tau_E V)}$, and its branches in $\mathcal{B}_{\mathrm{ref}}$ obey $(I_S \otimes \bra{e_y})\ket{\Psi'} = (I_S \otimes \bra{e_y}V^\dagger)\ket{\Psi}$, matching those of $\ket{\Psi}$ in $\mathcal{B}$. Heredity thus transfers to $\mathcal{B}$ by rotating $\tau_E \mapsto V^\dagger \tau_E V$, as permitted when every bath state is covered. In Corollary~\ref{cor:S_local_ext}(1), simultaneous rotations $V_n^{\otimes n}$ keep the factors identical while rotating the target, whereas in Theorem~2 both the target and repeated local basis remain fixed.

\subsection{Global Haar-averaging uniqueness proof and global stability bounds}
\label{sec:S6.2}

Fix a mixed target $\rho$. Under Eq.~\eqref{eq:S_block_rep} with exact mean $\rho^{\otimes n}$ ($W_0 = 0$), let $R_n(\Psi_n) = \Tr_{2:n}(P_{\Psi_n})$ denote the random reduced system state ($\mathbb{E}[R_n] = \rho$), with conditional mean $R_W = \mathbb{E}[R_n \mid W] = \sum_a W_a \tau_a$. For any Hermitian contraction $O$ on $\mathcal{H}$ ($\norm{O}_{\mathrm{op}} \le 1$), set $C = O \otimes I^{\otimes(n-1)}$ and $C_{ab} = \Pi_a C \Pi_b$. Inside each $d_a$-dimensional Haar block, the two-copy average $\mathbb{E}[P_u^{\otimes 2}] = (I + \mathsf{S})/[d_a(d_a + 1)]$ (with $\mathsf{S}$ the swap operator~\cite{Mele2024}) determines the diagonal block variance, while independent uniform phases pair each off-diagonal block $(a, b)$ ($a \neq b$) solely with $(b, a)$. Truncating to finitely many blocks and passing to the limit via bounded convergence gives
\begin{align}
\mathrm{Var}\bigl(\Tr(O R_n) \mid W = w\bigr)
&= \sum_a w_a^2\,\frac{\Tr(C_{aa}^2) - (\Tr C_{aa})^2/d_a}{d_a(d_a + 1)} + \sum_{a \neq b} \frac{w_a w_b}{d_a d_b}\norm{C_{ab}}_2^2 \nonumber \\
&\le \sum_a \frac{w_a^2}{d_a} + \sum_{a \neq b} \frac{w_a w_b}{d_a} = \sum_a \frac{w_a}{d_a},
\label{eq:S_var_cancel}
\end{align}
using $\Tr(C_{aa}^2) \le d_a$ and $\norm{C_{ab}}_2^2 \le \min(d_a, d_b) \le d_b$. Averaging via $\mathbb{E}[W_a] = d_a a$ yields $\mathbb{E}[\abs{\Tr(O(R_n - R_W))}^2] \le b_n$.

Fix any integer $J \ge 1$ ($J \le \mathrm{rank}(\rho)$ at finite rank), let $P_{\le J}$ project onto the top $J$ eigenvectors of $\rho$, set $P_{>J} = I - P_{\le J}$ and $\eta_J = \sum_{j > J} \lambda_j$, and decompose
\begin{equation}
\label{eq:S_Rn_decomp}
R_n - \rho = (R_n - P_{\le J}R_n P_{\le J}) + P_{\le J}(R_n - R_W)P_{\le J} + P_{\le J}(R_W - \rho)P_{\le J} - P_{>J}\rho P_{>J}.
\end{equation}
For any positive trace-class operator $T$ with $\Tr T \le 1$, factoring $T - P_{\le J}T P_{\le J} = (P_{>J}\sqrt{T})\sqrt{T} + (P_{\le J}\sqrt{T})(\sqrt{T}P_{>J})$ and applying Schatten Cauchy-Schwarz gives $\norm{T - P_{\le J}T P_{\le J}}_1 \le 2\sqrt{\Tr(P_{>J}T)}$, bounding the first term in mean by $2\sqrt{\eta_J}$. Expanding the second term in $J^2$ Hilbert-Schmidt orthonormal Hermitian contractions on $\mathrm{Ran}(P_{\le J})$ yields $\mathbb{E}\norm{P_{\le J}(R_n - R_W)P_{\le J}}_2^2 \le J^2 b_n$, hence $\mathbb{E}\norm{P_{\le J}(R_n - R_W)P_{\le J}}_1 \le J^{3/2}\sqrt{b_n}$. For the third term, the $j$-th diagonal entry of $\tau_a$ equals the conditional expectation of the empirical frequency of eigenvector $j$ given $A_n = a$ (even if $J$ cuts through a degenerate eigenspace, by uniformity inside that eigenspace), bounding its mean trace norm by $\sum_{j \le J}\sqrt{\lambda_j(1 - \lambda_j)/n} \le \sqrt{J/n}$, while the fourth has norm $\eta_J$. Summing yields
\begin{equation}
\label{eq:S_DnJ}
\mathbb{E}\norm{R_n - \rho}_1 \le D_{n,J} \equiv J^{3/2}\sqrt{b_n} + \sqrt{\frac{J}{n}} + 2\sqrt{\eta_J} + \eta_J.
\end{equation}

At fixed $n \ge 2$ and unit vector $\ket{\Psi_n}$, write $x_z = (I_S \otimes \bra{e_z})\ket{\Psi_n}$ in a bath basis with finite-rank projections $F_M = \sum_{z \le M} \ketbra{e_z}{e_z} \uparrow I_E$ ($M = \dim\mathcal{H}_E$ in finite dimension). Set $T_M = \sum_{z \le M} x_z x_z^\dagger$, $q_M = \Tr T_M$, and $R_{n,M} = T_M/q_M$ for $q_M > 0$ (which obeys $\norm{R_{n,M} - R_n}_1 \le 2(1 - q_M)$, setting $q_M G_{R_{n,M}}(f) = 0$ when $q_M = 0$). Rotating the first $M$ bath modes by an independent Haar unitary $V \in U(M)$ applies the fixed-vector Haar-basis identity of Goldstein \textit{et al.}~\cite{Goldstein2016CMP} (Lemma~1, Eq.~(37) of the preprint). Because the conjugated coefficients $u$ of each rotated basis vector follow $g/\norm{g}$ for $g \sim \mathcal{CN}(0, I_M)$ ($\mathbb{E}[\norm{g}^2] = M$), quadratic homogeneity yields
\begin{equation}
\label{eq:S_GLTZ_avg}
M\,\mathbb{E}_u\!\left[B_f\!\left(\sum_{z \le M} u_z x_z\right)\right] = \mathbb{E}_g\!\left[B_f\!\left(\sum_{z \le M} g_z x_z\right)\right] = q_M G_{R_{n,M}}(f),
\end{equation}
with tail at most $(1 - q_M)\norm{f}_\infty$. Taking $M = \dim\mathcal{H}_E$ (finite dimension) or $M \to \infty$ at fixed $n$ (infinite dimension, without requiring an infinite-dimensional Haar unitary measure), averaging A3 over $V$, and invoking Lemma~\ref{lem:S_gap_cont} and dominated convergence gives $\mu_\rho = \mathbb{E}[G_{R_n}]$. Lemma~\ref{lem:S_gap_cont} and Eq.~\eqref{eq:S_DnJ} then give $d_{\mathrm{BL}}(\mu_\rho, G_\rho) \le \sqrt{2 D_{n,J}}$; taking $n \to \infty$ at $J = r$ (finite rank) or the ordered limit $\lim_{J\to\infty}\limsup_{n\to\infty}$ (infinite rank) proves continuity-free hereditary uniqueness independently of local mutually unbiased bases.

Under approximate global-basis heredity $d_{\mathrm{BL}}(\mu_\rho, \mathcal{T}_{\mathcal{B}}\mu_{\rho^{\otimes n}}) \le \varepsilon_n$ (uniform over predetermined bath bases $\mathcal{B}$) and block-invariance defect $\kappa_n$ with exact A1, Lemma~\ref{lem:S_cond_lip} and averaging over $V$ give $d_{\mathrm{BL}}(\mu_\rho, \mathbb{E}_{\bar{\mu}_{\rho^{\otimes n}}}[G_{R_n}]) \le \varepsilon_n + \sqrt{2}\,\kappa_n$, hence
\begin{equation}
\label{eq:S_global_stab}
d_{\mathrm{BL}}(\mu_\rho, G_\rho) \le \min\Bigl\{1,\; \varepsilon_n + \sqrt{2}\,\kappa_n + \sqrt{2 D_{n,J}}\Bigr\}.
\end{equation}
At fixed finite rank $r \ge 2$ with $\lambda_{\min}^+ > 0$, conditional orthogonality of $R_n - R_W$ and $R_W - \rho$ under the twirled law $\bar{\mu}_{\rho^{\otimes n}}$ gives
\begin{equation}
\mathbb{E}\norm{R_n - \rho}_2^2 = \mathbb{E}\norm{R_n - R_W}_2^2 + \mathbb{E}\norm{R_W - \rho}_2^2 \le \widetilde{V}_n \equiv r^2 b_n + \frac{1 - \Tr(\rho^2)}{n}.
\end{equation}
Let $X = \sqrt{R_n} - \sqrt{\rho}$ on $\mathcal{H}_+$, which solves the Sylvester equation $\sqrt{R_n}X + X\sqrt{\rho} = R_n - \rho$. Expanding in the eigenbases $R_n = \sum_i r_i \ketbra{\phi_i}{\phi_i}$ and $\rho = \sum_j \lambda_j \ketbra{j}{j}$ on $\mathcal{H}_+$ gives
\begin{equation}
\mel{\phi_i}{X}{j} = \frac{\mel{\phi_i}{R_n - \rho}{j}}{\sqrt{r_i} + \sqrt{\lambda_j}}, \qquad \norm{\sqrt{R_n} - \sqrt{\rho}}_2 \le \frac{\norm{R_n - \rho}_2}{\sqrt{\lambda_{\min}^+}},
\end{equation}
using $\sqrt{r_i} + \sqrt{\lambda_j} \ge \sqrt{\lambda_{\min}^+}$. This yields the first-order term $\sqrt{2 \widetilde{V}_n / \lambda_{\min}^+}$. Combining it with Lemma~\ref{lem:S_taylor} at $x \le \norm{R_n - \rho}_2/\lambda_{\min}^+$ (using $\mathbb{E}[R_n] = \rho$) gives
\begin{equation}
\label{eq:S_global_finrank}
d_{\mathrm{BL}}(\mu_\rho, G_\rho) \le \min\left\{1,\; \varepsilon_n + \sqrt{2}\,\kappa_n + \min\!\left(\sqrt{\frac{2 \widetilde{V}_n}{\lambda_{\min}^+}},\; \frac{8 \widetilde{V}_n}{(\lambda_{\min}^+)^2}\right)\right\}.
\end{equation}

\subsection{Weakly correlated nonproduct backgrounds}
\label{sec:S6.3}

\begin{corollary}[Stability under weak system-bath correlations]
\label{cor:S_nonproduct}
Let $\omega_{SE}$ be a bipartite density operator with marginals $\rho_S = \Tr_E(\omega_{SE})$ and $\omega_E = \Tr_S(\omega_{SE})$, and let $\mathcal{B} = \{\ket{e_y}\}$ be a predetermined bath basis. Set $p_y = \Tr[(I_S \otimes P_{e_y})\omega_{SE}]$ and $\rho_y = (I_S \otimes \bra{e_y})\omega_{SE}(I_S \otimes \ket{e_y})/p_y$ ($p_y > 0$). Measuring the global GAP ensemble $G_{\omega_{SE}}$ in $\mathcal{B}$ yields $\mu_S = \sum_{y:\,p_y > 0} p_y G_{\rho_y}$~\cite{TumulkaCollapse}, which obeys
\begin{equation}
\label{eq:S_nonprod_bound}
d_{\mathrm{BL}}(\mu_S, G_{\rho_S}) \le \min\left\{1,\; \sqrt{2\sum_{y:\,p_y > 0} p_y\norm{\rho_y - \rho_S}_1},\; \sqrt{2 I(S{:} Y)_\omega}\right\}, \qquad I(S{:} Y)_\omega \le I(S{:} E)_\omega,
\end{equation}
where $I(S{:} Y)_\omega = \sum_{y:\,p_y > 0} p_y D(\rho_y \| \rho_S)$ is the classical-quantum mutual information induced by measuring $\mathcal{B}$ (distinct from the classical reference mutual information $\mathcal{I}_n$ in Sec.~\ref{sec:S4}) and $I(S{:} E)_\omega = D(\omega_{SE} \| \rho_S \otimes \omega_E)$ is the quantum mutual information in nats.
\end{corollary}

\begin{proof}
By Eq.~\eqref{eq:S_gap_collapse}, measuring $G_{\omega_{SE}}$ in $\mathcal{B}$ gives $\mu_S = \sum_{y:\,p_y > 0} p_y G_{\rho_y}$. Lemma~\ref{lem:S_gap_cont} and Jensen's inequality give both the trace-norm bound and
\begin{equation}
d_{\mathrm{BL}}(\mu_S, G_{\rho_S}) \le \sqrt{2 \sum_{y:\,p_y > 0} p_y \norm{\sqrt{\rho_y} - \sqrt{\rho_S}}_2^2}.
\end{equation}
For any two density operators $\sigma = \sum_i a_i P_{\ket{\alpha_i}}$ and $\tau = \sum_j b_j P_{\ket{\beta_j}}$ in complete orthonormal eigenbases (including kernels), form the classical Nussbaum-Szko{\l}a distributions~\cite{Nussbaum2009,Audenaert2008} $p_{ij} = a_i \abs{\braket{\alpha_i}{\beta_j}}^2$ and $q_{ij} = b_j \abs{\braket{\alpha_i}{\beta_j}}^2$, which obey $\sum_{ij}\sqrt{p_{ij} q_{ij}} = \Tr(\sqrt{\sigma}\sqrt{\tau})$. By the Nussbaum-Szko{\l}a divergence representation on finite- and infinite-dimensional separable spaces (Theorem~3.8 of Ref.~\cite{AndroulakisJohn2024} with $f(x) = x\ln x$), the extended quantum relative entropy equals $D(\sigma \| \tau) = \sum_{ij} p_{ij}\ln(p_{ij}/q_{ij})$ (with $0\ln(0/q) = 0$ and $p\ln(p/0) = +\infty$ for $p > 0$). Applying $-\ln x \ge 2(1 - \sqrt{x})$ to $x = q_{ij}/p_{ij}$ on all terms with $p_{ij} > 0$ gives
\begin{equation}
\label{eq:S_relent_sqrt}
\norm{\sqrt{\sigma} - \sqrt{\tau}}_2^2 = 2 - 2\Tr(\sqrt{\sigma}\sqrt{\tau}) \le D(\sigma \| \tau),
\end{equation}
which holds trivially when $D(\sigma \| \tau) = \infty$. Applying Eq.~\eqref{eq:S_relent_sqrt} to each pair $(\rho_y, \rho_S)$ yields $d_{\mathrm{BL}}(\mu_S, G_{\rho_S}) \le \sqrt{2 I(S{:} Y)_\omega}$. Writing $I(S{:} Y)_\omega = D(\bigoplus_y p_y \rho_y \| \bigoplus_y p_y \rho_S)$ as the relative entropy of block-diagonal classical-quantum states avoids subtracting possibly divergent entropies, and monotonicity of quantum relative entropy under positive trace-preserving maps on separable Hilbert spaces~\cite{Lindblad1975,MullerHermes2017} gives $I(S{:} Y)_\omega \le I(S{:} E)_\omega$. For example, on $\omega_{SE} = \frac{1}{2}\ketbra{00}{00} + \frac{1}{2}\ketbra{11}{11}$ measured in the Hadamard basis, $I(S{:} E)_\omega = \ln 2$ yet every posterior equals $I_2/2$, so $I(S{:} Y)_\omega = 0$ and the measured bound vanishes identically (verifying saturation at zero without claiming optimality of the positive prefactor).
\end{proof}

\subsection{Spectral compression, spherical phase lift, and fixed-order design counterexample}
\label{sec:S6.4}

\textit{Spectral-compression proof without infinite-dimensional Gaussian coupling.} An alternative closing of global hereditary uniqueness works throughout with finite system coordinates. Fix a nonempty finite positive-spectrum index set $F$ ($d_F = \abs{F}$) with coordinate restriction $C_F : \mathcal{H}_+ \to \mathbb{C}^F$ (extended by zero on $\ker\rho$) and projector $P_F = C_F^* C_F$. For any bounded continuous real test $f$ on $\mathbb{P}(\mathbb{C}^F)$, define
\begin{equation}
\label{eq:S_Hf_def}
\mathcal{H}_f(T) = d_F \int_{\mathbb{CP}^{d_F - 1}} B_f(\sqrt{T}u)\,\dd h_{d_F}(u)
\end{equation}
on the compact set $0 \le T \le I_F$. Since exact A1 enforces $\mathbb{E}[\norm{P_{\ker\rho}\psi}^2] = 0$, both $\mu_\rho$ and $G_\rho$ live almost surely on $\mathcal{H}_+ = (\ker\rho)^\perp$. Writing $v \in \mathcal{S}(\mathcal{H}_+) = \{v \in \mathcal{H}_+ : \norm{v} = 1\}$ for any unit representative of $[v] \in \mathbb{P}(\mathcal{H}_+)$, applying A3 under the $M$-dimensional bath Haar rotation $V \in U(M)$ yields
\begin{equation}
\int_{\mathbb{P}(\mathcal{H}_+)} B_f(C_F v)\,\dd\mu_\rho([v]) = \mathbb{E}_{\Psi_n}\mathbb{E}_V\!\left[\sum_{y=1}^M B_f\!\left(\sum_{z=1}^M V_{zy}^* C_F x_z\right) + \sum_{z > M} B_f(C_F x_z)\right].
\end{equation}
Evaluate three ordered limits without interchanging them. First, at fixed $F$ and $n$, taking $M = \dim\mathcal{H}_E$ (finite dimension) or $M \to \infty$ (infinite dimension, tail at most $(1 - q_M)\norm{f}_\infty$) converts the right-hand side to $\mathbb{E}[\mathcal{H}_f(C_F R_n C_F^*)]$. Continuity of $\mathcal{H}_f(T)$ holds even at rank loss by continuity of the matrix square root and bounded convergence (since $B_f(0) = 0$). Second, at fixed $F$, combining the conditional Haar variance bound~\eqref{eq:S_var_cancel} over $d_F^2$ matrix coordinates with empirical-frequency concentration on $F$ gives
\begin{equation}
\mathbb{E}\norm{C_F R_n C_F^* - C_F \rho C_F^*}_{\mathrm{op}} \le d_F \sqrt{b_n} + \sqrt{\frac{d_F}{n}} \longrightarrow 0 \qquad (n \to \infty).
\end{equation}
Uniform continuity of $\mathcal{H}_f$ on $0 \le T \le I_F$ then yields
\begin{equation}
\int_{\mathbb{P}(\mathcal{H}_+)} B_f(C_F v)\,\dd\mu_\rho([v]) = \mathcal{H}_f(C_F \rho C_F^*) = \int_{\mathbb{P}(\mathcal{H}_+)} B_f(C_F v)\,\dd G_\rho([v]),
\end{equation}
where the second equality uses the complex Gaussian characteristic function $\mathbb{E}[{\rm exp}(i\mathrm{Re}\braket{t}{Z_\rho})] = {\rm exp}(-\mel{t}{\rho}{t}/4)$ to identify $C_F Z_\rho \sim \mathcal{CN}(0, C_F \rho C_F^*)$, followed by finite-dimensional polar integration. Third, let finite sets $F_k$ exhaust the positive index set so $P_{F_k} \to P_{\mathrm{supp}\rho}$ strongly. For any bounded continuous real test $F_{\mathrm{test}}$ on $\mathbb{P}(\mathcal{H}_+)$, setting $f_k(Q) = F_{\mathrm{test}}(C_{F_k}^* Q C_{F_k})$ for normalized rank-one projectors $Q$ on $\mathbb{C}^{F_k}$ gives
\begin{equation}
B_{f_k}(C_{F_k}v) = \begin{cases} \norm{P_{F_k}v}^2 F_{\mathrm{test}}(P_{P_{F_k}v}), & P_{F_k}v \neq 0, \\ 0, & P_{F_k}v = 0, \end{cases}
\end{equation}
converging pointwise to $F_{\mathrm{test}}(P_v)$ on $\mathbb{P}(\mathcal{H}_+)$. Dominated convergence then yields $\mu_\rho(F_{\mathrm{test}}) = G_\rho(F_{\mathrm{test}})$.

\textit{Spherical phase lift.} Consider wave-function laws $\tilde{\mu}_\rho$ on the unit sphere $\mathcal{S}(\mathcal{H})$ obeying the spherical versions of A1 through A3~\cite{Goldstein2006JSP}. Passing to rank-one projectors yields A1 through A3 for the projective pushforward $\mu_\rho$ because Born probabilities and conditional projectors are independent of global phase. While projective uniqueness alone leaves arbitrary ray-dependent phase distributions undetermined, unitary covariance under scalar phase operators ${\rm exp}(i\theta)I$ enforces global phase invariance of $\tilde{\mu}_\rho$, fixing the uniform conditional phase law. For any bounded continuous function $g$ on $\mathcal{S}(\mathcal{H})$ and unit representative $v \in \mathcal{S}(\mathcal{H})$, the phase average
\begin{equation}
\bar{g}([v]) = \frac{1}{2\pi}\int_0^{2\pi} g\bigl({\rm exp}(i\theta)v\bigr)\,\dd\theta
\end{equation}
descends to a bounded continuous function on $\mathbb{P}(\mathcal{H})$ obeying $\int_{\mathcal{S}(\mathcal{H})} g\,\dd\tilde{\mu}_\rho = \int_{\mathbb{P}(\mathcal{H})} \bar{g}\,\dd\mu_\rho$. Because the spherical GAP measure is likewise phase invariant and shares the same projective pushforward by Theorem~1, both measures agree on all bounded continuous functions and therefore coincide on $\mathcal{S}(\mathcal{H})$.

\textit{Why fixed-order global $t$-designs cannot replace full block symmetry.} To illustrate why replacing full blockwise Haar invariance in Theorem~1 or Eq.~(5) by any fixed finite moment order $t \ge 1$ fails to guarantee weak convergence, set $\rho = I_r / r$ ($r \ge 2$) and $N = r^{n - 1}$, and fix an orthonormal bath basis $\{\ket{y}\}_{y=1}^N$. Under the global Haar distribution on $\mathbb{C}^{r^n}$ (which is the single block of $\rho^{\otimes n}$), expanding $\ket{\Psi_{\mathrm{Haar}}} = \sum_{y=1}^N \sqrt{p_y}\ket{\psi_y}\ket{y}$ yields Dirichlet probabilities $(p_1, \dots, p_N) \sim \mathrm{Dirichlet}(r, \dots, r)$ independent of the mutually independent Haar unit vectors $\ket{\psi_y} \in \mathbb{C}^r$ (with independent uniform phases). Now fix any finite weighted complex projective $t$-design $\mathcal{D}$ on $\mathbb{CP}^{r-1}$ (for $r = 2$ and $t = 2$, the six Pauli eigenstates with equal weight $1/6$). Construct the alternative global pure-state law $\nu_n^{(t)}$ by keeping the same Dirichlet weights $(p_1, \dots, p_N)$ and replacing each $\ket{\psi_y}$ independently by ${\rm exp}(i\theta_y)\ket{\phi_y}$, where $\theta_y \overset{\mathrm{iid}}{\sim} \mathrm{Uniform}[0, 2\pi)$ and $P_{\phi_y} \overset{\mathrm{iid}}{\sim} \mathcal{D}$ independently of $(p_y)$ and $(\theta_y)$.

For every moment order $1 \le k \le t$, expanding the $k$-copy tensor product $\mathbb{E}_{\nu_n^{(t)}}[(\ketbra{\Psi}{\Psi})^{\otimes k}]$ over bath index tuples $(y_1, \dots, y_k)$ and $(y'_1, \dots, y'_k)$ gives phase factors $\prod_{j=1}^k {\rm exp}[i(\theta_{y_j} - \theta_{y'_j})]$. Averaging over the independent uniform phases $\theta_y$ eliminates every term unless each bath label $y$ appears the exact same number of times $m_y \le k \le t$ among kets and bras. Because the branches $\ket{\phi_y}$ are mutually independent given $(p_y)$ and $\mathbb{E}[(P_{\phi_y})^{\otimes m_y}]$ matches the Haar $m_y$-copy moment for every $m_y \le t$ by the $t$-design property, every surviving term matches the global Haar moment identically,
\begin{equation}
\mathbb{E}_{\nu_n^{(t)}}\!\left[P_\Psi^{\otimes k}\right] = \mathbb{E}_{\mathrm{Haar}}\!\left[P_\Psi^{\otimes k}\right] \qquad (1 \le k \le t).
\end{equation}
In particular, $\nu_n^{(t)}$ has exact product mean $(I_r/r)^{\otimes n}$ and matches every global polynomial observable up to order $t$ (including the two-copy agreement observable $f_{\mathrm{agr}}$ whenever $t \ge 2$). Measuring the bath in $\{\ket{y}\}$, however, prepares the discrete ensemble $\mathcal{T}_{\mathcal{B}}\nu_n^{(t)} = \mathcal{D}$ at every $n \ge 2$, which remains at a strictly positive $d_{\mathrm{BL}}$ distance from the continuous Haar target $G_{I_r/r}$. Replacing full block invariance by approximate moment constraints therefore requires the moment order and precision to scale with the desired accuracy of the projected-ensemble distribution.

\bibliography{Refs}